\documentclass[12pt]{article}

\usepackage[a4paper,margin=1in]{geometry}
\usepackage{setspace}
\usepackage{amsmath,amssymb,amsfonts,amsthm,mathtools}
\usepackage{booktabs,tabularx,array}
\usepackage{graphicx}
\usepackage{xcolor}

\usepackage{tikz}
\usepackage{subcaption}
\usepackage{multirow}
\usetikzlibrary{positioning,arrows.meta}
\usepackage[percent]{overpic}
\usepackage{eso-pic}

\usepackage{authblk}
\usepackage{subcaption}
\usepackage{enumitem}
\setlist[enumerate,1]{label=(\alph*),leftmargin=2.2em}
\setlist[enumerate,2]{label=(\roman*),leftmargin=2.2em}

\usepackage[font=normalsize]{caption}

\usepackage[authoryear,round]{natbib}

\usepackage{bibunits}
\defaultbibliographystyle{apalike}
\defaultbibliography{reference}

\usepackage[colorlinks=true,citecolor=blue,linkcolor=red,urlcolor=red]{hyperref}
\usepackage{titlesec}
\usepackage{algorithm}
\usepackage{algpseudocode}
\usepackage{arydshln}

\titleformat{\section}
{\fontsize{14.4}{17}\selectfont\bfseries} {\thesection} {0.6em} {}

\titleformat{\subsection}
{\fontsize{12}{14.5}\selectfont\bfseries} {\thesubsection} {0.6em} {}

\makeatletter

\let\c@remark\undefined
\makeatother

\newtheorem{remark}{Remark}

\def\m{\mathcal}    \def\dd{{\rm d}}     
\newcommand{\R}{\mathbb{R}}
\newcommand{\E}{\mathbb{E}}
\newcommand{\Pp}{\mathbb{P}}
\newcommand{\cX}{\mathcal{X}}
\newcommand{\cZ}{\mathcal{Z}}

\newcommand{\cG}{\mathcal{G}}

\newcommand{\cR}{\mathcal{R}}
\newcommand{\Unif}{\operatorname{Unif}}

\newcommand{\Var}{\operatorname{Var}}

\newcommand{\mnorm}[1]{{\vert\kern-0.25ex\vert\kern-0.25ex\vert #1
\vert\kern-0.25ex\vert\kern-0.25ex\vert}}
\newcommand{\bmnorm}[1]{{\big\vert\kern-0.25ex\big\vert\kern-0.25ex\big\vert #1
\big\vert\kern-0.25ex\big\vert\kern-0.25ex\big\vert}}
\newcommand{\Bmnorm}[1]{{\Big\vert\kern-0.25ex\Big\vert\kern-0.25ex\Big\vert #1
\Big\vert\kern-0.25ex\Big\vert\kern-0.25ex\Big\vert}}
\newcommand{\bbmnorm}[1]{{\bigg\vert\kern-0.25ex\bigg\vert\kern-0.25ex\bigg\vert #1
\bigg\vert\kern-0.25ex\bigg\vert\kern-0.25ex\bigg\vert}}
\newcommand{\BBmnorm}[1]{{\Bigg\vert\kern-0.25ex\Bigg\vert\kern-0.25ex\Bigg\vert #1
\Bigg\vert\kern-0.25ex\Bigg\vert\kern-0.25ex\Bigg\vert}}

\usepackage{newtxtext,newtxmath}

\newtheorem{theorem}{Theorem}

\newtheorem{lemma}{Lemma}
\newtheorem{corollary}{Corollary}

\newtheorem{assumption}{Assumption}

\newcommand{\blind}{1}

\begin{document}
\makeatletter
\let\oldaddcontentsline\addcontentsline
\def\addcontentsline#1#2#3{}
\makeatother

\def\spacingset#1{\renewcommand{\baselinestretch}%
{#1}\small\normalsize} \spacingset{1}


\if1\blind { \bigskip \bigskip \bigskip \title{\LARGE\bf Identifiable Conditional Generative Models with Monotone Bernstein Networks} \author[1]{Chenyang Wang\thanks{cw80@illinois.edu}} \author[2]{Yanglei Song\thanks{yanglei.song@queensu.ca}} \author[3]{Yun Yang\thanks{yy84@umd.edu}} \affil[1]{\small Department of Statistics, University of Illinois Urbana-Champaign} \affil[2]{\small Department of Mathematics and Statistics, Queen's University} \affil[3]{\small Department of Mathematics, University of Maryland, College Park} 
\date{\vspace{-4em}}
\maketitle
} \fi

\if0\blind { \bigskip \bigskip \bigskip
  \begin{center}
{\LARGE\bf Identifiable Conditional Generative Models with Monotone Bernstein Networks}
\end{center}
\medskip } \fi

\setstretch{1} \bigskip

\begin{bibunit}

\begin{abstract}
Conditional generative models offer a flexible approach to conditional distribution estimation, but their generative maps are generally not identifiable. For univariate responses, we address this issue by imposing monotonicity with respect to a uniform latent variable, so that the generative map coincides with the conditional quantile function. We propose a neural-network-based Bernstein polynomial generator that guarantees monotonicity while allowing flexible dependence on covariates and accommodating conditional distributions with unbounded support. We establish fast excess-risk rates for training objectives based on maximum mean discrepancy, including the energy score, using only a fixed number of auxiliary Monte Carlo samples under suitable kernel conditions. By combining these objectives with weighted check loss, we further obtain sharper uniform quantile-error bounds in selected regions without sacrificing the global distributional convergence rate. For multivariate responses, we derive fast joint energy-risk rates under stagewise energy-score training. Numerical experiments show that the monotonicity constraint also acts as an implicit regularizer, improving estimation accuracy and training stability while mitigating probability collapse.
\end{abstract}


\spacingset{1.25}

\AtBeginDocument{%
    \setlength{\abovedisplayskip}{7pt plus 2pt minus 2pt}
    \setlength{\belowdisplayskip}{7pt plus 2pt minus 2pt}
    \setlength{\abovedisplayshortskip}{4pt plus 2pt minus 1pt}
    \setlength{\belowdisplayshortskip}{5pt plus 2pt minus 2pt}
}

\section{Introduction}

Conditional generative models provide an implicit approach to conditional distribution estimation by learning a transformation that generates responses from covariates and auxiliary randomness. Given covariates $X$ and a response $Y$, let $Z\sim P_Z$ be an auxiliary random vector, referred to as the latent variable, independent of $X$. A transformation $g$, called the \textit{generative map}, is learned so that, given $X$, the distribution of $g(X,Z)$ approximates that of $Y$.
Once learned, the generative map provides conditional samples that can be used to estimate moments, probabilities, prediction intervals, and other distributional functionals. In practice, $g$ is often parameterized by a deep neural network and trained using adversarial \citep{goodfellow2014gan}, kernel \citep{dziugaite2015gmmn}, flow-based \citep{papamakarios2021flows}, energy-based \citep{shenmeinshausen2025engression,chai2026neural}, or transport-based \citep{song2026wasserstein} objectives.

Accurate estimation of the conditional distribution, however, does not guarantee identifiability of the underlying generative map \citep{khemakhem2020variational,xi2023indeterminacy}. For example, different initializations of the optimization algorithm or small perturbations of the training data may lead to substantially different learned maps, even when their distributional fits are nearly identical. Consequently, the learned map remains a black box that is difficult to interpret or compare across runs. Moreover, conditional quantiles generally cannot be extracted from the map without Monte Carlo (MC) approximation, which incurs additional computational
cost and sampling error.
This raises a natural question of whether one can \emph{retain the flexibility of conditional generative models while ensuring identifiability and interpretability of the learned map}.

\subsection{Identifiability and monotone Bernstein networks}

For scalar responses, we address this nonidentifiability by exploiting a classical property of conditional quantile functions. By the noise-outsourcing lemma \citep{kallenberg2002foundations}, any conditional distribution can be represented using a scalar latent variable $U\sim\Unif(0,1)$ independent of $X$. If we further require $\tau\mapsto g(x,\tau)$ to be nondecreasing for every $x$, where $\tau\in(0,1)$ denotes a fixed latent input, then the generative map is uniquely identified by the conditional distribution, up to null sets, without restricting the class of distributions that can be represented. Indeed, letting $F_0(\cdot\mid x)$ denote the true conditional distribution function, the identified map is $g_0(x,\tau)=F_0^{-1}(\tau\mid x)$, the conditional quantile function. This identification property is well known in the quantile regression literature \citep{koenker2005quantile,carlier2016vector}. 
We use this classical identification to learn an interpretable quantile map through distributional objectives, including the energy score \citep{gneiting2007scoring} and maximum mean
discrepancy \citep[MMD,][]{gretton2012mmd}.
Our numerical results in Section~\ref{sec:numerics} also show that these distributional objectives can yield more accurate conditional distribution estimation than check-loss training. Moreover, the estimated generative map directly provides simultaneous \textit{noncrossing} conditional quantile estimates at different latent levels, without additional MC sampling.

To impose monotonicity on the generative map, we seek a function class that is nondecreasing in the latent input $\tau$ while retaining flexible nonlinear dependence on the covariates $x$. One approach is to penalize negative partial derivatives \citep{shen2024requ}, but such penalties do not guarantee monotonicity.
Alternatively, \cite{brando2022partial} constructs quantile functions by integrating Chebyshev polynomial approximations of learned positive derivatives. However, these approximations may become negative between interpolation nodes, so the resulting quantile functions are not guaranteed to be monotone.
Monotone spline transformations \citep{durkan2019neural} and constrained neural architectures \citep{wang2024pgqr,runje2023constrained,nolte2022expressive} can also enforce monotonicity directly. Our goal is to develop a construction that not only guarantees monotonicity but also admits explicit approximation and complexity bounds for theoretical analysis. This motivates our use of Bernstein polynomials (BP).

BPs have well-established approximation and shape-preserving properties \citep{lorentz2012bernstein}, and monotonicity can be enforced by ordering their coefficients. They have been used to estimate smooth quantile functions \citep{cheng1995bernstein} and construct noncrossing quantile processes \citep{reich2011bayesian}. More recently, Bernstein quantile networks have combined Bernstein expansions with neural networks 
to represent conditional quantile functions
\citep{bremnes2020ensemble,schulz2022machine}. 
Building on these works, we propose a monotone Bernstein generator that uses a single scalar-output neural network to parameterize the coefficient increments. In our fixed-grid construction, the number of trainable parameters remains unchanged as the Bernstein degree increases, provided the network architecture is fixed. We also introduce a tail-rescaled construction to accommodate conditional distributions with unbounded support. Under suitable regularity conditions, we establish approximation and complexity bounds for the proposed shared-network representation. The detailed construction and its comparison with existing Bernstein quantile networks are presented in Sections~\ref{subsec:architecture} and~\ref{subsec:shared-surface-theory}. Numerical results in Section~\ref{sec:numerics} further demonstrate that the proposed generator achieves accurate conditional distribution estimation with relatively few network parameters, even for heavy-tailed distributions, while exhibiting favorable optimization behavior.


\subsection{Additional benefits of monotonicity}\label{sec:benefits}

\begin{figure*}[t]
\centering

\begin{overpic}[width=0.32\textwidth]{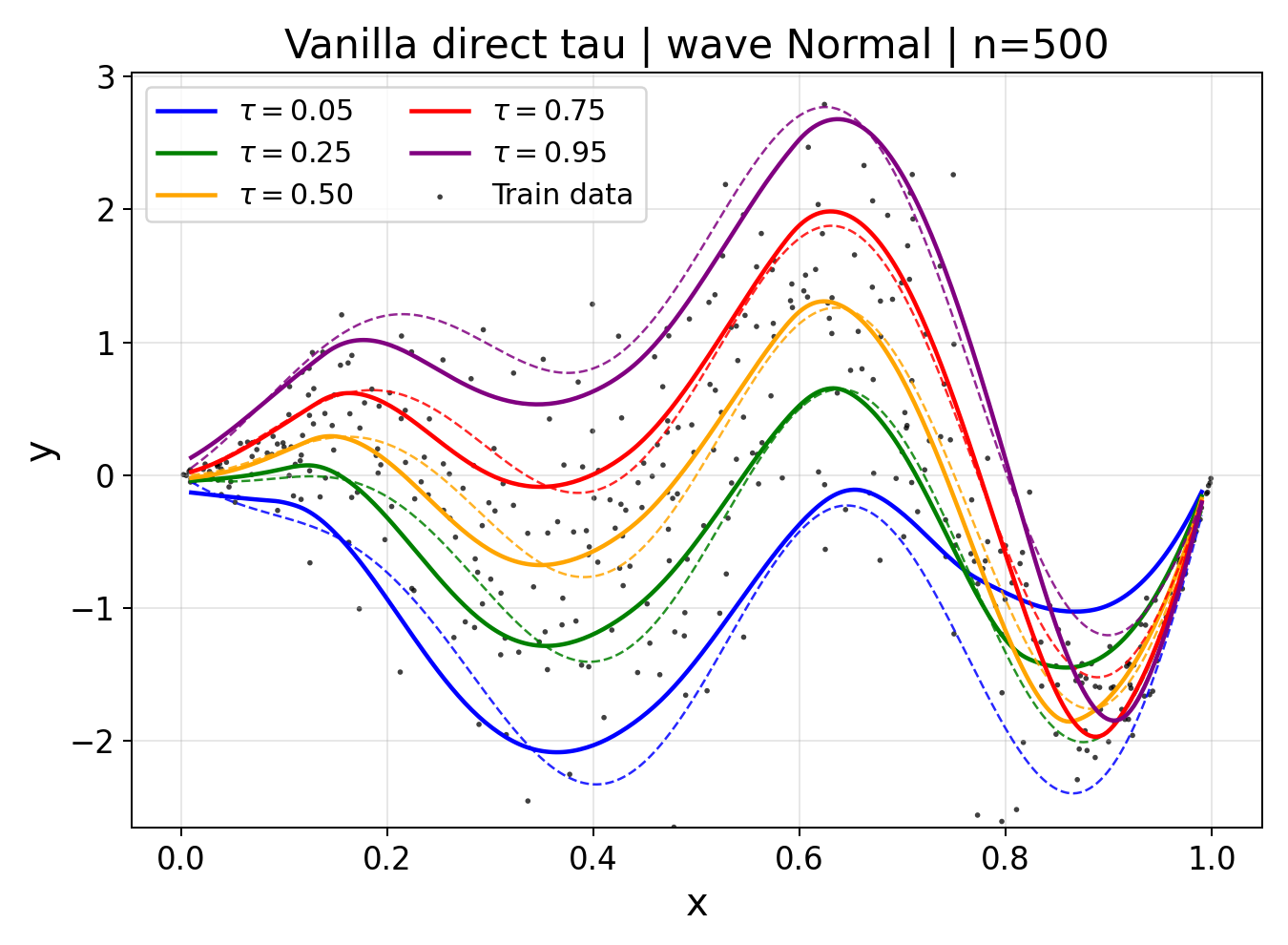}
\put(3,75){\small\bfseries (a)}
\end{overpic}\hfill
\begin{overpic}[width=0.32\textwidth]{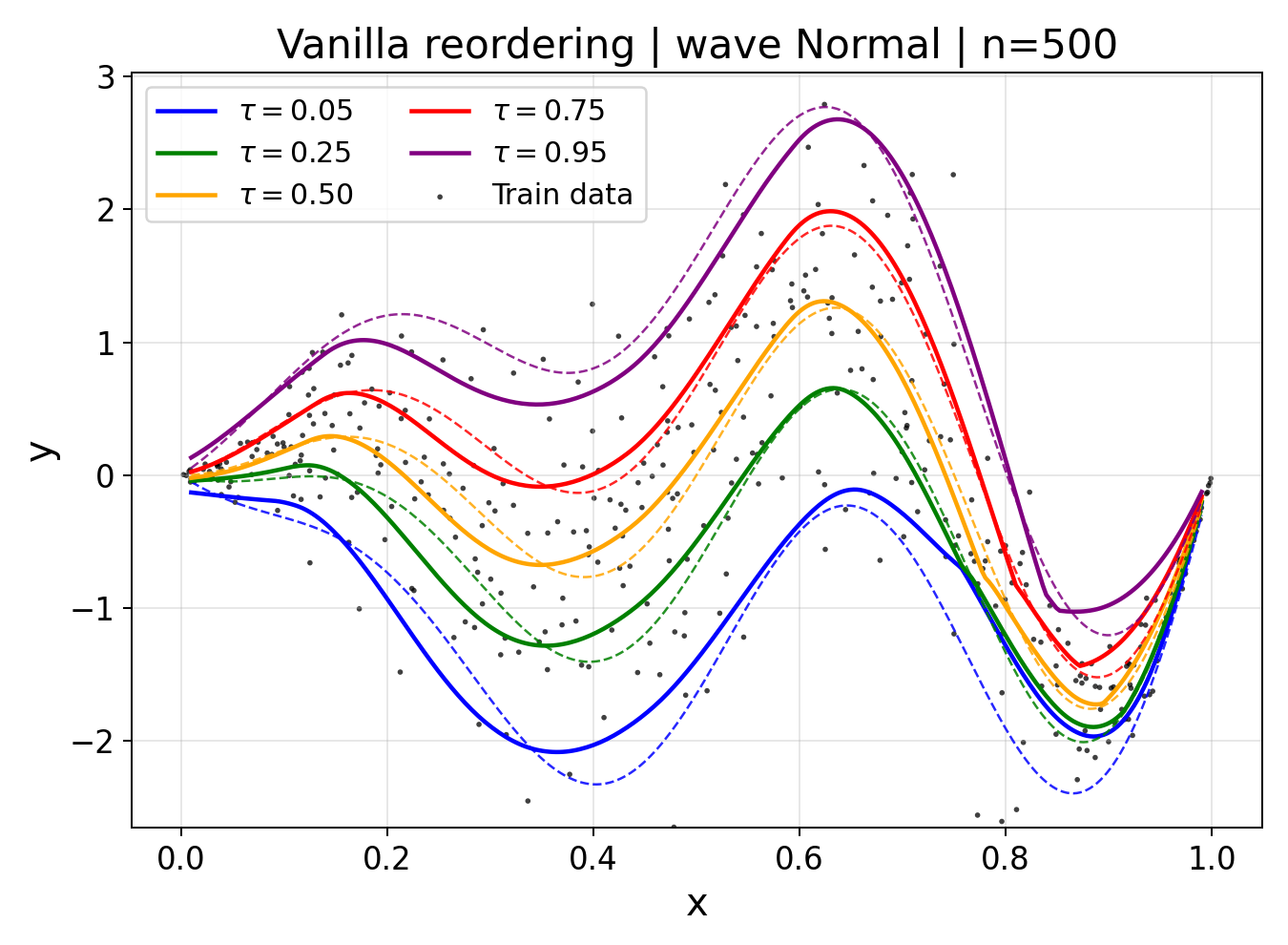}
\put(3,75){\small\bfseries (b)}
\end{overpic}\hfill
\begin{overpic}[width=0.32\textwidth]{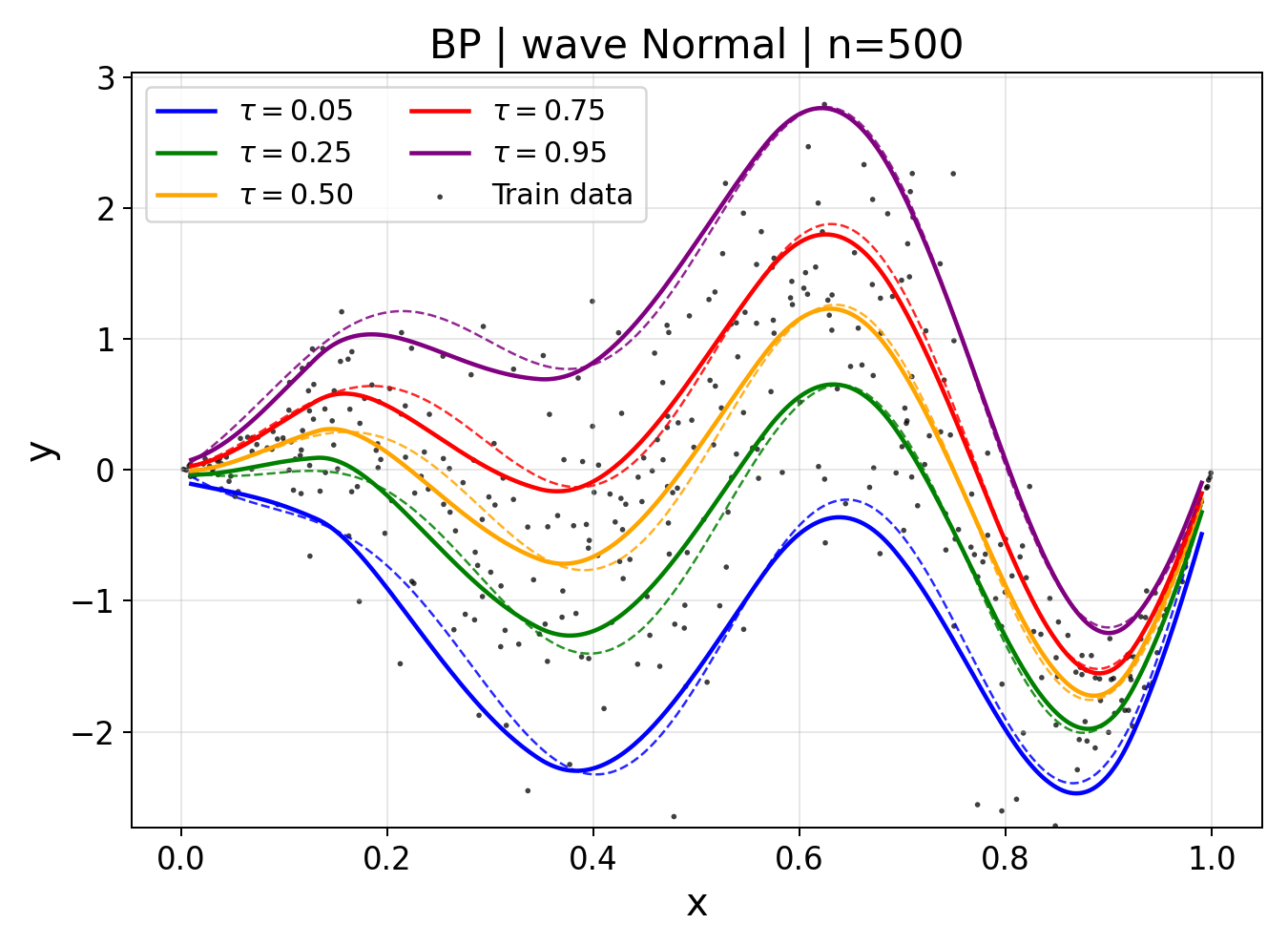}
\put(3,75){\small\bfseries (c)}
\end{overpic}

\caption{Comparison of conditional generative maps for a wavy Normal example with $n=500$. From left to right, the panels show \textbf{(a)} an unconstrained generator, \textbf{(b)} its post hoc rearrangement, and \textbf{(c)} the monotone Bernstein generator. Solid curves show the fitted generative maps evaluated at five fixed latent levels, dashed curves represent the true conditional quantiles, and black dots denote training observations.}
\label{fig:intro-collapse}
\end{figure*}

First, the shape constraint acts as an implicit regularizer, improving estimation stability and helping avoid the local probability mass collapse observed in some unconstrained generative models. Figure~\ref{fig:intro-collapse} illustrates this effect by comparing an unconstrained generator, its post hoc rearrangement, and our proposed monotone Bernstein generator. Post hoc rearrangement is commonly used in quantile regression to eliminate quantile crossing \citep{chernozhukov2010quantile}. Although it removes crossings among the fitted quantile curves, it preserves the fitted conditional distribution and therefore cannot correct the local probability mass collapse around $x=0.85$ in this example. In contrast, the monotone fit avoids this collapse. 
In Section \ref{subsec:distribution-performance}, we show numerically that monotone generators improve conditional distribution estimation over unconstrained generators, with larger gains in higher dimensions.

Second, the monotonicity constraint allows us to establish stronger statistical guarantees using only a fixed number of auxiliary MC samples. Among the distributional objectives we consider, the energy score coincides with the continuous ranked probability score (CRPS) for scalar responses. Existing studies have established convergence bounds for conditional distribution estimation under CRPS \citep{pic2023distributional,dombry2024distributional}. More recently, \citet{chai2026neural} obtained a fast convergence rate under energy-score training, but required the number $m$ of auxiliary samples per observation to grow with the training sample size. In contrast, we establish the same polynomial convergence rate for MMD objectives satisfying suitable kernel conditions, including the energy score, using any fixed number $m\ge 2$ of latent draws. This reduces the computational cost of training without sacrificing the convergence rate.

\subsection{Two extensions}

The first extension combines an MMD objective with weighted integrated quantile check loss to improve estimation in selected quantile regions while maintaining accuracy over the entire conditional distribution. Since the monotone generative map coincides with the conditional quantile function, integrated check loss can be directly incorporated into training, with weights emphasizing selected quantile regions, particularly near the tails where observations are relatively scarce. The MMD component, meanwhile, accounts for the fit to the full conditional distribution. While quantile weighting has been studied in forecast evaluation \citep{gneiting2011weighted}, we incorporate it into training and establish corresponding statistical guarantees. We obtain sharper uniform quantile-error bounds over selected interior regions while preserving the global MMD convergence rate; see Section~\ref{subsec:combined-theory}. Numerical experiments further show that the combined objective improves conditional distribution estimation compared with energy-score-only training using the same monotone BP architecture.

The second extension concerns multivariate responses, where we focus on stagewise energy-score training.
A standard approach to extending univariate methods to the multivariate setting is through a triangular, or inverse Rosenblatt, representation, which decomposes a joint distribution into a sequence of univariate conditional distributions \citep{rosenblatt1952remarks,irons2022triangular}. Such constructions have also been considered for multivariate conditional generation, including generalized Engression \citep{shen2026generalized}. Following this approach, we train a scalar monotone generator for each response coordinate conditional on the preceding
coordinates, using the energy score. We extend our univariate analysis by controlling error propagation through the triangular construction. Under suitable regularity and stability conditions, we establish a fast convergence rate
for the \textit{joint} energy risk with a \textit{fixed} number of auxiliary samples, improving on existing bounds at matched smoothness and dimension
\citep{huang2026theoretical,chen2026error,tan2026belted}.


Additional related work on conditional generation, noncrossing quantile regression, and triangular representations is discussed in Supplementary Section~\ref{supp:related-work}.

\subsection{Our contributions and organization}

Our main contributions are summarized as follows:

\noindent
\textbf{(i).~Identifiability and quantile interpretation.} For scalar responses, we address the identifiability and interpretability issues of conditional generative models by imposing monotonicity on the generative map with respect to the latent variable. This identifies the generative map with the conditional quantile function, allowing direct evaluation of conditional quantiles without additional Monte Carlo (MC) sampling.

\noindent \textbf{(ii).~Monotone BP networks.} We propose a BP network that enforces monotonicity in the latent variable while allowing flexible nonlinear dependence on the covariates. Our construction allows extensive parameter sharing across Bernstein coefficients and accommodates conditional distributions with unbounded tails. We establish quantitative bounds for approximating conditional quantile functions with this shared architecture.

\noindent \textbf{(iii).~Fast rates with fixed auxiliary sampling.} We establish fast MMD excess-risk rates under suitable kernel conditions using only a fixed number of auxiliary Monte Carlo (MC) samples. Combining MMD with weighted integrated quantile check loss yields sharper uniform quantile-error bounds over selected regions while preserving the global MMD convergence rate. Numerical results further show that the monotonicity constraint acts as an implicit regularizer, improving estimation stability and helping prevent the probability collapse observed in unconstrained models.

\noindent \textbf{(iv).~Extension to multivariate responses.} We extend the proposed method to multivariate conditional generation through a triangular representation. By controlling the propagation of stagewise energy-score estimation errors, we establish fast convergence rates for the \textit{joint} energy risk with a fixed number of auxiliary samples.

\smallskip
The remainder of the paper is organized as follows. Section~\ref{sec:method} introduces the identifiable conditional generative model and establishes its connection to conditional quantile functions. Section~\ref{sec:estimation} introduces the training objectives and the monotone BP network, followed by two extensions involving the combined loss and multivariate responses. Section~\ref{sec:theory} establishes approximation bounds, fast convergence rates with fixed auxiliary sampling, and theoretical guarantees for quantile estimation and multivariate conditional generation. Section~\ref{sec:numerics} evaluates the proposed method on simulated and real data.
Section~\ref{sec:discussion} concludes with a discussion. Additional literature review, technical proofs, and numerical results are provided in the supplementary material.

\section{Identifiable Monotone Conditional Generative Models}
\label{sec:method}

Let $(X,Y)$ be a random pair, where $X$ takes values in $\cX\subseteq\R^p$ and $Y\in\R$. Let $P_X$ denote the marginal distribution of $X$, and let $P_0(\cdot\mid x)$ denote the conditional distribution of $Y$ given $X=x$. A conditional generative model represents this law through a measurable map $g:\cX\times\cZ\to\R$ and an auxiliary random variable $Z\sim P_Z$ independent of $X$. Let $P_g(\cdot\mid x)$ denote the law of $g(x,Z)$. Conditional generative modeling aims to learn $g$ such that $P_g(\cdot\mid x)$ approximates $P_0(\cdot\mid x)$, allowing conditional samples to be generated without explicitly estimating the underlying conditional density, if it exists.

However, the generative map is generally not identifiable from the conditional distribution. To see this, let $T:\cX\times\cZ\to\cZ$ be a measurable transformation such that $T(x,Z)\sim P_Z$ for $P_X$-almost every $x$. Then $g(x,Z)\stackrel{d}{=}g[x,T(x,Z)]$ for $P_X$-almost every $x$. Thus, the two generative maps $g(x,z)$ and $g[x,T(x,z)]$ can produce different outputs for the same inputs, while inducing the same conditional distribution and achieving the same population risk under distribution-matching objectives. Consequently, the latent inputs remain difficult to interpret: it is unclear which aspects of the generated response they control, and their effects are not uniquely determined by the conditional distribution.

For scalar responses, any conditional distribution can be
represented using $U\sim\Unif(0,1)$ independent of $X$. Let $F_0(y\mid x)=\Pp(Y\le y\mid X=x)$ denote the conditional cumulative distribution function (CDF), and define the conditional quantile function by $Q_0(x,\tau)=\inf\{y\in\R:F_0(y\mid x)\ge\tau\}$ for $\tau\in(0,1)$. The following result is a standard consequence of the noise-outsourcing lemma \citep{kallenberg2002foundations}, also used in conditional generative modeling \citep{zhou2023deep,nguyen2024generative,song2026wasserstein}.

\begin{lemma}[Scalar noise outsourcing]
\label{lemma:noise-outsourcing}
On an extension of the underlying probability space, there exists $U\sim\Unif(0,1)$ independent of $X$ such that $Y=Q_0(X,U)$ almost surely. Moreover, for any $U'\sim\Unif(0,1)$ independent of $X$, $Q_0(X,U')$ has the same conditional distribution as $Y$ given $X$.
\end{lemma}

This lemma shows that the conditional quantile function $Q_0(x,\tau)$ provides a valid generative map, but training an unrestricted generator using a distributional loss does not necessarily recover this map. An important property of $Q_0(x,\tau)$ is that it is nondecreasing in $\tau$ for every $x$. The classical uniqueness property of univariate quantile functions \citep{koenker2005quantile,chernozhukov2010quantile} also establishes the converse: among all generators driven by a uniform latent variable and inducing the same conditional distribution, any nondecreasing generator must coincide with $Q_0(\cdot,\cdot)$ almost everywhere, as stated in the following lemma.

\begin{lemma}[Monotone uniqueness and quantile representation]
\label{lemma:monotone-uniqueness}
Let $g_1,g_2:\cX\times(0,1)\to\R$ be measurable maps that are nondecreasing in their second argument. Suppose that $P_{g_1}(\cdot\mid x)=P_{g_2}(\cdot\mid x)=P_0(\cdot\mid x)$ for $P_X$-almost every $x$. Then $g_1(x,\tau)=g_2(x,\tau)=Q_0(x,\tau)$ for $P_X$-almost every $x$ and Lebesgue-almost every $\tau\in(0,1)$.
\end{lemma}

For completeness, proofs of both lemmas are provided in Supplementary Section~\ref{supp:proof_section2}. Together, these results show that imposing monotonicity on the generative map with respect to the latent variable resolves the nonidentifiability issue without restricting the class of conditional distributions that can be represented. Even when a fitted monotone generator does not recover the true conditional distribution, it still agrees almost everywhere with the quantile function of its induced conditional distribution $P_g(\cdot\mid x)$. For a continuous monotone generative map, this identity holds at every $\tau\in(0,1)$. Thus, the latent input has a direct interpretation as a conditional quantile level, allowing conditional quantiles to be obtained by evaluating $g(x,\tau)$ without additional MC approximation or post hoc rearrangement.



\section{Training Monotone Conditional Generators with Bernstein Networks}
\label{sec:estimation}

In this section, we first introduce the distributional training objectives and develop the monotone BP network based on a shared increment representation. We then consider two extensions: combining MMD with weighted integrated quantile check loss and extending energy-score training to multivariate responses through a triangular construction.

\subsection{Distributional training objectives}
\label{subsec:training-objectives}

Let $U,V\stackrel{\mathrm{iid}}{\sim}\Unif(0,1)$ be independent of $(X,Y)$, and recall that $P_g(\cdot\mid x)$ denotes the conditional distribution induced by $g(x,U)$. We start with the general squared maximum mean discrepancy \citep[MMD,][]{gretton2012mmd} objective. For a measurable positive-definite kernel $K:\R\times\R\to\R$ and two probability distributions $P$ and $Q$ on $\R$, define
\begin{equation*}
    \operatorname{MMD}_K^2(P,Q)
    =    \E K(A,A')+\E K(B,B')-2\E K(A,B),
\end{equation*}
where $A,A'$ are independent draws from $P$, $B,B'$ are independent draws from $Q$, and all four random variables are mutually independent, assuming the expectations are finite. We define the population MMD risk of a generative map $g$ by
\begin{equation}
D_K(g):\,= \,
    \cR_{\mathrm{MMD},K}(g)
    =\E_X\operatorname{MMD}_K^2
      \big[\,P_g(\cdot\mid X),\,P_0(\cdot\mid X)\big], \label{eq:mmd-risk}
\end{equation}
where $\E_X$ denotes expectation with respect to the marginal distribution $P_X$, assuming the expectation is finite. Two examples of stationary kernels are the Laplace kernel $K_t^{\rm L}(a,b)=\exp\{-t|a-b|\}$ and the Gaussian kernel $K_t^{\rm G}(a,b)=\exp\{-t(a-b)^2\}$, where $t>0$ controls the sensitivity of the kernel to differences between responses. A nonstationary example is the distance-induced kernel $K_{\mathrm E}(a,b)=\tfrac12\{|a|+|b|-|a-b|\}$, which is associated with the energy score \citep{sejdinovic2013equivalence}. The population energy risk of a generative map $g$ is defined as $\cR_{\mathrm E}(g) = \E\Big[|Y-g(X,U)|-\frac12|g(X,U)-g(X,V)| \Big]$. Under the moment condition $\E|Y|+\E|g(X,U)|<\infty$, minimizing the energy risk is equivalent to minimizing $D_{K_{\mathrm E}}(g)$. For scalar responses, $\cR_{\mathrm E}(g)$ coincides with the expected continuous ranked probability score (CRPS). Let $F_g(\cdot\mid x)$ denote the conditional CDF of $g(x,U)$. The CRPS divergence identity \citep[Section~4.2]{gneiting2007scoring} then gives
\begin{equation}
D_{K_{\mathrm E}}(g)
=\cR_{\mathrm E}(g)-\cR_{\mathrm E}(Q_0)
=\E_X\int_{\R}
\{F_g(y\mid X)-F_0(y\mid X)\}^2\,\dd y.
\label{eq:energy-excess}
\end{equation}
Hence, the energy excess risk equals the integrated squared error between the generated and true conditional CDFs. The energy score requires no bandwidth selection.

We next introduce the empirical training criteria. Let
$\{(X_i,Y_i)\}_{i=1}^n$ be independent and identically distributed
observations from $P_{XY}$. For each observation, we generate
$m\ge2$ auxiliary samples
$U_{i1},\ldots,U_{im}\stackrel{\mathrm{iid}}{\sim}\Unif(0,1)$,
independently across observations and independently of the training
data. Since the term in the MMD objective involving two independent
draws from the true conditional distribution does not depend on $g$,
it can be omitted from the training objective. We thus consider
the empirical criterion
\begin{equation*}
    \widehat{\cR}_{\mathrm{MMD},m}(g)
    =
    \frac1n\sum_{i=1}^n
    \left[
        \frac{1}{m(m-1)}
        \sum_{j\ne\ell}
        K\{g(X_i,U_{ij}),g(X_i,U_{i\ell})\}
        -\frac2m\sum_{j=1}^m
        K\{Y_i,g(X_i,U_{ij})\}
    \right].
\end{equation*}
For the energy kernel $K=K_{\mathrm E}$, this reduces to $\widehat{\cR}_{\mathrm{MMD},m}(g) =\widehat{\cR}_{\mathrm E,m}(g) -n^{-1}\sum_{i=1}^n|Y_i|$, where
\begin{equation*}
    \widehat{\cR}_{\mathrm E,m}(g)
    =
    \frac1n\sum_{i=1}^n
    \left[
        \frac1m\sum_{j=1}^m|Y_i-g(X_i,U_{ij})|
        -\frac{1}{2m(m-1)}
        \sum_{j\ne\ell}
        |g(X_i,U_{ij})-g(X_i,U_{i\ell})|
    \right].
\end{equation*}
The two empirical criteria therefore have the same minimizers. For each fixed $g$, $\widehat{\cR}_{\mathrm E,m}(g)$ is an unbiased estimator of $\cR_{\mathrm E}(g)$. Conditional on each observation $(X_i,Y_i)$, the corresponding summand can be expressed as a second-order U-statistic in the auxiliary draws.
Energy-score training of neural conditional generators has been studied in \citep{shenmeinshausen2025engression,chai2026neural,
tan2026belted,shen2026generalized}.
Section~\ref{subsec:energy-only-theory} presents our convergence guarantees for the monotone Bernstein class introduced next and comparisons to existing results.


\subsection{Monotone Bernstein representation}

For an integer $M\ge1$, let $b_{M,k}(\tau)=\binom{M}{k}\tau^k(1-\tau)^{M-k}$, $k=0,\ldots,M$, denote the Bernstein basis functions of degree $M$. We consider generative maps of the form
\begin{equation*}
    g_{\beta,M}(x,\tau)
    =
    \sum_{k=0}^{M}\beta_k(x)b_{M,k}(\tau),
    \qquad 0\leq\tau\leq1,
\end{equation*}
where $\beta_0,\ldots,\beta_M$ are coefficient functions of the covariates $x$. Differentiating with respect to $\tau$ gives
\begin{equation*}
    \partial_\tau g_{\beta,M}(x,\tau)
    =
    M\sum_{k=0}^{M-1}
    \{\beta_{k+1}(x)-\beta_k(x)\}
    b_{M-1,k}(\tau).
\end{equation*}
Since the Bernstein basis functions are nonnegative, the ordering $\beta_0(x)\leq\beta_1(x)\leq\cdots\leq\beta_M(x)$ ensures that $g_{\beta,M}(x,\tau)$ is nondecreasing in $\tau$ for every $x$. For each $x$, define the adjacent coefficient increments by $\Delta_{M,k}(x):=\beta_{k+1}(x)-\beta_k(x)$, $k=0,\ldots,M-1$. Then the identifying monotonicity constraint in Section~\ref{sec:method} can be enforced by requiring these increments to be nonnegative for every $x$ and $k$.

The classical Bernstein approximation uses function values at equally spaced nodes as coefficients. For $f\in C^2[0,1]$, the polynomial $\mathfrak B_Mf(\tau)=\sum_{k=0}^M f(k/M)b_{M,k}(\tau)$ satisfies $\|\mathfrak B_Mf-f\|_\infty \le \|f''\|_\infty/(8M)$ \citep{lorentz1986bernstein,devorelorentz1993}. For conditional quantile functions, however, $Q_0(x,\tau)$ may diverge as $\tau\to0$ or $\tau\to1$, making the endpoint coefficients undefined. To accommodate such distributions, we use shifted interior nodes and define the population reference polynomial
\begin{equation*}
    \tau_{M,k}=\frac{k+1/2}{M+1},\qquad k=0,\ldots,M,
    \qquad
    g_M^\circ(x,\tau)
    =\sum_{k=0}^{M}Q_0(x,\tau_{M,k})b_{M,k}(\tau).
\end{equation*}
For each fixed $M$, the coefficients are finite and nondecreasing
in $k$, ensuring that $g_M^\circ$ is well defined and nondecreasing
on $[0,1]$. When the true conditional quantile function is unbounded
near the endpoints, uniform approximation over $(0,1)$ is generally
impossible. We therefore derive approximation bounds in terms of
integrated quantile error, which further yield MMD approximation
guarantees for suitable kernels under the conditions in
Section~\ref{sec:theory}.

\subsection{Neural parameterization of ordered Bernstein coefficients}
\label{subsec:architecture}

We next develop a neural parameterization of the ordered Bernstein coefficients. Rather than learning the $M+1$ coefficient functions separately, we construct them using a central coefficient and $M$ nonnegative adjacent increments, all generated through a shared neural network. This allows extensive parameter sharing across the increments while retaining flexible nonlinear dependence on the covariates.

\smallskip \noindent {\bf Neural construction.} We take $M$ to be even so that $\tau_{M,M/2}=1/2$, and use the middle Bernstein coefficient $\beta_{M/2}(x)$, which approximates the conditional median, as the anchor. Let $s_\phi(x)=\operatorname{Stem}_\phi(x)$ be a neural network that extracts a shared feature representation of the covariates, where $\phi$ denotes its parameters. An anchor network $A_\eta$ maps these features to $\beta_{M/2}(x)$, while a scalar-output network $D_\theta$ generates the adjacent increments using both the covariate features and a latent location. Here, $\eta$ and $\theta$ denote the parameters of the two networks, respectively. For the increment between coefficients $k$ and $k+1$, let $r_{M,k}=(k+1)/(M+1)$, $k=0,\ldots,M-1$, denote the midpoint of the adjacent grid points $\tau_{M,k}$ and $\tau_{M,k+1}$. Given a nonnegative output transformation $\psi:\R\to[0,\infty)$, define $\beta_{M/2}(x) = A_\eta[s_\phi(x)]$ and $h_{\theta,\phi,M,k}(x) = \psi\!\left[D_\theta(s_\phi(x),r_{M,k})\right]$.
The same increment network $D_\theta$ is evaluated at every gap location $r_{M,k}$, so its parameters are shared across all $M$ increments.

To accommodate distributions with unbounded tails, we introduce a deterministic rescaling of increments. The spacing between adjacent quantiles may increase near $\tau=0$ and $\tau=1$, which would require larger network outputs if the increments were parameterized directly. Motivated by the tail regularity condition in Section~\ref{sec:theory}, we use the weight function $w(r)=4r(1-r)$ and define
\begin{equation}
    w_{M,k}
    =
    w(r_{M,k})
    =
    \frac{4(k+1)(M-k)}{(M+1)^2},
    \qquad
    \Delta_{\theta,\phi,M,k}(x)
    =
    \frac{h_{\theta,\phi,M,k}(x)}{(M+1)w_{M,k}}.
    \label{eq:tail-rescaled-increment}
\end{equation}
Here, $\Delta_{\theta,\phi,M,k}(x)$ parameterizes the adjacent coefficient increment $\Delta_{M,k}(x)$ defined in the preceding subsection. Since $w_{M,k}$ decreases toward the latent boundaries, the rescaling allows larger increments in these regions without requiring larger outputs from the shared network. Moreover, $\Delta_{\theta,\phi,M,k}(x)\geq0$ because $h_{\theta,\phi,M,k}(x)\geq0$ and $w_{M,k}>0$.

We reconstruct all Bernstein coefficients from the central coefficient using adjacent increments:
\begin{equation}
\label{eq:coefficient-reconstruction}
\begin{aligned}
\beta_{M/2}(x;\eta,\theta,\phi)&=A_\eta[s_\phi(x)],\\
\beta_{k+1}(x;\eta,\theta,\phi)-\beta_k(x;\eta,\theta,\phi)&=\Delta_{\theta,\phi,M,k}(x),\qquad k=0,\ldots,M-1.
\end{aligned}
\end{equation}

\begin{figure}[t]
    \centering
    \resizebox{\linewidth}{!}{%
\begin{tikzpicture}[
        font=\small,
        >=Latex,
        block/.style={
            draw,
            rounded corners=2pt,
            minimum height=9mm,
            align=center,
            inner sep=5pt
        },
        flow/.style={->, semithick}
    ]
        \node (x) {$x$};
        \node[block, right=7mm of x] (stem)
            {$s_\phi(x)$: Shared features};
        \coordinate[right=5mm of stem] (branch);

        \node[block, above right=-1mm and 12mm of stem] (anchor)
            {$A_\eta$: Anchor network};
        \node[right=8mm of anchor] (anchorout)
            {$\beta_{M/2}(x)$};

        \node[block, below right=-1mm and 12mm of stem] (surface)
            {$D_\theta$: Increment network};
        \node[below=5mm of surface] (index)
            {$r_{M,k}$};
        \node[block, right=6mm of surface] (positive)
            {$\psi$};
        \node[block, right=6mm of positive] (scale)
            {$\displaystyle\frac{1}{(M+1)w_{M,k}}$};
        \node[right=6mm of scale] (delta)
            {$\Delta_{M,k}(x)$};

        \draw[flow] (x) -- (stem);
        \draw[semithick] (stem.east) -- (branch);
        \draw[flow] (branch) |- (anchor.west);
        \draw[flow] (branch) |- (surface.west);
        \draw[flow] (anchor) -- (anchorout);
        \draw[flow] (index) -- (surface);
        \draw[flow] (surface) -- (positive);
        \draw[flow] (positive) -- (scale);
        \draw[flow] (scale) -- (delta);
    \end{tikzpicture}%
}
\caption{Neural parameterization of the ordered Bernstein coefficients. A shared feature map $s_\phi(x)$ feeds the anchor and increment networks, with nonnegative increments $\Delta_{M,k}(x)$ constructed from $D_\theta$ at gap locations $r_{M,k}$.}
    \label{fig:shared-surface-architecture}
\end{figure}
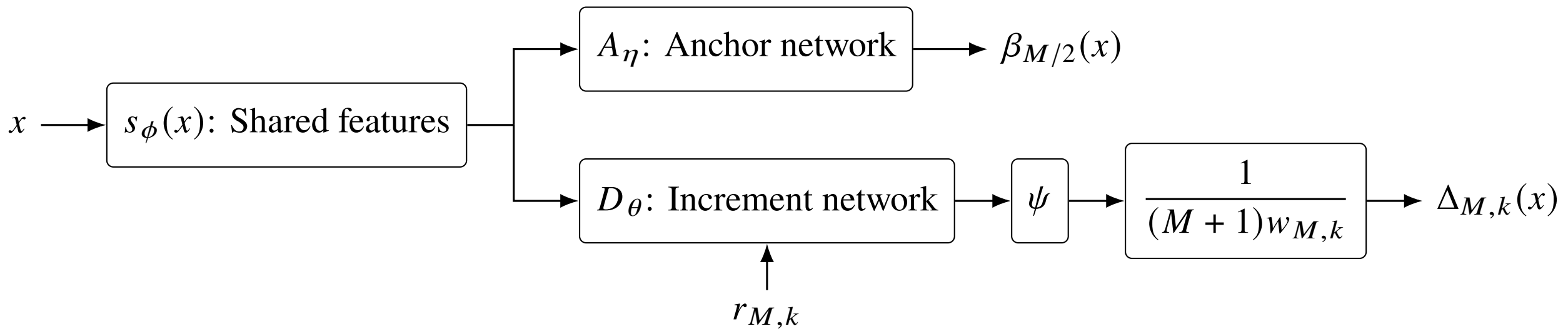

By construction, $\Delta_{\theta,\phi,M,k}(x)\geq0$ for every $x$ and $k$. Thus, the resulting Bernstein generator $g_{\eta,\theta,\phi,M}(x,\tau) = \sum_{k=0}^{M} \beta_k(x;\eta,\theta,\phi)b_{M,k}(\tau)$
is nondecreasing in $\tau$ for all network parameter values, ensuring that the monotonicity constraint is satisfied throughout training. We denote the resulting generator class with fixed gap locations and a shared increment network by $\cG_M^{\mathrm{surf}}$. An important feature of this construction is that, for fixed network widths and depths, the number of trainable parameters does not increase with the Bernstein degree $M$. Increasing $M$ only requires additional evaluations of the shared increment network. Figure~\ref{fig:shared-surface-architecture} illustrates the construction.

\smallskip \noindent {\bf Approximation interpretation.} We next explain why the shared-network construction, despite using substantially fewer parameters than separate networks for individual coefficients, can still approximate conditional quantile functions accurately. Recall the reference polynomial $g_M^\circ$ defined in the preceding subsection. If $Q_0(x,\cdot)$ is continuously differentiable on $(0,1)$, its adjacent reference coefficients satisfy
$Q_0(x,\tau_{M,k+1})-Q_0(x,\tau_{M,k})
    =
    \int_{\tau_{M,k}}^{\tau_{M,k+1}}
    \partial_\tau Q_0(x,r)\,\dd r$.
This suggests approximating the coefficient increments through a common function of the covariates and the latent location. To account for the possible growth of $\partial_\tau Q_0(x,r)$ near the endpoints, define the rescaled quantile derivative $s^\star(x,r)=4r(1-r)\partial_\tau Q_0(x,r)$. Applying the midpoint rule to the integral above gives the approximation
$\Delta_{M,k}^{\dagger}(x)
    :=
    \frac{s^\star(x,r_{M,k})}{(M+1)w_{M,k}}
    =
    \frac{\partial_\tau Q_0(x,r_{M,k})}{M+1}$.

This interpretation suggests using the anchor network to approximate the conditional median $Q_0(x,1/2)$ and the shared increment network to approximate the rescaled quantile derivative $s^\star(x,r)$. In particular, $s^\star(x,r)$ does not depend on the Bernstein degree $M$ and remains uniformly bounded under the tail regularity conditions in Section~\ref{sec:theory}, even when the conditional quantile function diverges near the endpoints. These properties are used in our approximation analysis to establish quantitative error bounds for the proposed shared-network construction. 
We emphasize that neither the true conditional quantile function nor its derivatives need to be estimated explicitly during training; 
the network is trained directly using the distributional loss.

\smallskip \noindent {\bf Comparison with existing Bernstein networks.} 
Existing Bernstein quantile networks
\citep{bremnes2020ensemble,schulz2022machine} use $M+1$
output coordinates to represent the coefficients or their increments.
In contrast, our construction uses a shared scalar-output network
evaluated at each gap location. Thus, increasing $M$ requires
more network evaluations but does not increase the number of
trainable parameters. The resulting approximation and complexity
bounds are discussed in Section~\ref{subsec:shared-surface-theory}.
These theoretical results apply to the fixed-grid shared-network
construction. In our numerical implementation, we also allow
learnable gap locations and location-specific linear readouts
while preserving monotonicity; see Supplementary
Section~\ref{supp:implementation-tuning} for details.

\subsection{Extension: combining MMD with weighted integrated quantile check loss}
\label{subsec:combined-objective}

\begin{algorithm}[t]
\caption{Stochastic training of the Bernstein generator}
\label{alg:training}
\begin{algorithmic}[1]
\Require Training data $\{(X_i,Y_i)\}_{i=1}^n$, validation data $\mathcal D_{\rm val}$, even Bernstein degree $M$, auxiliary MC sample size $m\ge2$, minibatch size $B$, maximum number of iterations $S$, minimum epoch $E_{\min}$, and a selected training objective
\State Initialize the network parameters and set $v_{\rm best}=\infty$
\For{$s=1,\ldots,S$}
\State Sample a minibatch $\mathcal B_s\subset\{1,\ldots,n\}$ with $|\mathcal B_s|=B$
\State Generate $U_{ij}^{(s)}\stackrel{\mathrm{iid}}{\sim}\Unif(0,1)$ for $i\in\mathcal B_s$ and $j=1,\ldots,m$
\State If a weighted check term is used, set $T_{ij}^{(s)}=F_\Pi^{-1}(U_{ij}^{(s)})$
\State Form the rescaled increments by \eqref{eq:tail-rescaled-increment} and reconstruct the ordered coefficients by \eqref{eq:coefficient-reconstruction}
\State Update the network using Adam to minimize the selected minibatch objective
\State At the end of each epoch, evaluate the validation loss and update $v_{\rm best}$ and the saved model if improved
\State Stop if at least $E_{\min}$ epochs have been completed and the stopping criterion based on validation loss is met
\EndFor
\State \Return the fitted generator $\widehat g$ with the best validation loss
\end{algorithmic}
\end{algorithm}

Since the monotone generative map coincides with the conditional
quantile function of its induced distribution, we can incorporate
quantile check loss into training to improve estimation in selected
quantile regions, while the MMD objective accounts for the fit to
the full conditional distribution. We consider a characteristic
kernel $K$ and the MMD risk introduced in
Section~\ref{subsec:training-objectives}. Weighted quantile scores
have previously been studied for forecast evaluation
\citep{gneiting2011weighted}; here we incorporate them into
training and establish corresponding statistical guarantees.

For $r\in\R$ and $\tau\in(0,1)$, define the check loss
$\rho_\tau(r)=r\{\tau-\mathbf1(r<0)\}$.
Let $\Pi$ be a probability measure on $(0,1)$ and
$T\sim\Pi$, independent of $(X,Y)$. We define the weighted
integrated quantile check risk as
$\cR_{\mathrm Q}^{\Pi}(g):=\E\rho_T\{Y-g(X,T)\}$,
with excess risk
$e_\Pi(g):=\cR_{\mathrm Q}^{\Pi}(g)-\cR_{\mathrm Q}^{\Pi}(Q_0)
=\int_0^1 e_g(u)\,d\Pi(u)$,
where
$e_g(u):=\E[\rho_u\{Y-g(X,u)\}-\rho_u\{Y-Q_0(X,u)\}]\ge0$.
We combine this risk with the MMD objective to obtain
\begin{equation}
\cR_{\lambda,\Pi,K}(g)
:=\cR_{\mathrm{MMD},K}(g)
+\lambda\cR_{\mathrm Q}^{\Pi}(g),
\qquad \lambda\ge0.
\label{eq:combined-loss-pop}
\end{equation}
The corresponding excess risk is
$\mathcal E_{\lambda,\Pi,K}(g)
:=\cR_{\lambda,\Pi,K}(g)-\cR_{\lambda,\Pi,K}(Q_0)
=D_K(g)+\lambda e_\Pi(g)$.
Since both terms are nonnegative,
$D_K(g)\le\mathcal E_{\lambda,\Pi,K}(g)$.
Thus, the combined objective retains control of the global
MMD discrepancy while placing additional emphasis on quantile
regions selected through $\Pi$.

To construct the empirical weighted check risk, we use the same
auxiliary uniforms as in Section~\ref{subsec:training-objectives}.
Specifically, let $T_{ij}=F_\Pi^{-1}(U_{ij})$, where
$F_\Pi^{-1}$ denotes the generalized quantile function of $\Pi$,
and define
\[
\widehat{\cR}_{\mathrm Q,m}^{\Pi}(g)
=\frac1{nm}\sum_{i=1}^n\sum_{j=1}^m
\rho_{T_{ij}}\{Y_i-g(X_i,T_{ij})\}.
\]
The empirical combined criterion is then
$\widehat{\cR}_{\lambda,\Pi,K,m}(g)
=\widehat{\cR}_{\mathrm{MMD},m}(g)
+\lambda\widehat{\cR}_{\mathrm Q,m}^{\Pi}(g)$.
In Section~\ref{subsec:combined-theory}, we establish
convergence guarantees for both the global MMD discrepancy
and the quantile estimation error over selected regions.
Algorithm~\ref{alg:training} summarizes stochastic training
of the monotone Bernstein generator under the distributional
or combined objective. Our theoretical analysis considers
auxiliary draws sampled once and held fixed throughout training.
In practice, neural generative models are commonly trained
by resampling the auxiliary variables at each minibatch update
\citep{shenmeinshausen2025engression,shen2024requ,chai2026neural},
allowing the model to encounter different latent inputs
during training. We follow this practice in our numerical
experiments unless otherwise specified.

\subsection{Extension: multivariate responses}
\label{subsec:triangular-construction}

We extend the scalar construction to multivariate responses by generating one coordinate at a time, conditional on the preceding coordinates, following the inverse Rosenblatt representation \citep{rosenblatt1952remarks}. Let $Y=(Y_1,\ldots,Y_d)$, where $d\ge2$ is fixed. For $j=1,\ldots,d$, write $Y_{<j}=(Y_1,\ldots,Y_{j-1})$, with $Y_{<1}$ empty, and define $W_j=(X,Y_{<j})$. Let $F_{0j}(\cdot\mid w)$ and $Q_{0,j}(w,u)=F_{0j}^{-1}(u\mid w)$ denote the conditional CDF and quantile function of $Y_j$ given $W_j=w$, respectively.
Let $U_1,\ldots,U_d$ be independent $\Unif(0,1)$ random variables, independent of $X$. We construct a triangular generator $g=(g_1,\ldots,g_d)$ that generates the response coordinates sequentially through $Y_j^g=g_j(X,Y_{<j}^g,U_j)$ for $j=1,\ldots,d$, where $Y_{<j}^g=(Y_1^g,\ldots,Y_{j-1}^g)$ contains the previously generated coordinates. We require each $g_j$ to be nondecreasing in its scalar latent input, so that the monotone Bernstein construction can be applied at every stage.

To estimate $g_j$, we use the scalar energy criterion from Section~\ref{subsec:training-objectives}. Let $W_{ij}=(X_i,Y_{i,<j})$, where $Y_{i,<j}$ contains the observed preceding response coordinates for the $i$th training observation. At stage $j$, we train $g_j$ using $\{(W_{ij},Y_{ij})\}_{i=1}^n$, with $m$ auxiliary latent draws per observation. Thus, although generation uses the previously generated coordinates $Y_{<j}^g$, estimation conditions on the observed coordinates $Y_{i,<j}$. We can train the stages separately or minimize the sum of their empirical energy criteria jointly. We establish in Section~\ref{subsec:multivariate-response} conditions
under which accurate stagewise estimation yields accurate
joint conditional generation.

\section{Theoretical Studies}
\label{sec:theory}
In this section, we establish theoretical guarantees for the methods
introduced in Section~\ref{sec:estimation}. We first introduce
regularity assumptions on the true conditional quantile function
and study the approximation properties of the proposed Bernstein
networks. We then derive fast convergence rates for MMD training
using a fixed number of auxiliary draws under suitable kernel
conditions. Finally, we establish convergence guarantees for
the combined MMD and weighted integrated quantile check loss
and the multivariate triangular extension. Detailed proofs are
provided in Supplementary Sections~\ref{supp:proof_section4}
and~\ref{supp:multivariate-proof}.

\subsection{Regularity conditions and approximation for scalar responses}\label{subsec:shared-surface-theory}

We first impose conditions on the true conditional distribution that control the behavior of its quantile function, particularly near the endpoints $\tau=0$ and $\tau=1$.

\begin{assumption}[Conditional density and tail regularity]
\label{ass:tail}
Let $\cX=[0,1]^p$. For every $x\in\cX$, choose versions of the conditional distribution and quantile functions such that $F_0(\cdot\mid x)$ is absolutely continuous and strictly increasing on the interior of its support, with a continuous conditional density $p_0(\cdot\mid x)$ there. We also assume that $Q_0(x,\cdot)$ is twice continuously differentiable on $(0,1)$. Extend $p_0(\cdot\mid x)$ by zero outside the interior of the conditional support.

Assume that there exist constants $B_0<\infty$, $\kappa>0$, $\overline p<\infty$, $L_0\in[0,\infty)$, and
$\tau_{\rm t}\in(0,1/2)$  such that
\begin{align}
 &   \sup_{x\in\cX}|Q_0(x,1/2)|\le B_0,
    \qquad  \kappa\,\tau(1-\tau)
    \le    p_0\{Q_0(x,\tau)\mid x\}
    \le    \overline p,
    \quad   x\in\cX,\ 0<\tau<1;
    \label{eq:anti-flatness} \\
&\sup_{x\in\cX}\sup_{0<\tau<1}
    \tau(1-\tau)
    \frac{|\partial_{\tau\tau}Q_0(x,\tau)|}
         {\partial_\tau Q_0(x,\tau)}
    \le L_0;
    \label{eq:relative-curvature}    \\
&\tau\longmapsto\partial_\tau Q_0(x,\tau)
    \quad\text{is monotone on each of }(0,\tau_{\rm t}]
    \text{ and }[1-\tau_{\rm t},1), \text{ for every } x\in \cX.
    \label{eq:eventual-tail-shape}
\end{align}
Note that in \eqref{eq:eventual-tail-shape}, the direction of monotonicity may differ between the two
intervals and across $x$.
\end{assumption}

The bound on $Q_0(x,1/2)$ in \eqref{eq:anti-flatness} controls the central coefficient in our Bernstein construction. The upper density bound in the same equation prevents the conditional quantile function from being too flat, while the lower density bound controls its growth near the endpoints. The relative-curvature condition \eqref{eq:relative-curvature} and the tail-monotonicity condition \eqref{eq:eventual-tail-shape} further control the variation of the quantile derivative, as needed for approximating the adjacent coefficient increments. In particular, the inverse-CDF identity and \eqref{eq:anti-flatness} imply
\begin{equation}
    \frac{1}{\overline p}
    \le
    \partial_\tau Q_0(x,\tau)
    \le
    \frac{1}{\kappa\tau(1-\tau)}, \qquad
    |Q_0(x,\tau)-Q_0(x,1/2)|
    \le
    \frac{1}{\kappa}
    \left|\log\frac{\tau}{1-\tau}\right|.
 \label{eq:first-derivative-tail}
\end{equation}

\begin{remark}[Interpretation and location--scale examples]
The relative-curvature condition bounds the variation of the logarithm of the quantile derivative with respect to the logit of $\tau$. It holds for sufficiently smooth log-concave conditional densities. The full set of conditions in Assumption~\ref{ass:tail} is satisfied by uniform, Gaussian, logistic, and one-sided exponential location--scale families, provided that the location is bounded and the scale is bounded above and away from zero. These examples include both bounded and unbounded conditional supports, as well as symmetric and asymmetric tails. The eventual tail-monotonicity condition is used to control the midpoint approximation of adjacent coefficient increments. A bounded-total-variation condition on the quantile derivative could also be used for this purpose, but would exclude the divergent derivatives near the endpoints allowed by our assumption. Detailed verification is provided in Supplementary Section~\ref{supp:assumption-examples}.
\end{remark}

It follows from \eqref{eq:first-derivative-tail} that the rescaled quantile derivative $s^\star(x,r)=4r(1-r)\partial_\tau Q_0(x,r)$, introduced in Section~\ref{subsec:architecture}, is uniformly bounded by $4/\kappa$. Let $H_M=\sum_{j=1}^M j^{-1}$ and define $\Lambda_M=1+H_M/4\le 5/4+(\log M)/4$. The factor $\Lambda_M$ accounts for the accumulation of approximation errors in the shared increments when reconstructing the Bernstein coefficients.

We next state the approximation properties of the anchor and shared increment networks in terms of the total number $N$ of nonzero trainable parameters, counting each shared parameter only once. This reflects the effective number of free parameters governing the statistical complexity of the network class and its estimation error, since repeated evaluations of the shared network do not introduce additional trainable parameters. The Bernstein degree $M$ enters through the subsequent reconstruction of the coefficient functions.

\begin{assumption}[Approximation and complexity of the shared networks]
\label{ass:shared-increment-surface}
Recall that the anchor and shared increment networks aim to approximate, respectively,
$a^\star(x):=Q_0(x,1/2)$ and $
    s^\star(x,r):=4r(1-r)\partial_\tau Q_0(x,r)$. 
We assume that there exist constants $\gamma>0$,
$\xi_1,\xi_2\ge0$, $C_{\rm app},C_{\rm ent}>0$, and an
integer $N_0\ge3$, all independent of $M$, such that the
following approximation and complexity bounds hold.
For each $N\ge N_0$, let $\mathfrak H_N$ be a class of pairs $(A,S)$ of scalar-output ReLU networks, where $A$ takes $x$ as input and $S$ takes $(x,r)$ as input. The two networks may share hidden layers and have at most $N$ nonzero trainable parameters in total, counting shared parameters only once. For two such pairs, define \( \|(A,S)-(\widetilde A,\widetilde S)\|_\infty := \max\{\|A-\widetilde A\|_\infty, \|S-\widetilde S\|_\infty\}, \) where the suprema are over $[0,1]^p$ and $[0,1]^p\times(0,1)$, respectively. We assume that $\mathfrak H_N$ contains a pair $(A_N^\circ,S_N^\circ)$ satisfying
\begin{equation}
    \sup_x|A_N^\circ(x)-a^\star(x)|
    \vee
    \sup_{x,r}|S_N^\circ(x,r)-s^\star(x,r)|
    \le
    \varepsilon_N :\,=C_{\rm app}N^{-\gamma}(\log N)^{\xi_1},
    \label{eq:component-network-approximation}
\end{equation}
and that, for every $0<\eta\le1$,
\begin{equation}
    \log\mathcal N(\eta,\mathfrak H_N,\|\cdot\|_\infty)
    \le
    C_{\rm ent}N(\log N)^{\xi_2}
    \log\left(\frac{C_{\rm ent}}{\eta}\right).
    \label{eq:pair-network-entropy-assumption}
\end{equation}
Here, $\mathcal N(\eta,\mathfrak H_N,\|\cdot\|_\infty)$ denotes the covering number of $\mathfrak H_N$ under the specified norm.
\end{assumption}

The shared representation allows all coefficient increments to be
approximated by a single function $s^\star(x,r)$. Approximating
each increment separately would generally increase the total
number of network parameters by a factor of $M$. Under
Assumption~\ref{ass:shared-increment-surface}, our construction
avoids this factor while controlling the accumulated coefficient
error by $\Lambda_M\varepsilon_N$. Thus, increasing the Bernstein
degree improves polynomial approximation without a corresponding
multiplicative increase in network complexity.

\begin{remark}[Examples of approximation rates]
\label{rem:compositional-propagation}
Assumption~\ref{ass:shared-increment-surface} requires accurate approximation of the conditional median $a^\star(x)$ and the rescaled quantile derivative $s^\star(x,r)$ using a shared network architecture. For an $h_A$-H\"older smooth anchor on $[0,1]^p$ and an $h_D$-H\"older smooth rescaled derivative on $[0,1]^{p+1}$, standard sparse ReLU approximation and covering bounds give $\gamma=\min\{h_A/p,h_D/(p+1)\}$, up to logarithmic factors. The approximation rate can improve when these functions have additional structure. For example, consider a logistic location--scale model:
$Q_0(x,\tau)=\mu(x)+\sigma(x)\log\frac{\tau}{1-\tau}$,
$a^\star(x)=\mu(x)$, and $s^\star(x,r)=4\sigma(x)$. 
In this case, $s^\star(x,r)$ does not depend on $r$, so both functions depend only on the $p$ covariates. If $\mu$ and $\sigma$ are $h$-H\"older smooth, we obtain the improved exponent $\gamma=h/p$, up to logarithmic factors. Further examples and the corresponding approximation and covering bounds are provided in Supplementary Section~\ref{supp:assumption-examples}.
\end{remark}

For the theoretical results below, let $\cG_{M,N}^{\mathrm{surf}}$ denote the fixed-grid Bernstein generator class constructed from \eqref{eq:tail-rescaled-increment}--\eqref{eq:coefficient-reconstruction} using network pairs $(A,S)\in\mathfrak H_N$, with the positive-part transformation $t\mapsto t_+:=\max\{t,0\}$ applied to the output of $S$ to ensure nonnegative increments. Since $s^\star(x,r)\ge0$, this transformation does not increase the approximation error.

Motivated by the quantile bound \eqref{eq:first-derivative-tail},
we set $B_M:=B_0+\frac{2}{\kappa}\log(2M+1)$ to control the
range of the generators. Let $\cG_{M,N}^{B,\mathrm{surf}}$
denote the class obtained by clipping each reconstructed
Bernstein coefficient to $[-B_M,B_M]$ before forming the BP.
Since clipping preserves the ordering of the coefficients,
the resulting generators remain nondecreasing.
We further allow the generator outputs to be restricted to
a fixed interval. Specifically, let $J=\mathbb R$ or
$J=I=[a,b]$ for some $a<b$, and define
$T_{\mathbb R}(z)=z$ and
$T_I(z)=\max\{a,\min(z,b)\}$.
The training class is then defined as
$\cG_{M,N}^{J,\mathrm{surf}}
:=\{T_J\circ g:g\in\cG_{M,N}^{B,\mathrm{surf}}\}$.
For $J=\mathbb R$, this reduces to
$\cG_{M,N}^{B,\mathrm{surf}}$, while for $J=I$,
the generator outputs are further clipped to $I$,
again preserving monotonicity.
Approximation and covering bounds for this class are
established in Supplementary Section~\ref{supp:proof_section4}.


\subsection{Convergence rates under MMD training}
\label{subsec:energy-only-theory}
Recall the MMD risk $D_K(g)$ defined in \eqref{eq:mmd-risk}.
Let $U,V\sim\Unif(0,1)$ be independent of each other and of
$(X,Y)$, and define the symmetric pairwise score
\[
h_K(g;X,Y,U,V)
:=K\{g(X,U),g(X,V)\}
-K\{Y,g(X,U)\}
-K\{Y,g(X,V)\}.
\]
The empirical MMD criterion in
Section~\ref{subsec:training-objectives} is obtained by averaging
this score over all distinct pairs of auxiliary draws and then
over the observations. In particular,
$\E h_K(g)-\E h_K(Q_0)=D_K(g)$.


\begin{assumption}[Structure of scalar kernel]
\label{ass:kernel-score}
Let $J$ be the output range defined in Section~\ref{subsec:shared-surface-theory}, and assume $P_0(J\mid x)=1$ for every $x\in\cX$.
Suppose that $K:J\times J\to\mathbb R$ is a continuous, symmetric, positive-definite kernel satisfying the following conditions.

\noindent (i) The mixed derivative of $K$, in the sense of distributions on $\operatorname{int}(J)^2$, admits the decomposition
\begin{equation*}
\partial_s\partial_t K(s,t)
=w_K(s)\delta(s-t)+\Gamma_K(s,t).
\end{equation*}
Here $\delta(s-t)$ denotes the Dirac delta concentrated on the diagonal $s=t$. The weight $w_K$ is measurable and satisfies $0<c_w\le w_K(s)\le C_w<\infty$ for almost every $s\in J$. The residual term $\Gamma_K$ is symmetric and locally integrable, and may take either sign.

\noindent (ii) The residual term is controlled by the true conditional response density $p_0(\cdot\mid x)$. Specifically, there exists $L_R\ge0$ such that, for every $x\in\cX$ and almost every $s\in J$,
\begin{equation}
\int_J|\Gamma_K(s,t)|\,dt\le L_Rp_0(s\mid x).
\label{eq:kernel-density-residual}
\end{equation}

\noindent (iii) The quadratic form associated with the mixed derivative is coercive: there exists $\alpha_K>0$ such that, for every real-valued $f\in L^2(J)$,
\begin{equation*}
\int_J w_K(s)f(s)^2\,ds
+\int_J\int_J f(s)\Gamma_K(s,t)f(t)\,ds\,dt
\ge\alpha_K\|f\|_{L^2(J)}^2.
\end{equation*}
The constants $c_w,C_w,L_R$, and $\alpha_K$ are independent of $x,M,N,n$, and $m$.
\end{assumption}

\begin{remark}[Scope of the kernel condition]
\label{rem:kernel-scope}
Assumption~\ref{ass:kernel-score} provides the conditions needed
for the approximation and localization arguments. Continuity allows
us to relate the weak derivative decomposition to differences in
kernel scores. The bounds on the diagonal weight and the
density-dependent bound on the residual term control the MMD
approximation error and the second moment of sampled-score
differences. The coercivity condition prevents cancellation between
the diagonal and residual components, allowing the second moment
to be bounded in terms of MMD excess risks.
The assumption is satisfied by the energy kernel and its
transformations under the derivative conditions in Supplementary
Section~\ref{supp:energy-kernels}. Under compact support and a
uniform positive lower bound on the conditional density, it also
holds for fixed-bandwidth Laplace kernels and the kernel mixtures
considered in Supplementary Sections~\ref{supp:laplace-kernels}
and~\ref{supp:kernel-mixtures}, respectively.
\end{remark}

For $\varepsilon_{{\rm opt},n}\ge0$, let $\widehat g_{K,M,N,m}\in\cG_{M,N}^{J,\mathrm{surf}}$ be a measurable approximate minimizer satisfying
$\widehat{\cR}_{\mathrm{MMD},m}(\widehat g_{K,M,N,m})\le\inf_{g\in\cG_{M,N}^{J,\mathrm{surf}}}\widehat{\cR}_{\mathrm{MMD},m}(g)+\varepsilon_{{\rm opt},n}$.

\begin{theorem}[High-probability MMD excess-risk bound]
\label{thm:energy-ERM-rate}
Suppose Assumptions~\ref{ass:tail}, \ref{ass:shared-increment-surface}, and \ref{ass:kernel-score} hold. There exists a constant $C<\infty$, depending only on the fixed tail, network-class, domain, and kernel constants, such that for any $n\ge2$, $c>0$, $m\ge2$, $N\ge N_0$, and even $M\ge2$, with probability at least $1-n^{-c}$,
\begin{equation}
\begin{aligned}
D_K(\widehat g_{K,M,N,m})\le C\bigg\{&\frac{\log M}{M^2}+(\log M)^2N^{-2\gamma}(\log N)^{2\xi_1}\\
&+\left(1+\frac2m\right)\log M\,\frac{N(\log N)^{\xi_2}\log(n\Lambda_M)+c\log n}{n}+\varepsilon_{{\rm opt},n}\bigg\}.
\label{eq:energy-main-bound}
\end{aligned}
\end{equation}
\end{theorem}

The first two terms in \eqref{eq:energy-main-bound} correspond to the Bernstein and shared-network approximation errors, respectively, while the last two terms account for estimation and optimization errors. Due to parameter sharing, the Bernstein degree $M$ enters the estimation term only through logarithmic factors. Moreover, the auxiliary sample size $m$ appears only through the factor $1+2/m$, allowing $m$ to remain fixed as $n$ increases. By balancing the approximation and estimation errors through suitable choices of $M$ and $N$, we obtain the following convergence rate.

\begin{corollary}[Convergence rate with fixed auxiliary sample size]
\label{cor:optimized-energy-rate}
Let $\nu_\star=2\gamma/(1+2\gamma)$, $\chi=2+\max\{2\xi_1,\xi_2\}$, $N_n=\lceil n^{1/(1+2\gamma)}\rceil$, and $M_n=2\lceil N_n^\gamma/2\rceil$. Under the assumptions of Theorem~\ref{thm:energy-ERM-rate}, for any fixed $c>0$ and $m\ge2$, with probability at least $1-n^{-c}$ for all sufficiently large $n$,
\begin{equation}
D_K(\widehat g_{K,M_n,N_n,m})\le C\left[\left(1+\frac2m\right)\left\{n^{-\nu_\star}(\log n)^\chi+\frac{c(\log n)^2}{n}\right\}+\varepsilon_{{\rm opt},n}\right].
\label{eq:optimized-energy-rate}
\end{equation}
Consequently, $D_K(\widehat g_{K,M_n,N_n,m})=\widetilde{\mathcal O}_P(n^{-\nu_\star})+\mathcal O(\varepsilon_{{\rm opt},n})$. In particular, if the shared anchor and rescaled derivative are $h$-H\"older smooth with approximation exponent $\gamma=h/(p+1)$, the resulting polynomial rate is $n^{-2h/(2h+p+1)}$.
\end{corollary}
Corollary~\ref{cor:optimized-energy-rate} establishes a fast MMD excess-risk rate using any fixed number $m\ge2$ of auxiliary draws per observation. For energy-score training, this matches the polynomial convergence rate obtained by \citet{chai2026neural} with a growing auxiliary sampling budget, under the respective assumptions. Our fixed-$m$ result also applies to the additional kernels discussed in Remark~\ref{rem:kernel-scope}.

\begin{remark}[Main ideas and relation to existing theory]
\label{rem:technical-highlights}
Our analysis builds on the oracle inequalities of \citet{chai2026neural}, including their extension to MMD objectives. Related localized Bernstein-type arguments have also been used by \citet{tan2026belted} to establish Engression bounds with fixed and growing auxiliary sampling budgets. Our analysis introduces two additional ingredients tailored to the monotone Bernstein class.
First, jointly approximating the conditional median and rescaled quantile derivative yields a common approximation oracle $g_{M,N}^{\dagger,B}$ (Lemma~\ref{lemma:interior-oracle-approximation}) satisfying $D_K(g_{M,N}^{\dagger,B})\lesssim
(\log M)/M^2+\Lambda_M^2\varepsilon_N^2$. At the same time, parameter sharing avoids an additional factor of $M$ in the entropy bound. Second, monotonicity and Assumption~\ref{ass:kernel-score} allow us to bound the second moments of sampled-score differences, evaluated using common auxiliary draws, by the sum of the corresponding MMD excess risks. This controls both observation and auxiliary sampling variability, yielding the fast rate for fixed $m$ without an additional auxiliary approximation error. Supplementary Remark~\ref{app_rk:why_mono} provides an example illustrating the role of monotonicity in this second-moment bound. Further proofs and numerical diagnostics are provided in Supplementary Sections~\ref{supp:scalar-completion} and~\ref{supp:auxiliary-localization}, respectively.
\end{remark}

\subsection{Convergence guarantees for combined MMD and weighted quantile training}
\label{subsec:combined-theory}
MMD training alone also provides quantile convergence guarantees.
Let $r_{K,n}$ denote the bound in \eqref{eq:optimized-energy-rate}.
Under the conditions of Corollary~\ref{cor:optimized-energy-rate},
for any fixed $0<\delta<1/2$, we have with the same high probability
\begin{equation}
\E_X\sup_{\tau\in[\delta,1-\delta]}
|\widehat g_{K,M_n,N_n,m}(X,\tau)-Q_0(X,\tau)|^2
\le C_{\delta,K}\big\{r_{K,n}^{2/3}
+(\log n)r_{K,n}\big\}.
\label{eq:energy-interior-uniform-quantile}
\end{equation}
Here $\E_X$ denotes expectation over a new covariate $X\sim P_X$,
with the fitted estimator held fixed.
The proof is given in Supplementary Section~\ref{supp:quantile-conversion}.
This yields a squared uniform quantile-error bound of order
$n^{-2\nu_\star/3}$, up to logarithmic factors and optimization error.
We next show that combining MMD with weighted integrated quantile
check loss can improve this rate over selected quantile regions
while preserving the global MMD convergence rate.

Consider the combined objective in \eqref{eq:combined-loss-pop},
where the weighting distribution $\Pi_n$ may concentrate on
selected quantile regions as $n$ increases.
Let $\pi_n$ denote the density of $\Pi_n$ and
$\mathcal J_n=[\delta_n,1-\delta_n]$, where $0<\delta_n<1/2$.
An endpoint condition on $\pi_n$ is given in
Assumption~\ref{ass:bounded-weighting} in the Supplement,
which does not impose a uniform upper bound on $\pi_n$
over $\mathcal J_n$.
Let $\widehat g_{\lambda,\Pi_n,K,M,N,m}$ be a measurable
approximate minimizer of $\widehat{\cR}_{\lambda,\Pi_n,K,m}$
over $\cG_{M,N}^{J,\mathrm{surf}}$, with optimization error
at most $\varepsilon_{{\rm opt},n}\ge0$.
Theorem~\ref{thm:combined-global-energy-rate} in
Supplementary Section~\ref{supp:combined-global-rate}
shows that the combined estimator retains the global MMD
excess-risk rate with any fixed $m\ge2$.
The following theorem establishes additional quantile-error
bounds over selected regions.

\setcounter{assumption}{4}
\begin{theorem}[Targeted quantile convergence rate]
\label{thm:combined-ERM-rate}
Suppose Assumptions~\ref{ass:tail}, \ref{ass:shared-increment-surface},
\ref{ass:kernel-score}, and \ref{ass:bounded-weighting} hold,
and $0<\lambda<\infty$ is fixed.
Assume $\delta_n\ge c_0n^{-\iota}$ for fixed $c_0>0$ and $\iota\ge0$.
Let $N_n=\lceil n^{1/(1+2\gamma)}\rceil$ and
$M_n=2\lceil \delta_n^{-1}N_n^\gamma/2\rceil$.
For deterministic closed intervals
$\mathcal I_{0,n}\subset\operatorname{int}(\mathcal I_n)\subset\mathcal J_n$,
define
$\underline\pi_n=\inf_{\tau\in\mathcal I_n}\pi_n(\tau)>0$
and
$\eta_n=\operatorname{dist}(\mathcal I_{0,n},\partial\mathcal I_n)>0$.
For any fixed $c>0$, let
\[
r_n^\star=\frac{(1+c)(1+2/m)n^{-\nu_\star}(\log n)^\chi+\varepsilon_{{\rm opt},n}}{2\alpha_K+\lambda\underline\pi_n}.
\]
Then, for every $m\ge2$ and all sufficiently large $n$,
with probability at least $1-n^{-c}$,
\begin{equation}
\E_X\sup_{\tau\in\mathcal I_{0,n}}|\widehat g_{\lambda,\Pi_n,K,M_n,N_n,m}(X,\tau)-Q_0(X,\tau)|^2\le C\left[\left\{\frac{1+\eta_n/\delta_n}{\delta_n^2}r_n^\star\right\}^{2/3}+\frac{\log n}{\eta_n\delta_n}r_n^\star\right].
\label{eq:targeted-uniform-rate}
\end{equation}
\end{theorem}

The denominator $2\alpha_K+\lambda\underline\pi_n$
in $r_n^\star$ shows that placing greater weight on a
selected quantile region can improve the corresponding
quantile-error bound.
For example, let $\Pi_n$ be uniform on
$\mathcal I_n=[\tau_0-h_n/2,\tau_0+h_n/2]$ and set
$\mathcal I_{0,n}=[\tau_0-h_n/4,\tau_0+h_n/4]$,
where $\tau_0\in(0,1)$ is fixed and $h_n=n^{-\zeta}$.
For $\zeta\ge\nu_\star/2$, the statistical part of the
squared uniform quantile-error bound is of order
$n^{-\nu_\star}$, compared with $n^{-2\nu_\star/3}$
under MMD training alone on the same interval
$\mathcal I_{0,n}$, up to logarithmic factors.
This improvement in the convergence exponent comes from
concentrating the weights on a shrinking interval.
For fixed weighting densities and a fixed target interval,
the weights affect only the constants in the bound.
The optimization-error terms are given in
\eqref{eq:shrinking-target-rate}, while
\eqref{eq:general-targeted-uniform-rate} describes
the dependence on the target interval as it approaches
$0$ or $1$.
Our numerical experiments with the combined objective use
the energy kernel and symmetric endpoint-emphasizing Beta
weights. Their parameterization and theoretical scope are
discussed in Supplementary Section~\ref{supp:add_numerical}.

\subsection{Convergence rates for joint conditional distributions using triangular generators}
\label{subsec:multivariate-response}

We study the joint conditional distribution generated by the triangular construction in Section~\ref{subsec:triangular-construction}, focusing on training with the energy score. The main goal is to relate estimation errors at individual stages to the error of the resulting joint conditional distribution.

We measure the estimation error at each stage by its energy excess risk. Let $F_{g_j}(\cdot\mid w)$ denote the conditional CDF of $g_j(w,U_j)$, and define
\[
    R_j(g_j)
    :=
    \E_{W_j}\int_{\mathbb R}
    \{F_{g_j}(t\mid W_j)-F_{0j}(t\mid W_j)\}^2\,dt,
    \qquad
    R(g):=\sum_{j=1}^dR_j(g_j).
\]
Our interest is in controlling the error of the joint conditional distribution generated by the sequential construction. Let $P_g^x$ and $P_0^x$ denote the conditional distributions of $Y^g$ and $Y$ given $X=x$, respectively. For probability distributions $P$ and $Q$ on $\R^d$, define the multivariate energy discrepancy by
\[
    \mathcal E_d(P,Q)
    :=    \E\|A-B\|_2
    -\frac12\E\|A-A'\|_2
    -\frac12\E\|B-B'\|_2,
\]
where $A,A'$ are independent draws from $P$, $B,B'$ are independent draws from $Q$, and all four random vectors are mutually independent. We assume that the expectations above are finite. The joint conditional distribution risk is then defined as $J(g):=\E_X\mathcal E_d(P_g^X,P_0^X)$.

\begin{assumption}[Regularity of triangular generators]
\label{ass:triangular-class}
For each $j=1,\ldots,d$, let $K_j=[l_j,r_j]$ and $\mathcal W_j=\cX\times K_1\times\cdots\times K_{j-1}$. Assume that the conditional distribution of $Y_j$ given $W_j=w$ is supported on $K_j$, with a conditional density $f_{0j}(\cdot\mid w)$ satisfying
$0<\underline f_j
    \le f_{0j}(y\mid w)
    \le\overline f_j<\infty$
uniformly over $w\in\mathcal W_j$ and $y\in K_j$.
For even $M\ge2$ and $N\ge3$, let $\cG_{M,N}^{\triangle}$ denote the constrained class of triangular Bernstein generators. We require every $g\in\cG_{M,N}^{\triangle}$ to take values in $K_j$ at stage $j$ and satisfy, for fixed constants $L_{jk}\ge0$ and $a_j>0$,
\[
    |g_j(x,y_{<j},u)-g_j(x,\widetilde y_{<j},u)|
    \le
    \sum_{k<j}L_{jk}|y_k-\widetilde y_k|,
    \qquad
    g_j(w,v)-g_j(w,u)\ge a_j(v-u),
\]
where the first inequality holds for every $x\in\cX$, $y_{<j},\widetilde y_{<j} \in K_1\times\cdots\times K_{j-1}$, and $u\in[0,1]$, while the second holds for every $w\in\mathcal W_j$ and $0\le u<v\le1$.
\end{assumption}

\begin{assumption}[Approximation and complexity of triangular generators]
\label{ass:triangular-approximation}
We further assume that the constrained class satisfies the following approximation and complexity bounds. There exist constants $\gamma_\triangle>0$, $\xi_{1,\triangle},\xi_{2,\triangle}\ge0$, and $C_A,C_H>0$, independent of $M$ and $N$, such that
\begin{align}
    \inf_{g\in\cG_{M,N}^{\triangle}}R(g)
    & \le
    C_A\left\{
        \frac{\log M}{M^2}
        +(\log M)^2
        N^{-2\gamma_\triangle}
        (\log N)^{2\xi_{1,\triangle}}
    \right\},
    \label{eq:triangular-approximation}\\
    \log\mathcal N(\eta,\cG_{M,N}^{\triangle},\|\cdot\|_\infty)
     & \le
    C_HN(\log N)^{\xi_{2,\triangle}}
    \log\left(\frac{C_HM}{\eta}\right),
    \qquad 0<\eta\le1,
    \label{eq:triangular-entropy}
\end{align}
where $\|g-h\|_\infty:=\max_j\sup_{w\in\mathcal W_j,\,u\in[0,1]}|g_j(w,u)-h_j(w,u)|$, with covering centers in $\cG_{M,N}^{\triangle}$.
\end{assumption}

The lower density bound allows us to control the squared error of each conditional generative map by its energy excess risk. The Lipschitz condition in the preceding response coordinates controls the propagation of errors through the sequential construction, while the upper density bound and positive latent slope are used to relate stagewise errors to the joint distributional discrepancy. Since $d$ is fixed, no contraction condition is needed to control error propagation across stages. We impose the approximation bound directly on the constrained class, as standard neural network approximation results do not necessarily preserve the range, Lipschitz, and positive-slope restrictions.

Let $\widehat g_{M,N,m}^{\triangle} \in\cG_{M,N}^{\triangle}$ be a measurable approximate minimizer of the sum of the empirical energy criteria across the $d$ stages, with optimization error at most $\varepsilon_{{\rm opt},n}\ge0$. The following theorem establishes a convergence rate for the joint conditional distribution generated by this estimator.

\begin{theorem}[Convergence rate for the joint conditional distribution]
\label{thm:multivariate-energy-rate}
Suppose Assumptions~\ref{ass:triangular-class} and~\ref{ass:triangular-approximation} hold, and $d$ is fixed. There exists a constant $C_\triangle<\infty$, depending only on the fixed response dimension, density bounds, Lipschitz constants in the preceding coordinates, latent slope constants, and approximation and entropy constants, such that for every $n\ge2$, $c>0$, $m\ge2$, $\varepsilon_{{\rm opt},n}\ge0$, even $M\ge2$, and $N\ge3$, with probability at least $1-n^{-c}$,
\begin{equation}
\begin{aligned}
    J(\widehat g_{M,N,m}^{\triangle})
    \le C_\triangle\bigg\{&
    \frac{\log M}{M^2}
    +(\log M)^2
    N^{-2\gamma_\triangle}
    (\log N)^{2\xi_{1,\triangle}}\\
    &+\left(1+\frac2m\right)\log M
    \frac{
        N(\log N)^{\xi_{2,\triangle}}
        \log(C_\triangle nM)
        +c\log n
    }{n}
    +\varepsilon_{{\rm opt},n}
    \bigg\}.
    \label{eq:multivariate-main-bound}
\end{aligned}
\end{equation}
Consequently, choosing \(N_n\asymp n^{1/(1+2\gamma_\triangle)}\) and \(M_n\asymp N_n^{\gamma_\triangle}\), with $M_n$ even, yields \( J(\widehat g_{M_n,N_n,m}^{\triangle}) = \widetilde{\mathcal O}_P \left( n^{-2\gamma_\triangle/(1+2\gamma_\triangle)} \right) +\mathcal O(\varepsilon_{{\rm opt},n}) \) for any fixed $m\ge2$.
\end{theorem}

The proof first applies the scalar localization argument to the sum of the stagewise energy losses, yielding a convergence rate for $R(g)$ with any fixed $m\ge2$. Under Assumption~\ref{ass:triangular-class}, we further establish $J(g)\le C_{\rm tr}R(g)$, which transfers the same convergence rate to the joint conditional distribution. In contrast, a direct coupling argument based on first moments would only yield $J(g)\lesssim R(g)^{1/2}$, resulting in a slower rate. The proof is given in Supplementary Section~\ref{supp:multivariate-proof}.

\begin{remark}[Comparison with existing convergence rates]
\label{rem:multivariate-rate-comparison}
The approximation exponent $\gamma_\triangle$ depends on the smoothness and structure of the conditional generative maps. If the anchor and rescaled quantile derivative at each stage have the same H\"older smoothness level $h$, and the constrained class satisfies the corresponding approximation bounds, we can take $\gamma_\triangle=h/(p+d)$, where $p+d$ is the largest input dimension among the stagewise networks. This yields \( J(\widehat g)=\widetilde{\mathcal O}_P(n^{-2h/(2h+p+d)}) +\mathcal O(\varepsilon_{{\rm opt},n}). \)
For general conditional generators with input dimension $D$ and $\beta$-H\"older smoothness, \citet{huang2026theoretical} obtain the rate exponent $\beta/(2\beta+D)$, while \citet{chen2026error} derive rates depending on the smoothness and effective dimensions of component functions. \citet{tan2026belted} obtain the exponent $\beta_g/(2\beta_g+D)$ for general $\beta_g$-H\"older generators with a fixed auxiliary sample size, controlling MC error separately. For matched smoothness $h$ and dimension $D=p+d$, our exponent $2h/(2h+D)$ is larger, while still allowing any fixed $m\ge2$. However, this faster rate relies on stronger regularity assumptions, including bounded conditional supports and conditional densities bounded away from zero. Extending these guarantees to more general conditional distributions remains an open problem.
\end{remark}

\section{Numerical Studies}
\label{sec:numerics}

We evaluate the proposed method through simulation studies and a real-data application. We focus on the effects of enforcing monotonicity through BP networks, tail rescaling (TR), and combining energy and quantile losses. Additional simulation results are provided in Supplementary Section~\ref{supp:additional-simulation-results}.

\subsection{Experimental settings}
\label{subsec:experimental-settings}

We consider four scalar-response data-generating models with covariate dimensions $p=1,5,$ and $8$. The two one-dimensional models are adapted from \citet{shen2024requ}. Throughout, we generate $X\sim\mathrm{Unif}([0,1]^p)$ and $Z\sim\mathcal N(0,1)$, unless stated otherwise.

 \textbf{(a).~1D Wave model.} $Y=2X\sin(4\pi X)+|\sin(\pi X)|Z$.

 \textbf{(b).~1D Triangle model.} $Y=4\{1-|X-0.5|\}+\exp(2X-1)Z$.

 \textbf{(c).~5D Wave model.} $Y=2X_1\sin(2\pi X_1X_2)+\exp(2X_3-1)Z$.

 \textbf{(d).~8D single-index model.} $Q_0(x,\tau)=\exp(0.1\beta^\top x) +\{0.8+0.2\sin(\beta^\top x)\}\Phi^{-1}(\tau)$, where $\beta=(0.8,-0.5,1.0,0.3,-0.7,0,0,0)^\top$.

We consider sample sizes $n\in\{500,2000\}$, using $80\%$ of the observations for training and $20\%$ for validation. All methods use the same training and validation split, and we standardize the covariates and responses using the training sample. Unless stated otherwise, we report results averaged over 100 independently generated datasets. The main text focuses on $n=500$ with Gaussian noise. For the 1D Wave model, we also consider standardized Student-$t_5$ noise to examine performance under heavier tails, which fall outside the tail regularity conditions in Section~\ref{sec:theory}.

\smallskip \noindent {\bf Compared methods.} We train BP networks using four objectives: the energy score, Gaussian-kernel MMD (G-MMD), quantile check loss, and the combined energy--check loss. For G-MMD, we use the Gaussian kernel $K_t^{\rm G}(a,b)=\exp\{-t(a-b)^2\}$; see Supplementary Section~\ref{supp:implementation-tuning}
for bandwidth selection. For comparison, we include unconstrained neural generators (Vanilla) trained using energy or G-MMD, and derivative-penalized noncrossing quantile regression (DQRP) from \citet{shen2024requ} for check-loss training. We also consider a constrained monotonic neural network (CMNN) based on \citet{runje2023constrained}, which we adapt to enforce monotonicity in the latent variable without restricting dependence on the covariates. For BP networks, TR indicates the use of tail rescaling, while ECB denotes energy training combined with a Beta-weighted check loss.

Unless otherwise specified, we use $m=2$ auxiliary MC draws during training. Network architectures and optimization hyperparameters are selected using validation data and \texttt{Optuna}. For ECB, we additionally tune the mixing coefficient $\lambda_{\mathrm{ECB}}$ and the shape parameter $\alpha$ of the symmetric Beta weighting distribution. Implementation and tuning details are provided in Supplementary Section~\ref{supp:implementation-tuning}.

\smallskip \noindent {\bf Evaluation metrics.} We evaluate conditional distribution estimation using absolute errors in the estimated conditional mean and variance, together with the CRPS excess risk defined in \eqref{eq:energy-excess}. We also measure quantile estimation accuracy at individual quantile levels and over selected quantile intervals. For Vanilla generators, we obtain the estimated quantile function $\widehat Q$ by monotonically rearranging the fitted generator outputs over the latent variable. For BP networks, we evaluate $\widehat Q$ directly from the fitted monotone generative map.

At each quantile level $\tau\in(0,1)$, define $L_1(\tau)=\E_X\left|\widehat Q(X,\tau)-Q_0(X,\tau)\right|$. We report results at $\tau\in\{0.01,0.05,0.25,0.50,0.75,0.95,0.99\}$. To summarize the overall quantile estimation error, we use $\mathrm{Global}\ L_1=\E_X\int_0^1 \left|\widehat Q(X,\tau)-Q_0(X,\tau)\right|\,d\tau$. We further report Mid $L_1$ and Tail $L_1$, which average the same absolute quantile error over $\tau\in[0.15,0.85]$ and $\tau\in(0,0.15)\cup(0.85,1)$, respectively, with each average normalized by the length of the corresponding region.

\subsection{Distributional and quantile estimation performance}
\label{subsec:distribution-performance}

\begin{table*}[t]
\centering
\captionsetup{position=top,skip=4pt}
\captionsetup[subtable]{font=footnotesize,position=top,skip=2pt}
\caption{Distributional and global quantile errors ($n=500$; Gaussian noise).}
\label{tab:wave-triangle-n500-general}
\setlength{\tabcolsep}{2.8pt}
\renewcommand{\arraystretch}{1.05}

\begin{subtable}{\textwidth}
\centering
\caption{1D Wave}
\resizebox{0.88\linewidth}{!}{%
\begin{tabular}{llcccccc}
\toprule
Loss & Method & Global $L_1$ & Mid $L_1$ & Tail $L_1$ & Mean & Variance & CRPS excess \\
\midrule
\multirow{4}{*}{Energy} & Vanilla
& 0.137 (0.030) & 0.106 (0.028) & 0.212 (0.044) & \textbf{0.092} (0.029) & \textbf{0.111} (0.037) & 0.012 (0.006) \\
& CMNN
& 0.166 (0.025) & 0.123 (0.026) & 0.268 (0.047) & 0.101 (0.028) & 0.160 (0.051) & 0.017 (0.005) \\
& BP
& \textbf{0.132} (0.028) & \textbf{0.099} (0.028) & \textbf{0.209} (0.043) & 0.093 (0.029) & 0.111 (0.043) & \textbf{0.011} (0.005) \\
\cdashline{2-8}[2pt/2pt]
& BP + TR
& 0.117 (0.029) & 0.103 (0.031) & 0.150 (0.031) & 0.096 (0.032) & \underline{0.064} (0.029) & 0.009 (0.005) \\
\cmidrule(lr){1-8}
ECB & BP + TR
& \underline{0.103} (0.029) & 0.090 (0.030) & \underline{0.136} (0.034) & 0.079 (0.030) & 0.084 (0.031) & 0.007 (0.005) \\
\cmidrule(lr){1-8}
\multirow{4}{*}{Check} & DQRP
& 0.128 (0.023) & 0.099 (0.025) & 0.198 (0.029) & 0.086 (0.027) & 0.109 (0.035) & 0.010 (0.004) \\
& CMNN
& 0.155 (0.027) & 0.113 (0.028) & 0.255 (0.041) & 0.095 (0.029) & 0.152 (0.043) & 0.015 (0.006) \\
& BP
& \textbf{0.116} (0.033) & \textbf{0.098} (0.026) & \textbf{0.159} (0.037) & \textbf{0.081} (0.025) & \textbf{0.085} (0.033) & \textbf{0.009} (0.007) \\
\cdashline{2-8}[2pt/2pt]
& BP + TR
& 0.105 (0.021) & \underline{0.089} (0.022) & 0.143 (0.027) & \underline{0.077} (0.023) & 0.087 (0.031) & \underline{0.007} (0.003) \\
\cmidrule(lr){1-8}
\multirow{4}{*}{G-MMD} & Vanilla
& 0.155 (0.033) & 0.122 (0.034) & 0.232 (0.044) & 0.106 (0.035) & 0.115 (0.039) & 0.015 (0.007) \\
& CMNN
& 0.187 (0.028) & 0.148 (0.029) & 0.279 (0.039) & 0.119 (0.032) & 0.145 (0.041) & 0.022 (0.006) \\
& BP
& \textbf{0.137} (0.027) & \textbf{0.110} (0.027) & \textbf{0.200} (0.043) & \textbf{0.096} (0.029) & \textbf{0.105} (0.046) & \textbf{0.012} (0.005) \\
\cdashline{2-8}[2pt/2pt]
& BP + TR
& 0.137 (0.033) & 0.113 (0.029) & 0.194 (0.064) & 0.106 (0.034) & 0.125 (0.085) & 0.011 (0.005) \\
\bottomrule
\end{tabular}%
}
\end{subtable}

\vspace{0.6em}

\begin{subtable}{\textwidth}
\centering
\caption{1D Triangle}
\resizebox{0.88\linewidth}{!}{%
\begin{tabular}{llcccccc}
\toprule
Loss & Method & Global $L_1$ & Mid $L_1$ & Tail $L_1$ & Mean & Variance & CRPS excess \\
\midrule
\multirow{4}{*}{Energy} & Vanilla
& 0.238 (0.055) & 0.178 (0.061) & 0.381 (0.067) & 0.154 (0.070) & 0.439 (0.161) & 0.016 (0.008) \\
& CMNN
& 0.235 (0.068) & 0.182 (0.071) & 0.362 (0.084) & 0.166 (0.074) & 0.417 (0.186) & 0.017 (0.011) \\
& BP
& \textbf{0.210} (0.061) & \textbf{0.161} (0.053) & \textbf{0.326} (0.102) & \textbf{0.146} (0.052) & \textbf{0.414} (0.209) & \textbf{0.013} (0.009) \\
\cdashline{2-8}[2pt/2pt]
& BP + TR
& 0.192 (0.054) & 0.163 (0.051) & 0.258 (0.075) & 0.152 (0.050) & 0.310 (0.154) & 0.012 (0.008) \\
\cmidrule(lr){1-8}
ECB & BP + TR
& 0.188 (0.055) & 0.162 (0.051) & 0.249 (0.075) & 0.147 (0.051) & 0.322 (0.166) & 0.012 (0.007) \\
\cmidrule(lr){1-8}
\multirow{4}{*}{Check} & DQRP
& 0.217 (0.051) & 0.165 (0.044) & 0.341 (0.084) & 0.146 (0.046) & 0.407 (0.167) & 0.014 (0.007) \\
& CMNN
& 0.237 (0.065) & 0.176 (0.068) & 0.381 (0.079) & 0.173 (0.077) & 0.418 (0.177) & 0.016 (0.011) \\
& BP
& \textbf{0.198} (0.050) & \underline{\textbf{0.159}} (0.049) & \textbf{0.290} (0.068) & \underline{\textbf{0.143}} (0.049) & \textbf{0.320} (0.143) & \textbf{0.012} (0.006) \\
\cdashline{2-8}[2pt/2pt]
& BP + TR
& \underline{0.185} (0.049) & 0.163 (0.050) & \underline{0.236} (0.060) & 0.143 (0.054) & \underline{0.268} (0.133) & \underline{0.011} (0.007) \\
\cmidrule(lr){1-8}
\multirow{4}{*}{G-MMD} & Vanilla
& 0.270 (0.095) & 0.211 (0.092) & 0.409 (0.121) & 0.203 (0.106) & \textbf{0.445} (0.226) & 0.022 (0.017) \\
& CMNN
& 0.271 (0.105) & 0.210 (0.094) & 0.416 (0.166) & 0.203 (0.115) & 0.522 (0.532) & 0.023 (0.020) \\
& BP
& \textbf{0.233} (0.072) & \textbf{0.175} (0.070) & \textbf{0.370} (0.107) & \textbf{0.162} (0.075) & 0.506 (0.204) & \textbf{0.016} (0.012) \\
\cdashline{2-8}[2pt/2pt]
& BP + TR
& 0.203 (0.069) & 0.169 (0.064) & 0.284 (0.105) & 0.152 (0.070) & 0.381 (0.212) & 0.013 (0.011) \\
\bottomrule
\end{tabular}%
}
\end{subtable}
\end{table*}

\begin{table*}[t]
\centering
\captionsetup{position=top,skip=4pt}
\captionsetup[subtable]{font=footnotesize,position=top,skip=2pt}
\caption{Quantile-specific $L_1$ errors ($n=500$; Gaussian noise).}
\label{tab:wave-triangle-n500-tau}
\setlength{\tabcolsep}{2.8pt}
\renewcommand{\arraystretch}{1.05}

\begin{subtable}{\textwidth}
\centering
\caption{1D Wave}
\resizebox{\linewidth}{!}{%
\begin{tabular}{llccccccc}
\toprule
Loss & Method & $\tau=.01$ & $\tau=.05$ & $\tau=.25$ & $\tau=.50$ & $\tau=.75$ & $\tau=.95$ & $\tau=.99$ \\
\midrule
\multirow{4}{*}{Energy} & Vanilla
& 0.451 (0.121) & 0.201 (0.072) & 0.109 (0.038) & \textbf{0.097} (0.030) & 0.110 (0.032) & 0.180 (0.064) & 0.423 (0.112) \\
& CMNN
& 0.620 (0.089) & 0.278 (0.079) & 0.126 (0.039) & 0.108 (0.030) & 0.136 (0.038) & 0.232 (0.074) & 0.535 (0.098) \\
& BP
& \textbf{0.346} (0.103) & \textbf{0.172} (0.054) & \textbf{0.105} (0.028) & 0.105 (0.031) & \textbf{0.103} (0.029) & \textbf{0.170} (0.057) & \textbf{0.306} (0.108) \\
\cdashline{2-9}[2pt/2pt]
& BP + TR
& 0.210 (0.079) & 0.139 (0.049) & 0.101 (0.034) & 0.102 (0.036) & 0.105 (0.035) & 0.146 (0.054) & 0.235 (0.089) \\
\cmidrule(lr){1-9}
ECB & BP + TR
& \underline{0.187} (0.057) & \underline{0.136} (0.043) & 0.091 (0.033) & 0.087 (0.033) & \underline{0.091} (0.035) & \underline{0.136} (0.058) & \underline{0.187} (0.085) \\
\cmidrule(lr){1-9}
\multirow{4}{*}{Check} & DQRP
& 0.445 (0.101) & 0.181 (0.054) & 0.101 (0.031) & \textbf{0.091} (0.028) & 0.104 (0.034) & 0.171 (0.058) & 0.398 (0.112) \\
& CMNN
& 0.606 (0.085) & 0.260 (0.072) & 0.116 (0.036) & 0.101 (0.030) & 0.123 (0.039) & 0.223 (0.068) & 0.533 (0.086) \\
& BP
& \textbf{0.281} (0.095) & \textbf{0.138} (0.045) & \textbf{0.098} (0.026) & 0.097 (0.036) & \textbf{0.103} (0.031) & \textbf{0.145} (0.060) & \textbf{0.281} (0.106) \\
\cdashline{2-9}[2pt/2pt]
& BP + TR
& 0.222 (0.077) & 0.137 (0.045) & \underline{0.088} (0.026) & \underline{0.086} (0.025) & 0.091 (0.030) & 0.143 (0.048) & 0.213 (0.083) \\
\cmidrule(lr){1-9}
\multirow{4}{*}{G-MMD} & Vanilla
& 0.466 (0.134) & 0.223 (0.069) & 0.121 (0.036) & 0.116 (0.036) & 0.128 (0.048) & 0.205 (0.074) & 0.417 (0.128) \\
& CMNN
& 0.608 (0.079) & 0.276 (0.062) & 0.156 (0.042) & 0.127 (0.033) & 0.164 (0.042) & 0.244 (0.075) & 0.526 (0.102) \\
& BP
& \textbf{0.338} (0.088) & \textbf{0.192} (0.072) & \textbf{0.110} (0.030) & \textbf{0.107} (0.029) & \textbf{0.115} (0.035) & \textbf{0.182} (0.071) & \textbf{0.400} (0.144) \\
\cdashline{2-9}[2pt/2pt]
& BP + TR
& 0.294 (0.145) & 0.205 (0.088) & 0.116 (0.038) & 0.104 (0.032) & 0.118 (0.034) & 0.201 (0.116) & 0.287 (0.232) \\
\bottomrule
\end{tabular}%
}
\end{subtable}

\vspace{0.6em}

\begin{subtable}{\textwidth}
\centering
\caption{1D Triangle}
\resizebox{\linewidth}{!}{%
\begin{tabular}{llccccccc}
\toprule
Loss & Method & $\tau=.01$ & $\tau=.05$ & $\tau=.25$ & $\tau=.50$ & $\tau=.75$ & $\tau=.95$ & $\tau=.99$ \\
\midrule
\multirow{4}{*}{Energy} & Vanilla
& 0.943 (0.177) & 0.346 (0.141) & 0.184 (0.080) & 0.161 (0.068) & 0.193 (0.081) & 0.320 (0.142) & 0.919 (0.182) \\
& CMNN
& 0.806 (0.238) & 0.316 (0.149) & 0.181 (0.082) & 0.170 (0.076) & 0.195 (0.087) & 0.330 (0.148) & 0.721 (0.268) \\
& BP
& \textbf{0.767} (0.237) & \textbf{0.293} (0.139) & \textbf{0.164} (0.065) & \textbf{0.147} (0.054) & \textbf{0.172} (0.067) & \textbf{0.264} (0.146) & \textbf{0.702} (0.254) \\
\cdashline{2-9}[2pt/2pt]
& BP + TR
& 0.419 (0.193) & 0.253 (0.113) & 0.176 (0.073) & 0.151 (0.051) & \underline{0.163} (0.058) & 0.236 (0.103) & 0.363 (0.163) \\
\cmidrule(lr){1-9}
ECB & BP + TR
& \underline{0.377} (0.167) & 0.245 (0.101) & 0.171 (0.068) & 0.152 (0.052) & 0.164 (0.067) & 0.237 (0.110) & 0.344 (0.164) \\
\cmidrule(lr){1-9}
\multirow{4}{*}{Check} & DQRP
& \textbf{0.639} (0.230) & 0.324 (0.149) & 0.175 (0.068) & \underline{\textbf{0.145}} (0.052) & \textbf{0.168} (0.058) & 0.317 (0.118) & \textbf{0.568} (0.239) \\
& CMNN
& 0.896 (0.251) & 0.373 (0.161) & 0.192 (0.089) & 0.159 (0.068) & 0.178 (0.074) & 0.315 (0.124) & 0.768 (0.227) \\
& BP
& 0.695 (0.182) & \textbf{0.245} (0.108) & \underline{\textbf{0.155}} (0.052) & 0.155 (0.051) & 0.170 (0.082) & \textbf{0.226} (0.095) & 0.610 (0.189) \\
\cdashline{2-9}[2pt/2pt]
& BP + TR
& 0.378 (0.171) & \underline{0.232} (0.098) & 0.165 (0.063) & 0.159 (0.055) & 0.166 (0.062) & \underline{0.208} (0.085) & \underline{0.319} (0.126) \\
\cmidrule(lr){1-9}
\multirow{4}{*}{G-MMD} & Vanilla
& 0.853 (0.278) & 0.361 (0.199) & 0.212 (0.106) & 0.192 (0.087) & 0.227 (0.124) & 0.376 (0.178) & \textbf{0.766} (0.300) \\
& CMNN
& 0.901 (0.263) & 0.363 (0.198) & 0.217 (0.111) & 0.185 (0.091) & 0.229 (0.108) & 0.384 (0.328) & 0.835 (0.422) \\
& BP
& \textbf{0.839} (0.247) & \textbf{0.323} (0.154) & \textbf{0.176} (0.087) & \textbf{0.162} (0.075) & \textbf{0.186} (0.085) & \textbf{0.324} (0.169) & 0.821 (0.262) \\
\cdashline{2-9}[2pt/2pt]
& BP + TR
& 0.456 (0.227) & 0.287 (0.143) & 0.180 (0.086) & 0.150 (0.066) & 0.177 (0.079) & 0.265 (0.134) & 0.428 (0.205) \\
\bottomrule
\end{tabular}%
}
\end{subtable}
\end{table*}

Tables~\ref{tab:wave-triangle-n500-general} and~\ref{tab:wave-triangle-n500-tau} compare the distributional and quantile estimation errors for the 1D Wave and Triangle models with $n=500$ and Gaussian noise. We report means and standard deviations over 100 repetitions, except for CMNN trained with G-MMD in the Triangle model, where 86 nondegenerate runs are retained. Boldface indicates the smallest mean among methods without TR under the same training objective, while underlining indicates the smallest mean across all methods.

\begin{figure}[t]
\centering
\begin{tikzpicture}
\node[inner sep=0] (img) {\includegraphics[width=0.9\linewidth]{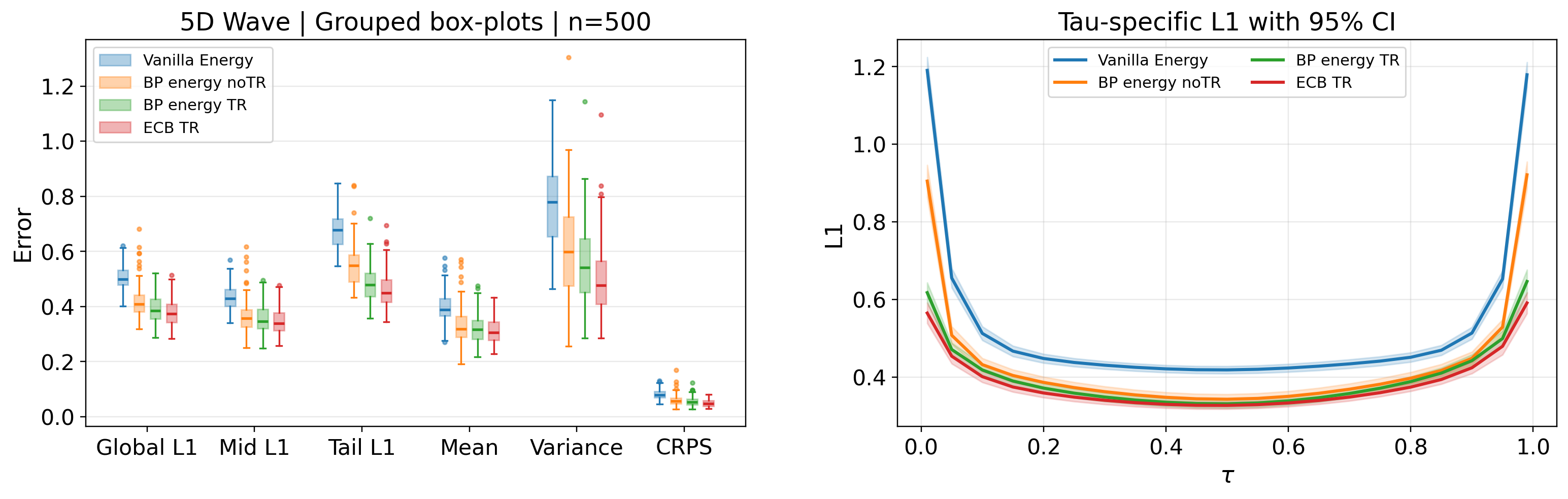}};
\node[anchor=north west,xshift=-5mm,yshift=3mm,font=\small\bfseries] at (img.north west) {(a)};
\end{tikzpicture}

\vspace{0.5em}

\begin{tikzpicture}
\node[inner sep=0] (img) {\includegraphics[width=0.9\linewidth]{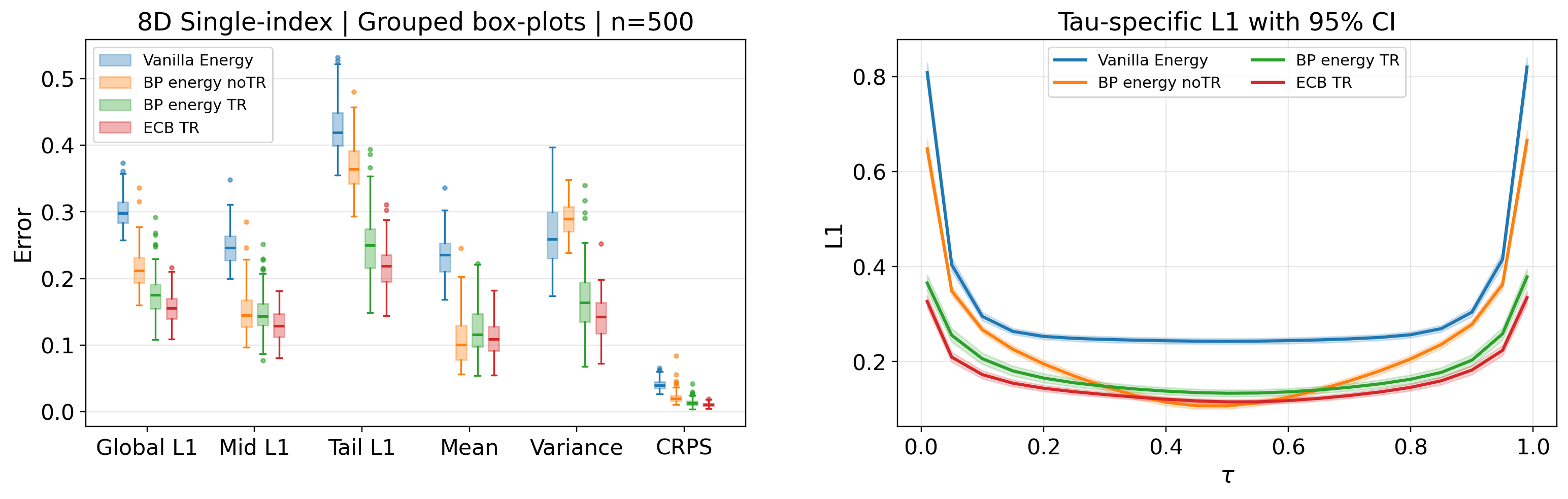}};
\node[anchor=north west,xshift=-5mm,yshift=3mm,font=\small\bfseries] at (img.north west) {(b)};
\end{tikzpicture}

\caption{Comparison of methods for the \textbf{(a)} 5D Wave and \textbf{(b)} 8D Single-index models with $n=500$. For each model, the left panel shows box plots of evaluation metrics, while the right panel presents quantile-specific $L_1$ errors with 95\% confidence bands.}
\label{fig:hd-comparison}
\end{figure}

\begin{figure}[t]
\centering

\begin{minipage}{0.315\textwidth}
\centering
\begin{tikzpicture}
\node[inner sep=0] (img) {\includegraphics[width=\linewidth]{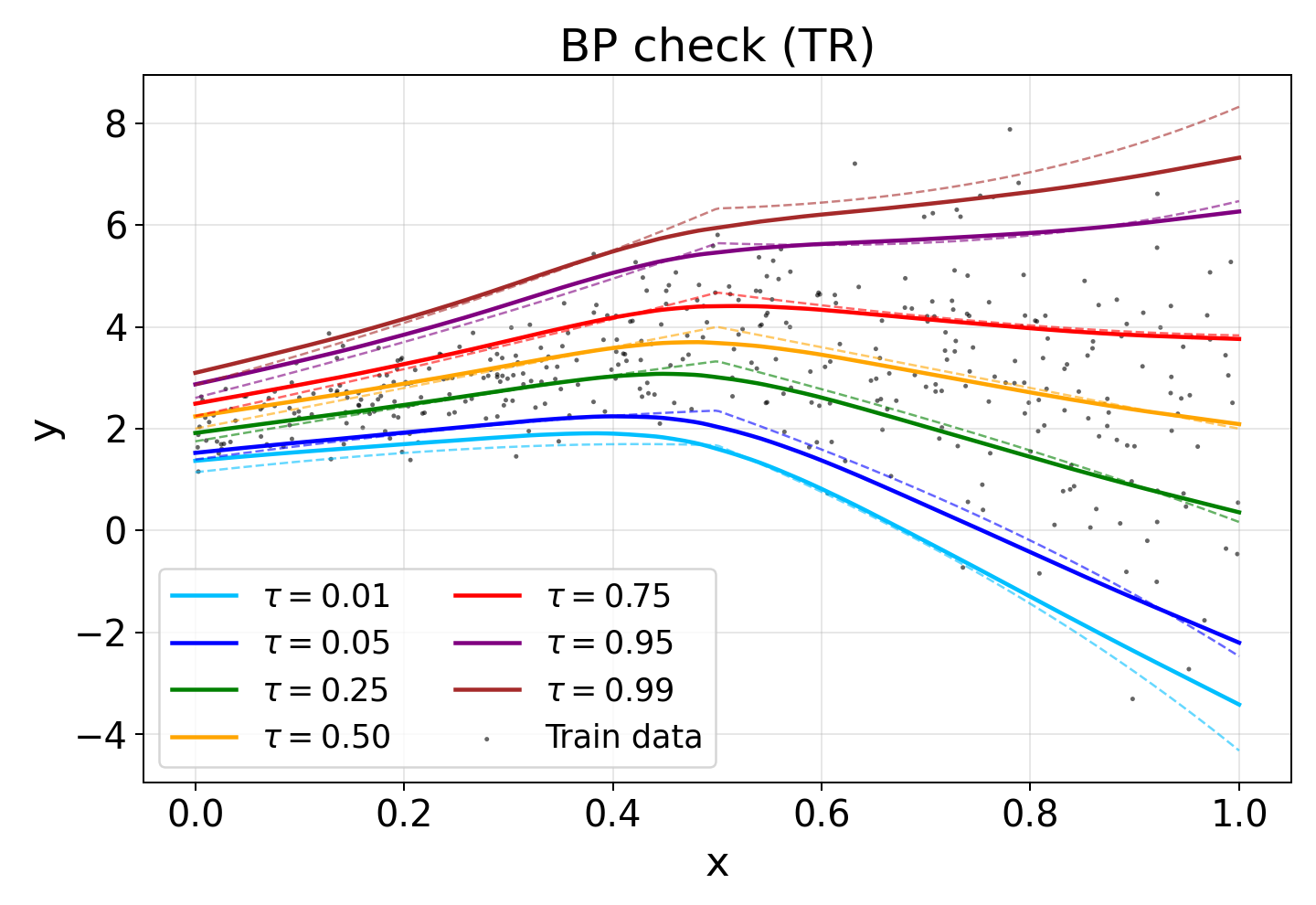}};
\node[overlay,anchor=north west,xshift=-2mm,yshift=2mm,font=\small\bfseries] at (img.north west) {(a)};
\end{tikzpicture}
\end{minipage}
\hfill
\begin{minipage}{0.315\textwidth}
\centering
\begin{tikzpicture}
\node[inner sep=0] (img) {\includegraphics[width=\linewidth]{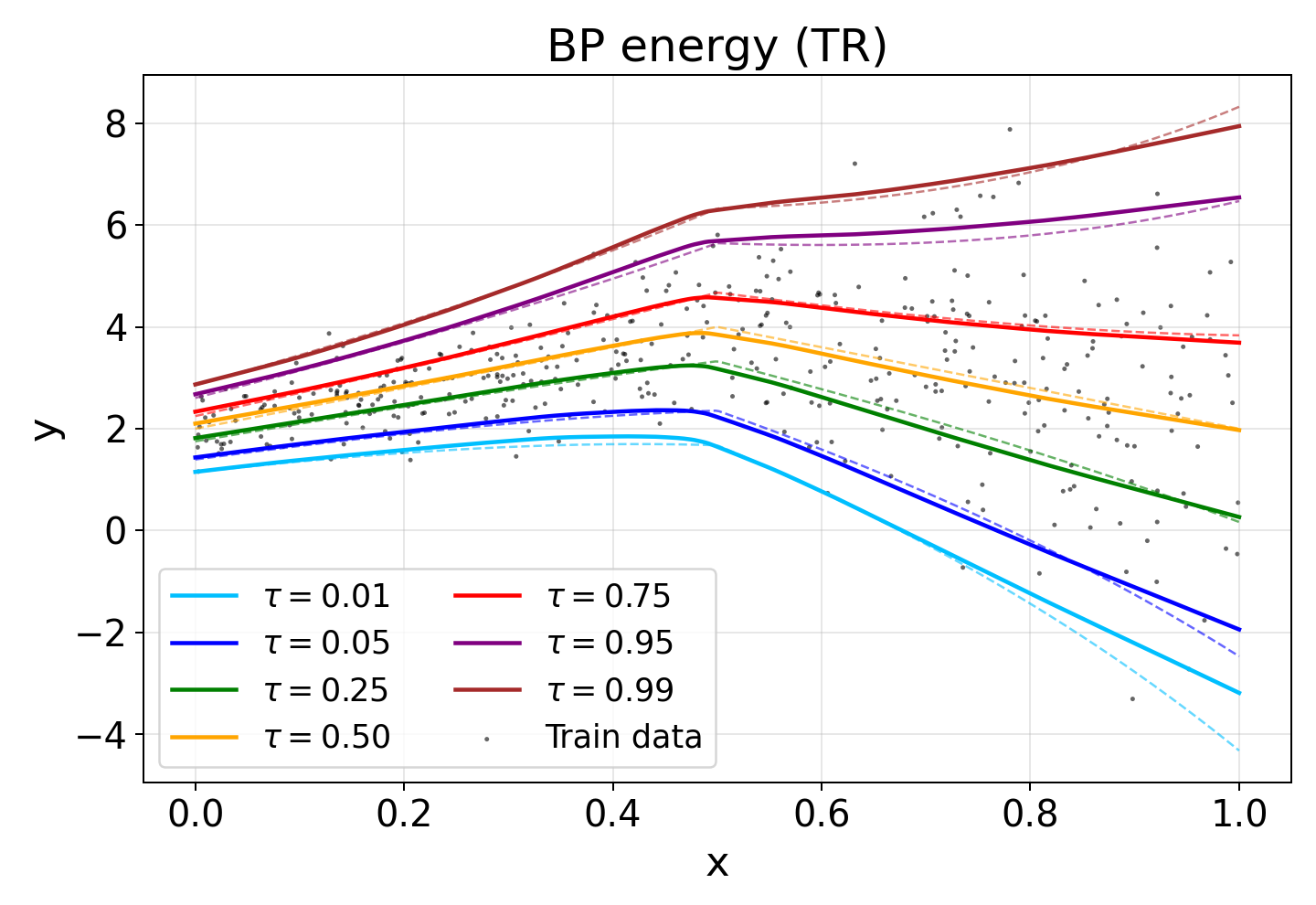}};
\node[overlay,anchor=north west,xshift=-2mm,yshift=2mm,font=\small\bfseries] at (img.north west) {(b)};
\end{tikzpicture}
\end{minipage}
\hfill
\begin{minipage}{0.315\textwidth}
\centering
\begin{tikzpicture}
\node[inner sep=0] (img) {\includegraphics[width=\linewidth]{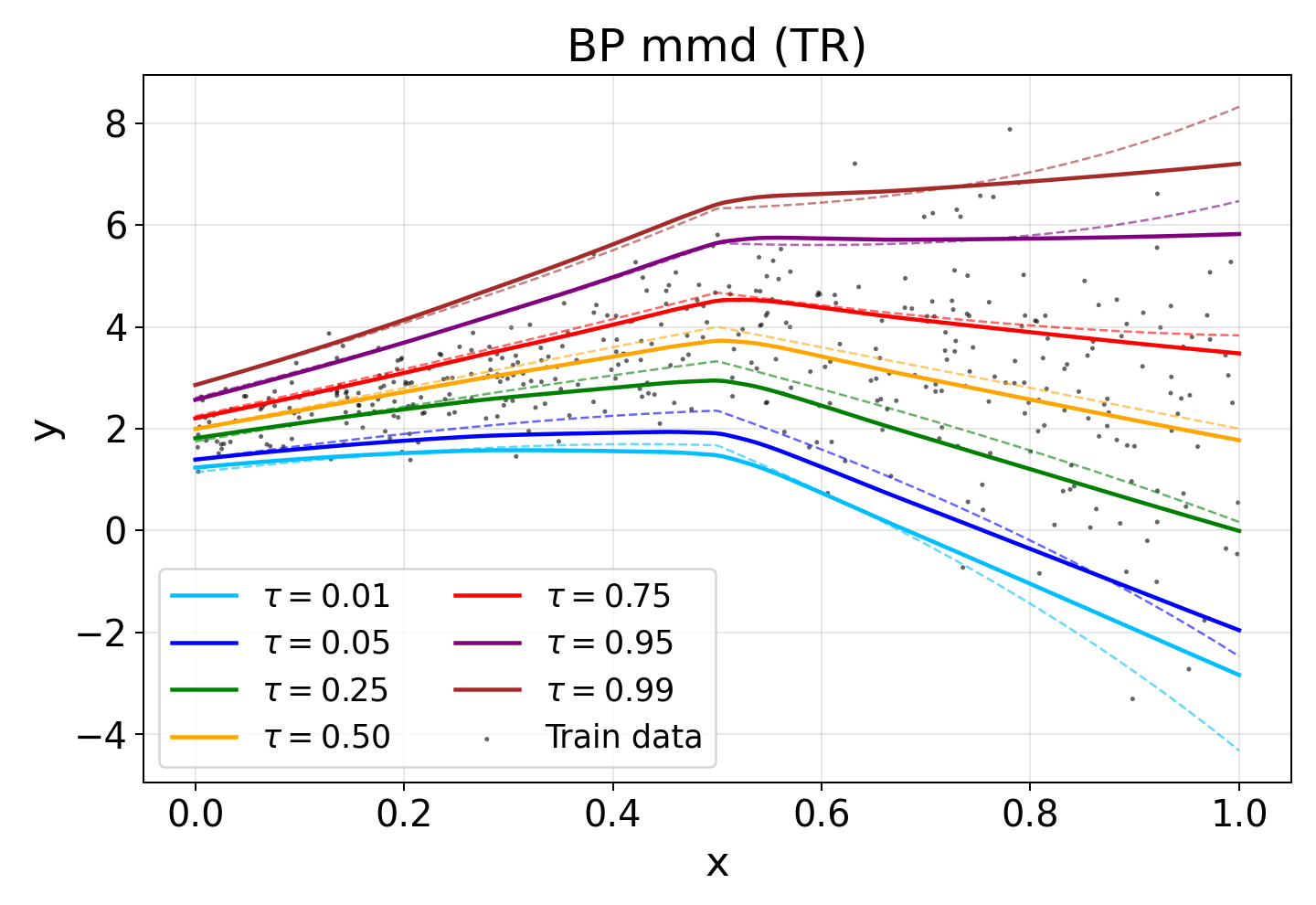}};
\node[overlay,anchor=north west,xshift=-2mm,yshift=2mm,font=\small\bfseries] at (img.north west) {(c)};
\end{tikzpicture}
\end{minipage}

\vspace{0.4em}

\begin{minipage}{0.315\textwidth}
\centering
\begin{tikzpicture}
\node[inner sep=0] (img) {\includegraphics[width=\linewidth]{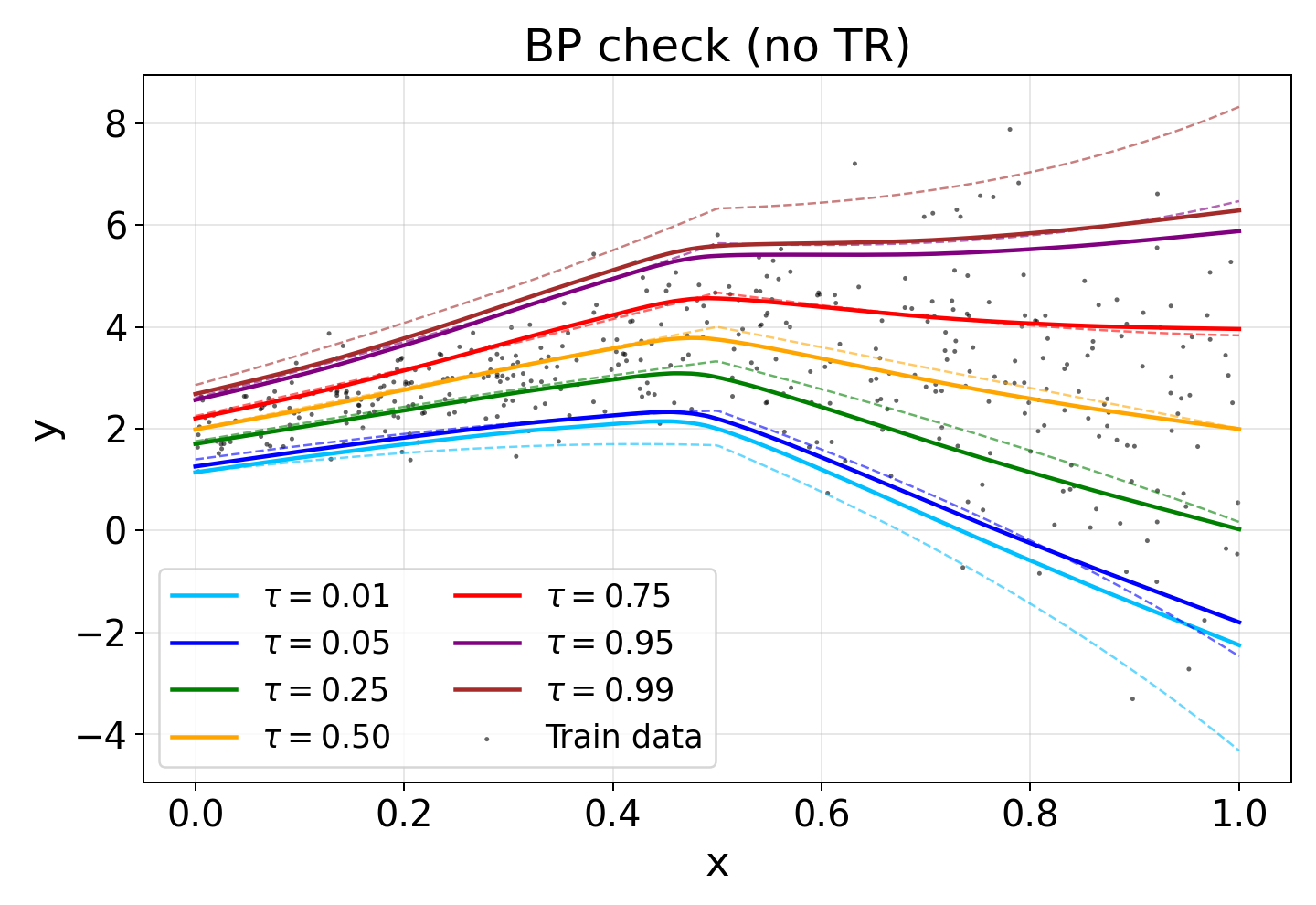}};
\node[overlay,anchor=north west,xshift=-2mm,yshift=2mm,font=\small\bfseries] at (img.north west) {(d)};
\end{tikzpicture}
\end{minipage}
\hfill
\begin{minipage}{0.315\textwidth}
\centering
\begin{tikzpicture}
\node[inner sep=0] (img) {\includegraphics[width=\linewidth]{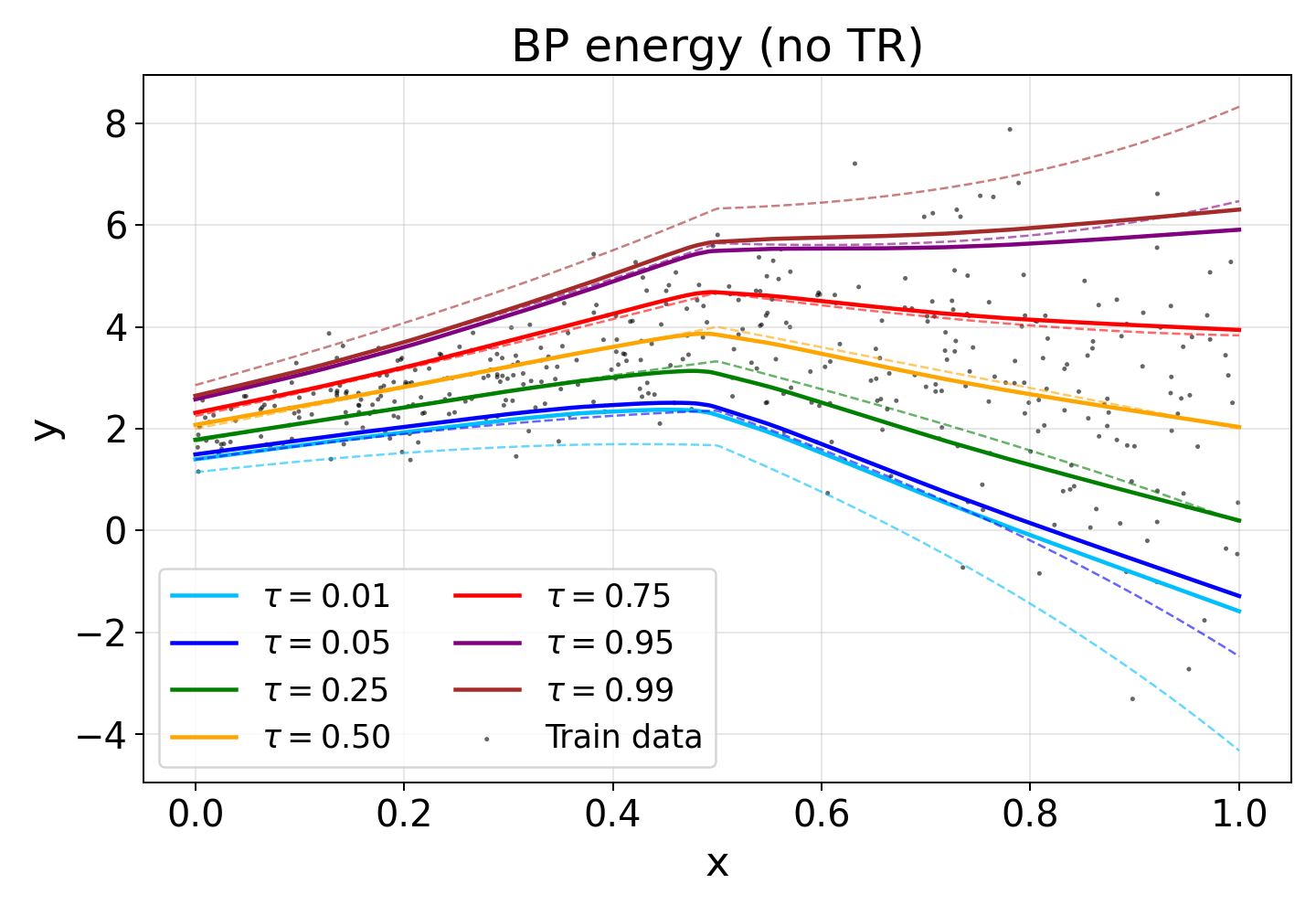}};
\node[overlay,anchor=north west,xshift=-2mm,yshift=2mm,font=\small\bfseries] at (img.north west) {(e)};
\end{tikzpicture}
\end{minipage}
\hfill
\begin{minipage}{0.315\textwidth}
\centering
\begin{tikzpicture}
\node[inner sep=0] (img) {\includegraphics[width=\linewidth]{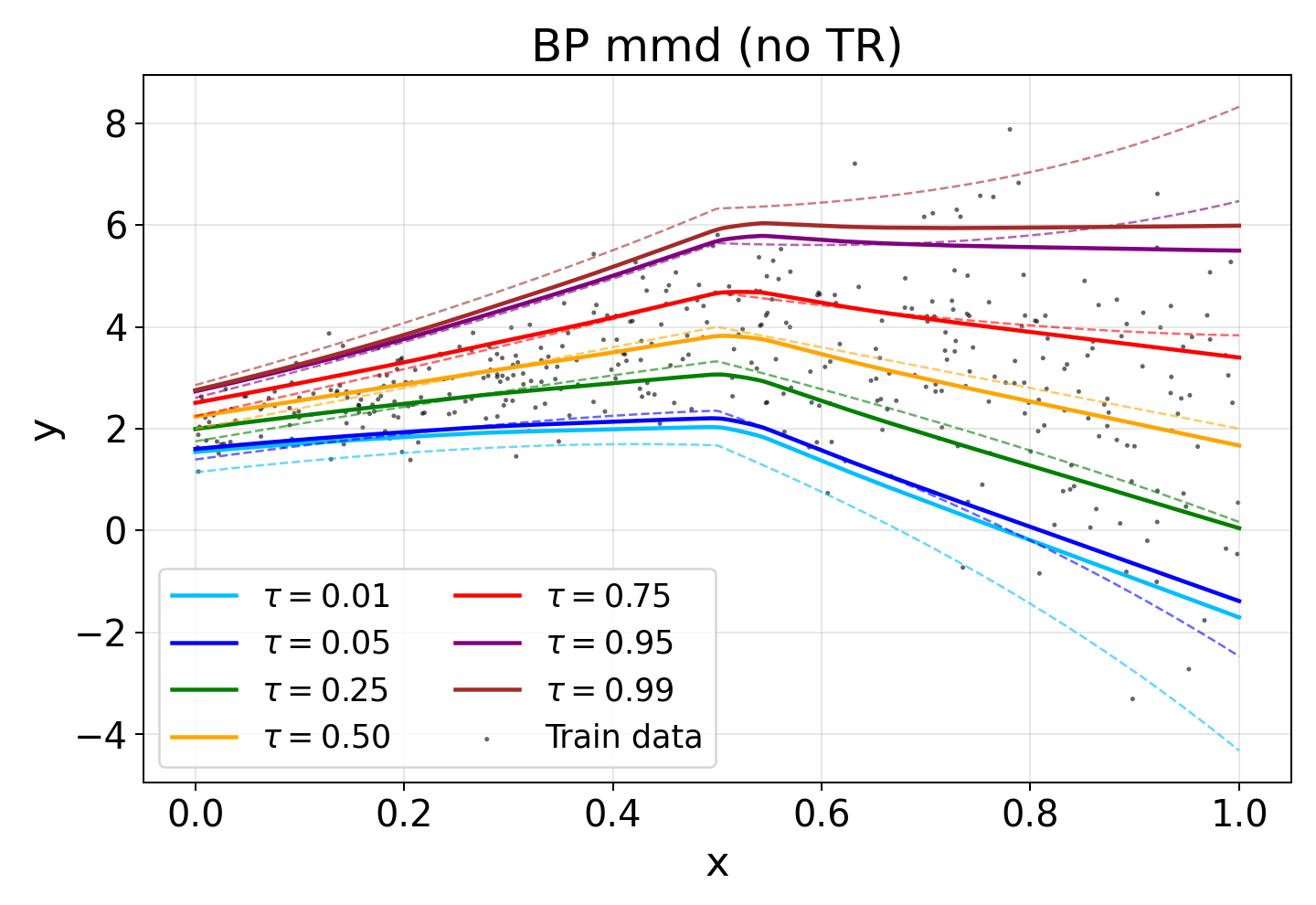}};
\node[overlay,anchor=north west,xshift=-2mm,yshift=2mm,font=\small\bfseries] at (img.north west) {(f)};
\end{tikzpicture}
\end{minipage}

\caption{Fitted conditional quantiles for the 1D Triangle model with $n=500$. Columns show check, energy, and G-MMD training; top and bottom rows show BP with and without tail rescaling, respectively.}
\label{fig:tail-rescaling-comparison}
\end{figure}

\smallskip \noindent {\bf BP versus competing estimators.}
Across Energy, check, and G-MMD training, BP generally achieves more accurate conditional distribution and quantile estimates than the competing methods. We first compare BP with unconstrained generators. Under Energy training, BP without TR reduces Global $L_1$ from $0.137$ to $0.132$ on the 1D Wave model and from $0.238$ to $0.210$ on the Triangle model. The improvement is particularly pronounced at extreme quantiles. For Wave, the errors at $\tau=0.01$ and $0.99$ decrease from $0.451$ and $0.423$ under Vanilla to $0.346$ and $0.306$ under BP. Similar improvements are observed under G-MMD. These results suggest that the monotonicity constraint reduces unnecessary flexibility in the latent representation, leading to more accurate estimation with limited data. The improvements are more pronounced in higher-dimensional settings. Figure~\ref{fig:hd-comparison} illustrates the differences in conditional distribution and quantile estimation for the 5D Wave and 8D single-index models.

We also compare BP with CMNN on the one-dimensional models. Although both architectures enforce monotonicity in the latent variable, their different parameterizations lead to different estimation performance. Under Energy training, CMNN and BP without TR achieve Energy excess risks of $0.0167$ and $0.0109$ on Wave, and $0.0166$ and $0.0132$ on Triangle, respectively. One possible explanation is that CMNN enforces partial monotonicity through constrained network weights and activation functions, which may limit its flexibility in modeling interactions between the covariates and latent variable. In contrast, BP allows these interactions to be modeled through covariate-dependent coefficient functions while maintaining monotonicity.

Supplementary Section~\ref{supp:auxiliary-localization} further examines the effect of the auxiliary sample size $m$. The coupled-score diagnostic investigates the variance localization used in our fixed-$m$ analysis. To align with the theoretical setting, we also conduct experiments in which auxiliary draws are sampled once and held fixed throughout training. In this setting, BP achieves a mean integrated squared CDF error of $0.0107$ with $m=12$, comparable to the error of $0.0106$ achieved by Vanilla Energy with $m=64$. Both methods benefit from increasing $m$, but BP stabilizes at smaller auxiliary sample sizes, whereas Vanilla shows greater improvement as $m$ increases. Moreover, local compression of Vanilla quantile curves persists in parts of the covariate domain even at $m=64$. These findings suggest that increasing the auxiliary sample size does not fully compensate for the lack of monotonicity constraints.

\smallskip \noindent {\bf Training stability.}
The differences in training stability are particularly pronounced under G-MMD. For the Triangle model, CMNN produces 14 degenerate fits out of 100 repetitions. On the 5D Wave model, Vanilla G-MMD produces 5 and 4 degenerate runs for $n=500$ and $n=2000$, respectively, whereas BP exhibits more stable performance. One possible explanation is that the Gaussian kernel assigns small similarities to responses that are far apart, leading to weak training signals when generated responses differ substantially from the observations. This can make optimization more sensitive to the generator architecture and initialization. The monotone Bernstein construction appears to alleviate this issue by restricting the flexibility of the generated quantile functions. These results illustrate that training stability depends on both the distributional objective and the generator architecture.

\smallskip \noindent {\bf Effect of tail rescaling.}
Although BP without TR already improves tail estimation, TR provides further gains by allowing larger spacings between extreme conditional quantiles. Under Energy training, TR reduces Tail $L_1$ from $0.209$ to $0.150$ on Wave and from $0.326$ to $0.258$ on Triangle. Without TR, the shared increment network must directly approximate potentially large coefficient gaps near the latent endpoints. The rescaling factor $\{4r(1-r)\}^{-1}$ allows the generator to represent larger tail increments without requiring correspondingly large network outputs. This provides additional flexibility for approximating extreme conditional quantiles.

Figure~\ref{fig:tail-rescaling-comparison} illustrates this improvement on Triangle, where TR produces better separated tail quantile curves that more closely follow the true conditional quantiles. In the remaining experiments, we use BP with TR unless otherwise specified.

\smallskip \noindent {\bf Energy, check, and combined training.}
We finally examine whether combining Energy training with weighted integrated quantile check loss improves estimation accuracy. For the 1D Wave model with TR, ECB reduces Global $L_1$ from $0.117$ under Energy to $0.103$ and Tail $L_1$ from $0.150$ to $0.136$. The weighted check loss provides additional training signals for selected quantile regions, complementing the global distributional objective. This is particularly useful near the tails, where observations are relatively scarce and the conditional quantile function may vary more rapidly.

The improvement is less pronounced on Triangle. ECB reduces Global $L_1$ from $0.192$ to $0.188$, while check-only training achieves a slightly smaller error of $0.185$. Thus, the benefit of combining the two objectives depends on the conditional distribution and the evaluation metric. The selected symmetric Beta weighting distributions have shape parameters $\alpha=0.5$ for Wave and $\alpha=0.8$ for Triangle, both placing greater weight near the endpoints. The gains are more pronounced for the 8D single-index model with $n=2000$, where ECB improves both global and tail accuracy over Energy and Check training with BP and TR (Table~\ref{tab:single-index-normal-n2000}). Overall, the combined objective allows greater emphasis on selected quantile regions while maintaining the global distributional criterion.

\subsection{Real-data analysis}
\label{sec:real_data}

We further evaluate the proposed method on the California Housing dataset, also studied in \cite{chai2026neural}, with 20,640 observations, median house value (in \$100,000) as the response, and eight covariates. Applying the standard 1.5-IQR outlier rule to each covariate and the response leaves 16,312 observations. Across 100 repetitions, we randomly split these into 70\% training, 15\% validation, and 15\% test samples, sharing splits across methods and standardizing covariates and responses using training-sample means and standard deviations.
We select hyperparameters by minimizing the validation score for the 95\% equal-tail prediction interval,
$\operatorname{IS}_{0.95}(l,u;y)
=(u-l)+\frac{2}{0.05}(l-y)\mathbf{1}\{y<l\}
+\frac{2}{0.05}(y-u)\mathbf{1}\{y>u\}$,
where $l$ and $u$ are the interval endpoints. We compare BP Energy with $m=2$ against unconstrained Vanilla Energy with $m=2$ and $m=16$, LinCDE \citep{gao2022lincde}, and Distribution Boosting (DB; \citep{friedman2020contrast}).

Evaluation metrics are IS$_{0.95}$, empirical coverage, average interval width, CRPS, calibration error, and smoothed mean discrepancy. Calibration error averages absolute empirical--nominal coverage differences over $\mathcal T=\{0.025,0.05,0.1,0.25,0.5,0.75,0.9,0.95,0.975\}$. Smoothed mean discrepancy averages absolute differences between empirical and fitted conditional mean curves smoothed using a Gaussian kernel on an equally spaced median-income grid. Lower scores, CRPS, calibration error, and mean discrepancy are preferable; coverage should approach $0.95$. Computational cost limits evaluation of LinCDE and DB to interval score, coverage, and interval width.

In Table~\ref{tab:housing-comparison}, BP Energy achieves the lowest $\operatorname{IS}_{0.95}$, CRPS, calibration error, and smoothed mean discrepancy wherever comparisons are available. It improves on Vanilla Energy in interval score and coverage, with widths similar to Vanilla at $m=16$. Increasing Vanilla's $m$ from 2 to 16 slightly improves its score and coverage but leaves a gap relative to BP at $m=2$. LinCDE overcovers with substantially wider intervals and a larger interval score; DB attains near-nominal coverage, similar to BP, but with wider intervals. BP therefore offers a more favorable balance between width and coverage.

\begin{figure*}[t]
\centering
\begin{tikzpicture}
\node[inner sep=0] (img) {\includegraphics[width=0.9\textwidth]{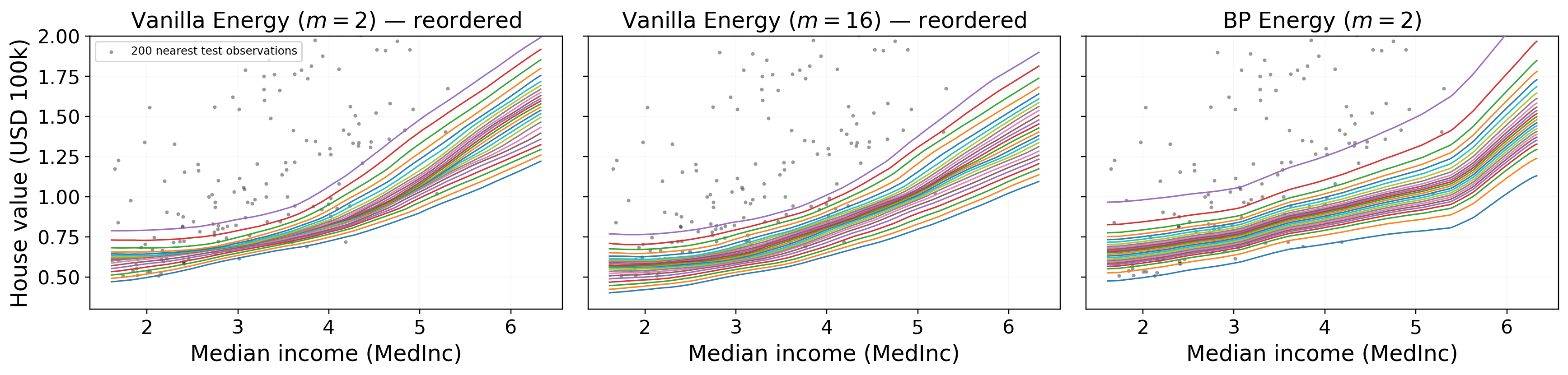}};
\node[overlay,anchor=north west,xshift=-5mm,yshift=3mm,font=\small\bfseries] at (img.north west) {(a)};
\end{tikzpicture}

\vspace{0.4em}

\begin{tikzpicture}
\node[inner sep=0] (img) {\includegraphics[width=0.9\textwidth]{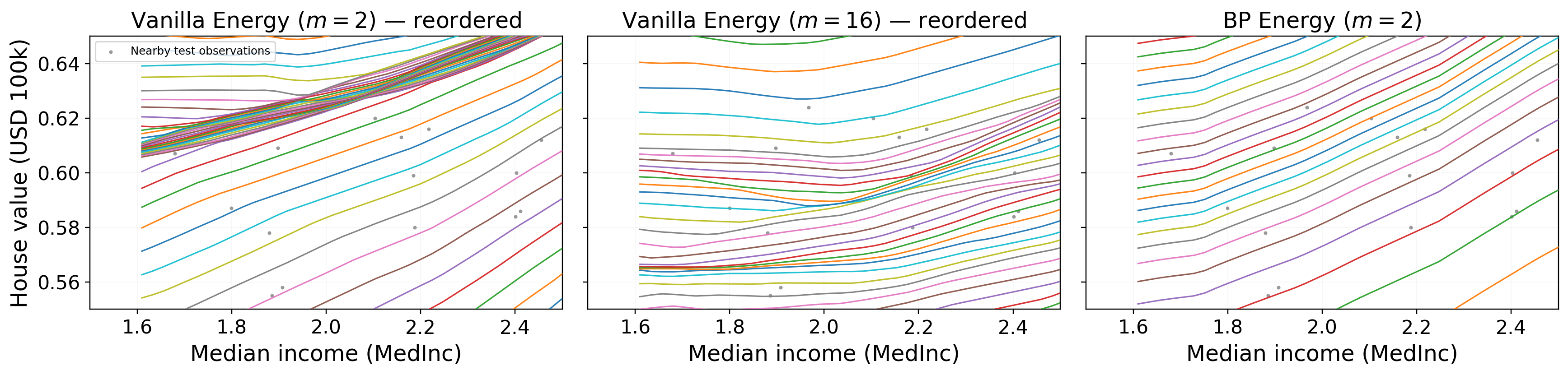}};
\node[overlay,anchor=north west,xshift=-5mm,yshift=3mm,font=\small\bfseries] at (img.north west) {(b)};
\end{tikzpicture}

\caption{Conditional quantile curves on a selected median-income slice, shown at full scale \textbf{(a)} and in a zoomed view \textbf{(b)}. Vanilla quantiles are obtained by rearrangement, while BP quantiles are evaluated directly from the monotone generator.}
\label{fig:housing-quantiles}
\end{figure*}

On a median-income slice from one split, with the other seven covariates fixed, increasing $m$ from 2 to 16 reduces but does not eliminate Vanilla's quantile crossings; BP is noncrossing by construction. Figure~\ref{fig:housing-quantiles} shows that, even after rearrangement, Vanilla's quantiles at levels spaced by $0.02$ remain locally compressed, especially at $m=2$, whereas BP's are more clearly separated. Rearrangement thus removes crossings without correcting local probability concentration.

\begin{table}[t!]
\centering
\small \caption{Comparison on the California Housing dataset. Entries are means (standard deviations).}
\label{tab:housing-comparison}
\resizebox{\linewidth}{!}{
\begin{tabular}{lcccccc}
\toprule
Method & IS$_{0.95}$ & Coverage$_{0.95}$ & Width$_{0.95}$ & CRPS & Calibration Error & Mean discrepancy \\
\midrule
Vanilla Energy ($m=2$) & 2.149 (0.088) & 0.928 (0.014) & 1.466 (0.094) & 0.217 (0.006) & 0.020 (0.009) & 0.036 (0.016) \\
Vanilla Energy ($m=16$) & 2.129 (0.087) & 0.935 (0.014) & 1.490 (0.091) & 0.218 (0.006) & 0.019 (0.009) & 0.039 (0.016) \\
BP Energy & \textbf{2.083} (0.071) & {0.940} (0.008) & 1.496 (0.061) & \textbf{0.213} (0.005) & \textbf{0.014} (0.005) & \textbf{0.027} (0.009) \\
LinCDE & 2.432 (0.059) & 0.974 (0.004) & 2.116 (0.015) & {--} & {--} & {--} \\
Distribution Boosting & 2.407 (0.077) & \textbf{0.941} (0.010) & 1.825 (0.088) & {--} & {--} & {--} \\
\bottomrule
\end{tabular}
}
\end{table}

\begin{figure*}[t]
\centering
\includegraphics[width=0.9\textwidth]{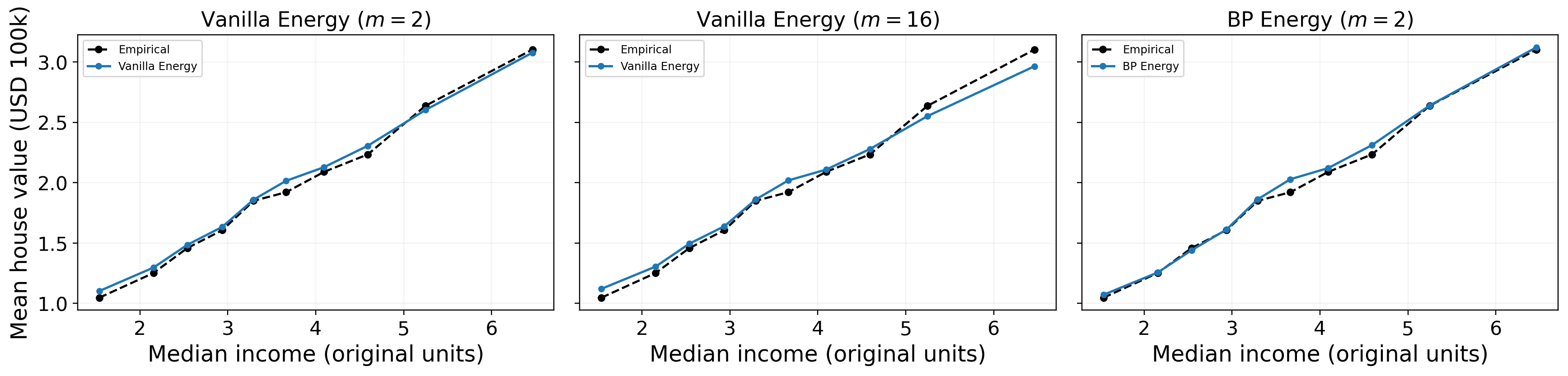} \caption{Empirical and fitted mean house values across ten median-income groups. BP Energy more closely matches the empirical means at both ends of the income range.}
\label{fig:housing-mean}
\end{figure*}

We also compare the fitted conditional means across different median-income groups in Figure~\ref{fig:housing-mean}. We divide the observations into ten groups. Within each group, the empirical mean is computed from the test responses.
All three neural estimators capture the overall relationship between median income and house value, but BP follows the empirical means more closely at both ends of the income range. Thus, BP improves not only quantile estimation but also conditional mean estimation at extreme covariate values for this dataset.

\section{Discussion}
\label{sec:discussion}

Our results show that identifiability can play a broader role in conditional generative modeling beyond providing an interpretable representation. For scalar responses, imposing monotonicity with respect to the latent variable identifies the generative map with the conditional quantile function, while also providing useful structure for estimation and theoretical analysis. In particular, we establish fast convergence rates for MMD objectives satisfying suitable kernel conditions, including the energy score, using only a fixed number of auxiliary samples. Our numerical results further suggest that enforcing monotonicity during training, rather than correcting the fitted generator afterward, can improve estimation accuracy and training stability.

Several questions remain open. Our multivariate energy-risk guarantees rely on stagewise training and relatively strong regularity conditions, including bounded conditional supports and a fixed response dimension. It would be of interest to extend these results to more general conditional distributions, growing response dimensions, and direct joint distributional training. Another direction is to extend the proposed framework to dependent data, such as time series, and study how dependence affects identifiability and statistical convergence. Finally, it remains to be understood whether other identifying restrictions can similarly improve the statistical and computational properties of generative models.


\singlespacing
\setlength{\bibsep}{1pt}
\putbib[reference]
\end{bibunit}

\newpage

\setcounter{page}{1}
\renewcommand{\thepage}{S\arabic{page}}
\renewcommand{\thefigure}{S\arabic{figure}}
\renewcommand{\thetable}{S\arabic{table}}
\renewcommand{\theequation}{S\arabic{equation}}

\appendix

\begin{bibunit}

\begin{center}
{\LARGE\bfseries Supplementary Materials for ``Identifiable Conditional Generative Models with Monotone Bernstein Networks''\par}
\end{center}

\spacingset{1.2}

\makeatletter
\let\addcontentsline\oldaddcontentsline
\makeatother

\begingroup
\setcounter{tocdepth}{2}
\tableofcontents
\endgroup
\clearpage

\spacingset{1.25}

The supplement provides additional examples, numerical results, and proofs of the theoretical guarantees. Section~\ref{supp:related-work} reviews related literature, while Section~\ref{supp:assumption-examples} discusses tail regularity and shared-network approximation. Section~\ref{supp:kernel-verification} establishes the equivalence between MMD excess risk for kernels satisfying Assumption~\ref{ass:kernel-score} and energy excess risk (Lemma~\ref{lem:kernel-cdf-form}). It also derives bounds on sampled loss fluctuations in terms of excess risks (Lemmas~\ref{lem:energy-check-verification} and~\ref{lemma:localized-combined-variance}), which are essential for obtaining fast convergence rates with a fixed number of auxiliary samples. The section further verifies the kernel assumptions for the energy kernel and suitable response transformations, as well as Laplace kernels and their mixtures on compact response domains. Section~\ref{supp:add_numerical} provides implementation details, additional simulation results, and diagnostics for finite auxiliary sampling.

Following the identifiability proofs, Section~\ref{supp:proof_section4} establishes the main statistical guarantees. We first construct a common Bernstein approximation oracle (Lemma~\ref{lemma:interior-oracle-approximation}), using the endpoint weighting condition to control its weighted check-loss regret. Combining this approximation bound with the covering bound in Lemma~\ref{lem:shared-surface-entropy} and the preceding variance bounds yields the MMD and combined-risk convergence rates. We then establish uniform quantile-error bounds using check-loss curvature and monotonicity (Lemmas~\ref{lem:check-regret-curvature} and~\ref{lemma:explicit-quantile-conversion}). Section~\ref{supp:check-endpoint} separately analyzes check-only training. Finally, Section~\ref{supp:multivariate-proof} extends the analysis to stagewise energy-score training, where Lemma~\ref{lem:triangular-risk-transfer} controls error propagation through the triangular generator and relates the stagewise excess risks to the joint energy risk.

\section{Additional Related Work}
\label{supp:related-work}

\medskip \noindent \textbf{Distributional training of conditional generators.}
The main text reviews the principal distributional training criteria. Additional examples include conditional adversarial networks that supply covariates to the generator and discriminator \citep{mirza2014conditional}, generative moment matching networks \citep{li2015generative}, and Wasserstein adversarial training \citep{arjovsky2017wasserstein}. These constructions target the induced conditional laws rather than uniquely determining their latent representations.

\medskip \noindent \textbf{Noncrossing and simultaneous quantile regression.}
Beyond the representative methods discussed in the main text, earlier finite-level approaches include restricted regression quantiles \citep{he1997quantile}, kernel-based noncrossing constraints \citep{takeuchi2006nonparametric,liu2011simultaneous}, stepwise estimation across quantile levels \citep{liu2009stepwise}, and explicit constraints on linear or nonparametric quantile curves \citep{bondell2010noncrossing}. Related neural methods estimate multiple quantile levels jointly through shared architectures or composite losses \citep{white1992nonparametric,xu2017composite,shen2021deep,padilla2022quantile}. Further rearrangement methods are studied in \citep{dette2008non,chernozhukov2009improving,chernozhukov2010quantile}. Other continuous-index approaches include semiparametric quantile processes \citep{chao2017quantile} and Bayesian or spline-based formulations \citep{reich2013bayesian,das2018bayesian,xu2023bayesian,o2025generative}. Finite-level methods do not by themselves specify the quantile function between fitted levels or beyond the most extreme ones, whereas continuous-index methods model the process throughout the quantile domain.

\medskip \noindent \textbf{Multivariate generative regression and triangular representations.}
Beyond the triangular representations discussed in the main text, related sequential structures underlie autoregressive and normalizing-flow models \citep{kingma2016improved,papamakarios2017masked,huang2018neural}. These models motivate sequential constructions; our analysis concerns stagewise scalar energy risks and their propagation to the joint conditional law. Complementary work has also studied sufficient dimension reduction in distributional regression \citep{henzi2026sufficiently}.



\section{Examples and Sufficient Conditions for the Theoretical Assumptions}
\label{supp:assumption-examples}

\subsection{Interpretation of the tail conditions}
\label{supp:tail-interpretation}

The conditions in Assumption~\ref{ass:tail} serve different purposes. The bounded median controls the central coefficient in the Bernstein construction. The lower density bound limits the growth of the quantile function near $\tau=0$ and $\tau=1$, while allowing it to diverge at these endpoints. The upper density bound keeps the quantile derivative uniformly away from zero and is used to translate uniform approximation of the quantile function into approximation of the conditional distribution. The bound in \eqref{eq:relative-curvature} controls the relative variation of the quantile derivative on the logit scale. The monotonicity condition in \eqref{eq:eventual-tail-shape} further restricts the behavior of this derivative near each endpoint, as needed to approximate adjacent coefficient increments.

The bound in \eqref{eq:relative-curvature} holds, in particular, for conditional distributions with positive, differentiable, log-concave densities on the interior of their support. To see this, fix $x$, write $p$ and $F$ for the conditional density and distribution function, and let $\phi=\log p$. Log-concavity gives $F(z)\phi'(z)\le p(z)$ when $\phi'(z)\ge0$ and $\{1-F(z)\}|\phi'(z)|\le p(z)$ when $\phi'(z)\le0$. Together with the inverse-CDF identities, these inequalities imply \eqref{eq:relative-curvature} with $L_0=1$. The remaining conditions in Assumption~\ref{ass:tail} must still be checked separately.

\subsection{Location--scale examples for Assumption~\ref{ass:tail}}

Consider $Y=\mu(X)+\sigma(X)Z$, where $Z$ is independent of $X$, the functions $\mu$ and $\sigma$ are measurable, $\|\mu\|_\infty<\infty$, and $0<\underline\sigma\le\sigma(x)\le\overline\sigma<\infty$. Suppose that $Z$ has median zero, and write $q_Z$ for its quantile function. Then $Q_0(x,\tau)=\mu(x)+\sigma(x)q_Z(\tau)$, so the median condition in Assumption~\ref{ass:tail} holds with $B_0=\|\mu\|_\infty$. We verify the remaining conditions for four reference distributions below. In each case, the quantile derivative is monotone on each side of $1/2$, so any fixed $\tau_{\rm t}\in(0,1/2)$ satisfies \eqref{eq:eventual-tail-shape}.

\medskip
\noindent
\textbf{Uniform distribution.}
If $Z\sim\Unif(-\sqrt3,\sqrt3)$, then $Q_0(x,\tau)=\mu(x)+\sqrt3\,\sigma(x)(2\tau-1)$ and $p_0\{Q_0(x,\tau)\mid x\}=1/\{2\sqrt3\,\sigma(x)\}$. Since $\tau(1-\tau)\le1/4$, the density bounds in \eqref{eq:anti-flatness} hold with
\[
\kappa=\frac{2}{\sqrt3\,\overline\sigma}, \qquad \overline p=\frac{1}{2\sqrt3\,\underline\sigma}.
\]
The quantile derivative is constant in $\tau$, so \eqref{eq:relative-curvature} holds with $L_0=0$, and \eqref{eq:eventual-tail-shape} holds with $\tau_{\rm t}=1/4$.

\medskip
\noindent
\textbf{Gaussian distribution.}
If $Z\sim\m N(0,1)$, let $\phi$ and $\Phi$ denote the standard normal density and distribution function, and write $z_\tau=\Phi^{-1}(\tau)$. Then $p_0\{Q_0(x,\tau)\mid x\}=\phi(z_\tau)/\sigma(x)$. The bounds
\[
\inf_{0<\tau<1}\frac{\phi(z_\tau)}{\tau(1-\tau)}=4\phi(0)=\sqrt{\frac{8}{\pi}}, \qquad \sup_{0<\tau<1}\tau(1-\tau)\frac{|z_\tau|}{\phi(z_\tau)}\le1
\]
give admissible constants
\[
\kappa=\frac{\sqrt{8/\pi}}{\overline\sigma}, \qquad \overline p=\frac{\phi(0)}{\underline\sigma}, \qquad L_0=1.
\]
These two bounds are verified below. Moreover, $\partial_{\tau\tau}Q_0(x,\tau)=\sigma(x)z_\tau/\phi(z_\tau)^2$ is negative for $\tau<1/2$ and positive for $\tau>1/2$. Thus the quantile derivative decreases on the left and increases on the right, as required by \eqref{eq:eventual-tail-shape}.

\medskip
\noindent
\textbf{Logistic distribution.}
For the standard logistic reference distribution, $q_Z(\tau)=\log\{\tau/(1-\tau)\}$ and $p_0\{Q_0(x,\tau)\mid x\}=\tau(1-\tau)/\sigma(x)$. Hence \eqref{eq:anti-flatness} holds with
\[
\kappa=\frac{1}{\overline\sigma}, \qquad \overline p=\frac{1}{4\underline\sigma}.
\]
The quantile derivatives satisfy
\[
\partial_\tau Q_0(x,\tau)=\frac{\sigma(x)}{\tau(1-\tau)}, \qquad \partial_{\tau\tau}Q_0(x,\tau)=\frac{\sigma(x)(2\tau-1)}{\tau^2(1-\tau)^2}.
\]
Consequently, the expression in \eqref{eq:relative-curvature} equals $|2\tau-1|\le1$, so one may take $L_0=1$. The quantile derivative decreases on the left of $1/2$ and increases on the right, verifying \eqref{eq:eventual-tail-shape}.

\medskip
\noindent
\textbf{Shifted exponential distribution.}
For an asymmetric example, let $Z=E-\log 2$, where $E\sim\operatorname{Exp}(1)$. This reference distribution has median zero and quantile function $q_Z(\tau)=-\log(1-\tau)-\log 2$. Since $p_0\{Q_0(x,\tau)\mid x\}=(1-\tau)/\sigma(x)$, the density bounds hold with
\[
\kappa=\frac{1}{\overline\sigma}, \qquad \overline p=\frac{1}{\underline\sigma}.
\]
Here $\partial_\tau Q_0(x,\tau)=\sigma(x)/(1-\tau)$, and the expression in \eqref{eq:relative-curvature} equals $\tau\le1$, so one may take $L_0=1$. The quantile derivative is increasing on both tails. Thus \eqref{eq:eventual-tail-shape} permits the same direction of monotonicity near both endpoints and accommodates a distribution with a finite lower endpoint and an unbounded upper tail.

\medskip
\noindent
\textbf{Verification of the Gaussian bounds.}
For the density lower bound, let $\phi$ and $\Phi$ denote the standard normal density and distribution function, respectively. Set $c_0=4\phi(0)$ and, for $z\ge0$, define
\[
D(z)=\phi(z)-c_0\Phi(z)\{1-\Phi(z)\}, \qquad H(z)=c_0\{2\Phi(z)-1\}-z.
\]
Then $D(0)=0$, $D'(z)=\phi(z)H(z)$, and $H'(z)=2c_0\phi(z)-1$ decreases strictly from $4/\pi-1>0$ to $-1$. Since $H(0)=0$ and $H(z)\to-\infty$, the function $H$ is positive and then negative, with exactly one zero on $(0,\infty)$. Therefore, $D$ first increases and then decreases to zero, which implies $D(z)\ge0$. Symmetry and equality at $z=0$ establish the stated infimum.

For the relative curvature bound, observe that, for $z>0$,
\[
z\{1-\Phi(z)\}\le\int_z^\infty t\phi(t)\,dt=\phi(z).
\]
It follows that $\Phi(z)\{1-\Phi(z)\}z/\phi(z)\le1$. Symmetry gives the same bound for $z<0$, while the expression is zero at $z=0$. This proves the stated bound with $L_0=1$.

\subsection{Sufficient conditions for Assumption~\ref{ass:shared-increment-surface}}

Assumption~\ref{ass:shared-increment-surface} requires both uniform approximation of the anchor $a^\star(x)=Q_0(x,1/2)$ and the rescaled quantile derivative $s^\star(x,r)=4r(1-r)\partial_\tau Q_0(x,r)$, and a covering bound for the network pairs. We first describe a shared representation that yields the approximation bound, then give sufficient conditions for the covering bound. Throughout, $N$ denotes the total number of nonzero trainable parameters, counting shared parameters only once.

\medskip
\noindent
\textbf{Approximation through a shared representation.}
Suppose that the two target functions admit the representation
\[
a^\star(x)=a_0\{\phi_0(x)\}, \qquad s^\star(x,r)=s_0\{\phi_0(x),r\},
\]
where $\phi_0$ takes values in a fixed box $\mathcal Z=\prod_{j=1}^{d_z}[\ell_j,u_j]$. Assume that fixed fractions of the parameter budget can be allocated to ReLU networks $\Phi_N$, $\widetilde A_N$, and $\widetilde S_N$ satisfying
\[
\begin{aligned}
\|\Phi_N-\phi_0\|_\infty &\lesssim N^{-\gamma_\phi}(\log N)^{\xi_{1,\phi}},\\
\|\widetilde A_N-a_0\|_\infty &\lesssim N^{-\gamma_A}(\log N)^{\xi_{1,A}},\\
\|\widetilde S_N-s_0\|_\infty &\lesssim N^{-\gamma_D}(\log N)^{\xi_{1,D}}.
\end{aligned}
\]
The norms are taken over $[0,1]^p$, $\mathcal Z$, and $\mathcal Z\times(0,1)$, respectively, with the first norm also maximized over the coordinates of $\phi_0$. All polynomial exponents are positive, and all logarithmic exponents are nonnegative.

Project $\Phi_N$ coordinatewise onto $\mathcal Z$ and retain the same notation. This projection does not increase its approximation error and can be implemented by a ReLU network of fixed size. Define
\[
A_N(x)=\widetilde A_N\{\Phi_N(x)\}, \qquad S_N(x,r)=\widetilde S_N\{\Phi_N(x),r\}.
\]
The projection ensures that both outer networks are evaluated within their approximation domains. The component budgets can be chosen so that the resulting pair has at most $N$ nonzero trainable parameters, including the parameters needed for composition and projection.

Suppose that, for all $z,z'\in\mathcal Z$ and uniformly in $r\in(0,1)$,
\begin{equation}
\begin{aligned}
|a_0(z)-a_0(z')| &\le L_A\|z-z'\|_\infty^{\alpha_A},\\
|s_0(z,r)-s_0(z',r)| &\le L_D\|z-z'\|_\infty^{\alpha_D},
\end{aligned}
\qquad 0<\alpha_A,\alpha_D\le1.
\label{eq:outer-holder-propagation}
\end{equation}
The triangle inequality then gives
\[
\begin{aligned}
\|A_N-a^\star\|_\infty &\le \|\widetilde A_N-a_0\|_\infty+L_A\|\Phi_N-\phi_0\|_\infty^{\alpha_A},\\
\|S_N-s^\star\|_\infty &\le \|\widetilde S_N-s_0\|_\infty+L_D\|\Phi_N-\phi_0\|_\infty^{\alpha_D}.
\end{aligned}
\]
Consequently, \eqref{eq:component-network-approximation} holds with
\[
\begin{aligned}
\gamma &= \min\{\gamma_A,\gamma_D,\alpha_A\gamma_\phi,\alpha_D\gamma_\phi\},\\
\xi_1 &= \max\{\xi_{1,A},\xi_{1,D},\alpha_A\xi_{1,\phi},\alpha_D\xi_{1,\phi}\}.
\end{aligned}
\]
The exponents $\alpha_A$ and $\alpha_D$ describe how errors in $\phi_0$ affect the two outputs. They do not limit the smoothness orders of $a_0$ and $s_0$. In particular, outer functions with bounded first derivatives satisfy \eqref{eq:outer-holder-propagation} with $\alpha_A=\alpha_D=1$, while additional smoothness can improve their direct approximation exponents $\gamma_A$ and $\gamma_D$.

\medskip
\noindent
\textbf{Examples of approximation exponents.}
For the isotropic setting in Remark~\ref{rem:compositional-propagation}, an $h_A$-H\"older smooth anchor on $[0,1]^p$ and an $h_D$-H\"older smooth rescaled quantile derivative on $[0,1]^{p+1}$ yield
\[
\gamma=\min\left\{\frac{h_A}{p},\frac{h_D}{p+1}\right\},
\]
up to logarithmic factors. Additional structure can improve this exponent. In the logistic location--scale model discussed in that remark, $a^\star(x)=\mu(x)$ and $s^\star(x,r)=4\sigma(x)$. Both targets therefore depend only on $x$, and $h$-H\"older smoothness of $\mu$ and $\sigma$ gives $\gamma=h/p$.

Anisotropic smoothness provides another source of improved approximation rates. Consider a fixed ball in the anisotropic Besov space $B^{\boldsymbol h}_{u,v}([0,1]^d)$, where $\boldsymbol h=(h_1,\ldots,h_d)$ and $0<u,v\le\infty$. Write
\[
\widetilde h=\left(\sum_{j=1}^d h_j^{-1}\right)^{-1}.
\]
If $\widetilde h>1/u$, Proposition~2 of \citet{suzuki2021besov}, applied with approximation norm $L^\infty$, gives error of order $K^{-\widetilde h}$ using ReLU networks with sparsity of order $K\log K$. Taking $K\asymp N/\log N$ therefore gives
\[
\|f-f_N\|_\infty\lesssim N^{-\widetilde h}(\log N)^{\widetilde h}.
\]
This explains the logarithmic factor when the approximation bound is indexed by the actual number of nonzero parameters. The same principle of propagating approximation errors through the H\"older continuity of subsequent components underlies Theorem~1 of \citet{suzuki2021besov}.

\medskip
\noindent
\textbf{Covering numbers.}
The covering bound in \eqref{eq:pair-network-entropy-assumption} requires control of the network class in addition to approximation of the target functions. A sufficient choice is a class with at most $N$ nonzero trainable parameters, depth of order $\log N$, and width and parameter magnitudes bounded by fixed powers of $N$. Lemma~6 in the Supplementary Material of \citet{suzuki2021besov} then gives
\[
\log\mathcal N(\eta,\mathfrak H_N,\|\cdot\|_\infty)\lesssim N\{(\log N)^2+\log(1/\eta)\}, \qquad 0<\eta\le1.
\]
Covering the two scalar outputs separately changes only the constant in this bound. Thus \eqref{eq:pair-network-entropy-assumption} holds with $\xi_2=2$ and a sufficiently large $C_{\rm ent}\ge1$. The general assumption retains $\xi_2$ explicitly to accommodate other network classes.

All target functions, network classes, and constants in this construction are independent of the Bernstein degree $M$. As in the main text, $M$ enters only through the subsequent reconstruction of the Bernstein coefficients.

\section{Kernel Score Localization and Verification}
\label{supp:kernel-verification}

This section derives the population quadratic form, sampled-score localization, and envelope and Lipschitz bounds from Assumptions~\ref{ass:tail} and~\ref{ass:kernel-score}. 
We then treat the combined score and verify the kernel examples.

Write $H_{x,g}(s)=F_g(s\mid x)-F_0(s\mid x)$ and define
\begin{equation}
\mathcal C(g):=\E_X\int_{\mathbb R} H_{X,g}(s)^2\,ds=D_{K_{\mathrm E}}(g)=2\int_0^1 e_g(u)\,du.
\label{eq:energy-check-identity}
\end{equation}
When $P_0(J\mid x)=1$ and $g$ takes values in $J$,
the integral over $\mathbb R$ equals the integral over $J$.
The final equality holds for every integrable monotone generator. Indeed, the conditional check regret is $e_{x,g}(u)=\int_{Q_0(x,u)}^{g(x,u)}\{F_0(s\mid x)-u\}\,ds$. Integration over $u$ and interchange of the nonnegative signed-area integrals give $2\int_0^1e_{x,g}(u)\,du=\int H_{x,g}(s)^2\,ds$: for almost every $s$, the sets $\{u:g(x,u)\le s\}$ and $\{u:Q_0(x,u)\le s\}$ have lengths $F_g(s\mid x)$ and $F_0(s\mid x)$, respectively. 
For fixed $x$ and almost every $s$, the integral over $u$ is
\[
\int_{\min\{F_0(s\mid x),F_g(s\mid x)\}}^{\max\{F_0(s\mid x),F_g(s\mid x)\}}|F_0(s\mid x)-u|\,du=\frac12\{F_g(s\mid x)-F_0(s\mid x)\}^2.
\]
This calculation requires only that $g(x,\cdot)$ be nondecreasing, so the identity remains valid when the generated distribution has point masses, including point masses that may arise from applying the output clipping map $T_J$.

\begin{lemma}[Kernel representation and CDF quadratic form]
\label{lem:kernel-cdf-form}
Under Assumptions~\ref{ass:tail} and~\ref{ass:kernel-score}, all the kernel risks considered here are finite.
For every bounded measurable map $g:\cX\times(0,1)\to J$ that is nondecreasing in its second argument,
\begin{align}
D_K(g)&=\E_X\left[\int_Jw_K(s)H_{X,g}(s)^2\,ds+\int_J\int_JH_{X,g}(s)\Gamma_K(s,t)H_{X,g}(t)\,ds\,dt\right],\nonumber\\
\alpha_K\mathcal C(g)&\le D_K(g)\le\beta_K\mathcal C(g),\qquad \beta_K:=C_w+L_R\overline p.
\label{eq:kernel-cdf-bounds}
\end{align}
\end{lemma}

\begin{proof}
Fix $c$ in the interior of $J$ and put $v(a)=\int_c^a w_K(s)\,ds$. Define
\[
K_w(a,b)=\frac12\{|v(a)|+|v(b)|-|v(a)-v(b)|\},\qquad K_R(a,b)=\int_c^a\int_c^b\Gamma_K(s,t)\,dt\,ds,
\]
where integrals with reversed limits are oriented. By \eqref{eq:kernel-density-residual} and the fact that the true conditional distribution is supported on $J$,
\[
\int_J\int_J|\Gamma_K(s,t)|\,dt\,ds\le L_R.
\]
Thus $K_R$ is bounded and continuous. Moreover, for every $x$ and $a,a',b\in J$,
\begin{equation}
|K_R(a,b)-K_R(a',b)|\le L_R|F_0(a\mid x)-F_0(a'\mid x)|\le L_R\overline p|a-a'|.
\label{eq:kernel-residual-increments}
\end{equation}

The mixed distributional derivatives of $K_w$ and $K_R$ are $w_K(s)\delta(s-t)$ and $\Gamma_K(s,t)$, respectively. Hence $K-K_w-K_R$ has zero mixed distributional derivative. Mollifying this continuous function on interior rectangles gives smooth functions with zero mixed derivative and therefore zero rectangular increments. Passing to the limit yields the same identity for $K-K_w-K_R$, and continuity extends it to any finite endpoints of $J$. Since both anchored components vanish when either argument equals $c$, symmetry gives
\[
K(a,b)=K_w(a,b)+K_R(a,b)+q(a)+q(b),\qquad q(a)=K(a,c)-\tfrac12K(c,c).
\]
Consequently, the anchored kernel
\(
K^\circ(a,b):=K(a,b)-K(a,c)-K(c,b)+K(c,c)
\)
equals $K_w(a,b)+K_R(a,b)$. The additive terms $q(a)+q(b)$ cancel in the MMD. They also contribute only $-2q(Y)$ to $h_K(g)$ and therefore cancel in every score difference.

We next verify integrability. Assumption~\ref{ass:tail} gives
\[
\E(|Y|\mid X=x)\le B_0+\frac{2\log 2}{\kappa}
\]
uniformly in $x$. Positive definiteness and the feature space triangle inequality imply
\[
K(a,a)\le2K^\circ(a,a)+2K(c,c),\qquad 0\le K^\circ(a,a)\le C_w|a-c|+L_R.
\]
It follows that $\E K(Y,Y)<\infty$. The bound $|g(x,u)|\le B_g$ similarly gives $\E K\{g(X,U),g(X,U)\}<\infty$. Finally,
\[
|K(a,b)|\le\{K(a,a)K(b,b)\}^{1/2}\le\tfrac12\{K(a,a)+K(b,b)\},
\]
so all cross terms defining the kernel risks are integrable.

To derive the CDF representation, define
\(
\eta_c(a;s)=\mathbf1\{s\le a\}-\mathbf1\{s\le c\}.
\)
The two anchored components can be written as
\[
K_w(a,b)=\int_Jw_K(s)\eta_c(a;s)\eta_c(b;s)\,ds
\]
and
\[
K_R(a,b)=\int_J\int_J\eta_c(a;s)\Gamma_K(s,t)\eta_c(b;t)\,ds\,dt.
\]
For fixed $x$, let $\nu_x=P_g(\cdot\mid x)-P_0(\cdot\mid x)$. Since $\nu_x$ has total mass zero,
\[
\int_J\eta_c(a;s)\,\nu_x(da)=-H_{x,g}(s)
\]
for Lebesgue almost every $s$. Fubini's theorem applies to the $K_w$ term because both conditional distributions have finite first moments, and to the $K_R$ term because $\Gamma_K$ is absolutely integrable and $|\eta_c|\le1$. Expanding the conditional MMD and then averaging over $X$ therefore gives the first identity in the lemma. This argument does not require a density for the generated distribution and remains valid when it has point masses, including at finite endpoints of $J$.

The finite first moments also imply that $H_{x,g}\in L^2(J)$ for $P_X$-almost every $x$. By symmetry of $\Gamma_K$ and the bound $\int_J|\Gamma_K(s,t)|\,dt\le L_R\overline p$, every $f\in L^2(J)$ satisfies
\[
\begin{aligned}
\left|\int_J\int_J f(s)\Gamma_K(s,t)f(t)\,ds\,dt\right|
 \le\frac12\int_J\int_J|\Gamma_K(s,t)|\{f(s)^2+f(t)^2\}\,ds\,dt \le L_R\overline p\|f\|_2^2.
\end{aligned}
\]
Together with $w_K\le C_w$, this proves the upper bound in \eqref{eq:kernel-cdf-bounds}. Applying the coercivity condition in Assumption~\ref{ass:kernel-score} to $H_{x,g}$ and averaging over $X$ proves the lower bound.
\end{proof}

\subsection{Direct localization of the sampled scores}
The following CDF separation bound is used for both
localization and quantile conversion.

\begin{lemma}[CDF separation under the density lower bound]
\label{lem:cdf-separation}
Under Assumption~\ref{ass:tail}, for every $x\in\cX$, $0<u<1$, and $a\in\mathbb R$,
\begin{equation}
    |F_0(a\mid x)-u|\ge u(1-u)\left[1-e^{-\kappa|a-Q_0(x,u)|}\right].
    \label{eq:proof-logistic-endpoint}
\end{equation}
The conclusion remains valid if $a$ is outside a bounded conditional support.
\end{lemma}
\begin{proof}
Put $q=Q_0(x,u)$, $d=a-q$, $q_s=q+sd$, and $v_s=F_0(q_s\mid x)$. While $q_s$ is in the support interior, $p_0(q_s\mid x)\ge\kappa v_s(1-v_s)$ and
\[
    \frac{d}{ds}\log\frac{v_s}{1-v_s}=d\frac{p_0(q_s\mid x)}{v_s(1-v_s)}.
\]
For $d>0$, integration yields $v_1\ge u e^{\kappa d}/(1-u+u e^{\kappa d})$, and hence $v_1-u\ge u(1-u)(1-e^{-\kappa d})$. For $d<0$, the analogous bound is $u-v_1\ge u(1-u)(1-e^{-\kappa|d|})$. If the segment reaches a support endpoint, the CDF equals zero or one beyond it; the right-hand side of \eqref{eq:proof-logistic-endpoint} is no larger than either $u$ or $1-u$, so the inequality still holds. The case $d=0$ is immediate.
\end{proof}

We also use
\begin{equation}
    1-\frac{1-e^{-z}}z\ge\frac{z}{z+2},\qquad z\ge0,
    \label{eq:elementary-exp-ratio}
\end{equation}
with the left side defined by continuity at zero. For $z>0$, the inequality is equivalent to $z-2+(z+2)e^{-z}\ge0$; its left side vanishes at zero and has derivative $1-(z+1)e^{-z}\ge0$.

For $B>0$, write
$\operatorname{clip}_B(z):=\max\{-B,\min(z,B)\}$.
Set $B_{M,J}=B_M$ when $J=\mathbb R$ and
$B_{M,J}=\max\{|a|,|b|\}$ when $J=I$, and let
$b=Q_{0,M}^B=\operatorname{clip}_{B_{M,J}}(Q_0)$.
Thus $b$ is the clipped true quantile when $J=\mathbb R$ and equals $Q_0$ when $J=I$. Define
\begin{equation}
C_M:=4/\kappa+6B_{M,J},\qquad K_{Q,M}:=2/\kappa+4B_{M,J}.
\label{eq:explicit-localization-constants}
\end{equation}
On the compact domain, $b=Q_0$ because the true quantiles lie in $I\subset[-B_{M,J},B_{M,J}]$. All paths below remain in $J$. Write $h_w$ for the pair score of $K_w$ from the preceding proof and $e_{x,g}^B(u)$ for check regret relative to $b(x,u)$. The proof will establish
\begin{align}
& \E\{h_w(g)-h_w(b)\}^2\le C_w^2C_M\{\mathcal C(g)-\mathcal C(b)\},\label{eq:proof-energy-clipped-localization-ref}\\
& \E[\{\rho_u(Y-g(x,u))-\rho_u(Y-b(x,u))\}^2\mid X=x]\le K_{Q,M}e_{x,g}^B(u).\label{eq:check-second-moment-localization}
\end{align}

\begin{lemma}[General kernel and weighted-check score localization]
\label{lem:energy-check-verification}
Under Assumptions~\ref{ass:tail} and~\ref{ass:kernel-score}, for every pair of measurable maps
$g,h:\cX\times(0,1)\to J\cap[-B_{M,J},B_{M,J}]$
that are nondecreasing in their second argument,
\begin{align}
\E\{h_K(g)-h_K(h)\}^2&\le A_{K,M}\{D_K(g)+D_K(h)\},\label{eq:kernel-second-moment}\\
|h_K(g)-h_K(h)|&\le G_{K,M},\label{eq:kernel-envelope}\\
|h_K(g)-h_K(h)|&\le L_K\|g-h\|_\infty,\label{eq:kernel-lipschitz}
\end{align}
where one may take
\[
A_{K,M}=\frac{4C_w^2C_M+64L_R^2\overline p}{\alpha_K},\qquad L_K=2C_w+4L_R\overline p,\qquad G_{K,M}=2B_{M,J}L_K.
\]
For every probability measure $\Pi$ on $(0,1)$, let $T(u)=F_\Pi^{-1}(u)$ and $h_Q(g)=\tfrac12[\rho_{T(U)}\{Y-g(X,T(U))\}+\rho_{T(V)}\{Y-g(X,T(V))\}]$. The analogous bounds hold relative to $e_\Pi(g)$ with $A_{Q,M}=2K_{Q,M}$, $G_{Q,M}=2B_{M,J}$, and $L_Q=1$, uniformly in $\Pi$. In particular, $A_{K,M}+G_{K,M}=O(\log M)$ and $L_K=O(1)$.
\end{lemma}

\begin{proof}
Fix $x\in\cX$ and write
\[
    q(u)=Q_0(x,u),
    \qquad
    b(u)=Q_{0,M}^{B}(x,u)=\operatorname{clip}_{B_{M,J}}\{q(u)\},
    \qquad
    g(u)=g(x,u).
\]
Both $b$ and $g$ are nondecreasing and take values in $[-B_{M,J},B_{M,J}]$. Recall also the levelwise check regret relative to the clipped reference,
\[
    e_{x,g}^{B}(u)
    :=
    \E\!\left[
        \rho_u\{Y-g(x,u)\}
        -
        \rho_u\{Y-b(u)\}
        \mid X=x
    \right].
\]
For $u\in(0,1)$, set
\[
    \delta(u)=g(u)-b(u),
    \qquad
    d(u)=|\delta(u)|,
    \qquad
    g_t(u)=b(u)+t\delta(u),
    \qquad
    w_t(u)=F_0\{g_t(u)\mid x\}.
\]

We first derive a levelwise bound that will be used for both the diagonal and weighted-check components. Since $b(u)$ is the projection of $q(u)$ onto $[-B_{M,J},B_{M,J}]$, the segment from $b(u)$ to $g(u)$ remains on the same side of $q(u)$ and satisfies
\[
    |g_t(u)-q(u)|\ge t\,d(u),
    \qquad 0\le t\le1.
\]
Since $F_0\{q(u)\mid x\}=u$, the projection property and monotonicity of $F_0(\cdot\mid x)$ imply that, whenever $d(u)>0$, $w_t(u)-u$ is either zero or has the same sign as $\delta(u)$. Define
\[
    H(u):=\int_0^1|w_t(u)-u|\,dt.
\]
Integrating the derivative of the conditional check risk along the segment from $b(u)$ to $g(u)$ gives
\begin{equation}
    e_{x,g}^{B}(u)
    =\delta(u)\int_0^1\{w_t(u)-u\}\,dt
    =d(u)H(u)\ge0.
    \label{eq:proof-constrained-check-regret}
\end{equation}
When $d(u)=0$, both sides of this identity are zero, so \eqref{eq:proof-constrained-check-regret} remains valid.

Applying \eqref{eq:proof-logistic-endpoint} with $a=g_t(u)$ and using $|g_t(u)-q(u)|\ge t\,d(u)$ gives
\[
    |w_t(u)-u|
    \ge
    u(1-u)
    \left[
        1-e^{-\kappa|g_t(u)-q(u)|}
    \right]
    \ge
    u(1-u)\{1-e^{-\kappa t d(u)}\}.
\]

Using \eqref{eq:elementary-exp-ratio},
\[
H(u)\ge u(1-u)\int_0^1\{1-e^{-\kappa t d(u)}\}\,dt=u(1-u)\left[1-\frac{1-e^{-\kappa d(u)}}{\kappa d(u)}\right]\ge u(1-u)\frac{\kappa d(u)}{2+\kappa d(u)}.
\]
where the case $d(u)=0$ follows by continuity. Hence
\begin{equation}
    d(u)u(1-u)
    \le
    \left(d(u)+\frac2\kappa\right)H(u).
    \label{eq:proof-constrained-curvature}
\end{equation}

We now localize the diagonal pair kernel directly around the clipped reference. For independent $U,V\sim\Unif(0,1)$, independent of $Y$ conditional on $X=x$, write \(\Psi_{g,B}:=L_g-L_b\) and
\[
    L_g(Y;U,V)
    :=
    \frac12\{|v(g(U))-v(Y)|+|v(g(V))-v(Y)|\}
    -\frac12|v(g(U))-v(g(V))|,
\]
Let $A=U\wedge V$ and $B=U\vee V$. Since every $g_t$ is nondecreasing,
\[
    L_{g_t}(Y;U,V)
    =
    \{v(g_t(A))-v(Y)\}_+
    +
    \{v(Y)-v(g_t(B))\}_+.
\]
For almost every $t$,
\[
    \frac{d}{dt}L_{g_t}(Y;U,V)
    =
    w_K(g_t(A))\delta(A)\mathbf1\{Y<g_t(A)\}
    -
    w_K(g_t(B))\delta(B)\mathbf1\{Y>g_t(B)\}.
\]
The two indicator events are disjoint. Therefore, integrating in $t$, applying Cauchy--Schwarz, and using the densities $2(1-u)$ and $2u$ of $A$ and $B$ gives
\[
    \E(\Psi_{g,B}^2\mid X=x)
    \le
    2C_w^2\int_0^1 d(u)^2S_{\mathrm E}(u)\,du,
\]
where
\[
    S_{\mathrm E}(u)
    :=
    \int_0^1
    \left[
        (1-u)w_t(u)
        +
        u\{1-w_t(u)\}
    \right]dt.
\]
Since
\[
    (1-u)w_t(u)+u\{1-w_t(u)\}
    =
    2u(1-u)+(1-2u)\{w_t(u)-u\},
\]
we have \(S_{\mathrm E}(u) \le 2u(1-u)+H(u)\).
Combining \eqref{eq:proof-constrained-check-regret} and \eqref{eq:proof-constrained-curvature},
\begin{align*}
    d(u)^2S_{\mathrm E}(u)
    &\le
    2d(u)^2u(1-u)+d(u)^2H(u)\\
    &\le
    2d(u)\left(d(u)+\frac2\kappa\right)H(u)
    +d(u)^2H(u)\\
    &=
    \left(\frac4\kappa+3d(u)\right)d(u)H(u)\\
    &=
    \left(\frac4\kappa+3d(u)\right)e_{x,g}^{B}(u)\\
    &\le
    C_M e_{x,g}^{B}(u),
\end{align*}
because $d(u)\le2B_{M,J}$ and $C_M=4/\kappa+6B_{M,J}$. Hence
\[
    \E(\Psi_{g,B}^2\mid X=x)
    \le
    2C_w^2C_M\int_0^1e_{x,g}^{B}(u)\,du.
\]
By the CDF--check identity \eqref{eq:energy-check-identity},
\[
    \mathcal C(g)-\mathcal C(Q_{0,M}^{B})
    =
    2\E_X\int_0^1e_{X,g}^{B}(u)\,du.
\]
Averaging over $X$ therefore gives
\begin{equation}
    \E\Psi_{g,B}^2
    \le
    C_w^2C_M
    \{\mathcal C(g)-\mathcal C(Q_{0,M}^{B})\}.
    \label{eq:proof-energy-clipped-localization}
\end{equation}
Thus the diagonal score is localized by the CDF error relative to the clipped reference, without an additive remainder. The identity is valid for almost every path parameter because $v$ is Lipschitz; where a path is constant its derivative is zero.

For the weighted-check component, let
\(
    R_{g,B}(Y;u)
    :=
    \rho_u\{Y-g(u)\}
    -
    \rho_u\{Y-b(u)\}.
\)
Integrating along $g_t(u)$ gives
\[
    R_{g,B}(Y;u)
    =
    \delta(u)
    \int_0^1
    \{\mathbf1(Y<g_t(u))-u\}\,dt.
\]
By Cauchy--Schwarz,
\[
    \E\{R_{g,B}(Y;u)^2\mid X=x\}
    \le
    d(u)^2S_{\mathrm Q}(u),
\]
where
\[
    S_{\mathrm Q}(u)
    :=
    \int_0^1
    \E[
        \{\mathbf1(Y<g_t(u))-u\}^2
        \mid X=x
    ]dt.
\]
Under Assumption~\ref{ass:tail}, the conditional distribution is continuous, so
\[
    \E[
        \{\mathbf1(Y<g_t(u))-u\}^2
        \mid X=x
    ]
    =
    w_t(u)\{1-2u\}+u^2.
\]
Writing $w_t(u)=u+\{w_t(u)-u\}$ yields
\[
    w_t(u)\{1-2u\}+u^2
    =
    u(1-u)
    +(1-2u)\{w_t(u)-u\}
    \le
    u(1-u)+|w_t(u)-u|.
\]
Consequently,
\(
    S_{\mathrm Q}(u)
    \le
    u(1-u)+H(u).
\)
Using \eqref{eq:proof-constrained-check-regret} and \eqref{eq:proof-constrained-curvature},
\begin{align*}
    d(u)^2S_{\mathrm Q}(u)
    &\le
    d(u)^2u(1-u)+d(u)^2H(u)\\
    &\le
    d(u)\left(d(u)+\frac2\kappa\right)H(u)
    +d(u)^2H(u)\\
    &=
    \left(\frac2\kappa+2d(u)\right)e_{x,g}^{B}(u)\\
    &\le
    K_{Q,M}e_{x,g}^{B}(u),
\end{align*}
where $K_{Q,M}=2/\kappa+4B_{M,J}$. This proves \eqref{eq:check-second-moment-localization}. Integrating over $X$ and $T\sim\Pi$ gives
\begin{equation}
    \E R_{g,B}(Y;T)^2
    \le
    K_{Q,M}
    \{\cR_{\mathrm Q}^{\Pi}(g)-\cR_{\mathrm Q}^{\Pi}(Q_{0,M}^{B})\}.
    \label{eq:proof-check-integrated-localization}
\end{equation}

The clipped-reference check regrets are nonnegative. The triangle inequality around $b$, followed by the squared inequality $(a+b)^2\le2a^2+2b^2$, therefore gives
\[
\begin{aligned}
\E\{h_w(g)-h_w(h)\}^2&\le2C_w^2C_M\{\mathcal C(g)+\mathcal C(h)\},\\
\E\{h_Q(g)-h_Q(h)\}^2&\le2K_{Q,M}\{e_\Pi(g)+e_\Pi(h)\}.
\end{aligned}
\]
The latter also uses Jensen's inequality for the average of the two check losses. No density height bound on $\Pi$ is needed.

It remains to control the residual score; population risk comparison alone would not supply this step. Define the conditional levelwise regret $e_x(u;a):=\E[\rho_u(Y-a)-\rho_u\{Y-Q_0(x,u)\}\mid X=x]$. For any $a\in J$, the global $\overline p$-Lipschitz property of $F_0$ implies
\(
|F_0(a\mid x)-u|^2\le2\overline p\,e_x(u;a).
\)
Indeed, if $d=|F_0(a\mid x)-u|$, the area under $|F_0(s\mid x)-u|$ between $Q_0(x,u)$ and $a$ contains a triangle of height $d$ and base $d/\overline p$. This also applies when $a$ is outside the true support. Consequently $\E_{X,U}|F_0(g(X,U)\mid X)-U|^2\le\overline p\mathcal C(g)$. With $d_U=|F_0(g(X,U)\mid X)-F_0(h(X,U)\mid X)|$, \eqref{eq:kernel-residual-increments} gives
\[
|h_{K_R}(g)-h_{K_R}(h)|\le2L_R(d_U+d_V),\qquad \E d_U^2\le2\overline p\{\mathcal C(g)+\mathcal C(h)\}.
\]
Hence
\[
\E\{h_{K_R}(g)-h_{K_R}(h)\}^2\le32L_R^2\overline p\{\mathcal C(g)+\mathcal C(h)\}.
\]
Adding the diagonal and residual components with $(a+b)^2\le2a^2+2b^2$, and then using \eqref{eq:kernel-cdf-bounds}, proves \eqref{eq:kernel-second-moment}. This proves the random second-moment bound directly from the decomposition, including its residual term.

The ordered-pair representation gives $|h_w(g)-h_w(h)|\le2C_w\|g-h\|_\infty$. Equation~\eqref{eq:kernel-residual-increments}, applied to the four changing coordinates in the residual score, gives $|h_{K_R}(g)-h_{K_R}(h)|\le4L_R\overline p\|g-h\|_\infty$. The additive part $q(a)+q(b)$ cancels. This proves the Lipschitz bound, and $\|g-h\|_\infty\le2B_{M,J}$ proves the envelope bound. The check loss is $1$-Lipschitz in its fitted value, so its stated envelope and Lipschitz bounds follow as well.
\end{proof}

\begin{remark}
    \label{app_rk:why_mono}
The monotonicity restriction matters for
\eqref{eq:kernel-second-moment}. To see this, omit covariates,
let $Y,U,V$ be independent $\Unif(0,1)$ variables, and take
$g(u)=u$ and $h(u)=1-u$. Both generators have the true law,
so $D_{K_{\mathrm E}}(g)=D_{K_{\mathrm E}}(h)=0$.
On the event $0<Y<U<V<1/2$, however,
$h_{K_{\mathrm E}}(g)-h_{K_{\mathrm E}}(h)=U+V-1<0$.
This event has positive probability, so the second moment
of the score difference is positive. Thus this sampled-score
bound cannot hold over arbitrary representations of the
same law.
\end{remark}

\subsection{Localization of the general MMD--weighted-check score}

For a generic row let $U_1,\ldots,U_m$ be the bank of auxiliary draws, $T_j=F_\Pi^{-1}(U_j)$, and define
\[
\begin{aligned}
\ell_{K,m}(g)&=\frac{1}{m(m-1)}\sum_{j\ne k}K\{g(X,U_j),g(X,U_k)\}-\frac2m\sum_{j=1}^mK\{Y,g(X,U_j)\},\\
\ell_{Q,m}^{\Pi}(g)&=\frac1m\sum_{j=1}^m\rho_{T_j}\{Y-g(X,T_j)\}.
\end{aligned}
\]
The combined row loss is $\ell_{\lambda,\Pi,K,m}(g)=\ell_{K,m}(g)+\lambda\ell_{Q,m}^{\Pi}(g)$. For candidates $g,h$, its difference $D_{\lambda,\Pi,K,m}(g,h):=\ell_{\lambda,\Pi,K,m}(g)-\ell_{\lambda,\Pi,K,m}(h)$ is unbiased for $\mathcal E_{\lambda,\Pi,K}(g)-\mathcal E_{\lambda,\Pi,K}(h)$.

\begin{lemma}[General combined-score localization]
\label{lemma:localized-combined-variance}
Suppose Assumptions~\ref{ass:tail} and~\ref{ass:kernel-score} hold, and fix $\lambda\ge0$. For maps $g,h$ satisfying the conditions of Lemma~\ref{lem:energy-check-verification}, set
\[
A_{\lambda,K,M}=A_{K,M}+\lambda A_{Q,M},\qquad G_{\lambda,K,M}=G_{K,M}+\lambda G_{Q,M},\qquad L_{\lambda,K}=L_K+\lambda L_Q.
\]
Then the pair score $h_{\lambda,\Pi,K}(g):=h_K(g)+\lambda h_Q(g)$ satisfies the three score-difference conditions with constants $A_{\lambda,K,M},G_{\lambda,K,M},L_{\lambda,K}$ relative to $\mathcal E_{\lambda,\Pi,K}(g)$. In particular, for every $m\ge2$,
\begin{equation}
\E_{X,Y}\Var_{\rm aux}\{D_{\lambda,\Pi,K,m}(g,h)\mid X,Y\}\le\frac{2A_{\lambda,K,M}}m\{\mathcal E_{\lambda,\Pi,K}(g)+\mathcal E_{\lambda,\Pi,K}(h)\}.
\label{eq:row-variance-localization}
\end{equation}
The MMD and weighted-check components may share the same uniforms.
\end{lemma}

\begin{proof}
Let $D_\Sigma=D_K(g)+D_K(h)$ and $Q_\Sigma=e_\Pi(g)+e_\Pi(h)$. Minkowski's and Cauchy--Schwarz inequalities yield
\[
\|h_{\lambda,\Pi,K}(g)-h_{\lambda,\Pi,K}(h)\|_{L^2}\le\sqrt{A_{K,M}D_\Sigma}+\lambda\sqrt{A_{Q,M}Q_\Sigma}\le\sqrt{(A_{K,M}+\lambda A_{Q,M})(D_\Sigma+\lambda Q_\Sigma)}.
\]
The envelope and Lipschitz bounds follow by the triangle inequality. Pair averaging makes $D_{\lambda,\Pi,K,m}(g,h)$ an unbiased order-two U-statistic in the uniforms conditional on $(X,Y)$; the standard Hoeffding decomposition bounds its conditional variance by $2/m$ times the second moment of the pair-score difference. Taking expectations and applying the displayed inequality proves \eqref{eq:row-variance-localization}. Independence between the two components is not used. More explicitly, condition on $(X,Y)$ and write the centered pair difference as $\psi_1(U)+\psi_1(V)+\psi_2(U,V)$, with the usual degenerate second component. Its variance is $2\E_{\rm aux}\psi_1^2+\E_{\rm aux}\psi_2^2$, whereas the row average has variance $4\E_{\rm aux}\psi_1^2/m+2\E_{\rm aux}\psi_2^2/\{m(m-1)\}$. This proves the factor $2/m$ for every $m\ge2$. Jensen's inequality also bounds the variance of the conditional mean by $A_{\lambda,K,M}\{\mathcal E(g)+\mathcal E(h)\}$. The law of total variance consequently gives
\begin{equation}
\Var\{D_{\lambda,\Pi,K,m}(g,h)\}\le\left(1+\frac2m\right)A_{\lambda,K,M}\{\mathcal E_{\lambda,\Pi,K}(g)+\mathcal E_{\lambda,\Pi,K}(h)\}.
\label{eq:total-row-variance}
\end{equation}
The term $1$ controls variation between observed rows, and $2/m$ controls the conditional auxiliary variation. This valid decomposition need not be sharp in its dependence on $m$; it is uniform for every fixed $m\ge2$.
\end{proof}

\subsection{Energy and response transformations}\label{supp:energy-kernels}

For $K_{\rm E}(a,b)=\tfrac12\{|a|+|b|-|a-b|\}$, the mixed derivative is $\delta(s-t)$. Thus $w_K=1$, $\Gamma_K=0$, and $\alpha_K=\beta_K=1$ satisfy Assumption~\ref{ass:kernel-score}, and $D_{K_{\rm E}}(g)=\mathcal C(g)$. The direct diagonal calculation above permits the sharper constant $A_{K_{\rm E},M}=2C_M$, with $G_{K_{\rm E},M}=4B_{M,J}$ and $L_{K_{\rm E}}=2$.

Let $v:\mathbb R\to\mathbb R$ be increasing and continuously differentiable with $0<c_v\le v'\le C_v<\infty$, and set $K_v(a,b)=\tfrac12\{|v(a)|+|v(b)|-|v(a)-v(b)|\}$. This is a continuous positive-definite kernel, as follows by composition with the energy kernel. Its mixed derivative is $v'(s)\delta(s-t)$, so $w_K=v'$, $\Gamma_K=0$, and coercivity holds with $\alpha_K=c_v$. Lemma~\ref{lem:kernel-cdf-form} gives
\begin{equation}
c_v\mathcal C(g)\le D_{K_v}(g)=\E_X\int_{\mathbb R}H_{X,g}(s)^2v'(s)\,ds\le C_v\mathcal C(g).
\label{eq:transformed-energy-comparison}
\end{equation}
Thus both the oracle approximation and the sampled-score bounds follow from the general lemmas without reapplying an energy theorem on a transformed scale. Unbounded conditional supports are permitted.

\subsection{Laplace kernels under compact support}\label{supp:laplace-kernels}

Use the output-projected class on $I=[a,b]$ from Section~\ref{subsec:shared-surface-theory}.
For this example, assume $P_0(I\mid x)=1$ and
$p_0(y\mid x)\ge\underline p_I>0$ uniformly over $x\in\cX$
and $y\in(a,b)$, with fixed $\underline p_I$.
Put $L_I=b-a>0$.
For fixed $t>0$, the continuous positive-definite Laplace kernel $K_t^{\rm L}(z,z')=e^{-t|z-z'|}$ has
\[
\partial_s\partial_rK_t^{\rm L}(s,r)=2t\delta(s-r)-t^2e^{-t|s-r|}.
\]
Thus $w_K=2t$ and $\Gamma_K(s,r)=-t^2e^{-t|s-r|}$, with $\int_I|\Gamma_K(s,r)|dr\le2t\le(2t/\underline p_I)p_0(s\mid x)$. To check coercivity, the exact row integral is $t\{2-e^{-t(s-a)}-e^{-t(b-s)}\}\le2t\{1-e^{-tL_I/2}\}$. The symmetric integral bound used in Lemma~\ref{lem:kernel-cdf-form} therefore implies
\begin{equation}
c_{t,I}\mathcal C(g)\le D_{K_t^{\rm L}}(g)\le2t\mathcal C(g),\qquad c_{t,I}:=2te^{-tL_I/2}>0.
\label{eq:laplace-energy-comparison}
\end{equation}
Here the upper bound uses positive definiteness of $e^{-t|s-r|}$, so its quadratic form is nonnegative and the residual term is nonpositive. These computations verify every clause of Assumption~\ref{ass:kernel-score} with constants independent of the sieve dimensions.

For this compact case, the localization constants can in fact be bounded independently of $M$. The density floor and \eqref{eq:energy-check-identity} give $\underline p_I\E_{X,U}|g(X,U)-Q_0(X,U)|^2\le\mathcal C(g)$. Since $K_t^{\rm L}$ is coordinatewise $t$-Lipschitz, changing the arguments of the pair score gives
\[
\E\{h_{K_t^{\rm L}}(g)-h_{K_t^{\rm L}}(h)\}^2\le\frac{32t^2}{\underline p_Ic_{t,I}}\{D_{K_t^{\rm L}}(g)+D_{K_t^{\rm L}}(h)\}.
\]
One may take $L_{K_t^{\rm L}}=4t$ and $G_{K_t^{\rm L}}\le\min\{3,4tL_I\}$. This strengthens, but is not needed for, the stated $O(\log M)$ bounds. Output projection preserves the common-oracle bounds by
Lemma~\ref{lemma:interior-oracle-approximation}.
The density lower bound is used here to verify
\eqref{eq:kernel-density-residual} and obtain the sharper
localization bound, not to establish the approximation rate.

\subsection{Mixtures and the scope of the sufficient conditions}
\label{supp:kernel-mixtures}
Under the support and density lower-bound conditions in
Supplementary Section~\ref{supp:laplace-kernels},
the verification extends to
$K_\nu(z,z')=\int_0^\infty e^{-t|z-z'|}\nu(dt)$
for any fixed finite nonzero positive measure $\nu$ on
$(0,\infty)$ satisfying $\int_0^\infty t\,\nu(dt)<\infty$.
Its diagonal weight is $2\int t\nu(dt)$, its residual row bound is at most this same constant, and its coercivity constant is at least $\int2te^{-tL_I/2}\nu(dt)>0$. Continuity follows by dominated convergence, and the mixed-derivative identity follows by testing against compactly supported smooth functions and using the integrable row bounds.

A Gaussian kernel has a smooth mixed derivative and no positive diagonal Dirac component. It therefore does not satisfy Assumption~\ref{ass:kernel-score}. On a compact interval its continuous mixed-derivative kernel defines a compact operator on $L^2(I)$, which cannot be uniformly coercive on this infinite-dimensional space. Characteristicness alone does not give either the CDF coercivity or the sampled-score localization proved here. Gaussian MMD remains a valid distributional objective in the numerical experiments; the present sufficient conditions make no claim that comparable rates are impossible under other assumptions.

\section{Additional Numerical Results}
\label{supp:add_numerical}

\medskip \noindent \textbf{Experimental and theoretical combined-loss parameters.}
The reported ECB experiments retain the original mixing convention, $(1-\lambda_{\rm ECB})\cR_{\rm E}+2\lambda_{\rm ECB}\cR_{\rm Q}^{\Pi}$. For $\lambda_{\rm ECB}<1$, divide by $1-\lambda_{\rm ECB}$ and take the energy kernel in \eqref{eq:combined-loss-pop}. Up to an additive term independent of the generator, the resulting objective is the theoretical additive objective with
\[
\lambda_{\rm theory}=\frac{2\lambda_{\rm ECB}}{1-\lambda_{\rm ECB}}.
\]
All ECB coefficients and numerical results below use the original experimental convention. The endpoint $\lambda_{\rm ECB}=1$ is check-only training, discussed separately in Section~\ref{supp:check-endpoint}. Symmetric Beta weights with shape parameter below one have unbounded endpoint densities and do not satisfy Assumption~\ref{ass:bounded-weighting}; the corresponding experiments explore weights beyond the sufficient conditions of the combined-rate theorem. Similarly, the simulation designs need not all satisfy the uniform regularity conditions: Student-$t$ tails and the vanishing noise scale at the boundary in the Wave design provide examples outside the scalar assumptions. These observations do not change the experimental objectives or reported results.

\subsection{Implementation Details and Hyperparameter Tuning}
\label{supp:implementation-tuning}

\medskip \noindent \textbf{Learnable gap indexing and stochastic optimization.}\label{sec:3.4}

The numerical implementation retains the shared covariate representation and monotone coefficient reconstruction of Section~\ref{subsec:architecture}, with learnable gap indices and location-specific linear readouts. Let $H_\theta$ denote the shared nonlinear feature network in the increment branch. For a learnable scalar encoding $e_{M,k}\in(0,1)$, define
\begin{equation}
    \begin{aligned}
    z_{\theta,\phi,M,k}(x)
    &=
    c_k^\top H_\theta\{s_\phi(x),e_{M,k}\}+b_k,\\
    h_{\theta,\phi,M,k}(x)
    &=
    \psi\{z_{\theta,\phi,M,k}(x)\},
    \qquad k=0,\ldots,M-1.
    \end{aligned}
    \label{eq:learnable-indexed-increment}
\end{equation}
The nonlinear representation remains shared across all gaps, while the learnable encodings and linear readouts $(c_k,b_k)$ provide additional location-specific flexibility. Thus increasing $M$ adds only scalar encodings and linear readouts rather than replicating the nonlinear network. In the numerical studies, $M$ is selected from a moderate candidate range by validation, so the additional parameter growth remains limited.

Substituting \eqref{eq:learnable-indexed-increment} into \eqref{eq:tail-rescaled-increment} and applying \eqref{eq:coefficient-reconstruction} defines the practical class $\cG_M^{\mathrm{idx}}$. Fixing $e_{M,k}=r_{M,k}$ and tying the linear readouts across gaps recovers the shared scalar surface used in $\cG_M^{\mathrm{surf}}$. The practical architecture therefore preserves the shared representation, tail rescaling, and monotone coefficient reconstruction while allowing additional finite-sample flexibility. Stochastic gradient updates use fresh auxiliary draws, as summarized in Algorithm~\ref{alg:training} in the main text.

\medskip \noindent \textbf{Practical BP architecture.}
The following details further specify the numerical implementation. The learned indices \(e_k\) affect only the neural evaluation locations. The Bernstein basis remains defined on the fixed quantile coordinate, and the tail rescaling factors continue to use the deterministic grid locations \(r_k=(k+1)/(M+1)\). Without TR, the coefficient gaps are proportional to
\[
\frac{1}{M+1}\texttt{softplus}\{z_k(x)\},
\]
whereas with TR they are proportional to
\[
\frac{1}{(M+1)4r_k(1-r_k)}\texttt{softplus}\{z_k(x)\}.
\]

The theoretical analysis uses a positive part output map because it allows the network output to approximate the nonnegative rescaled slope surface directly. In the numerical implementation, we instead use the smooth softplus output map to improve gradient-based optimization and avoid inactive coefficient gaps while preserving nonnegativity of all adjacent increments. Starting from the central anchor coefficient, the positive gaps are accumulated outward in both directions to construct the ordered coefficient sequence, so global monotonicity is preserved exactly.

The theoretical scalar classes use coefficient clipping for envelope control and, when $J=I$, final-output projection onto $I$. Neither operation is imposed in the numerical implementation, where responses are standardized before training and no clipping was needed for stable optimization in the reported experiments.

\begin{table}[t]
\centering
\footnotesize
\setlength{\tabcolsep}{4pt}
\renewcommand{\arraystretch}{1.05}
\caption{Main hyperparameter search spaces used in the simulation studies.}
\label{tab:hyperparameter-search}
\begin{tabular}{lll}
\toprule
Parameter & Model & Search space \\
\midrule
Activation & All & $\{\mathrm{ReLU},\mathrm{ReQU}\}$ \\
Learning rate & All & $[10^{-4},5\times10^{-3}]$, log scale \\
Weight decay & All & $[10^{-6},10^{-4}]$, log scale \\
Batch size & All & $\{32,64,128\}$ \\
\midrule
Bernstein degree $M$ & BP & $\{16,20,24,32,40\}$ \\
Stem width & BP & $\{64,128,256\}$ \\
Anchor width & BP & $\{64,128,256\}$ \\
Increment width & BP & $\{64,128,256,512\}$ \\
Stem, anchor, increment depth & BP & $\{1,2,3\}$ \\
\midrule
Hidden width & Vanilla, DQRP & $\{64,128,256,512\}$ \\
Depth & Vanilla, DQRP & $\{2,3,4\}$ \\
\midrule
Beta shape $\alpha$ & ECB & $\{0.5,0.8,1.0,1.2,1.6\}$ \\
Mixing coefficient $\lambda_{\mathrm{ECB}}$ & ECB & $\{0.05,0.15,0.4,0.6,0.9\}$ \\
\bottomrule
\end{tabular}
\end{table}

\medskip \noindent \textbf{Training and hyperparameter selection.}
Unless stated otherwise, neural models are trained with auxiliary MC sample size $m=2$, the smallest value for which the pairwise distributional objectives are well defined. At each minibatch, fresh i.i.d. $\mathrm{Unif}(0,1)$ auxiliary variables are generated independently across observations and auxiliary draws. A fixed auxiliary bank is used for validation to reduce MC variation in model selection and early stopping. For G-MMD training, we apply the Gaussian RBF kernel \( K_t^{\rm G}(a,b)=\exp\big\{-t(a-b)^2\big\}. \) For each training split, the bandwidth $t^{-1/2}$ is set to the median of the nonzero pairwise distances among the standardized training responses and is then held fixed throughout training and validation. Parameters are optimized using \texttt{Adam}. Validation performance is monitored throughout training, but early stopping is not permitted before 200 epochs.
The parameter state attaining the smallest validation criterion is retained.

The architecture and optimization hyperparameters, including network widths and depths, learning rate, weight decay, batch size, and the Bernstein degree \(M\), are selected by \texttt{Optuna} separately for each DGP, sample size, and training objective. To reduce sensitivity to a particular simulated dataset and limit overfitting of the hyperparameter search, each trial is evaluated on two independently generated datasets of the target sample size. For each dataset, we form a five-fold partition and evaluate the trial on three folds when $n=500$ and two folds when $n=2000$. The validation criteria are averaged over the selected folds from both datasets to obtain the trial objective. We use 400 \texttt{Optuna} trials for $n=500$ and 200 trials for $n=2000$. For objectives with a single validation criterion, we select the hyperparameter configuration attaining the smallest averaged validation loss. The main search spaces are summarized in Table~\ref{tab:hyperparameter-search}.

For ECB, to give the weighted check component appreciable influence while keeping the overall training-loss scale moderate, we use the empirical objective
\[
\widehat{\cR}_{\mathrm{ECB},m}(g)=(1-\lambda_{\mathrm{ECB}})\widehat{\cR}_{\mathrm E,m}(g)+2\lambda_{\mathrm{ECB}}\widehat{\cR}_{\mathrm Q,m}^{\Pi}(g),\qquad 0\le\lambda_{\mathrm{ECB}}<1.
\]
Here $\lambda_{\mathrm{ECB}}$ is the experimental mixing coefficient, distinct from the additive coefficient $\lambda$ used in the theoretical objective~\eqref{eq:combined-loss-pop}. The experiments tune $\lambda_{\mathrm{ECB}}\in\{0.05,0.15,0.4,0.6,0.9\}$ jointly with the symmetric Beta shape $\alpha$ and the other hyperparameters, as summarized in Table~\ref{tab:hyperparameter-search}. For the 1D Wave and Triangle models, the selected combinations were $(\lambda_{\mathrm{ECB}},\alpha)=(0.15,0.5)$ and $(0.15,0.8)$, respectively. Hyperparameters for ECB are selected using a Pareto-based rule that balances global validation energy loss and check losses over the interior and tail quantile regions. This selection rule is used only for hyperparameter tuning and is not part of the definition of ECB. Jointly tuning $\lambda_{\mathrm{ECB}}$ and $\alpha$ determines both the overall contribution of the weighted check component and the quantile regions receiving greater emphasis.

\medskip \noindent \textbf{Implementation of competing methods.}
For CMNN, we adapt the partially monotone neural architecture of \citet{runje2023constrained}, implemented using the \texttt{mononet} package. The covariates are first mapped through an unconstrained embedding network, whose output is combined with the latent variable and passed through monotone layers. This construction guarantees monotonicity in the latent input without imposing monotonicity constraints on the original covariates. The candidate widths for the embedding and monotone networks are $\{64,128,256\}$ and $\{64,128,256,512\}$, respectively, with depths in $\{1,2,3\}$. The embedding network uses ReQU or LeakyReLU activation, with the latter's negative slope in $[0.05,0.12]$, while the monotone network uses ELU or softplus activation. The common optimization ranges are learning rate $[10^{-4},5\times10^{-3}]$, weight decay $[10^{-6},10^{-4}]$, and batch size $\{32,64,128\}$.

For the California Housing application, LinCDE is implemented using the \texttt{LinCDE} R package, with tree depth 3, 100 response bins, 10 spline degrees of freedom, 4 regression degrees of freedom, and minimum terminal node size 20. Distribution Boosting (DB) is implemented using \texttt{conTree}, with tree size 10 and minimum node size 100. For both methods, the learning rate is selected from $[0.03,0.2]$ on a logarithmic scale, and the number of boosting iterations is selected from $\{50,100,150,200,250\}$ based on the validation 95\% interval score.

\subsection{Complete Simulation Results}
\label{supp:additional-simulation-results}

\label{supp:complete-quantile-grid}

The following tables summarize the MC results for all four DGPs and both sample size settings. Unless otherwise indicated in the table captions, summaries include all 100 repetitions. For Vanilla G-MMD in the 5D Wave model, the tables report 95 and 96 repetitions at $n=500$ and $n=2000$, respectively, after excluding runs with validation G-MMD greater than $0.8$. The numbers of excluded runs are reported separately to document optimization failures.

\medskip \noindent \textbf{Stability of Vanilla G-MMD in the five-dimensional Wave model.}
The Vanilla G-MMD hyperparameters are tuned once within each sample-size setting and the selected configuration is then reused across all 100 independent repetitions. With the validation criterion used for tuning, 5 of the 100 $n=500$ fits (repetitions 1, 14, 40, 48, and 97) and 4 of the 100 $n=2000$ fits (repetitions 27, 82, 90, and 94) have validation G-MMD above $0.8$. These runs are excluded from the summaries reported in Tables~\ref{tab:wave-hd-n500} and~\ref{tab:wave-hd-n2000}, and their counts are reported separately to document optimization failures.

The reported Vanilla G-MMD summaries use the remaining 95 and 96 runs at $n=500$ and $n=2000$, respectively. Their Global $L_1$ averages are $0.564$ and $0.359$, compared with $0.379$ and $0.237$ for BP+TR G-MMD computed over all 100 repetitions. Thus, BP+TR retains lower Global $L_1$ errors even after the failed Vanilla runs are excluded. For the Gaussian-MMD objective after removal of its data-only constant, an objective value near one is consistent with high generated--generated kernel similarity together with low data--generated similarity, as would occur in a badly misplaced collapsed fit. Because the saved output does not separately store these two kernel components, this interpretation is diagnostic rather than a direct decomposition of the failed objectives.

\begin{table}[!h]
\centering
\caption{Simulation results for the 1D Wave model under Gaussian noise with $n=500$.}
\label{tab:wave-normal-n500}
\setlength{\tabcolsep}{2.3pt}
\renewcommand{\arraystretch}{1.00}
\resizebox{\textwidth}{!}{%
\begin{tabular}{c|ccc|cc|cc}
\toprule
& \multicolumn{3}{c|}{Energy}
& \multicolumn{2}{c|}{Check}
& \multicolumn{2}{c}{G-MMD} \\
$\tau$/Metric
& Vanilla--Energy
& BP+TR--Energy
& BP+TR--ECB
& DQRP
& BP+TR--Check
& Vanilla--G-MMD
& BP+TR--G-MMD \\
\midrule
0.01 & 0.4508 (0.1209) & 0.2104 (0.0794) & \underline{\textbf{0.1871 (0.0572)}} & 0.4451 (0.1009) & \textbf{0.2224 (0.0772)} & 0.4656 (0.1343) & \textbf{0.2935 (0.1450)} \\
0.05 & 0.2010 (0.0724) & 0.1392 (0.0492) & \underline{\textbf{0.1363 (0.0432)}} & 0.1808 (0.0538) & \textbf{0.1372 (0.0450)} & 0.2225 (0.0686) & \textbf{0.2051 (0.0876)} \\
0.15 & 0.1303 (0.0466) & 0.1106 (0.0359) & \textbf{0.1039 (0.0326)} & 0.1121 (0.0355) & \underline{\textbf{0.0992 (0.0275)}} & 0.1463 (0.0436) & \textbf{0.1363 (0.0443)} \\
0.25 & 0.1088 (0.0383) & 0.1012 (0.0336) & \textbf{0.0910 (0.0327)} & 0.1006 (0.0306) & \underline{\textbf{0.0878 (0.0263)}} & 0.1212 (0.0359) & \textbf{0.1155 (0.0382)} \\
0.35 & 0.0997 (0.0333) & 0.0984 (0.0337) & \textbf{0.0857 (0.0327)} & 0.0950 (0.0277) & \underline{\textbf{0.0848 (0.0256)}} & 0.1140 (0.0347) & \textbf{0.1061 (0.0348)} \\
0.45 & 0.0972 (0.0304) & 0.1011 (0.0358) & \textbf{0.0863 (0.0326)} & 0.0919 (0.0276) & \underline{\textbf{0.0861 (0.0253)}} & 0.1146 (0.0351) & \textbf{0.1035 (0.0329)} \\
0.50 & 0.0969 (0.0297) & 0.1022 (0.0364) & \textbf{0.0866 (0.0326)} & 0.0913 (0.0283) & \underline{\textbf{0.0862 (0.0252)}} & 0.1158 (0.0360) & \textbf{0.1039 (0.0324)} \\
0.55 & 0.0973 (0.0294) & 0.1021 (0.0362) & \textbf{0.0862 (0.0323)} & 0.0917 (0.0289) & \underline{\textbf{0.0857 (0.0256)}} & 0.1171 (0.0374) & \textbf{0.1042 (0.0318)} \\
0.65 & 0.1005 (0.0298) & 0.1012 (0.0345) & \textbf{0.0862 (0.0331)} & 0.0949 (0.0304) & \underline{\textbf{0.0861 (0.0272)}} & 0.1201 (0.0416) & \textbf{0.1082 (0.0320)} \\
0.75 & 0.1098 (0.0319) & 0.1046 (0.0346) & \underline{\textbf{0.0905 (0.0353)}} & 0.1036 (0.0338) & \textbf{0.0911 (0.0298)} & 0.1277 (0.0479) & \textbf{0.1183 (0.0344)} \\
0.85 & 0.1273 (0.0390) & 0.1148 (0.0395) & \underline{\textbf{0.1015 (0.0382)}} & 0.1207 (0.0401) & \textbf{0.1033 (0.0337)} & 0.1481 (0.0547) & \textbf{0.1349 (0.0413)} \\
0.95 & 0.1800 (0.0639) & 0.1455 (0.0535) & \underline{\textbf{0.1360 (0.0579)}} & 0.1707 (0.0578) & \textbf{0.1428 (0.0479)} & 0.2048 (0.0735) & \textbf{0.2008 (0.1164)} \\
0.99 & 0.4230 (0.1119) & 0.2351 (0.0892) & \underline{\textbf{0.1866 (0.0849)}} & 0.3984 (0.1124) & \textbf{0.2126 (0.0827)} & 0.4172 (0.1281) & \textbf{0.2871 (0.2321)} \\
\midrule
Global $L_1$ & 0.1372 (0.0295) & 0.1167 (0.0292) & \underline{\textbf{0.1031 (0.0285)}} & 0.1282 (0.0227) & \textbf{0.1047 (0.0212)} & 0.1549 (0.0329) & \textbf{0.1368 (0.0331)} \\
Mid $L_1$ & 0.1055 (0.0277) & 0.1027 (0.0312) & \textbf{0.0895 (0.0295)} & 0.0988 (0.0254) & \underline{\textbf{0.0886 (0.0223)}} & 0.1224 (0.0336) & \textbf{0.1125 (0.0287)} \\
Tail $L_1$ & 0.2124 (0.0443) & 0.1498 (0.0309) & \underline{\textbf{0.1355 (0.0335)}} & 0.1980 (0.0290) & \textbf{0.1429 (0.0270)} & 0.2316 (0.0439) & \textbf{0.1943 (0.0638)} \\
Mean & 0.0919 (0.0287) & 0.0960 (0.0324) & \textbf{0.0787 (0.0299)} & 0.0856 (0.0269) & \underline{\textbf{0.0769 (0.0228)}} & \textbf{0.1057 (0.0350)} & \textbf{0.1057 (0.0344)} \\
Variance & 0.1107 (0.0374) & \underline{\textbf{0.0640 (0.0288)}} & 0.0842 (0.0313) & 0.1088 (0.0345) & \textbf{0.0868 (0.0309)} & \textbf{0.1150 (0.0394)} & 0.1252 (0.0846) \\
CRPS excess & 0.0117 (0.0059) & 0.0093 (0.0049) & \textbf{0.0073 (0.0046)} & 0.0096 (0.0036) & \underline{\textbf{0.0070 (0.0030)}} & 0.0154 (0.0073) & \textbf{0.0113 (0.0049)} \\
\bottomrule
\end{tabular}%
}
\end{table}

\begin{table}[!h]
\centering
\caption{Simulation results for the 1D Wave model under Gaussian noise with $n=2000$.}
\label{tab:wave-normal-n2000}
\setlength{\tabcolsep}{2.3pt}
\renewcommand{\arraystretch}{1.00}
\resizebox{\textwidth}{!}{%
\begin{tabular}{c|ccc|cc|cc}
\toprule
& \multicolumn{3}{c|}{Energy}
& \multicolumn{2}{c|}{Check}
& \multicolumn{2}{c}{G-MMD} \\
$\tau$/Metric
& Vanilla--Energy
& BP+TR--Energy
& BP+TR--ECB
& DQRP
& BP+TR--Check
& Vanilla--G-MMD
& BP+TR--G-MMD \\
\midrule
0.01 & 0.3231 (0.0946) & 0.1197 (0.0402) & \underline{\textbf{0.1119 (0.0362)}} & 0.2782 (0.0645) & \textbf{0.1153 (0.0385)} & 0.3405 (0.0855) & \textbf{0.1687 (0.0629)} \\
0.05 & 0.1063 (0.0405) & \underline{\textbf{0.0828 (0.0282)}} & 0.0844 (0.0276) & 0.0841 (0.0261) & \textbf{0.0834 (0.0286)} & 0.1207 (0.0385) & \textbf{0.1156 (0.0434)} \\
0.15 & 0.0688 (0.0211) & 0.0634 (0.0204) & \underline{\textbf{0.0614 (0.0174)}} & 0.0684 (0.0218) & \textbf{0.0644 (0.0190)} & \textbf{0.0806 (0.0262)} & 0.0873 (0.0250) \\
0.25 & \underline{\textbf{0.0567 (0.0164)}} & 0.0588 (0.0176) & \underline{\textbf{0.0567 (0.0160)}} & \textbf{0.0584 (0.0182)} & 0.0592 (0.0174) & \textbf{0.0647 (0.0198)} & 0.0772 (0.0209) \\
0.35 & 0.0550 (0.0160) & 0.0565 (0.0164) & \underline{\textbf{0.0543 (0.0155)}} & \textbf{0.0554 (0.0176)} & 0.0567 (0.0166) & \textbf{0.0654 (0.0185)} & 0.0739 (0.0202) \\
0.45 & 0.0556 (0.0170) & 0.0554 (0.0165) & \underline{\textbf{0.0545 (0.0154)}} & \textbf{0.0557 (0.0184)} & \textbf{0.0557 (0.0172)} & \textbf{0.0662 (0.0180)} & 0.0758 (0.0218) \\
0.55 & 0.0564 (0.0175) & 0.0559 (0.0171) & \underline{\textbf{0.0551 (0.0152)}} & 0.0574 (0.0190) & \textbf{0.0563 (0.0183)} & \textbf{0.0651 (0.0188)} & 0.0748 (0.0217) \\
0.65 & 0.0573 (0.0177) & 0.0586 (0.0185) & \underline{\textbf{0.0565 (0.0156)}} & 0.0593 (0.0184) & \textbf{0.0585 (0.0191)} & \textbf{0.0633 (0.0196)} & 0.0737 (0.0212) \\
0.75 & 0.0620 (0.0195) & 0.0634 (0.0207) & \underline{\textbf{0.0598 (0.0177)}} & 0.0651 (0.0195) & \textbf{0.0623 (0.0196)} & \textbf{0.0633 (0.0206)} & 0.0769 (0.0226) \\
0.85 & 0.0742 (0.0249) & 0.0707 (0.0237) & \underline{\textbf{0.0662 (0.0209)}} & 0.0778 (0.0266) & \textbf{0.0683 (0.0207)} & \textbf{0.0769 (0.0261)} & 0.0871 (0.0271) \\
0.95 & 0.1024 (0.0425) & 0.0897 (0.0323) & \textbf{0.0886 (0.0259)} & 0.1037 (0.0399) & \underline{\textbf{0.0874 (0.0255)}} & \textbf{0.1083 (0.0357)} & 0.1168 (0.0395) \\
0.99 & 0.3467 (0.0767) & 0.1291 (0.0518) & \underline{\textbf{0.1226 (0.0422)}} & 0.3539 (0.0734) & \textbf{0.1227 (0.0398)} & 0.3107 (0.0818) & \textbf{0.2009 (0.0775)} \\
\midrule
Global $L_1$ & 0.0815 (0.0157) & 0.0682 (0.0160) & \underline{\textbf{0.0662 (0.0125)}} & 0.0804 (0.0154) & \textbf{0.0678 (0.0146)} & \textbf{0.0886 (0.0171)} & 0.0903 (0.0199) \\
Mid $L_1$ & 0.0588 (0.0143) & 0.0592 (0.0158) & \underline{\textbf{0.0571 (0.0137)}} & 0.0603 (0.0159) & \textbf{0.0591 (0.0157)} & \textbf{0.0661 (0.0162)} & 0.0768 (0.0194) \\
Tail $L_1$ & 0.1351 (0.0257) & 0.0895 (0.0206) & \underline{\textbf{0.0879 (0.0141)}} & 0.1279 (0.0185) & \textbf{0.0883 (0.0165)} & 0.1419 (0.0241) & \textbf{0.1222 (0.0248)} \\
Mean & \underline{\textbf{0.0490 (0.0155)}} & 0.0540 (0.0162) & 0.0528 (0.0141) & \textbf{0.0535 (0.0187)} & 0.0544 (0.0161) & \textbf{0.0554 (0.0196)} & 0.0691 (0.0203) \\
Variance & 0.0700 (0.0259) & 0.0548 (0.0214) & \underline{\textbf{0.0476 (0.0162)}} & 0.0643 (0.0208) & \textbf{0.0481 (0.0187)} & 0.0688 (0.0218) & \textbf{0.0501 (0.0209)} \\
CRPS excess & 0.0037 (0.0017) & 0.0030 (0.0016) & \underline{\textbf{0.0028 (0.0011)}} & 0.0035 (0.0015) & \textbf{0.0029 (0.0012)} & \textbf{0.0049 (0.0020)} & 0.0055 (0.0021) \\
\bottomrule
\end{tabular}%
}
\end{table}

\begin{table}[!t]
\centering
\caption{Simulation results for the 1D Wave model under Student-$t_5$ noise with $n=500$.}
\label{tab:wave-t5-n500}
\setlength{\tabcolsep}{2.3pt}
\renewcommand{\arraystretch}{1.00}
\resizebox{\textwidth}{!}{%
\begin{tabular}{c|ccc|cc|cc}
\toprule
& \multicolumn{3}{c|}{Energy}
& \multicolumn{2}{c|}{Check}
& \multicolumn{2}{c}{G-MMD} \\
$\tau$/Metric
& Vanilla--Energy
& BP+TR--Energy
& BP+TR--ECB
& DQRP
& BP+TR--Check
& Vanilla--G-MMD
& BP+TR--G-MMD \\
\midrule
0.01 & 0.7172 (0.1328) & 0.3019 (0.1079) & \underline{\textbf{0.2704 (0.0901)}} & 0.6477 (0.1093) & \textbf{0.3237 (0.1077)} & 0.7226 (0.1643) & \textbf{0.3833 (0.1197)} \\
0.05 & 0.2195 (0.0779) & \textbf{0.1532 (0.0617)} & 0.1538 (0.0511) & 0.2016 (0.0562) & \underline{\textbf{0.1391 (0.0487)}} & 0.2569 (0.0927) & \textbf{0.1646 (0.0615)} \\
0.15 & 0.1275 (0.0422) & 0.1094 (0.0363) & \textbf{0.1030 (0.0321)} & 0.1198 (0.0342) & \underline{\textbf{0.0939 (0.0276)}} & 0.1482 (0.0592) & \textbf{0.1123 (0.0349)} \\
0.25 & 0.1052 (0.0353) & 0.0966 (0.0297) & \textbf{0.0883 (0.0293)} & 0.0983 (0.0299) & \underline{\textbf{0.0797 (0.0236)}} & 0.1184 (0.0420) & \textbf{0.0953 (0.0288)} \\
0.35 & 0.0936 (0.0311) & 0.0904 (0.0263) & \textbf{0.0822 (0.0263)} & 0.0892 (0.0266) & \underline{\textbf{0.0753 (0.0217)}} & 0.1093 (0.0327) & \textbf{0.0875 (0.0259)} \\
0.45 & 0.0891 (0.0293) & 0.0893 (0.0251) & \textbf{0.0834 (0.0243)} & 0.0866 (0.0251) & \underline{\textbf{0.0766 (0.0214)}} & 0.1060 (0.0308) & \textbf{0.0863 (0.0251)} \\
0.50 & 0.0887 (0.0293) & 0.0898 (0.0254) & \textbf{0.0847 (0.0243)} & 0.0867 (0.0248) & \underline{\textbf{0.0773 (0.0213)}} & 0.1049 (0.0316) & \textbf{0.0869 (0.0251)} \\
0.55 & 0.0900 (0.0293) & 0.0904 (0.0258) & \textbf{0.0853 (0.0247)} & 0.0880 (0.0252) & \underline{\textbf{0.0771 (0.0211)}} & 0.1046 (0.0334) & \textbf{0.0873 (0.0252)} \\
0.65 & 0.0970 (0.0318) & 0.0928 (0.0269) & \textbf{0.0873 (0.0255)} & 0.0951 (0.0290) & \underline{\textbf{0.0780 (0.0220)}} & 0.1076 (0.0406) & \textbf{0.0896 (0.0254)} \\
0.75 & 0.1113 (0.0386) & 0.0993 (0.0296) & \textbf{0.0923 (0.0270)} & 0.1113 (0.0382) & \underline{\textbf{0.0835 (0.0248)}} & 0.1215 (0.0538) & \textbf{0.0959 (0.0276)} \\
0.85 & 0.1315 (0.0455) & 0.1133 (0.0367) & \textbf{0.1035 (0.0312)} & 0.1345 (0.0482) & \underline{\textbf{0.0959 (0.0296)}} & 0.1524 (0.0735) & \textbf{0.1082 (0.0322)} \\
0.95 & 0.2022 (0.0677) & 0.1624 (0.0658) & \textbf{0.1446 (0.0543)} & 0.2080 (0.0589) & \underline{\textbf{0.1363 (0.0548)}} & 0.2256 (0.0986) & \textbf{0.1439 (0.0476)} \\
0.99 & 0.6783 (0.1171) & 0.3137 (0.1087) & \underline{\textbf{0.2474 (0.0924)}} & 0.6745 (0.1140) & \textbf{0.2861 (0.0950)} & 0.6396 (0.1493) & \textbf{0.3503 (0.1190)} \\
\midrule
Global $L_1$ & 0.1525 (0.0271) & 0.1201 (0.0244) & \textbf{0.1106 (0.0211)} & 0.1477 (0.0216) & \underline{\textbf{0.1050 (0.0204)}} & 0.1687 (0.0395) & \textbf{0.1208 (0.0229)} \\
Mid $L_1$ & 0.1017 (0.0278) & 0.0953 (0.0241) & \textbf{0.0885 (0.0226)} & 0.0988 (0.0228) & \underline{\textbf{0.0803 (0.0191)}} & 0.1159 (0.0344) & \textbf{0.0928 (0.0232)} \\
Tail $L_1$ & 0.2728 (0.0387) & 0.1788 (0.0337) & \underline{\textbf{0.1630 (0.0250)}} & 0.2635 (0.0308) & \textbf{0.1633 (0.0317)} & 0.2936 (0.0606) & \textbf{0.1871 (0.0308)} \\
Mean & 0.0890 (0.0297) & 0.0883 (0.0278) & \textbf{0.0821 (0.0239)} & 0.0869 (0.0256) & \underline{\textbf{0.0709 (0.0206)}} & 0.1027 (0.0480) & \textbf{0.0864 (0.0252)} \\
Variance & 0.1677 (0.0464) & 0.1031 (0.0406) & \underline{\textbf{0.0866 (0.0302)}} & 0.1624 (0.0409) & \textbf{0.1068 (0.0395)} & 0.1682 (0.0477) & \textbf{0.1088 (0.0396)} \\
CRPS excess & 0.0123 (0.0051) & 0.0091 (0.0040) & \textbf{0.0080 (0.0033)} & 0.0109 (0.0038) & \underline{\textbf{0.0066 (0.0026)}} & 0.0162 (0.0079) & \textbf{0.0088 (0.0033)} \\
\bottomrule
\end{tabular}%
}
\end{table}

\begin{table}[!t]
\centering
\caption{Simulation results for the 1D Wave model under Student-$t_5$ noise with $n=2000$.}
\label{tab:wave-t5-n2000}
\setlength{\tabcolsep}{2.3pt}
\renewcommand{\arraystretch}{1.00}
\resizebox{\textwidth}{!}{%
\begin{tabular}{c|ccc|cc|cc}
\toprule
& \multicolumn{3}{c|}{Energy}
& \multicolumn{2}{c|}{Check}
& \multicolumn{2}{c}{G-MMD} \\
$\tau$/Metric
& Vanilla--Energy
& BP+TR--Energy
& BP+TR--ECB
& DQRP
& BP+TR--Check
& Vanilla--G-MMD
& BP+TR--G-MMD \\
\midrule
0.01 & 0.5557 (0.1108) & 0.2813 (0.0793) & \underline{\textbf{0.1734 (0.0561)}} & 0.4586 (0.0790) & \textbf{0.1927 (0.0683)} & 0.6063 (0.1014) & \textbf{0.2455 (0.0778)} \\
0.05 & 0.1270 (0.0418) & \underline{\textbf{0.0836 (0.0307)}} & 0.0894 (0.0337) & 0.0954 (0.0264) & \textbf{0.0919 (0.0256)} & 0.1488 (0.0418) & \textbf{0.0980 (0.0326)} \\
0.15 & 0.0763 (0.0252) & 0.0570 (0.0173) & \underline{\textbf{0.0556 (0.0140)}} & 0.0677 (0.0222) & \textbf{0.0600 (0.0173)} & 0.0834 (0.0254) & \textbf{0.0674 (0.0174)} \\
0.25 & 0.0588 (0.0170) & 0.0504 (0.0143) & \underline{\textbf{0.0479 (0.0126)}} & 0.0537 (0.0150) & \textbf{0.0514 (0.0152)} & 0.0726 (0.0164) & \textbf{0.0558 (0.0146)} \\
0.35 & 0.0527 (0.0136) & 0.0466 (0.0135) & \underline{\textbf{0.0446 (0.0117)}} & 0.0493 (0.0133) & \textbf{0.0469 (0.0140)} & 0.0679 (0.0146) & \textbf{0.0506 (0.0142)} \\
0.45 & 0.0507 (0.0134) & 0.0460 (0.0129) & \underline{\textbf{0.0430 (0.0113)}} & 0.0483 (0.0133) & \textbf{0.0453 (0.0147)} & 0.0621 (0.0135) & \textbf{0.0569 (0.0152)} \\
0.50 & 0.0506 (0.0135) & 0.0460 (0.0127) & \underline{\textbf{0.0427 (0.0112)}} & 0.0488 (0.0133) & \textbf{0.0446 (0.0144)} & 0.0605 (0.0129) & \textbf{0.0579 (0.0146)} \\
0.55 & 0.0510 (0.0136) & 0.0459 (0.0127) & \underline{\textbf{0.0425 (0.0110)}} & 0.0495 (0.0133) & \textbf{0.0435 (0.0131)} & 0.0598 (0.0123) & \textbf{0.0558 (0.0135)} \\
0.65 & 0.0542 (0.0143) & 0.0459 (0.0127) & \underline{\textbf{0.0439 (0.0109)}} & 0.0505 (0.0134) & \textbf{0.0450 (0.0118)} & 0.0610 (0.0127) & \textbf{0.0515 (0.0135)} \\
0.75 & 0.0651 (0.0193) & 0.0483 (0.0137) & \underline{\textbf{0.0467 (0.0119)}} & 0.0560 (0.0170) & \textbf{0.0492 (0.0130)} & 0.0656 (0.0144) & \textbf{0.0550 (0.0154)} \\
0.85 & 0.0833 (0.0276) & 0.0561 (0.0150) & \underline{\textbf{0.0546 (0.0144)}} & 0.0758 (0.0264) & \textbf{0.0588 (0.0163)} & 0.0917 (0.0238) & \textbf{0.0619 (0.0187)} \\
0.95 & 0.1320 (0.0517) & \underline{\textbf{0.0884 (0.0318)}} & 0.0913 (0.0348) & 0.1061 (0.0392) & \textbf{0.0926 (0.0310)} & 0.1361 (0.0378) & \textbf{0.0982 (0.0342)} \\
0.99 & 0.5998 (0.0975) & 0.2549 (0.0823) & \underline{\textbf{0.1609 (0.0509)}} & 0.5589 (0.0805) & \textbf{0.1718 (0.0704)} & 0.5562 (0.0833) & \textbf{0.2945 (0.0993)} \\
\midrule
Global $L_1$ & 0.1000 (0.0131) & 0.0692 (0.0112) & \underline{\textbf{0.0633 (0.0097)}} & 0.0889 (0.0123) & \textbf{0.0667 (0.0117)} & 0.1096 (0.0128) & \textbf{0.0767 (0.0122)} \\
Mid $L_1$ & 0.0585 (0.0116) & 0.0483 (0.0115) & \underline{\textbf{0.0460 (0.0095)}} & 0.0536 (0.0121) & \textbf{0.0484 (0.0116)} & 0.0673 (0.0105) & \textbf{0.0556 (0.0120)} \\
Tail $L_1$ & 0.1984 (0.0241) & 0.1188 (0.0153) & \underline{\textbf{0.1044 (0.0164)}} & 0.1724 (0.0172) & \textbf{0.1099 (0.0175)} & 0.2097 (0.0229) & \textbf{0.1266 (0.0175)} \\
Mean & 0.0509 (0.0139) & 0.0449 (0.0128) & \underline{\textbf{0.0415 (0.0100)}} & 0.0486 (0.0142) & \textbf{0.0440 (0.0117)} & 0.0548 (0.0162) & \textbf{0.0478 (0.0144)} \\
Variance & 0.1333 (0.0331) & 0.0746 (0.0246) & \underline{\textbf{0.0645 (0.0212)}} & 0.1157 (0.0285) & \textbf{0.0675 (0.0232)} & 0.1346 (0.0253) & \textbf{0.0808 (0.0256)} \\
CRPS excess & 0.0045 (0.0015) & 0.0026 (0.0009) & \underline{\textbf{0.0023 (0.0008)}} & 0.0034 (0.0012) & \textbf{0.0025 (0.0011)} & 0.0060 (0.0016) & \textbf{0.0036 (0.0011)} \\
\bottomrule
\end{tabular}%
}
\end{table}

\begin{table}[!t]
\centering
\caption{Simulation results for the 1D Triangle model with $n=500$ and $m=2$ under normal noise. Entries are MC means (standard deviations). Bold indicates the smallest mean within each loss family, and underlining indicates the smallest mean across all methods.}
\label{tab:triangle-n500}
\setlength{\tabcolsep}{2.3pt}
\renewcommand{\arraystretch}{1.00}
\resizebox{\textwidth}{!}{%
\begin{tabular}{c|ccc|cc|cc}
\toprule
& \multicolumn{3}{c|}{Energy}
& \multicolumn{2}{c|}{Check}
& \multicolumn{2}{c}{G-MMD} \\
$\tau$/Metric
& Vanilla--Energy
& BP+TR--Energy
& BP+TR--ECB
& DQRP
& BP+TR--Check
& Vanilla--G-MMD
& BP+TR--G-MMD \\
\midrule
0.01 & 0.9429 (0.1770) & 0.4192 (0.1931) & \underline{\textbf{0.3771 (0.1669)}} & 0.6388 (0.2302) & \textbf{0.3779 (0.1707)} & 0.8531 (0.2782) & \textbf{0.4555 (0.2271)} \\
0.05 & 0.3455 (0.1408) & 0.2525 (0.1129) & \textbf{0.2450 (0.1008)} & 0.3243 (0.1492) & \underline{\textbf{0.2323 (0.0978)}} & 0.3611 (0.1986) & \textbf{0.2868 (0.1427)} \\
0.15 & 0.1938 (0.0820) & 0.1933 (0.0833) & \textbf{0.1863 (0.0812)} & 0.2126 (0.0891) & \underline{\textbf{0.1810 (0.0698)}} & 0.2400 (0.1280) & \textbf{0.2055 (0.1015)} \\
0.25 & 0.1837 (0.0801) & 0.1757 (0.0733) & \textbf{0.1710 (0.0684)} & 0.1752 (0.0676) & \underline{\textbf{0.1652 (0.0632)}} & 0.2122 (0.1062) & \textbf{0.1798 (0.0856)} \\
0.35 & 0.1710 (0.0747) & 0.1633 (0.0642) & \textbf{0.1607 (0.0585)} & 0.1616 (0.0575) & \underline{\textbf{0.1569 (0.0592)}} & 0.1992 (0.0921) & \textbf{0.1631 (0.0762)} \\
0.45 & 0.1605 (0.0694) & 0.1539 (0.0549) & \textbf{0.1532 (0.0527)} & \underline{\textbf{0.1495 (0.0535)}} & 0.1576 (0.0559) & 0.1936 (0.0860) & \textbf{0.1531 (0.0677)} \\
0.50 & 0.1605 (0.0677) & \textbf{0.1512 (0.0512)} & 0.1515 (0.0517) & \underline{\textbf{0.1448 (0.0523)}} & 0.1592 (0.0552) & 0.1922 (0.0869) & \textbf{0.1504 (0.0661)} \\
0.55 & 0.1641 (0.0676) & \textbf{0.1498 (0.0487)} & 0.1509 (0.0525) & \underline{\textbf{0.1423 (0.0513)}} & 0.1593 (0.0553) & 0.1929 (0.0903) & \textbf{0.1507 (0.0655)} \\
0.65 & 0.1792 (0.0723) & \textbf{0.1526 (0.0499)} & 0.1547 (0.0570) & \underline{\textbf{0.1463 (0.0511)}} & 0.1592 (0.0575) & 0.2014 (0.1040) & \textbf{0.1605 (0.0677)} \\
0.75 & 0.1932 (0.0805) & \underline{\textbf{0.1631 (0.0575)}} & 0.1644 (0.0666) & 0.1683 (0.0579) & \textbf{0.1658 (0.0623)} & 0.2268 (0.1236) & \textbf{0.1772 (0.0792)} \\
0.85 & 0.1951 (0.0806) & 0.1857 (0.0700) & \textbf{0.1846 (0.0806)} & 0.2232 (0.0849) & \underline{\textbf{0.1790 (0.0693)}} & 0.2771 (0.1493) & \textbf{0.2011 (0.0968)} \\
0.95 & 0.3196 (0.1421) & \textbf{0.2360 (0.1030)} & 0.2366 (0.1103) & 0.3167 (0.1180) & \underline{\textbf{0.2078 (0.0849)}} & 0.3763 (0.1781) & \textbf{0.2651 (0.1338)} \\
0.99 & 0.9194 (0.1819) & 0.3627 (0.1626) & \textbf{0.3439 (0.1644)} & 0.5682 (0.2394) & \underline{\textbf{0.3192 (0.1262)}} & 0.7659 (0.2997) & \textbf{0.4275 (0.2047)} \\
\midrule
Global $L_1$ & 0.2382 (0.0549) & 0.1916 (0.0540) & \textbf{0.1881 (0.0549)} & 0.2169 (0.0510) & \underline{\textbf{0.1846 (0.0485)}} & 0.2697 (0.0945) & \textbf{0.2031 (0.0694)} \\
Mid $L_1$ & 0.1780 (0.0614) & 0.1634 (0.0511) & \underline{\textbf{0.1624 (0.0512)}} & 0.1645 (0.0441) & \textbf{0.1631 (0.0499)} & 0.2111 (0.0916) & \textbf{0.1691 (0.0642)} \\
Tail $L_1$ & 0.3809 (0.0666) & 0.2583 (0.0751) & \textbf{0.2492 (0.0749)} & 0.3411 (0.0836) & \underline{\textbf{0.2356 (0.0597)}} & 0.4087 (0.1210) & \textbf{0.2837 (0.1045)} \\
Mean & 0.1536 (0.0697) & 0.1517 (0.0495) & \textbf{0.1473 (0.0510)} & 0.1456 (0.0455) & \underline{\textbf{0.1434 (0.0540)}} & 0.2026 (0.1063) & \textbf{0.1517 (0.0697)} \\
Variance & 0.4389 (0.1607) & \textbf{0.3101 (0.1539)} & 0.3223 (0.1655) & 0.4072 (0.1666) & \underline{\textbf{0.2678 (0.1325)}} & 0.4452 (0.2264) & \textbf{0.3811 (0.2121)} \\
CRPS excess & 0.0159 (0.0079) & 0.0118 (0.0079) & \textbf{0.0116 (0.0073)} & 0.0137 (0.0071) & \underline{\textbf{0.0112 (0.0073)}} & 0.0221 (0.0174) & \textbf{0.0134 (0.0113)} \\
\bottomrule
\end{tabular}%
}
\end{table}

\begin{table}[!t]
\centering
\caption{Simulation results for the 1D Triangle model with $n=2000$.}
\label{tab:triangle-n2000}
\setlength{\tabcolsep}{2.3pt}
\renewcommand{\arraystretch}{1.00}
\resizebox{\textwidth}{!}{%
\begin{tabular}{c|ccc|cc|cc}
\toprule
& \multicolumn{3}{c|}{Energy}
& \multicolumn{2}{c|}{Check}
& \multicolumn{2}{c}{G-MMD} \\
$\tau$/Metric
& Vanilla--Energy
& BP+TR--Energy
& BP+TR--ECB
& DQRP
& BP+TR--Check
& Vanilla--G-MMD
& BP+TR--G-MMD \\
\midrule
0.01 & 0.4834 (0.1574) & \textbf{0.2277 (0.1005)} & 0.3511 (0.1016) & 0.4432 (0.1497) & \underline{\textbf{0.1965 (0.0950)}} & 0.6006 (0.8306) & \textbf{0.2728 (0.1157)} \\
0.05 & 0.1888 (0.0795) & 0.1567 (0.0680) & \textbf{0.1491 (0.0372)} & 0.1687 (0.0811) & \underline{\textbf{0.1220 (0.0497)}} & 0.3884 (0.6232) & \textbf{0.1776 (0.0817)} \\
0.15 & 0.1340 (0.0576) & 0.1110 (0.0424) & \textbf{0.1027 (0.0272)} & 0.1246 (0.0516) & \underline{\textbf{0.0959 (0.0341)}} & 0.2205 (0.2523) & \textbf{0.1302 (0.0604)} \\
0.25 & 0.1026 (0.0343) & 0.0997 (0.0353) & \underline{\textbf{0.0851 (0.0245)}} & 0.0963 (0.0362) & \textbf{0.0890 (0.0334)} & 0.1506 (0.0879) & \textbf{0.1141 (0.0519)} \\
0.35 & 0.0935 (0.0292) & 0.0933 (0.0323) & \underline{\textbf{0.0755 (0.0225)}} & 0.0873 (0.0309) & \textbf{0.0866 (0.0318)} & 0.1227 (0.0505) & \textbf{0.1067 (0.0484)} \\
0.45 & 0.0862 (0.0296) & 0.0897 (0.0336) & \underline{\textbf{0.0685 (0.0199)}} & \textbf{0.0800 (0.0278)} & 0.0901 (0.0311) & 0.1104 (0.0435) & \textbf{0.1034 (0.0467)} \\
0.50 & 0.0845 (0.0306) & 0.0895 (0.0356) & \underline{\textbf{0.0665 (0.0189)}} & \textbf{0.0785 (0.0283)} & 0.0920 (0.0314) & 0.1091 (0.0422) & \textbf{0.1026 (0.0459)} \\
0.55 & 0.0842 (0.0322) & 0.0905 (0.0375) & \underline{\textbf{0.0664 (0.0184)}} & \textbf{0.0792 (0.0300)} & 0.0914 (0.0322) & 0.1099 (0.0414) & \textbf{0.1027 (0.0451)} \\
0.65 & 0.0865 (0.0367) & 0.0949 (0.0404) & \underline{\textbf{0.0724 (0.0194)}} & \textbf{0.0833 (0.0354)} & 0.0886 (0.0342) & 0.1128 (0.0434) & \textbf{0.1074 (0.0443)} \\
0.75 & 0.0955 (0.0435) & 0.1027 (0.0429) & \underline{\textbf{0.0842 (0.0217)}} & 0.0916 (0.0423) & \textbf{0.0900 (0.0365)} & 0.1232 (0.0466) & \textbf{0.1140 (0.0447)} \\
0.85 & 0.1229 (0.0600) & 0.1167 (0.0471) & \textbf{0.1041 (0.0233)} & 0.1182 (0.0587) & \underline{\textbf{0.0960 (0.0395)}} & 0.1634 (0.0608) & \textbf{0.1242 (0.0489)} \\
0.95 & 0.1797 (0.0844) & 0.1582 (0.0776) & \textbf{0.1493 (0.0346)} & 0.1658 (0.0844) & \underline{\textbf{0.1204 (0.0468)}} & 0.2592 (0.1023) & \textbf{0.1694 (0.0680)} \\
0.99 & 0.4754 (0.1771) & \textbf{0.2545 (0.1173)} & 0.3476 (0.0963) & 0.4845 (0.1587) & \underline{\textbf{0.2003 (0.1025)}} & 0.5277 (0.1978) & \textbf{0.2901 (0.1183)} \\
\midrule
Global $L_1$ & 0.1339 (0.0285) & 0.1172 (0.0306) & \textbf{0.1075 (0.0135)} & 0.1262 (0.0334) & \underline{\textbf{0.1031 (0.0295)}} & 0.1884 (0.1166) & \textbf{0.1313 (0.0417)} \\
Mid $L_1$ & 0.0957 (0.0277) & 0.0975 (0.0304) & \underline{\textbf{0.0788 (0.0132)}} & 0.0903 (0.0291) & \textbf{0.0900 (0.0296)} & 0.1299 (0.0544) & \textbf{0.1104 (0.0425)} \\
Tail $L_1$ & 0.2242 (0.0432) & \textbf{0.1640 (0.0415)} & 0.1755 (0.0242) & 0.2110 (0.0487) & \underline{\textbf{0.1340 (0.0343)}} & 0.3269 (0.2750) & \textbf{0.1809 (0.0498)} \\
Mean & 0.0873 (0.0360) & 0.0859 (0.0296) & \underline{\textbf{0.0647 (0.0171)}} & 0.0835 (0.0382) & \textbf{0.0800 (0.0293)} & 0.1396 (0.1149) & \textbf{0.1026 (0.0507)} \\
Variance & 0.2268 (0.0989) & \textbf{0.2232 (0.1174)} & 0.2878 (0.0730) & 0.2171 (0.0985) & \underline{\textbf{0.1377 (0.0694)}} & 0.5389 (2.4378) & \textbf{0.1906 (0.0676)} \\
CRPS excess & 0.0049 (0.0024) & 0.0042 (0.0025) & \underline{\textbf{0.0032 (0.0008)}} & 0.0044 (0.0026) & \textbf{0.0036 (0.0024)} & 0.0110 (0.0168) & \textbf{0.0052 (0.0033)} \\
\bottomrule
\end{tabular}%
}
\end{table}

\begin{table}[!t]
\centering
\caption{Simulation results for the 5D Wave model under Gaussian noise with $n=500$. Entries are MC means (std) over 100 repetitions, except Vanilla G-MMD, which reports 95 runs after excluding five degenerate runs with validation G-MMD $>0.8$.}
\label{tab:wave-hd-n500}
\setlength{\tabcolsep}{2.3pt}
\renewcommand{\arraystretch}{1.00}
\resizebox{\textwidth}{!}{%
\begin{tabular}{c|ccc|cc|cc}
\toprule
& \multicolumn{3}{c|}{Energy}
& \multicolumn{2}{c|}{Check}
& \multicolumn{2}{c}{G-MMD} \\
$\tau$/Metric
& Vanilla--Energy
& BP+TR--Energy
& BP+TR--ECB
& DQRP
& BP+TR--Check
& Vanilla--G-MMD
& BP+TR--G-MMD \\
\midrule
0.01 & 1.1901 (0.1728) & 0.6179 (0.1309) & \underline{\textbf{0.5652 (0.1331)}} & 1.1508 (0.2093) & \textbf{0.6229 (0.1512)} & 1.1315 (0.2516) & \textbf{0.6752 (0.1909)} \\
0.05 & 0.6557 (0.1273) & 0.4714 (0.0869) & \textbf{0.4543 (0.0985)} & 0.6906 (0.1206) & \textbf{0.4776 (0.0881)} & 0.7691 (0.2358) & \underline{\textbf{0.4534 (0.1093)}} \\
0.15 & 0.4672 (0.0693) & 0.3903 (0.0675) & \textbf{0.3749 (0.0644)} & 0.5288 (0.0768) & \textbf{0.3961 (0.0633)} & 0.5857 (0.1599) & \underline{\textbf{0.3721 (0.0788)}} \\
0.25 & 0.4381 (0.0540) & 0.3591 (0.0599) & \textbf{0.3488 (0.0567)} & 0.4834 (0.0648) & \textbf{0.3631 (0.0569)} & 0.5002 (0.1048) & \underline{\textbf{0.3436 (0.0709)}} \\
0.35 & 0.4256 (0.0492) & 0.3412 (0.0567) & \textbf{0.3345 (0.0512)} & 0.4544 (0.0573) & \textbf{0.3439 (0.0540)} & 0.4523 (0.0786) & \underline{\textbf{0.3290 (0.0656)}} \\
0.45 & 0.4193 (0.0477) & 0.3322 (0.0553) & \textbf{0.3277 (0.0477)} & 0.4380 (0.0553) & \textbf{0.3345 (0.0527)} & 0.4318 (0.0714) & \underline{\textbf{0.3229 (0.0610)}} \\
0.50 & 0.4189 (0.0484) & 0.3315 (0.0552) & \textbf{0.3274 (0.0471)} & 0.4356 (0.0559) & \textbf{0.3340 (0.0530)} & 0.4301 (0.0722) & \underline{\textbf{0.3230 (0.0597)}} \\
0.55 & 0.4205 (0.0500) & 0.3337 (0.0555) & \textbf{0.3294 (0.0473)} & 0.4374 (0.0572) & \textbf{0.3365 (0.0544)} & 0.4339 (0.0750) & \underline{\textbf{0.3250 (0.0594)}} \\
0.65 & 0.4286 (0.0550) & 0.3473 (0.0571) & \textbf{0.3403 (0.0490)} & 0.4534 (0.0623) & \textbf{0.3498 (0.0602)} & 0.4576 (0.0873) & \underline{\textbf{0.3356 (0.0611)}} \\
0.75 & 0.4416 (0.0596) & 0.3719 (0.0612) & \textbf{0.3602 (0.0516)} & 0.4823 (0.0715) & \textbf{0.3733 (0.0682)} & 0.5027 (0.1122) & \underline{\textbf{0.3547 (0.0636)}} \\
0.85 & 0.4695 (0.0659) & 0.4107 (0.0696) & \textbf{0.3942 (0.0596)} & 0.5297 (0.0869) & \textbf{0.4103 (0.0788)} & 0.5748 (0.1532) & \underline{\textbf{0.3861 (0.0683)}} \\
0.95 & 0.6530 (0.1116) & 0.4998 (0.1006) & \textbf{0.4798 (0.1109)} & 0.7063 (0.1401) & \textbf{0.4902 (0.1077)} & 0.7512 (0.1953) & \underline{\textbf{0.4639 (0.0887)}} \\
0.99 & 1.1788 (0.1645) & 0.6466 (0.1536) & \underline{\textbf{0.5913 (0.1375)}} & 1.1902 (0.2128) & \textbf{0.6389 (0.1531)} & 1.1549 (0.2415) & \textbf{0.6363 (0.1556)} \\
\midrule
Global $L_1$ & 0.5059 (0.0464) & 0.3933 (0.0522) & \textbf{0.3801 (0.0485)} & 0.5422 (0.0521) & \textbf{0.3952 (0.0552)} & 0.5635 (0.0856) & \underline{\textbf{0.3791 (0.0574)}} \\
Mid $L_1$ & 0.4335 (0.0467) & 0.3542 (0.0521) & \textbf{0.3457 (0.0465)} & 0.4671 (0.0537) & \textbf{0.3569 (0.0524)} & 0.4779 (0.0771) & \underline{\textbf{0.3406 (0.0577)}} \\
Tail $L_1$ & 0.6774 (0.0670) & 0.4858 (0.0662) & \underline{\textbf{0.4615 (0.0681)}} & 0.7203 (0.0777) & \textbf{0.4859 (0.0750)} & 0.7665 (0.1337) & \textbf{0.4703 (0.0701)} \\
Mean & 0.3962 (0.0573) & 0.3202 (0.0548) & \textbf{0.3123 (0.0505)} & 0.4287 (0.0618) & \textbf{0.3253 (0.0556)} & 0.4531 (0.0950) & \underline{\textbf{0.3113 (0.0580)}} \\
Variance & 0.7619 (0.1519) & 0.5564 (0.1523) & \textbf{0.4962 (0.1305)} & 0.7867 (0.1500) & \textbf{0.5591 (0.1609)} & 0.8474 (0.3642) & \underline{\textbf{0.4892 (0.1381)}} \\
CRPS excess & 0.0827 (0.0179) & 0.0560 (0.0168) & \underline{\textbf{0.0499 (0.0128)}} & 0.0969 (0.0209) & \textbf{0.0569 (0.0174)} & 0.0933 (0.0257) & \textbf{0.0507 (0.0163)} \\
\bottomrule
\end{tabular}%
}
\end{table}

\begin{table}[!t]
\centering
\caption{Simulation results for the 5D Wave model under Gaussian noise with $n=2000$. Entries are MC means (std) over 100 repetitions, except Vanilla G-MMD, which reports 96 runs after excluding four degenerate runs with validation G-MMD $>0.8$.}
\label{tab:wave-hd-n2000}
\setlength{\tabcolsep}{2.3pt}
\renewcommand{\arraystretch}{1.00}
\resizebox{\textwidth}{!}{%
\begin{tabular}{c|ccc|cc|cc}
\toprule
& \multicolumn{3}{c|}{Energy}
& \multicolumn{2}{c|}{Check}
& \multicolumn{2}{c}{G-MMD} \\
$\tau$/Metric
& Vanilla--Energy
& BP+TR--Energy
& BP+TR--ECB
& DQRP
& BP+TR--Check
& Vanilla--G-MMD
& BP+TR--G-MMD \\
\midrule
0.01 & 0.9319 (0.1702) & 0.4317 (0.1242) & \underline{\textbf{0.3265 (0.0662)}} & 0.8622 (0.1333) & \textbf{0.4078 (0.0977)} & 0.7792 (0.1594) & \textbf{0.4238 (0.0865)} \\
0.05 & 0.4566 (0.0798) & 0.3038 (0.0602) & \underline{\textbf{0.2493 (0.0399)}} & 0.3789 (0.0632) & \textbf{0.3105 (0.0610)} & 0.4862 (0.1035) & \textbf{0.2878 (0.0530)} \\
0.15 & 0.3308 (0.0501) & 0.2403 (0.0432) & \underline{\textbf{0.2220 (0.0323)}} & 0.2739 (0.0348) & \textbf{0.2534 (0.0406)} & 0.3733 (0.0803) & \textbf{0.2375 (0.0347)} \\
0.25 & 0.3003 (0.0415) & 0.2187 (0.0390) & \underline{\textbf{0.2065 (0.0331)}} & 0.2588 (0.0351) & \textbf{0.2330 (0.0364)} & 0.3158 (0.0589) & \textbf{0.2169 (0.0309)} \\
0.35 & 0.2798 (0.0358) & 0.2034 (0.0346) & \underline{\textbf{0.1970 (0.0350)}} & 0.2450 (0.0320) & \textbf{0.2211 (0.0355)} & 0.2845 (0.0458) & \textbf{0.2074 (0.0299)} \\
0.45 & 0.2698 (0.0346) & \underline{\textbf{0.1892 (0.0316)}} & 0.1926 (0.0329) & 0.2362 (0.0290) & \textbf{0.2073 (0.0317)} & 0.2704 (0.0404) & \textbf{0.2084 (0.0282)} \\
0.50 & 0.2692 (0.0349) & \underline{\textbf{0.1859 (0.0321)}} & 0.1941 (0.0333) & 0.2347 (0.0286) & \textbf{0.2007 (0.0293)} & 0.2687 (0.0396) & \textbf{0.2083 (0.0277)} \\
0.55 & 0.2716 (0.0357) & \underline{\textbf{0.1870 (0.0328)}} & 0.1987 (0.0346) & 0.2352 (0.0292) & \textbf{0.1973 (0.0279)} & 0.2705 (0.0398) & \textbf{0.2069 (0.0278)} \\
0.65 & 0.2853 (0.0393) & \underline{\textbf{0.2025 (0.0347)}} & 0.2090 (0.0373) & 0.2412 (0.0328) & \textbf{0.2056 (0.0294)} & 0.2845 (0.0440) & \textbf{0.2107 (0.0293)} \\
0.75 & 0.3090 (0.0446) & 0.2221 (0.0390) & \underline{\textbf{0.2189 (0.0398)}} & 0.2496 (0.0366) & \textbf{0.2235 (0.0344)} & 0.3152 (0.0554) & \textbf{0.2198 (0.0317)} \\
0.85 & 0.3387 (0.0498) & 0.2447 (0.0448) & \textbf{0.2348 (0.0425)} & 0.2569 (0.0379) & \textbf{0.2468 (0.0388)} & 0.3637 (0.0733) & \underline{\textbf{0.2340 (0.0376)}} \\
0.95 & 0.4480 (0.0960) & 0.3032 (0.0573) & \underline{\textbf{0.2670 (0.0482)}} & 0.3917 (0.0779) & \textbf{0.3067 (0.0601)} & 0.4634 (0.0947) & \textbf{0.2730 (0.0509)} \\
0.99 & 0.9134 (0.1827) & 0.4186 (0.0929) & \underline{\textbf{0.3418 (0.0724)}} & 0.9286 (0.1139) & \textbf{0.4028 (0.0823)} & 0.8123 (0.1880) & \textbf{0.4058 (0.0917)} \\
\midrule
Global $L_1$ & 0.3517 (0.0322) & 0.2373 (0.0349) & \underline{\textbf{0.2246 (0.0314)}} & 0.3009 (0.0269) & \textbf{0.2454 (0.0289)} & 0.3590 (0.0438) & \textbf{0.2373 (0.0268)} \\
Mid $L_1$ & 0.2923 (0.0342) & 0.2088 (0.0327) & \underline{\textbf{0.2072 (0.0322)}} & 0.2471 (0.0291) & \textbf{0.2192 (0.0283)} & 0.3001 (0.0426) & \textbf{0.2148 (0.0270)} \\
Tail $L_1$ & 0.4924 (0.0490) & 0.3048 (0.0460) & \underline{\textbf{0.2658 (0.0328)}} & 0.4284 (0.0361) & \textbf{0.3075 (0.0404)} & 0.4987 (0.0611) & \textbf{0.2908 (0.0334)} \\
Mean & 0.2614 (0.0424) & 0.1843 (0.0341) & \underline{\textbf{0.1811 (0.0306)}} & 0.2220 (0.0336) & \textbf{0.1875 (0.0292)} & 0.2820 (0.0542) & \textbf{0.1896 (0.0285)} \\
Variance & 0.5133 (0.1119) & 0.3480 (0.0964) & \underline{\textbf{0.2599 (0.0535)}} & 0.4327 (0.0933) & \textbf{0.3509 (0.0904)} & 0.4969 (0.1080) & \textbf{0.2641 (0.0535)} \\
CRPS excess & 0.0374 (0.0084) & 0.0196 (0.0066) & \underline{\textbf{0.0194 (0.0059)}} & 0.0272 (0.0061) & \textbf{0.0209 (0.0050)} & 0.0390 (0.0096) & \textbf{0.0196 (0.0049)} \\
\bottomrule
\end{tabular}%
}
\end{table}
\begin{table}[!t]
\centering
\caption{Simulation results for the 8D single-index model with $n=500$.}
\label{tab:single-index-n500}
\setlength{\tabcolsep}{2.3pt}
\renewcommand{\arraystretch}{1.00}
\resizebox{\textwidth}{!}{%
\begin{tabular}{c|ccc|cc|cc}
\toprule
& \multicolumn{3}{c|}{Energy}
& \multicolumn{2}{c|}{Check}
& \multicolumn{2}{c}{G-MMD} \\
$\tau$/Metric
& Vanilla--Energy
& BP+TR--Energy
& BP+TR--ECB
& DQRP
& BP+TR--Check
& Vanilla--G-MMD
& BP+TR--G-MMD \\
\midrule
0.01 & 0.8086 (0.1043) & 0.3656 (0.0864) & \underline{\textbf{0.3268 (0.0685)}} & 0.8378 (0.1179) & \textbf{0.3599 (0.0894)} & 0.8236 (0.1328) & \textbf{0.3488 (0.0870)} \\
0.05 & 0.4041 (0.0719) & 0.2556 (0.0723) & \textbf{0.2095 (0.0529)} & 0.4339 (0.0866) & \underline{\textbf{0.2021 (0.0558)}} & 0.4401 (0.0906) & \textbf{0.2394 (0.0567)} \\
0.15 & 0.2637 (0.0333) & 0.1805 (0.0532) & \textbf{0.1546 (0.0367)} & 0.2800 (0.0412) & \underline{\textbf{0.1496 (0.0379)}} & 0.3145 (0.0456) & \textbf{0.1887 (0.0425)} \\
0.25 & 0.2491 (0.0308) & 0.1555 (0.0431) & \textbf{0.1367 (0.0317)} & 0.2564 (0.0307) & \underline{\textbf{0.1302 (0.0323)}} & 0.3006 (0.0365) & \textbf{0.1646 (0.0377)} \\
0.35 & 0.2453 (0.0311) & 0.1424 (0.0386) & \textbf{0.1254 (0.0277)} & 0.2487 (0.0302) & \underline{\textbf{0.1199 (0.0290)}} & 0.2969 (0.0344) & \textbf{0.1482 (0.0346)} \\
0.45 & 0.2432 (0.0306) & 0.1349 (0.0370) & \textbf{0.1173 (0.0262)} & 0.2452 (0.0310) & \underline{\textbf{0.1131 (0.0273)}} & 0.2952 (0.0341) & \textbf{0.1400 (0.0329)} \\
0.50 & 0.2429 (0.0306) & 0.1335 (0.0365) & \textbf{0.1153 (0.0268)} & 0.2445 (0.0315) & \underline{\textbf{0.1114 (0.0271)}} & 0.2951 (0.0344) & \textbf{0.1395 (0.0332)} \\
0.55 & 0.2433 (0.0307) & 0.1340 (0.0362) & \textbf{0.1155 (0.0274)} & 0.2446 (0.0320) & \underline{\textbf{0.1113 (0.0273)}} & 0.2955 (0.0350) & \textbf{0.1412 (0.0344)} \\
0.65 & 0.2458 (0.0312) & 0.1404 (0.0373) & \textbf{0.1226 (0.0280)} & 0.2465 (0.0329) & \underline{\textbf{0.1164 (0.0283)}} & 0.2972 (0.0369) & \textbf{0.1510 (0.0384)} \\
0.75 & 0.2511 (0.0316) & 0.1533 (0.0423) & \textbf{0.1362 (0.0324)} & 0.2507 (0.0337) & \underline{\textbf{0.1291 (0.0318)}} & 0.2995 (0.0392) & \textbf{0.1689 (0.0425)} \\
0.85 & 0.2696 (0.0354) & 0.1774 (0.0524) & \textbf{0.1598 (0.0410)} & 0.2686 (0.0412) & \underline{\textbf{0.1542 (0.0401)}} & 0.3087 (0.0441) & \textbf{0.1940 (0.0474)} \\
0.95 & 0.4157 (0.0737) & 0.2586 (0.0670) & \textbf{0.2238 (0.0564)} & 0.4208 (0.0881) & \underline{\textbf{0.2160 (0.0544)}} & 0.4235 (0.0740) & \textbf{0.2452 (0.0569)} \\
0.99 & 0.8203 (0.1058) & 0.3786 (0.0870) & \underline{\textbf{0.3348 (0.0711)}} & 0.8365 (0.1180) & \textbf{0.3611 (0.0891)} & 0.7984 (0.1134) & \textbf{0.3589 (0.0858)} \\
\midrule
Global $L_1$ & 0.3011 (0.0247) & 0.1786 (0.0339) & \textbf{0.1561 (0.0225)} & 0.3077 (0.0288) & \underline{\textbf{0.1523 (0.0241)}} & 0.3445 (0.0328) & \textbf{0.1842 (0.0367)} \\
Mid $L_1$ & 0.2485 (0.0287) & 0.1478 (0.0332) & \textbf{0.1295 (0.0234)} & 0.2515 (0.0292) & \underline{\textbf{0.1239 (0.0240)}} & 0.2990 (0.0340) & \textbf{0.1573 (0.0344)} \\
Tail $L_1$ & 0.4259 (0.0404) & 0.2516 (0.0465) & \underline{\textbf{0.2191 (0.0325)}} & 0.4409 (0.0577) & \textbf{0.2196 (0.0370)} & 0.4522 (0.0439) & \textbf{0.2478 (0.0470)} \\
Mean & 0.2348 (0.0327) & 0.1233 (0.0380) & \textbf{0.1100 (0.0275)} & 0.2364 (0.0351) & \underline{\textbf{0.1078 (0.0297)}} & 0.2825 (0.0340) & \textbf{0.1296 (0.0332)} \\
Variance & 0.2652 (0.0520) & 0.1677 (0.0488) & \textbf{0.1411 (0.0327)} & 0.2797 (0.0630) & \underline{\textbf{0.1396 (0.0417)}} & 0.2534 (0.0523) & \textbf{0.1559 (0.0380)} \\
CRPS excess & 0.0411 (0.0090) & 0.0141 (0.0062) & \textbf{0.0108 (0.0035)} & 0.0429 (0.0105) & \underline{\textbf{0.0101 (0.0035)}} & 0.0555 (0.0125) & \textbf{0.0193 (0.0113)} \\
\bottomrule
\end{tabular}%
}
\end{table}

\begin{table}[t]
\centering
\caption{Simulation results for the 8D single-index model with $n=2000$.}
\label{tab:single-index-normal-n2000}
\setlength{\tabcolsep}{2.3pt}
\renewcommand{\arraystretch}{1.00}
\resizebox{\textwidth}{!}{%
\begin{tabular}{c|ccc|cc|cc}
\toprule
& \multicolumn{3}{c|}{Energy}
& \multicolumn{2}{c|}{Check}
& \multicolumn{2}{c}{G-MMD} \\
$\tau$/Metric
& Vanilla--Energy
& BP+TR--Energy
& BP+TR--ECB
& DQRP
& BP+TR--Check
& Vanilla--G-MMD
& BP+TR--G-MMD \\
\midrule
0.01 & 0.6901 (0.0579) & 0.2430 (0.0557) & \underline{\textbf{0.1698 (0.0437)}} & 0.7083 (0.0527) & \textbf{0.2137 (0.0627)} & 0.7512 (0.0509) & \textbf{0.2684 (0.0588)} \\
0.05 & 0.2661 (0.0431) & 0.1487 (0.0337) & \underline{\textbf{0.1179 (0.0284)}} & 0.2839 (0.0404) & \textbf{0.1373 (0.0396)} & 0.3108 (0.0434) & \textbf{0.1727 (0.0401)} \\
0.15 & 0.1504 (0.0170) & 0.1031 (0.0258) & \underline{\textbf{0.0761 (0.0166)}} & 0.1518 (0.0165) & \textbf{0.0933 (0.0261)} & 0.1535 (0.0200) & \textbf{0.1170 (0.0261)} \\
0.25 & 0.1522 (0.0199) & 0.0867 (0.0236) & \underline{\textbf{0.0661 (0.0159)}} & 0.1472 (0.0176) & \textbf{0.0776 (0.0216)} & 0.1476 (0.0178) & \textbf{0.0985 (0.0238)} \\
0.35 & 0.1465 (0.0180) & 0.0789 (0.0212) & \underline{\textbf{0.0607 (0.0153)}} & 0.1418 (0.0169) & \textbf{0.0683 (0.0197)} & 0.1456 (0.0172) & \textbf{0.0905 (0.0218)} \\
0.45 & 0.1383 (0.0146) & 0.0745 (0.0188) & \underline{\textbf{0.0578 (0.0145)}} & 0.1358 (0.0146) & \textbf{0.0631 (0.0187)} & 0.1423 (0.0160) & \textbf{0.0861 (0.0202)} \\
0.50 & 0.1363 (0.0136) & 0.0739 (0.0180) & \underline{\textbf{0.0577 (0.0143)}} & 0.1349 (0.0139) & \textbf{0.0627 (0.0189)} & 0.1415 (0.0155) & \textbf{0.0855 (0.0197)} \\
0.55 & 0.1364 (0.0135) & 0.0747 (0.0174) & \underline{\textbf{0.0584 (0.0143)}} & 0.1357 (0.0140) & \textbf{0.0641 (0.0200)} & 0.1418 (0.0153) & \textbf{0.0864 (0.0195)} \\
0.65 & 0.1414 (0.0153) & 0.0799 (0.0179) & \underline{\textbf{0.0620 (0.0143)}} & 0.1411 (0.0159) & \textbf{0.0709 (0.0236)} & 0.1446 (0.0153) & \textbf{0.0913 (0.0202)} \\
0.75 & 0.1462 (0.0170) & 0.0885 (0.0194) & \underline{\textbf{0.0680 (0.0144)}} & 0.1453 (0.0171) & \textbf{0.0818 (0.0263)} & 0.1470 (0.0151) & \textbf{0.0996 (0.0233)} \\
0.85 & 0.1484 (0.0184) & 0.1033 (0.0223) & \underline{\textbf{0.0771 (0.0159)}} & 0.1486 (0.0179) & \textbf{0.0986 (0.0284)} & 0.1555 (0.0190) & \textbf{0.1149 (0.0277)} \\
0.95 & 0.2794 (0.0371) & 0.1416 (0.0308) & \underline{\textbf{0.1094 (0.0237)}} & 0.2878 (0.0432) & \textbf{0.1368 (0.0367)} & 0.3181 (0.0444) & \textbf{0.1628 (0.0419)} \\
0.99 & 0.7077 (0.0468) & 0.2452 (0.0553) & \underline{\textbf{0.1669 (0.0375)}} & 0.7198 (0.0540) & \textbf{0.2131 (0.0571)} & 0.7597 (0.0509) & \textbf{0.2622 (0.0518)} \\
\midrule
Global $L_1$ & 0.1895 (0.0110) & 0.1040 (0.0157) & \underline{\textbf{0.0790 (0.0101)}} & 0.1909 (0.0121) & \textbf{0.0939 (0.0191)} & 0.1998 (0.0143) & \textbf{0.1170 (0.0193)} \\
Mid $L_1$ & 0.1442 (0.0134) & 0.0833 (0.0165) & \underline{\textbf{0.0640 (0.0116)}} & 0.1422 (0.0135) & \textbf{0.0741 (0.0184)} & 0.1457 (0.0149) & \textbf{0.0950 (0.0191)} \\
Tail $L_1$ & 0.2968 (0.0207) & 0.1529 (0.0197) & \underline{\textbf{0.1147 (0.0137)}} & 0.3062 (0.0185) & \textbf{0.1407 (0.0250)} & 0.3279 (0.0206) & \textbf{0.1693 (0.0259)} \\
Mean & 0.1281 (0.0131) & 0.0708 (0.0202) & \underline{\textbf{0.0530 (0.0122)}} & 0.1305 (0.0138) & \textbf{0.0623 (0.0217)} & 0.1364 (0.0153) & \textbf{0.0918 (0.0240)} \\
Variance & 0.1840 (0.0268) & 0.0933 (0.0176) & \underline{\textbf{0.0716 (0.0140)}} & 0.1988 (0.0228) & \textbf{0.0996 (0.0233)} & 0.2237 (0.0227) & \textbf{0.0899 (0.0165)} \\
CRPS excess & 0.0145 (0.0019) & 0.0046 (0.0019) & \underline{\textbf{0.0026 (0.0008)}} & 0.0148 (0.0022) & \textbf{0.0037 (0.0018)} & 0.0162 (0.0027) & \textbf{0.0058 (0.0022)} \\
\bottomrule
\end{tabular}%
}
\end{table}
\clearpage

\subsection{Empirical Diagnostic for Localization with Finite Auxiliary Sampling}
\label{supp:auxiliary-localization}

\begin{figure}[t]
\centering
\includegraphics[width=0.8\textwidth] {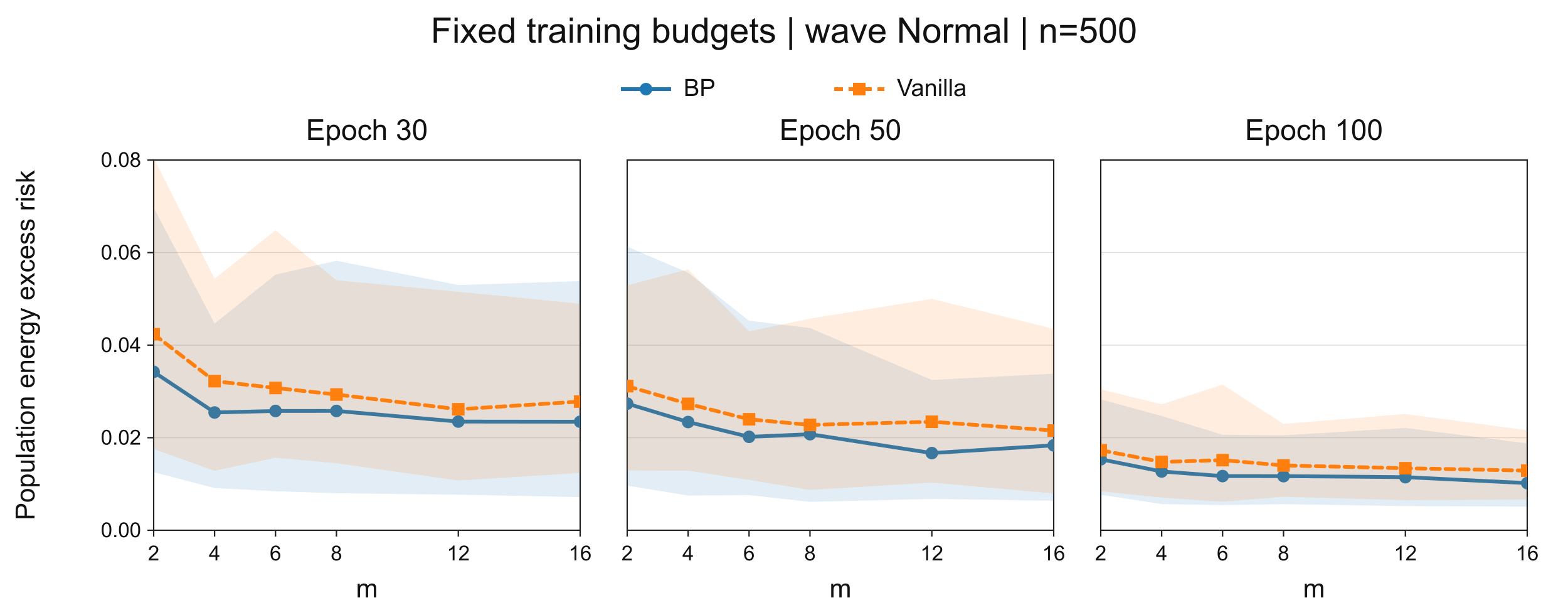}

\medskip

\includegraphics[width=0.8\textwidth] {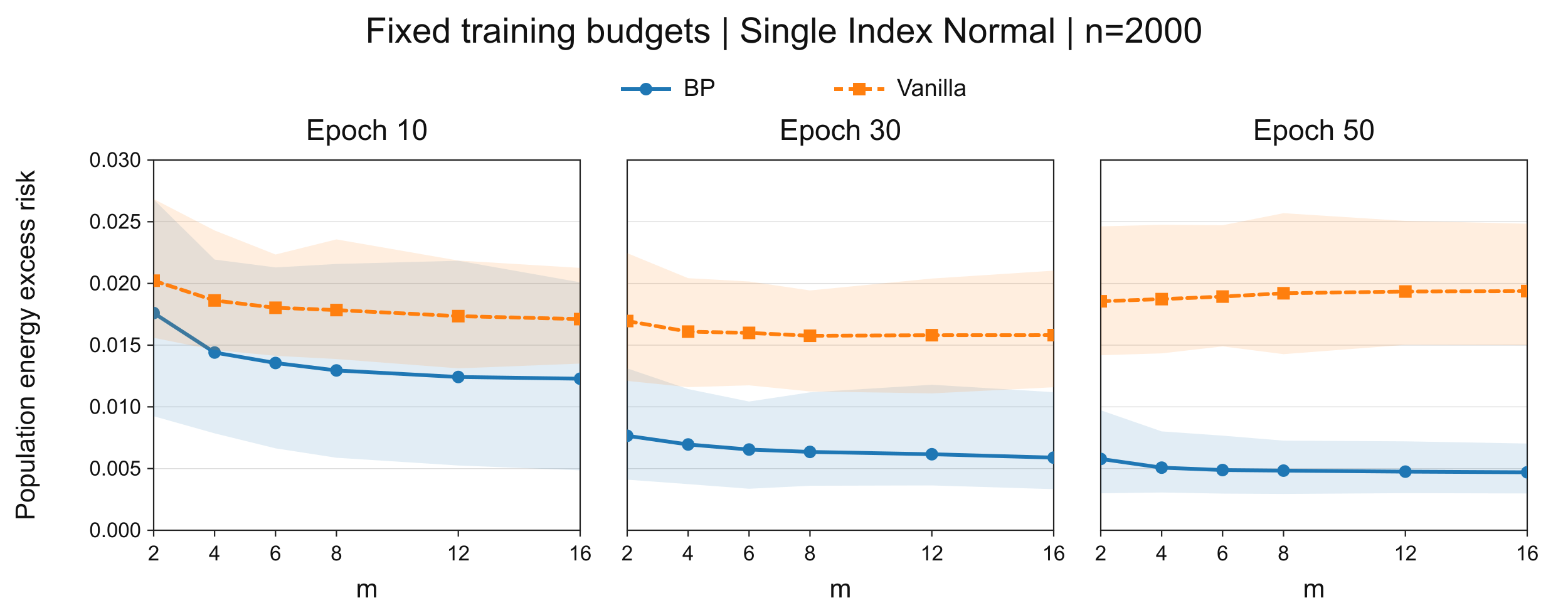}

\caption{Population energy excess risk versus $m$ under fixed training budgets for the Gaussian Wave model with $n=500$ (top) and the Gaussian 8D Single-index model with $n=2000$ (bottom). Curves show means over 100 repetitions; shaded regions indicate the 5th--95th empirical quantiles.}
\label{fig:epoch-budget-risk}
\end{figure}

We examine the coupled-score localization mechanism verified in Supplementary Section~\ref{supp:kernel-verification} for energy training. Let $b=Q_{0,M}^{B}$ and let $D_{{\rm E},m}(g)$ denote the single-row energy-loss difference between $g$ and $b$ evaluated using the same auxiliary uniforms. For a fixed measurable generator $g$ that is nondecreasing in its second argument and satisfies $\|g\|_\infty\le B_M$, the energy clipped-reference bound and Hoeffding decomposition give
\[
\E_{X,Y}\Var_{\mathrm{aux}}\{D_{{\rm E},m}(g)\mid X,Y\}
\le\frac{2C_M}{m}\{\mathcal C(g)-\mathcal C(b)\}
\le\frac{2C_M}{m}\mathcal C(g).
\]
Thus, the excess risk controls $m$ times the coupled auxiliary variance, motivating the following experiments.

\medskip \noindent \textbf{Resampled auxiliary draws and localization.}
\begin{figure}[t]
\centering
\includegraphics[width=\textwidth] {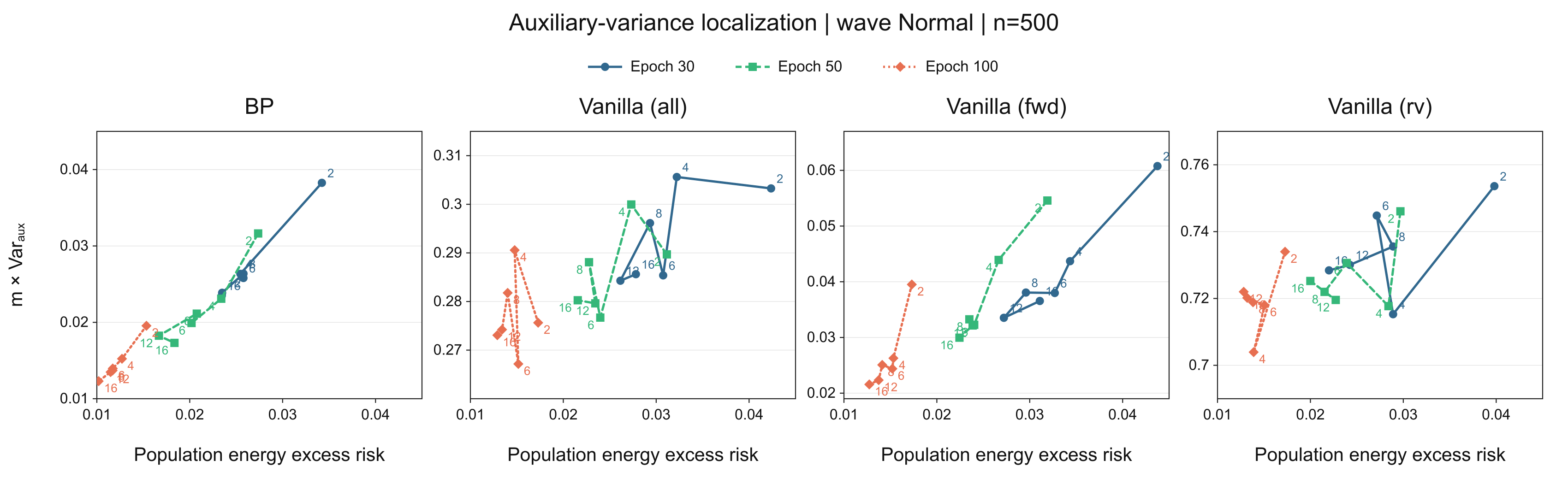}

\medskip

\includegraphics[width=\textwidth] {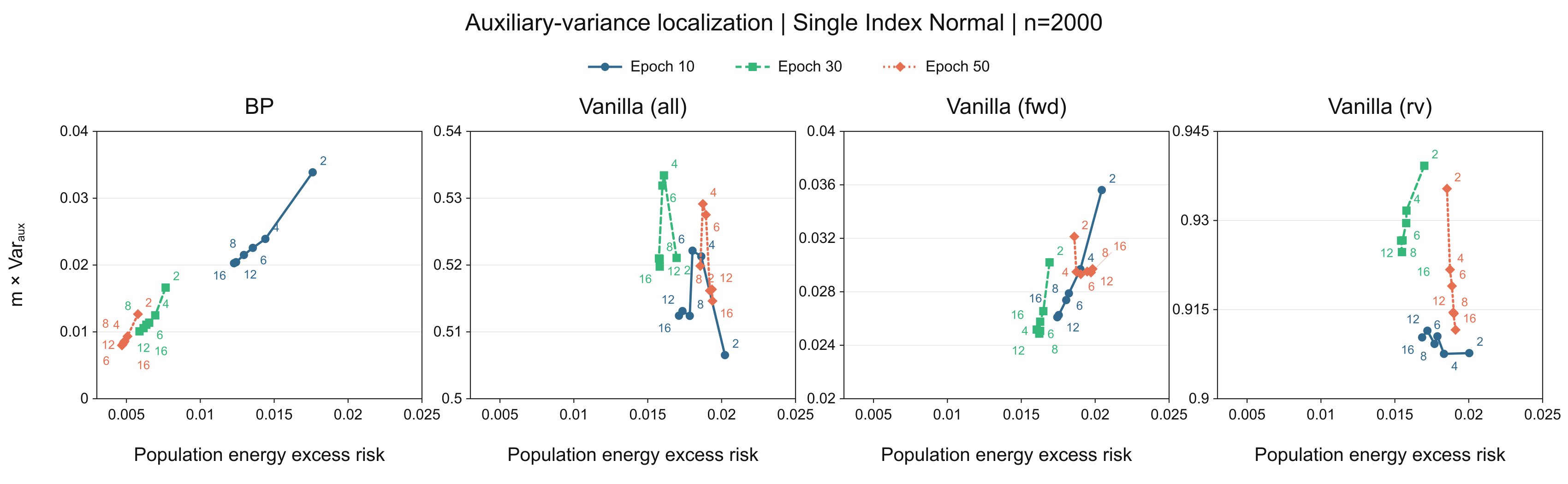}

\caption{$m$-scaled conditional auxiliary variance versus population energy excess risk for the Gaussian Wave model with $n=500$ (top) and the Gaussian 8D Single-index model with $n=2000$ (bottom). Points show averages within each method or orientation group at each checkpoint and $m$. Colors indicate checkpoints; point labels indicate $m$.}
\label{fig:auxiliary-localization}
\end{figure}

We consider the Gaussian Wave model with $n=500$ and the Gaussian 8D Single-index model with $n=2000$. BP and Vanilla are trained with energy loss using $m\in\{2,4,6,8,12,16\}$. Within each method, architecture and optimization hyperparameters are held fixed across $m$, while training data, initialization, epoch permutations, and auxiliary random-number streams are matched whenever applicable. Fresh auxiliary uniforms are generated at each minibatch. Results are recorded over 100 repetitions at 30, 50, and 100 epochs for Wave and at 10, 30, and 50 epochs for Single-index.

Figure~\ref{fig:epoch-budget-risk} (top) shows that Vanilla is relatively stable across $m$ under fresh auxiliary resampling, while BP achieves smaller mean excess risk. The difference is more pronounced in the Single-index model (Figure~\ref{fig:epoch-budget-risk}, bottom), where BP achieves lower mean risk across checkpoints and its empirical bands narrow with training. Vanilla improves initially but exhibits increased mean risk and variability at 50 epochs. These comparisons use fixed training checkpoints, whereas the main experiments select validation-best models.

To examine localization directly, we estimate the coupled auxiliary variance using the true quantile map $Q_0$ as reference. For each fitted generator and evaluation pair $(X,Y)$, we repeatedly redraw $m$ auxiliary uniforms and compute the difference between the energy U-statistics at $g$ and $Q_0$, denoted by $D_{0,m}^{\mathrm{truth}}(g)$. We estimate its conditional variance over redraws and average over evaluation observations. Since the lemma uses a clipped reference, this diagnostic examines the same coupling mechanism rather than directly verifying its bound.

Vanilla is not identified with respect to latent orientation: $Q_0(x,u)$ and $Q_0(x,1-u)$ induce the same conditional law but differ in their coupling with $Q_0(x,u)$. We therefore report Vanilla both in aggregate and by orientation, classifying each fit according to
\[
L_{\mathrm{fwd}}=\operatorname{mean}_{x,u}|g(x,u)-Q_0(x,u)|,\qquad L_{\mathrm{rv}}=\operatorname{mean}_{x,u}|g(x,u)-Q_0(x,1-u)|.
\]
These labels indicate relative proximity to the two orientations without requiring Vanilla to be monotone.

Figure~\ref{fig:auxiliary-localization} shows that, in both models, BP and forward-oriented Vanilla have coupled variances of comparable order, whereas reverse-oriented Vanilla exhibits substantially larger values. For BP, smaller excess risk is consistently associated with smaller $m$-scaled auxiliary variance. This relationship is weaker for Vanilla, particularly for reverse-oriented fits. These findings illustrate how the common latent ordering in BP supports the localization mechanism, while distributional accuracy alone need not control the variance under a given coupling.

\medskip \noindent \textbf{Fixed auxiliary augmentation.}
We further examine the effect of the auxiliary sample size when the augmented uniforms are fixed throughout training, as assumed in our theoretical analysis. For the Gaussian Wave model with $n=500$, we generate a fixed bank of auxiliary uniforms for each observation and reuse it across optimization steps. Different auxiliary sample sizes use nested prefixes of the same bank, shared between BP and Vanilla Energy. Hyperparameters are tuned at $m=8$ and then held fixed across all auxiliary sample sizes.

\begin{figure}[t]
\centering
\includegraphics[width=0.8\textwidth]{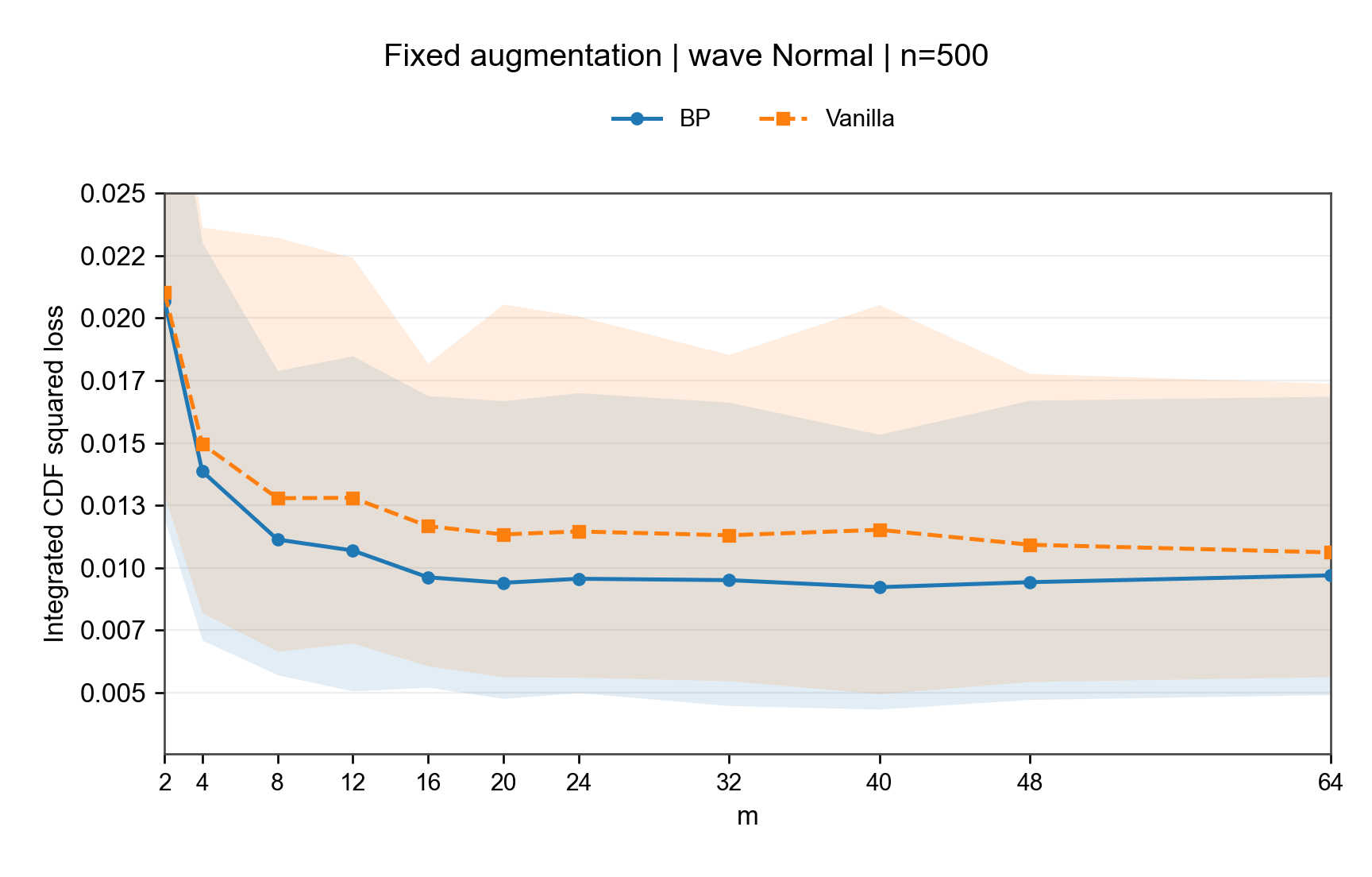} \caption{Integrated CDF squared loss versus auxiliary sample size $m$ for BP and Vanilla Energy on the Gaussian Wave model with $n=500$, using fixed auxiliary augmentation throughout training. Hyperparameters are tuned at $m=8$ and held fixed across $m$. Curves show mean losses, with shaded regions indicating variability across repetitions.}
\label{fig:fixed-augmentation-loss}
\end{figure}

Figure~\ref{fig:fixed-augmentation-loss} shows that both methods benefit from increasing $m$ at small auxiliary budgets, while BP achieves lower mean loss and stabilizes earlier. For BP, the mean loss stays between $0.00923$ and $0.00970$ over the tested values of $m\ge16$. For Vanilla Energy, the loss remains between $0.01130$ and $0.01167$ from $m=16$ to $40$, followed by a modest decline from $0.01152$ at $m=40$ to $0.01062$ at $m=64$, a $7.8\%$ reduction. Thus, increasing $m$ continues to benefit Vanilla Energy beyond its initial plateau, whereas BP exhibits little change in mean loss beyond $m=16$. Notably, BP at $m=12$ achieves a mean loss of $0.01069$, close to Vanilla Energy's $0.01062$ at $m=64$, using approximately one-fifth of the auxiliary sample size.

\begin{figure}[t]
\centering
\begin{minipage}{0.315\textwidth}
\centering
\includegraphics[width=\linewidth]{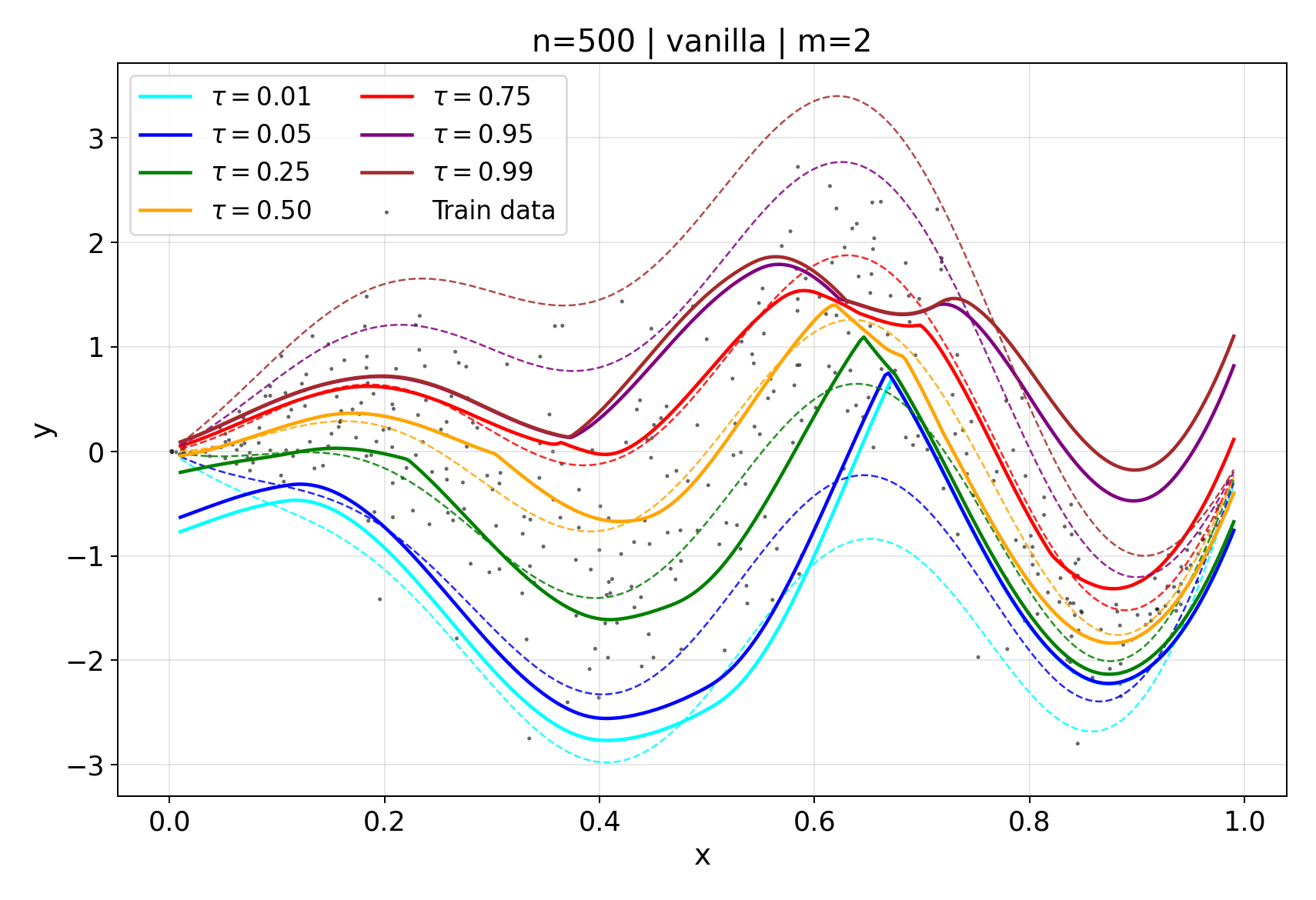}
\end{minipage}
\hfill
\begin{minipage}{0.315\textwidth}
\centering
\includegraphics[width=\linewidth]{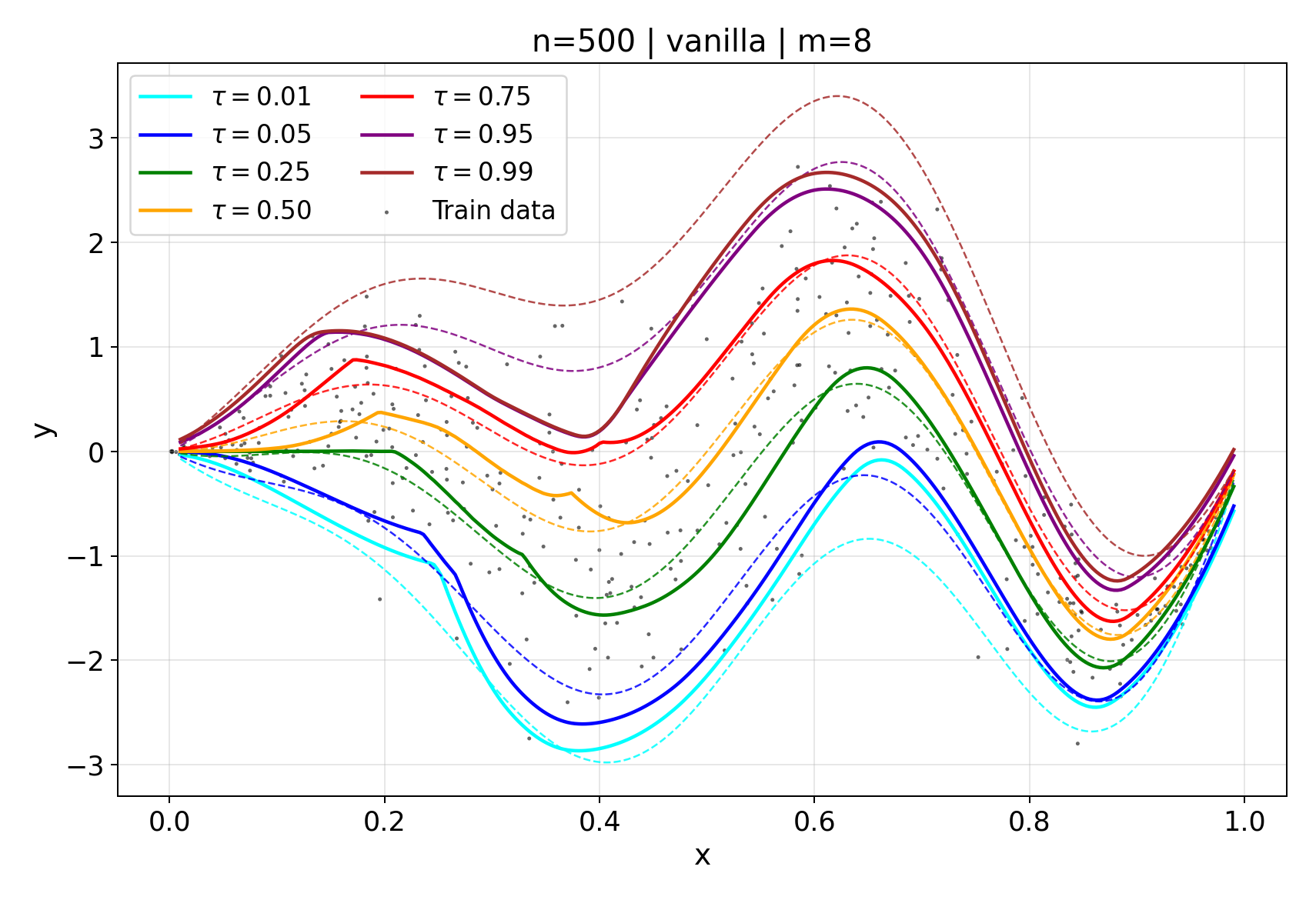}
\end{minipage}
\hfill
\begin{minipage}{0.315\textwidth}
\centering
\includegraphics[width=\linewidth]{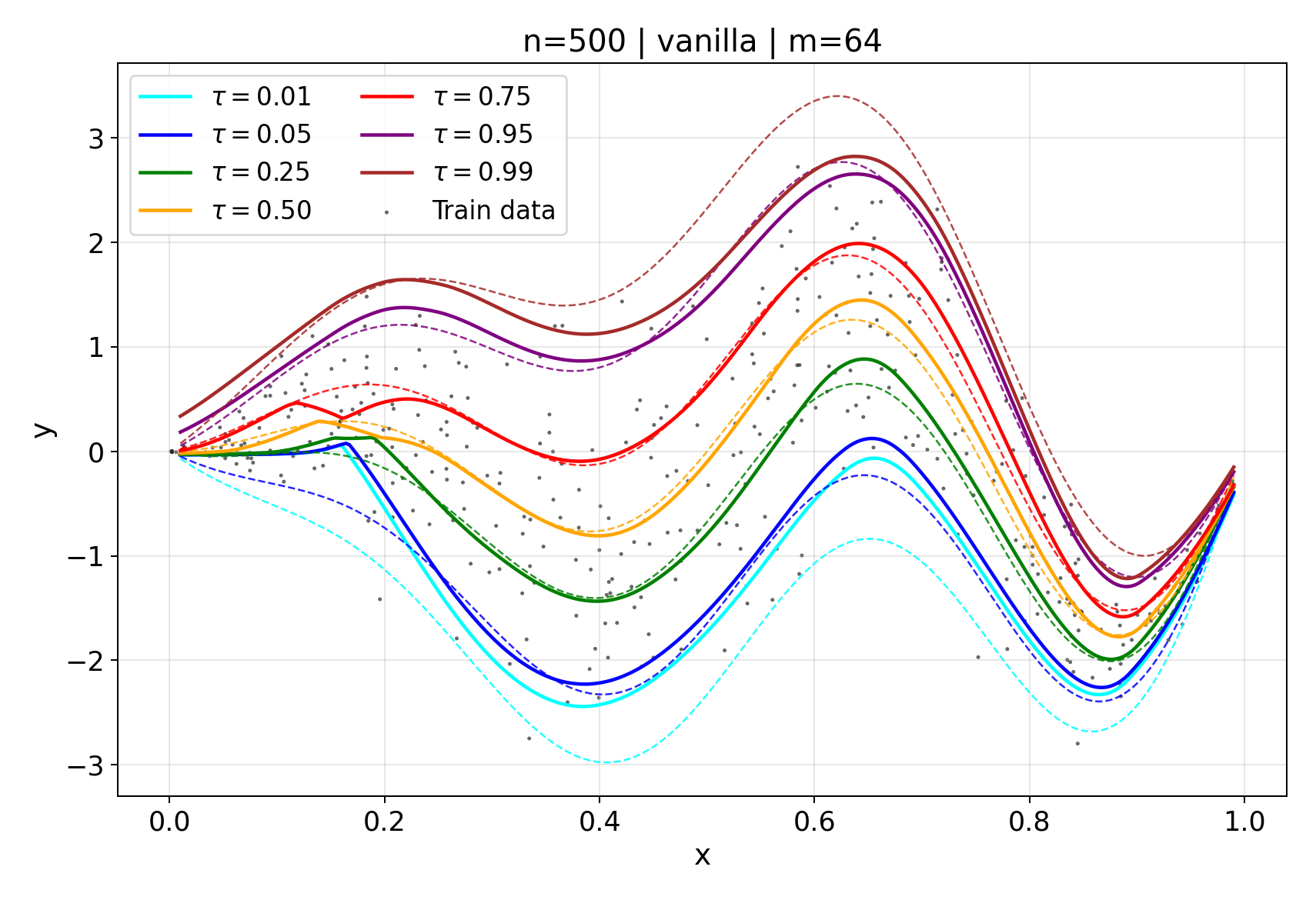}
\end{minipage}

\vspace{0.4em}

\begin{minipage}{0.315\textwidth}
\centering
\includegraphics[width=\linewidth]{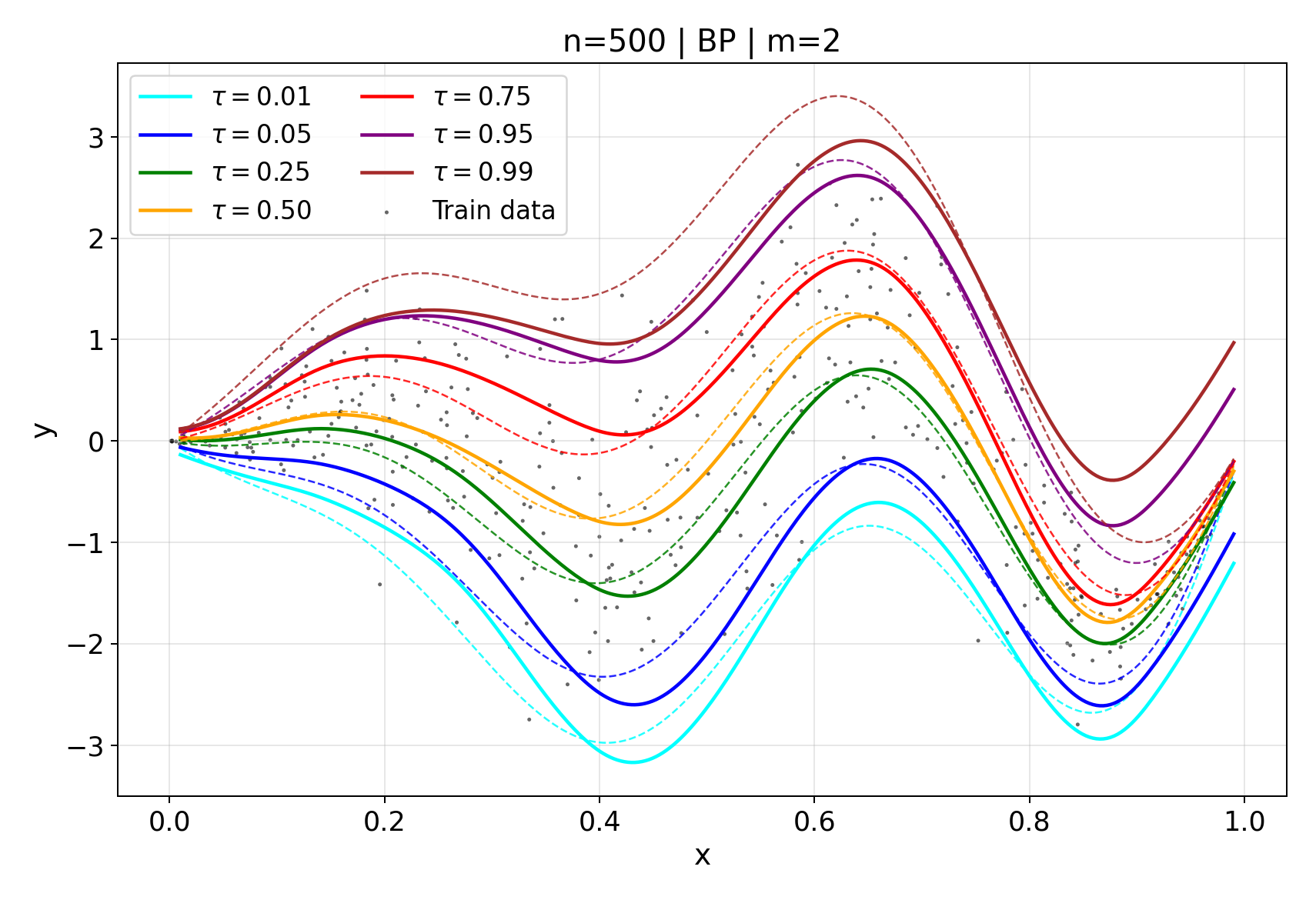}
\end{minipage}
\hfill
\begin{minipage}{0.315\textwidth}
\centering
\includegraphics[width=\linewidth]{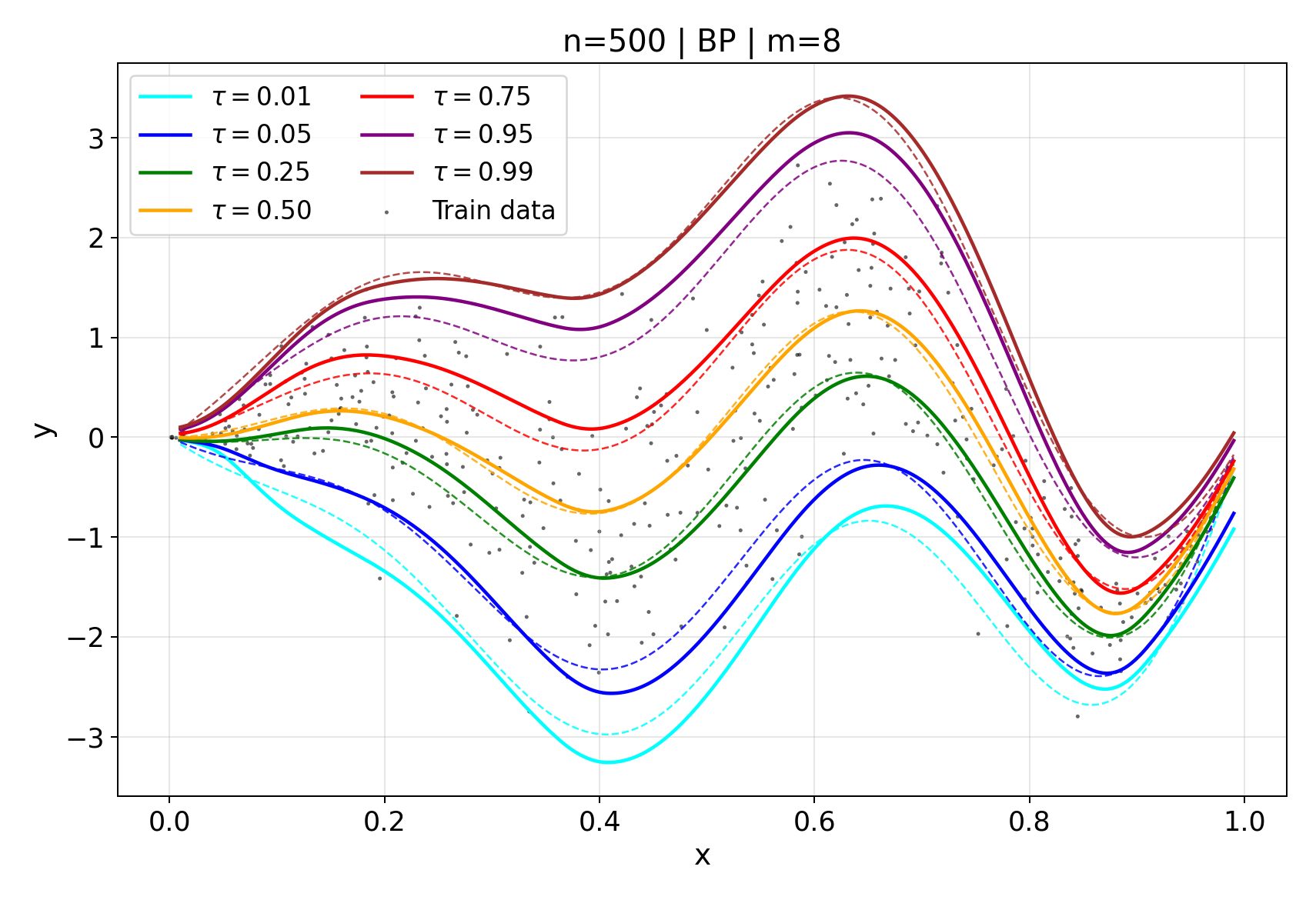}
\end{minipage}
\hfill
\begin{minipage}{0.315\textwidth}
\centering
\includegraphics[width=\linewidth]{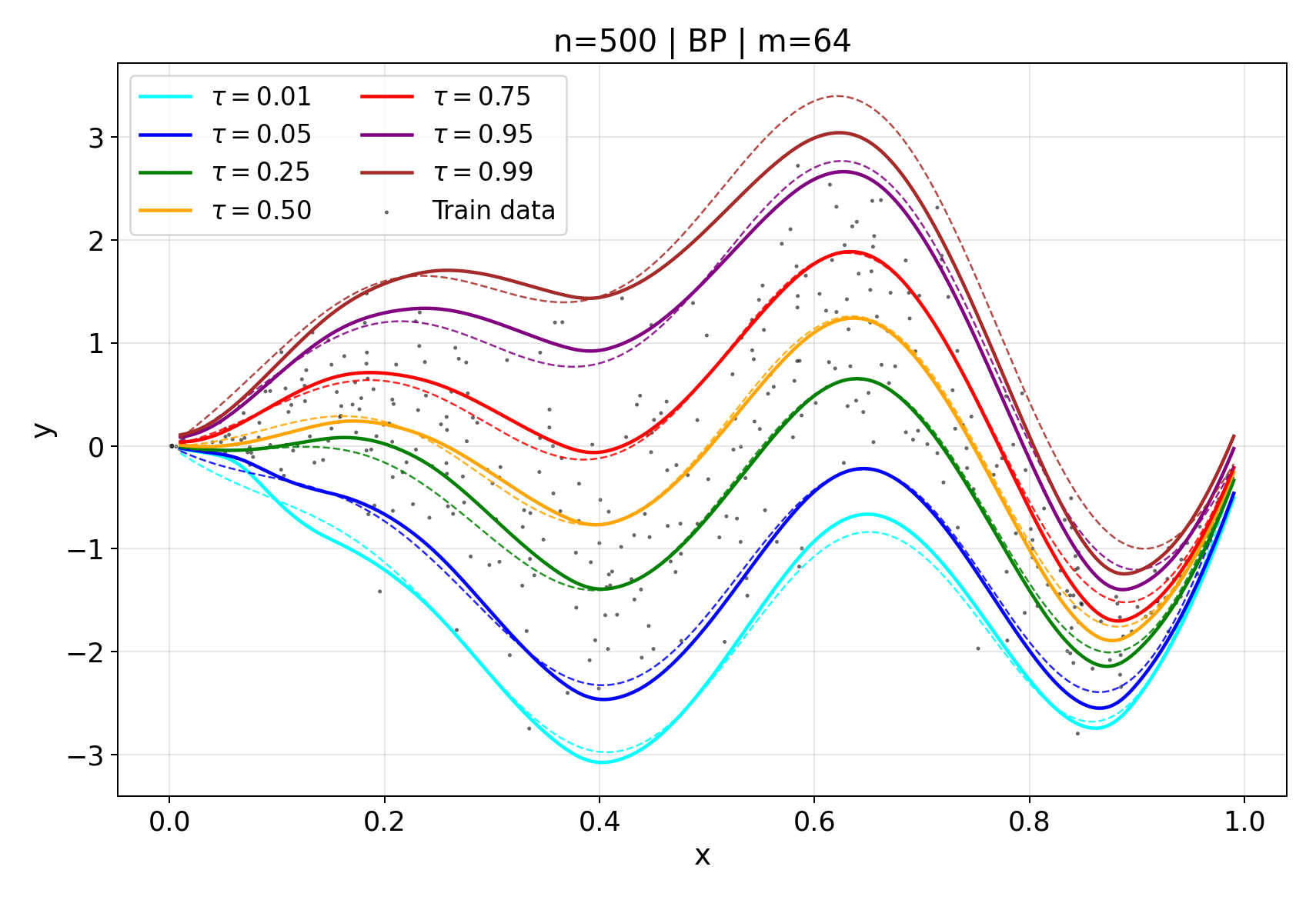}
\end{minipage}

\caption{Estimated conditional quantiles under fixed auxiliary augmentation for the Gaussian Wave model with $n=500$ and $m=2,8,64$, shown for one realization. Top row: Vanilla Energy with rearranged quantiles; bottom row: BP Energy with directly estimated quantiles. Solid curves represent estimated quantiles, and dashed curves represent the true conditional quantiles.}
\label{fig:fixed-augmentation-quantiles}
\end{figure}

Figure~\ref{fig:fixed-augmentation-quantiles} further illustrates how the fitted conditional quantiles change with the auxiliary budget in a representative realization. At $m=2$, Vanilla Energy exhibits pronounced local compression of the rearranged quantile curves around $x=0.6$--$0.7$, together with distortions in their shape, while BP better preserves the overall quantile structure, although tail and boundary errors remain. At $m=8$, BP already captures the main features of the conditional distribution, with comparatively modest changes as $m$ increases to $64$. Vanilla shows more pronounced improvements as $m$ increases, although local collapse of the rearranged quantile curves persists in parts of the covariate domain, even at $m=64$. These visual patterns are consistent with the aggregate loss comparison and illustrate the reduced sensitivity of BP to limited auxiliary sampling in this experiment.

\section{Proofs for Section~\ref{sec:method}}
\label{supp:proof_section2}

\subsection{Proof of Lemma~\ref{lemma:noise-outsourcing}}
\begin{proof}
Because $\cX$ and $\R$ are standard Borel spaces, a regular conditional distribution of $Y$ given $X=x$ exists \citep[Theorem~6.3]{kallenberg2002foundations}. Let
\[
F_x(y)=\Pp(Y\le y\mid X=x),
    \qquad
F_x(y-)=\Pp(Y<y\mid X=x).
\]
The map $(x,y)\mapsto F_x(y)$ can be chosen jointly measurable, and therefore its generalized inverse
\[
Q_0(x,u)=\inf\{y\in\R:F_x(y)\ge u\}
\]
is Borel measurable in $(x,u)$.

Enlarge the probability space, if necessary, to carry an auxiliary random variable $V\sim\Unif(0,1)$ independent of $(X,Y)$, and define
\[
U = F_X(Y-) + V\{F_X(Y)-F_X(Y-)\}.
\]
This is the randomized probability integral transform. To verify its conditional law directly, fix $x$ and $u\in(0,1)$ and set $y_u=Q_0(x,u)$. Conditional on $X=x$, values $Y<y_u$ always give $U\le u$, while values $Y>y_u$ do not contribute to the event $\{U\le u\}$ almost surely. On $Y=y_u$, the conditional probability is
\[
    \frac{u-F_x(y_u-)}{F_x(y_u)-F_x(y_u-)}
\]
when the denominator is positive. The generalized-inverse inequalities $F_x(y_u-)\le u\le F_x(y_u)$ show that, when the denominator is zero, necessarily $F_x(y_u-)=F_x(y_u)=u$. Hence in either case
\[
    \Pp(U\le u\mid X=x)=u.
\]
Thus $U\mid X=x\sim\Unif(0,1)$ for $P_X$-almost every $x$, and therefore $U$ is independent of $X$.

It remains to verify that $Q_0(X,U)=Y$ almost surely. Fix $x$. If $y$ is an atom of $F_x$, then conditional on $X=x$ and $Y=y$, \( U\in\bigl(F_x(y-),F_x(y)\bigr] \) almost surely, and hence the defining property of the generalized inverse gives $Q_0(x,U)=y$. At non-atomic points, $U=F_x(y)$, and \( Q_0\{x,F_x(Y)\}=Y \) holds $P_0(\cdot\mid x)$-almost surely. Any failure can occur only on intervals over which $F_x$ is constant, which have zero $P_0(\cdot\mid x)$-probability. Therefore,
\[
Q_0(X,U)=Y
    \qquad\text{almost surely}.
\]

Finally, let $U'\sim\Unif(0,1)$ be independent of $X$. For $P_X$-almost every $x$ and every $y\in\R$,
\[
    \Pp\{Q_0(X,U')\le y\mid X=x\}
=
    \Pp\{U'\le F_x(y)\}
= F_x(y).
\]
Thus
\(
Q_0(X,U')\mid X=x\sim P_0(\cdot\mid x),
\)
which completes the proof.
\end{proof}

\subsection{Proof of Lemma~\ref{lemma:monotone-uniqueness}}
\begin{proof}
Fix $x$ outside a $P_X$-null set for which the stated monotonicity and distributional equality hold, and let $h(\tau)=g_1(x,\tau)$. Denote by $H$ the CDF of $h(U)$ for $U\sim\Unif(0,1)$. By assumption, $H(y)=F_0(y\mid x)$. We show that $h(\tau)=H^{-1}(\tau)$ at every continuity point $\tau\in(0,1)$ of $h$. Since $h$ is nondecreasing, $h(u)\le h(\tau)$ for every $u\le\tau$, and therefore
\[
H\{h(\tau)\} =
    \Pp\{h(U)\le h(\tau)\}
    \ge
    \Pp(U\le\tau)
=
    \tau.
\]
Hence $H^{-1}(\tau)\le h(\tau)$.

Conversely, for any $\varepsilon>0$, continuity of $h$ at $\tau$ gives some $\delta\in(0,\tau)$ such that $h(\tau-\delta)>h(\tau)-\varepsilon$. By monotonicity, $h(u)>h(\tau)-\varepsilon$ for all $u\ge\tau-\delta$, so
\[
H\{h(\tau)-\varepsilon\}
    \le
    \Pp(U<\tau-\delta)
=
    \tau-\delta
<
    \tau.
\]
By the definition of the generalized inverse, $H^{-1}(\tau)\ge h(\tau)-\varepsilon$. Letting $\varepsilon\downarrow0$ yields $H^{-1}(\tau)\ge h(\tau)$, and hence
\[
h(\tau) = H^{-1}(\tau) = Q_0(x,\tau)
\]
at every continuity point of $h$.

A monotone real-valued function has at most countably many discontinuities. Therefore $g_1(x,\tau)=Q_0(x,\tau)$ for Lebesgue-almost every $\tau\in(0,1)$. Applying the same argument to $g_2$ gives $g_2(x,\tau)=Q_0(x,\tau)$ for Lebesgue-almost every $\tau$. Since the argument holds for $P_X$-almost every $x$, the claimed result follows.
\end{proof}

\section{Proofs for Section~\ref{sec:theory}}
\label{supp:proof_section4}

This section proves the scalar oracle approximation, the general MMD fixed-$m$ risk theorem, and the combined-loss and quantile-conversion results. Kernel-specific score localization is verified in Supplementary Section~\ref{supp:kernel-verification}, before it is invoked here. 
The arguments use the same common approximation oracle for both components of the combined objective.

\subsection{Common approximation oracle and notation}

\setcounter{assumption}{3}
\begin{assumption}[Control of quantile weights near the endpoints]
\label{ass:bounded-weighting}
Let $\{\Pi_n:n\ge2\}$ be a deterministic sequence of probability measures on $(0,1)$, each with a Lebesgue density $\pi_n$ that is continuous on the relative interior of its support (with endpoint jumps permitted) and zero outside that support. Let $0<\delta_n<1/2$ be deterministic and set $\mathcal J_n=[\delta_n,1-\delta_n]$. We assume that there exists a constant $K_w<\infty$ such that
\begin{equation}
\sup_{n\ge2}\sup_{\tau\in(0,1)\setminus\mathcal J_n}\pi_n(\tau)\le K_w.
\label{eq:weight-endpoint-control}
\end{equation}
\end{assumption}

\setcounter{assumption}{6}

\begin{lemma}[Common approximation oracle]
\label{lemma:interior-oracle-approximation}
Suppose Assumptions~\ref{ass:tail} and~\ref{ass:shared-increment-surface}
hold and $P_0(J\mid x)=1$ for every $x\in\cX$.
There exist constants $C_{\rm mid},C_{\rm int}>0$ such that,
for every even $M\ge2$ and $N\ge N_0$, there is one
$g_{M,N}^{\dagger,B}\in\cG_{M,N}^{J,\mathrm{surf}}$ satisfying
\[
    \mathcal C(g_{M,N}^{\dagger,B})
    \le
    C_{\rm mid}\frac{\log M}{M^2}
    +C_{\rm mid}\Lambda_M^2\varepsilon_N^2.
\]
Moreover, for every $0<\delta<1/2$ with $M\delta$ sufficiently large, the same oracle satisfies
\begin{equation}
    2\sup_{\delta\le\tau\le1-\delta}
    e_{g_{M,N}^{\dagger,B}}(\tau)
    \le
    C_{\rm int}
    \left\{
        \frac{1}{M^2\delta^2}
        +\Lambda_M^2\varepsilon_N^2
    \right\}.
    \label{eq:common-oracle-interior}
\end{equation}
The oracle does not depend on $\delta$ or on the weighting measure. In the compact case it is obtained by applying $T_I$ to the real-line oracle, with the same approximation constants.
Under Assumption~\ref{ass:kernel-score}, the same oracle satisfies
$D_K(g_{M,N}^{\dagger,B})\le\beta_K\mathcal C(g_{M,N}^{\dagger,B})$, where $\beta_K=C_w+L_R\overline p$.
\end{lemma}

\subsection{Bernstein and derivative-grid approximation}

Recall the shifted grid $\tau_{M,k}=(k+1/2)/(M+1)$, the gap midpoints $r_{M,k}=(k+1)/(M+1)$, and the central coefficient index $M/2$ from Section~\ref{subsec:architecture}. Write
\[
    g_M^\circ(x,\tau)=\sum_{k=0}^M Q_0(x,\tau_{M,k})b_{M,k}(\tau),\qquad h_M=(M+1)^{-1}.
\]
For fixed $x$, this benchmark is nondecreasing. Define
\[
    \Gamma_2(x):=\sup_{0<u<1}\{u(1-u)\}^2|\partial_{\tau\tau}Q_0(x,u)|,\qquad \Gamma_{2,\mathrm w}:=\E_X\Gamma_2(X).
\]
Equations~\eqref{eq:first-derivative-tail} and~\eqref{eq:relative-curvature} imply $\Gamma_2(x)\le L_0/\kappa$ uniformly. This weighted curvature bound allows integrated approximation even when the quantile values diverge at the endpoints.
\begin{lemma}[Bernstein approximation from shifted quantiles]
\label{lemma:bp-energy-approximation}
Suppose Assumption~\ref{ass:tail} holds and let $M\ge2$ be even. Then $g_M^\circ(x,\cdot)$ is nondecreasing for every $x$, and
\begin{equation*}
    \E_X\int_0^1
    |g_M^\circ(X,\tau)-Q_0(X,\tau)|\,d\tau
    \le
    \frac{1+\log(M+1)}{\kappa M}
    +
    \frac{2\Gamma_{2,\mathrm w}\log(2M+1)}{M}.
\end{equation*}
\end{lemma}

\begin{proof}[Proof of Lemma~\ref{lemma:bp-energy-approximation}]
Monotonicity follows immediately from the ordering of the coefficients $Q_0(x,\tau_{M,k})$. Fix $x\in\cX$ and write \(q(t)=Q_0(x,t).\) Put
\[
a_M=\frac{1}{2(M+1)}, \qquad s_M=\frac{M}{M+1}, \qquad q_M^{\rm sh}(t)=q(a_M+s_Mt).
\]
Let $\mathfrak B_M$ denote the ordinary degree-$M$ Bernstein operator,
\[
(\mathfrak B_M f)(t)=\sum_{k=0}^M f\left(\frac{k}{M}\right)b_{M,k}(t).
\]
Since
\[
q_M^{\rm sh}\left(\frac{k}{M}\right)=q\left(a_M+s_M\frac{k}{M}\right)=q\left(\frac{k+1/2}{M+1}\right),
\]
we have
\[
g_M^\circ(x,t)=(\mathfrak B_M q_M^{\rm sh})(t).
\]
Hence
\begin{equation*}
\int_0^1|g_M^\circ(x,t)-q(t)|dt
\le
\int_0^1|\mathfrak B_Mq_M^{\rm sh}(t)-q_M^{\rm sh}(t)|dt
+
\int_0^1|q_M^{\rm sh}(t)-q(t)|dt.
\end{equation*}

For a twice continuously differentiable $f$ on $[0,1]$, the representation
\[
f(s)=f(0)+sf'(0)+\int_0^1(s-u)_+f''(u)du
\]
and reproduction of affine functions by $\mathfrak B_M$ give
\[
\mathfrak B_Mf(t)-f(t)=\int_0^1K_M(t,u)f''(u)du,
\]
where
\[
K_M(t,u)=\mathfrak B_M\{(\cdot-u)_+\}(t)-(t-u)_+\ge0
\]
by Jensen's inequality. Direct integration of the Bernstein basis yields
\begin{equation*}
\int_0^1K_M(t,u)dt\le\frac{u(1-u)}{M+1}.
\end{equation*}
Indeed, writing $j=\lfloor Mu\rfloor$ and $\eta=Mu-j$ gives
\[
\frac{u(1-u)}{M+1}-\int_0^1K_M(t,u)dt
=
\frac{j(1-\eta)^2+(M-j-1)(j+\eta^2)}{2M^2(M+1)}
\ge0.
\]
Fubini's theorem therefore gives
\begin{equation*}
\int_0^1|\mathfrak B_Mf(t)-f(t)|dt
\le
\frac{1}{M+1}\int_0^1u(1-u)|f''(u)|du.
\end{equation*}

Applying this to $q_M^{\rm sh}$, changing variables $v=a_M+s_Mu$, and using the curvature envelope $\Gamma_2(x)$ defined before Lemma~\ref{lemma:bp-energy-approximation} yields
\begin{align*}
\int_0^1|\mathfrak B_Mq_M^{\rm sh}(t)-q_M^{\rm sh}(t)|dt
&\le
\frac{2\Gamma_2(x)\log(2M+1)}{M}.
\end{align*}

For the shifted-grid term,
\[
a_M+s_Mt-t=\frac{1/2-t}{M+1}.
\]
Since $q$ is increasing,
\[
|q_M^{\rm sh}(t)-q(t)|
=
\left|\int_t^{a_M+s_Mt}q'(v)dv\right|.
\]
Changing the order of integration gives
\begin{equation*}
\int_0^1|q_M^{\rm sh}(t)-q(t)|dt
=
\int_0^1\omega_M(v)q'(v)dv,
\end{equation*}
where
\[
\omega_M(v)=
\begin{cases}
v, &0\le v<a_M,\\[1mm]
(1/2-v)/M, &a_M\le v\le1/2,\\[1mm]
(v-1/2)/M, &1/2\le v\le1-a_M,\\[1mm]
1-v, &1-a_M<v\le1.
\end{cases}
\]
Using \eqref{eq:first-derivative-tail} in the preceding identity and symmetry about $1/2$ yields
\begin{align*}
\int_0^1|q_M^{\rm sh}(t)-q(t)|dt
&\le
\frac{2}{\kappa}\log\frac{2(M+1)}{2M+1}
+
\frac{1}{\kappa M}\log\frac{(M+1)^2}{2M+1}
\le
\frac{1+\log(M+1)}{\kappa M}.
\end{align*}
Combining the decomposition above, the Bernstein-term bound, and the preceding shifted-grid bound, and then taking expectation over $X$, proves Lemma~\ref{lemma:bp-energy-approximation}.

\end{proof}

The network construction uses midpoint slope evaluations rather than the exact shifted coefficients. Its population counterpart has coefficients
\begin{equation}
    \beta_{M,M/2}^{\dagger}(x)=Q_0(x,1/2),\qquad \beta_{M,k+1}^{\dagger}(x)-\beta_{M,k}^{\dagger}(x)=h_M\partial_\tau Q_0(x,r_{M,k}),
    \label{eq:derivative-grid-coefficients}
\end{equation}
and $g_M^\dagger(x,\tau)=\sum_{k=0}^M\beta_{M,k}^\dagger(x)b_{M,k}(\tau)$. The next lemma controls both the probability level of each reconstructed coefficient and the integrated discrepancy from $g_M^\circ$.
\begin{lemma}[Midpoint reconstruction of the coefficient grid]
\label{lem:midpoint-grid-reconstruction}
Let $M\ge2$ be even and define $\beta_{M,0}^{\dagger},\ldots,\beta_{M,M}^{\dagger}$ by \eqref{eq:derivative-grid-coefficients}. Under Assumption~\ref{ass:tail}, there is a finite constant $C_{\rm grid}$, independent of $M$, such that
\begin{equation}
    \sup_{x\in\cX}\max_{0\le k\le M}
    \left|
        F_0\{\beta_{M,k}^{\dagger}(x)\mid x\}
        -
        \tau_{M,k}
    \right|
    \le
    \frac{C_{\rm grid}}{M+1},
    \label{eq:midpoint-grid-index}
\end{equation}
and
\begin{equation}
    \sup_{x\in\cX}
    \int_0^1
    |g_M^{\dagger}(x,\tau)-g_M^\circ(x,\tau)|\,d\tau
    \le
    C_{\rm grid}\frac{\log M}{M}.
    \label{eq:midpoint-grid-L1}
\end{equation}
\end{lemma}

\begin{proof}[Proof of Lemma~\ref{lem:midpoint-grid-reconstruction}]
Recall $h_M=(M+1)^{-1}$ from the derivative-grid construction. Fix $x\in\cX$, write $q(\tau)=Q_0(x,\tau)$. The coefficient error on the left of the anchor is exactly the composite midpoint error
\begin{equation}
    \beta_{M,k}^{\dagger}-q(\tau_{M,k})
    =
    \int_{\tau_{M,k}}^{1/2}q'(u)\,du
    -
    h_M\sum_{j=k}^{M/2-1}q'(r_{M,j}),
    \qquad k<M/2,
    \label{eq:midpoint-coefficient-error}
\end{equation}
and the right side is analogous.

Recall the fixed tail threshold $\tau_{\rm t}$ from \eqref{eq:eventual-tail-shape}. It is enough to consider $M$ such that $h_M\le \tau_{\rm t}/3$. For the finitely many smaller even degrees, the quantile-index error is at most one, while \eqref{eq:first-derivative-tail} uniformly bounds the derivative-grid coefficients and shifted quantiles. Their contributions to both asserted bounds can therefore be absorbed into a constant independent of $x$. From \eqref{eq:first-derivative-tail} and \eqref{eq:relative-curvature},
\[
    |q''(u)|
    \le
    \frac{L_0}{\kappa u^2(1-u)^2},
\]
so there is a finite $L_{\tau_{\rm t}}$, depending on $L_0$ but independent of $x$, such that $|q''(u)|\le L_{\tau_{\rm t}}$ on $[\tau_{\rm t}/2,1-\tau_{\rm t}/2]$.

Consider the left side. Since $r_{M,0}=h_M\le\tau_{\rm t}$ and $r_{M,M/2}>1/2>\tau_{\rm t}$, there is a unique $K\in\{0,\ldots,M/2-1\}$ such that $r_{M,K}\le\tau_{\rm t}<r_{M,K+1}$. The grid spacing gives $r_{M,K}>\tau_{\rm t}-h_M$, and hence
\[
    \tau_{M,K}=r_{M,K}-h_M/2>\tau_{\rm t}-3h_M/2\ge\tau_{\rm t}/2.
\]
Thus the midpoint remainder between $\tau_{M,K}$ and $1/2$ satisfies
\begin{equation}
    \delta_K
    :=
    \beta_{M,K}^{\dagger}-q(\tau_{M,K}),
    \qquad
    |\delta_K|
    \le
    \frac{h_M}{2}
    \int_{\tau_{M,K}}^{1/2}|q''(u)|\,du
    \le
    \frac{L_{\tau_{\rm t}} h_M}{2}.
    \label{eq:interior-anchor-midpoint-error}
\end{equation}
For $k<K$, distinguish the two monotonicity directions allowed by \eqref{eq:eventual-tail-shape}. If $q'$ is nonincreasing on the left tail, then
\begin{equation}
    \int_{\tau_{M,k}+h_M/2}^{\tau_{M,K}+h_M/2}q'(u)\,du
    \le
    h_M\sum_{j=k}^{K-1}q'(r_{M,j})
    \le
    \int_{\tau_{M,k}-h_M/2}^{\tau_{M,K}-h_M/2}q'(u)\,du.
    \label{eq:tail-midpoint-bracket}
\end{equation}
For the same tail reconstruction anchored exactly at $q(\tau_{M,K})$, write
\[
    \bar\beta_{M,k}:=q(\tau_{M,K})-h_M\sum_{j=k}^{K-1}q'(r_{M,j}).
\]
Equation~\eqref{eq:tail-midpoint-bracket} gives
\begin{align*}
\bar\beta_{M,k}
&\ge q(\tau_{M,k}-h_M/2)
    +q(\tau_{M,K})-q(\tau_{M,K}-h_M/2),\\
\bar\beta_{M,k}
&\le q(\tau_{M,k}+h_M/2)
    +q(\tau_{M,K})-q(\tau_{M,K}+h_M/2).
\end{align*}
By monotonicity of $q$, this places $\bar\beta_{M,k}$ between $q(\tau_{M,k}-h_M/2)$ and $q(\tau_{M,k}+h_M/2)$, with the endpoint interpreted by the corresponding support limit. The actual coefficient differs from this exactly anchored reconstruction by $\delta_K$. Because the density is bounded above by $\overline p$, the map $y\mapsto F_0(y\mid x)$ is $\overline p$-Lipschitz, and hence
\[
    \left|
        F_0(\beta_{M,k}^{\dagger}\mid x)-\tau_{M,k}
    \right|
    \le
    \frac{h_M}{2}+\overline p|\delta_K|
    \le
    \frac{1+\overline pL_{\tau_{\rm t}}}{2}h_M.
\]
If instead $q'$ is nondecreasing on the left tail, then it is uniformly bounded there by
\[
    q'(u)\le q'(\tau_{\rm t})\le\{\kappa\tau_{\rm t}(1-\tau_{\rm t})\}^{-1},
    \qquad 0<u\le\tau_{\rm t}.
\]
The composite midpoint rule for a monotone function therefore gives
\[
    \left|
      \int_{\tau_{M,k}}^{\tau_{M,K}}q'(u)\,du
      -h_M\sum_{j=k}^{K-1}q'(r_{M,j})
    \right|
    \le \frac{h_M}{2}\{q'(\tau_{M,K})-q'(\tau_{M,k})\}
    \le C_{\tau_{\rm t}}h_M.
\]
Together with \eqref{eq:interior-anchor-midpoint-error}, this yields $|\beta_{M,k}^{\dagger}-q(\tau_{M,k})|\le C_{\tau_{\rm t}}'h_M$ and hence the same $\m O(h_M)$ quantile-index error by the $\overline p$-Lipschitz property of the CDF. For $K\le k\le M/2$, \eqref{eq:midpoint-coefficient-error} and the same first-order midpoint remainder give $|\beta_{M,k}^{\dagger}-q(\tau_{M,k})|\le L_{\tau_{\rm t}} h_M/2$. The right tail is handled analogously: the shifted-integral bracket applies when $q'$ is nondecreasing toward the right endpoint, while a nonincreasing right-tail slope is uniformly bounded by $q'(1-\tau_{\rm t})$ and is controlled by the ordinary monotone midpoint bound. This proves \eqref{eq:midpoint-grid-index}.

For \eqref{eq:midpoint-grid-L1}, use nonnegativity and unit sum of the Bernstein basis together with $\int_0^1b_{M,k}(t)\,dt=h_M$:
\begin{equation*}
    \int_0^1|g_M^{\dagger}(x,t)-g_M^\circ(x,t)|\,dt
    \le
    h_M\sum_{k=0}^M
    |\beta_{M,k}^{\dagger}(x)-q(\tau_{M,k})|.
\end{equation*}
On the fixed interior, the coefficient error is $\m O(h_M)$. On any tail where the monotonicity direction makes $q'$ bounded toward the endpoint, the preceding ordinary midpoint argument gives a uniform $\m O(h_M)$ coefficient error. On a potentially divergent left tail, $q'$ is nonincreasing and \eqref{eq:tail-midpoint-bracket} together with \eqref{eq:interior-anchor-midpoint-error} shows that, for $k\ge1$,
\[
    |\beta_{M,k}^{\dagger}-q(\tau_{M,k})|
    \le
    |\delta_K|
    +
    \int_{k h_M}^{(k+1)h_M}q'(u)\,du
    \le
    C h_M+\frac{C}{k},
\]
where \eqref{eq:first-derivative-tail} is used in the last step. The analogous potentially divergent right-tail bound is $C h_M+C/(M-k)$. For the two extreme coefficients, the anchor bound and the harmonic sum of the derivative-grid increments give $|\beta_{M,0}^{\dagger}|+|\beta_{M,M}^{\dagger}|\le C\{1+\log M\}$, while \eqref{eq:first-derivative-tail} gives the same bound for $|q(\tau_{M,0})|+|q(\tau_{M,M})|$. Substitution into the preceding coefficient-sum bound and the harmonic-series bound $\sum_{j=1}^M j^{-1}\le1+\log M$ prove \eqref{eq:midpoint-grid-L1}.
\end{proof}

Coefficient calibration alone does not control an average on the coefficient-value scale. For $Z\sim\operatorname{Binomial}(M,t)$, Bernstein aggregation is an expectation over $Z$. If a nonlinear increasing function $L$ interpolates the coefficient sequence, its effective index is $L^{-1}\{\E L(Z)\}$, which need not equal $\E Z=Mt$. The following lemma bounds this shift. In its application, $L$ is the piecewise-linear interpolant of the derivative-grid coefficients, and its cellwise slopes are their positive adjacent gaps.
\begin{lemma}[Effective-index stability under Bernstein averaging]
\label{lem:discrete-logit-power-mean}
For $M\ge2$, set $\omega_{M,k}:=(k+1)/(M-k)$ for $k=0,\ldots,M-1$. Let $L:[0,M]\to\mathbb R$ be continuous, strictly increasing, and piecewise linear, with $L'(z)=d_k>0$ on $(k,k+1)$. Suppose, for a fixed $0\le L_0<\infty$,
\[
    \left|\log\frac{d_\ell}{d_k}\right|
    \le L_0\log\frac{\omega_{M,\ell}}{\omega_{M,k}},
    \qquad 0\le k<\ell\le M-1.
\]
If $Z\sim\operatorname{Binomial}(M,t)$ and $A_L(t):=L^{-1}\{\E L(Z)\}$, then there is a finite constant $C(L_0)$, independent of $M$, $t$, and $L$, such that
\begin{equation}
    |A_L(t)-Mt|\le C(L_0),\qquad 0\le t\le1.
    \label{eq:discrete-logit-power-mean}
\end{equation}
\end{lemma}

\begin{proof}[Proof of Lemma~\ref{lem:discrete-logit-power-mean}]
Put $r=\max\{1,\lceil L_0\rceil\}$. Let $H_\pm$ be continuous piecewise-linear functions on $[0,M]$, with $H_\pm(0)=0$ and cellwise slopes $\omega_{M,k}^{\pm r}$, and define $A_\pm(t)=H_\pm^{-1}\{\E H_\pm(Z)\}$. The slope comparison implies that $L\circ H_-^{-1}$ is convex and $L\circ H_+^{-1}$ is concave. Jensen's inequality therefore gives
\begin{equation}
    A_-(t)\le A_L(t)\le A_+(t).
    \label{eq:effective-index-sandwich}
\end{equation}
Since $\omega_{M,M-1-k}=\omega_{M,k}^{-1}$, reflection gives $A_+(t)=M-A_-(1-t)$. It suffices to bound $0\le a-A_-(t)$ for $a=Mt$. The cases $t=0,1$ are immediate. When $0<a<1$, concavity of $H_-$ gives $0\le A_-(t)\le a<1$.

Suppose now that $a\ge1$ and $0<t<1$. Set $j=\lfloor a\rfloor$, $\beta=M-j$, $v=Mt(1-t)$, and $c_k=\omega_{M,k}^{-r}$. Thus $c_k$ are the decreasing slopes of the concave function $H_-$, with $c_j>0$. Define its tangent remainder
\[
    R(z)=H_-(a)+c_j(z-a)-H_-(z)\ge0.
\]
Because $\E Z=a$ and every slope of $H_-$ between $A_-(t)$ and $a$ is at least $c_j$,
\begin{equation}
    0\le a-A_-(t)
    \le \frac{H_-(a)-\E H_-(Z)}{c_j}
    =\frac{\E R(Z)}{c_j}.
    \label{eq:effective-index-gap}
\end{equation}
For $k<j$, the slope ratios satisfy the exact identity
\[
    \left(\frac{c_k}{c_j}\right)^{1/r}-1
    =\frac{(M+1)(j-k)}{(k+1)\beta}.
\]
If $a/2\le z<a$ and $z$ is an integer, then $k+1\ge a/2$ for each cell $k$ between $z$ and $j$, and
\[
    \left(\frac{c_k}{c_j}\right)^{1/r}
    =\frac{j+1}{k+1}\left(1+\frac{j-k}{\beta}\right)
    \le4\left(1+\frac{|z-a|}{\beta}\right).
\]
The portion of the cell $(j,j+1)$ between $a$ and an integer endpoint contributes zero to $R$, since its slope is $c_j$; all other crossed cells are complete. Using $u^r-1\le r(u-1)u^{r-1}$ for $u\ge1$ and $\sum_{k=z}^{j-1}(j-k)=(j-z)(j-z+1)/2\le(a-z)^2$, we obtain
\[
\begin{aligned}
\frac{R(z)}{c_j}=\sum_{k=z}^{j-1}\left(\frac{c_k}{c_j}-1\right) \le 2r4^{r-1}\frac{M+1}{a\beta}\left(1+\frac{a-z}{\beta}\right)^{r-1}(a-z)^2.
\end{aligned}
\]
Here an empty sum is zero; the last inequality uses that $j-z$ is a nonnegative integer. For integers $z>a$ (the case $z=a$ is immediate), the corresponding slope ratios are at most one, and the identity
\[
    1-\left(\frac{c_k}{c_j}\right)^{1/r}
    =\frac{(M+1)(k-j)}{(k+1)\beta},\qquad k>j,
\]
Using $1-u^r\le r(1-u)$ for $0\le u\le1$, $k+1\ge a$, and $\sum_{k=j+1}^{z-1}(k-j)=(z-j-1)(z-j)/2\le(z-a)^2$, we obtain
\[
\frac{R(z)}{c_j} =\sum_{k=j+1}^{z-1}\left(1-\frac{c_k}{c_j}\right) \le r\frac{M+1}{a\beta}(z-a)^2.
\]
where $z-j-1$ is a nonnegative integer and $z-a\ge z-j-1$. Combining the two cases, for every integer $z\ge a/2$,
\begin{equation}
    \frac{R(z)}{c_j}
    \le C_r\frac{M+1}{a\beta}(z-a)^2
    \left(1+\frac{|z-a|}{\beta}\right)^{r-1}.
    \label{eq:effective-index-remainder}
\end{equation}

For a binomial variable, with $D=Z-a$, the standard centered-moment estimate gives $\E|D|^s\le C_s(v^{s/2}+v)$ for each fixed integer $s\ge2$. Since $\beta\ge\max\{1,v\}$, expansion of the integer power yields
\[
    \E\left[D^2\left(1+\frac{|D|}{\beta}\right)^{r-1}\right]
    \le C_r\sum_{\ell=0}^{r-1}
    \frac{v^{(\ell+2)/2}+v}{\beta^\ell}
    \le C_rv.
\]
Moreover, $\beta\ge M-a$ and $v=a(M-a)/M$, so $(M+1)v/(a\beta)\le3/2$. Hence the contribution of $\{Z\ge a/2\}$ to $\E R(Z)/c_j$ is bounded by $C_r$.

For the remaining integers $z<a/2$, monotonicity of the slopes gives
\[
    0\le\frac{R(z)}{c_j}
    \le a\frac{c_0}{c_j}
    =a\left(\frac{M(j+1)}{\beta}\right)^r
    \le a(a+1)^{2r},
\]
where $M/\beta\le j+1$. The binomial Chernoff bound $\Pp(Z<a/2)\le e^{-a/8}$ then implies
\[
    \E\left[\frac{R(Z)}{c_j}\mathbf 1\{Z<a/2\}\right]
    \le a(a+1)^{2r}e^{-a/8}\le C_r.
\]
Together with \eqref{eq:effective-index-gap}, this proves $0\le a-A_-(t)\le C_r$. Reflection and \eqref{eq:effective-index-sandwich} give the claimed bound, with $C(L_0)=C_r$.
\end{proof}

\begin{lemma}[Derivative-grid approximation]
\label{lemma:derivative-grid-approximation}
Suppose Assumption~\ref{ass:tail} holds, let $U\sim\Unif(0,1)$, and let $F_M^{\dagger}(\cdot\mid x)$ be the CDF induced by $g_M^{\dagger}(x,U)$. There is a finite constant $C_{\rm mid}$, depending only on the fixed constants in Assumption~\ref{ass:tail}, such that for every even $M\ge2$,
\begin{equation}
    \sup_{x\in\cX}\sup_{0\le\tau\le1}
    \left|F_0\{g_M^{\dagger}(x,\tau)\mid x\}-\tau\right|
    \le
    \frac{C_{\rm mid}}{M},
    \label{eq:derivative-grid-horizontal-bound}
\end{equation}
and
\begin{equation}
    \E_X\int_{\mathbb R}
    \{F_M^{\dagger}(y\mid X)-F_0(y\mid X)\}^2dy
    \le
    C_{\rm mid}\frac{\log M}{M^2}.
    \label{eq:derivative-grid-energy-bound}
\end{equation}
\end{lemma}
\begin{remark}
The first bound controls approximation error on the
probability scale, even when the conditional quantiles are
unbounded. The second gives the Bernstein approximation
term used in the risk bounds.
\end{remark}
\begin{proof}[Proof of Lemma~\ref{lemma:derivative-grid-approximation}]
Recall $h_M=(M+1)^{-1}$. Fix $x\in\cX$, write $q(u)=Q_0(x,u)$. Lemma~\ref{lem:midpoint-grid-reconstruction} gives
\begin{equation}
    \max_{0\le k\le M}
    \left|
        F_0\{\beta_{M,k}^{\dagger}(x)\mid x\}
        -\tau_{M,k}
    \right|
    \le
    C_{\rm grid}h_M,
    \label{eq:proof-derivative-grid-node-index}
\end{equation}
which supplies the nodewise quantile-index calibration used below.

We next propagate this nodewise index control through the Bernstein average without discarding the derivative-grid structure. Define the continuous piecewise-linear interpolant $L_M^{\dagger}:[0,M]\to\mathbb R$ by
\[
    L_M^{\dagger}(k)=\beta_{M,k}^{\dagger}(x),
    \qquad k=0,\ldots,M.
\]
On the cell $(k,k+1)$,
\begin{equation}
    (L_M^{\dagger})'(z)
    =
    \beta_{M,k+1}^{\dagger}(x)-\beta_{M,k}^{\dagger}(x)
    =
    h_Mq'(r_{M,k})
    >0.
    \label{eq:derivative-grid-piecewise-slope}
\end{equation}
Hence $L_M^{\dagger}$ is strictly increasing. If $Z\sim\operatorname{Binomial}(M,t)$, then
\(
    g_M^{\dagger}(x,t)
    =
    \E L_M^{\dagger}(Z).
\)
Let
\(
    A_M^{\dagger}(t):=(L_M^{\dagger})^{-1}\{\E L_M^{\dagger}(Z)\}.
\)
We show that $A_M^{\dagger}(t)$ differs from $Mt$ by at most a constant independent of $M,t$, and $x$.

For $k=0,\ldots,M-1$, set
\[
    \omega_{M,k}
    =
    \frac{r_{M,k}}{1-r_{M,k}}
    =
    \frac{k+1}{M-k},
    \qquad
    d_k:=h_Mq'(r_{M,k}).
\]
Since $q'>0$, the relative-curvature condition \eqref{eq:relative-curvature} implies
\[
    \left|\frac{d}{du}\log q'(u)\right|
    =\frac{|q''(u)|}{q'(u)}
    \le\frac{L_0}{u(1-u)},\qquad 0<u<1.
\]
Recall that $d_k=h_Mq'(r_{M,k})$ and $\omega_{M,k}=r_{M,k}/(1-r_{M,k})$. For $k<\ell$, integrating between the two gap midpoints therefore gives
\[
    \left|\log\frac{d_\ell}{d_k}\right|
    =\left|\log\frac{q'(r_{M,\ell})}{q'(r_{M,k})}\right|
    =\left|\int_{r_{M,k}}^{r_{M,\ell}}\frac{q''(u)}{q'(u)}\,du\right| \le L_0\int_{r_{M,k}}^{r_{M,\ell}}\frac{du}{u(1-u)} 
    =L_0\log\frac{\omega_{M,\ell}}{\omega_{M,k}}.
\]
Therefore Lemma~\ref{lem:discrete-logit-power-mean} applies directly to $L_M^{\dagger}$ and gives $|A_M^{\dagger}(t)-Mt|\le C(L_0)$.

It remains to return from the coefficient-index scale to the true quantile-index scale. For any $z\in[0,M]$, let $k=\lfloor z\rfloor$, with $k=M-1$ when $z=M$. Since $L_M^{\dagger}$ is linear and increasing between consecutive coefficients, monotonicity of $F_0(\cdot\mid x)$ and \eqref{eq:proof-derivative-grid-node-index} imply
\begin{equation*}
    \left|
        F_0\{L_M^{\dagger}(z)\mid x\}
        -h_M(z+1/2)
    \right|
    \le
    (C_{\rm grid}+1)h_M.
\end{equation*}
Applying this with $z=A_M^{\dagger}(t)$ and using the preceding bound,
\begin{align}
    \left|
        F_0\{g_M^{\dagger}(x,t)\mid x\}-t
    \right| \le
    (C_{\rm grid}+1)h_M
    +h_M|A_M^{\dagger}(t)-Mt|
    +\left|
        \frac{Mt+1/2}{M+1}-t
    \right|\le
    C h_M.
    \label{eq:proof-derivative-grid-horizontal}
\end{align}
Taking the supremum over $x$ and $t$ and enlarging the constant proves \eqref{eq:derivative-grid-horizontal-bound}. The derivative-grid coefficients are strictly increasing by \eqref{eq:derivative-grid-piecewise-slope}, so $g_M^{\dagger}(x,\cdot)$ is strictly increasing. For $y$ in its range, write $y=g_M^{\dagger}(x,t)$. Then $F_M^{\dagger}(y\mid x)=t$, and \eqref{eq:proof-derivative-grid-horizontal} gives $|F_M^{\dagger}(y\mid x)-F_0(y\mid x)|\le C/M$. For $y$ below or above the range of $g_M^{\dagger}(x,\cdot)$, the same bound follows from \eqref{eq:proof-derivative-grid-horizontal} at $t=0$ or $t=1$. Thus the horizontal bound also gives the intermediate CDF estimate
\begin{equation}
    \sup_{x,y}|F_M^\dagger(y\mid x)-F_0(y\mid x)|\le C/M.
    \label{eq:derivative-grid-cdf-bound}
\end{equation}

For the integrated quantile error, Lemma~\ref{lem:midpoint-grid-reconstruction} and the fixed-$x$ estimates in the proof of Lemma~\ref{lemma:bp-energy-approximation} apply uniformly in $x$, since $\Gamma_2(x)\le L_0/\kappa$. Hence
\begin{align*}
    \int_0^1
    |g_M^{\dagger}(x,t)-Q_0(x,t)|\,dt \le
    \int_0^1
    |g_M^{\dagger}(x,t)-g_M^\circ(x,t)|\,dt
    +
    \int_0^1
    |g_M^\circ(x,t)-Q_0(x,t)|\,dt \le
    C\frac{\log M}{M}.
\end{align*}
In particular,
\begin{equation}
    \E_X\int_0^1|g_M^\dagger(X,t)-Q_0(X,t)|\,dt\le C\frac{\log M}{M}.
    \label{eq:derivative-grid-L1-bound}
\end{equation} The logarithmic envelope \eqref{eq:first-derivative-tail} gives finite first moments, so the one-dimensional Wasserstein identity yields
\[
    \int_{\mathbb R}
    |F_M^{\dagger}(y\mid x)-F_0(y\mid x)|\,dy
    =
    \int_0^1
    |g_M^{\dagger}(x,t)-Q_0(x,t)|\,dt.
\]
Combining this identity with the Kolmogorov bound above,
\[
    \int_{\mathbb R}
    \{F_M^{\dagger}(y\mid x)-F_0(y\mid x)\}^2\,dy
    \le
    \frac{C}{M}
    \int_0^1
    |g_M^{\dagger}(x,t)-Q_0(x,t)|\,dt
    \le
    C\frac{\log M}{M^2}.
\]
Taking expectation over $X$ and enlarging the common constant gives \eqref{eq:derivative-grid-energy-bound}.
\end{proof}

\subsection{Shared-surface approximation and the common oracle}

The next deterministic bound translates errors in the anchor and the one shared surface into coefficient errors. The same reconstruction map will also be used to transfer a network cover to a generator cover.
\begin{lemma}[Stability of shared-surface reconstruction]
\label{lem:shared-surface-reconstruction}
Let $M\ge2$ be even. Suppose an anchor approximation $\widetilde A$ and one nonnegative surface approximation $\widetilde s$ satisfy
\[
    \sup_x|\widetilde A(x)-Q_0(x,1/2)|\le\varepsilon,
    \qquad
    \max_{0\le k<M}\sup_x
    |\widetilde s(x,r_{M,k})-s^\star(x,r_{M,k})|
    \le\varepsilon.
\]
Reconstruct $\widetilde\beta_0,\ldots,\widetilde\beta_M$ through \eqref{eq:tail-rescaled-increment}--\eqref{eq:coefficient-reconstruction}, using $\widetilde s(x,r_{M,k})$ as the normalized surface output. Then
\begin{equation}
    \max_{0\le k\le M}\sup_x
    |\widetilde\beta_k(x)-\beta_{M,k}^{\dagger}(x)|
    \le
    \Lambda_M\varepsilon.
    \label{eq:shared-surface-reconstruction-bound}
\end{equation}
If $\widetilde g_M(x,\tau)=\sum_{k=0}^M\widetilde\beta_k(x)b_{M,k}(\tau)$, then
\[
    \sup_{x,\tau}
    |\widetilde g_M(x,\tau)-g_M^{\dagger}(x,\tau)|
    \le
    \Lambda_M\varepsilon.
\]
\end{lemma}

\begin{proof}[Proof of Lemma~\ref{lem:shared-surface-reconstruction}]
Using the central index $M/2$, write
\[
    e_A(x)=\widetilde A(x)-Q_0(x,1/2),
    \qquad
    e_j(x)=\widetilde s(x,r_{M,j})-s^\star(x,r_{M,j}).
\]
The derivative-grid oracle and the approximating sequence use the same reconstruction formula, so for $k<M/2$,
\[
    \widetilde\beta_k(x)-\beta_{M,k}^{\dagger}(x)
    =
    e_A(x)
    -
    \sum_{j=k}^{M/2-1}
    \frac{e_j(x)}{(M+1)w_{M,j}},
\]
and the analogous expression with a plus sign holds for $k>M/2$. The tail-rescaling weights satisfy
\begin{equation*}
    \frac{1}{(M+1)w_{M,j}}
    =
    \frac14
    \left(
        \frac{1}{j+1}
        +
        \frac{1}{M-j}
    \right),
\end{equation*}
and therefore
\begin{equation}
    \sum_{j=0}^{M/2-1}\frac{1}{(M+1)w_{M,j}}
    =
    \sum_{j=M/2}^{M-1}\frac{1}{(M+1)w_{M,j}}
    =
    \frac14H_M.
    \label{eq:proof-one-sided-harmonic}
\end{equation}
The assumed errors give \eqref{eq:shared-surface-reconstruction-bound}. The generator bound follows because the Bernstein basis functions are nonnegative and sum to one.
\end{proof}

\begin{proof}[Proof of Lemma~\ref{lemma:interior-oracle-approximation}]
We first prove the result for $J=\mathbb R$, with the reconstructed
Bernstein coefficients clipped to $[-B_M,B_M]$.
For $J=I$, we then apply $T_I$ to the resulting generator outputs
and show that this preserves both the CDF approximation bound
and the bound on check regret.

Choose the approximating pair $(A_N^\circ,S_N^\circ)\in\mathfrak H_N$ from Assumption~\ref{ass:shared-increment-surface}. Positivity of $s^\star$ and the Lipschitz property of the positive-part map give
\[
    \sup_x|A_N^\circ(x)-a^\star(x)|\vee\sup_{x,r}|[S_N^\circ(x,r)]_+-s^\star(x,r)|\le\varepsilon_N.
\]
Evaluate this single surface at the $M$ gap midpoints and reconstruct the coefficients. Denote the un-clipped coefficients by $\beta_{M,N,k}^\dagger$ and their Bernstein generator by $g_{M,N}^\dagger$. Lemma~\ref{lem:shared-surface-reconstruction} gives
\[
    \sup_x\max_k|\beta_{M,N,k}^\dagger(x)-\beta_{M,k}^\dagger(x)|\le\Lambda_M\varepsilon_N.
\]
The pair and its sparsity budget do not change when the evaluation grid changes.

We now clip the network coefficients. The true derivative-grid gaps satisfy
\[
    0<\beta_{M,k+1}^\dagger(x)-\beta_{M,k}^\dagger(x)\le\frac{1}{\kappa(M+1)r_{M,k}(1-r_{M,k})}.
\]
Summing on either side of the median anchor gives a bound $H_M/\kappa\le2\kappa^{-1}\log(2M+1)$. Hence $|\beta_{M,k}^\dagger(x)|\le B_M$. Projection onto $[-B_M,B_M]$ cannot increase distance to these coefficients. Define
\[
    \beta_{M,N,k}^{\dagger,B}(x):=\operatorname{clip}_{B_M}\{\beta_{M,N,k}^\dagger(x)\},\qquad g_{M,N}^{\dagger,B}(x,\tau):=\sum_{k=0}^M\beta_{M,N,k}^{\dagger,B}(x)b_{M,k}(\tau).
\]
The Bernstein basis is nonnegative and sums to one, so
\begin{equation}
    \|g_{M,N}^{\dagger,B}-g_M^\dagger\|_\infty\le\Lambda_M\varepsilon_N.
    \label{eq:proof-common-oracle-network}
\end{equation}
This establishes approximation within the clipped candidate class, not merely in the larger unbounded construction.

To convert this comparison to CDF error, the density upper bound gives $\partial_\tau Q_0\ge\overline p^{-1}$. The Bernstein derivative identity yields
\[
    \partial_\tau g_M^\dagger(x,\tau)=\frac{M}{M+1}\sum_{k=0}^{M-1}\partial_\tau Q_0(x,r_{M,k})b_{M-1,k}(\tau)\ge\frac{M}{(M+1)\overline p}=:c_M.
\]
Consequently the CDF $F_M^\dagger$ induced by $g_M^\dagger(x,U)$ is globally $c_M^{-1}$-Lipschitz. Write $F_{M,N}^{\dagger,B}$ for the CDF induced by the clipped network oracle and $e_N=\Lambda_M\varepsilon_N$. Equation~\eqref{eq:proof-common-oracle-network} gives
\[
    F_M^\dagger(y-e_N\mid x)\le F_{M,N}^{\dagger,B}(y\mid x)\le F_M^\dagger(y+e_N\mid x).
\]
Thus their CDF sup-distance is at most $e_N/c_M$, while the monotone coupling and the one-dimensional Wasserstein identity bound their CDF $L^1$ distance by $e_N$. Multiplication gives
\[
    \E_X\int_{\mathbb R}(F_{M,N}^{\dagger,B}-F_M^\dagger)^2\,dy\le\frac{M+1}{M}\overline p\,\Lambda_M^2\varepsilon_N^2.
\]
Combining this bound with Lemma~\ref{lemma:derivative-grid-approximation} and $(a+b)^2\le2a^2+2b^2$ proves the global CDF bound in Lemma~\ref{lemma:interior-oracle-approximation}. No slope lower bound is required for the clipped network map itself.

For the interior assertion, fix $0<\delta<1/2$ and suppose $M\delta>2C_{\rm mid}+1$. For $\tau\in[\delta,1-\delta]$, put $v=F_0\{g_M^\dagger(x,\tau)\mid x\}$. The horizontal bound gives
\[
    |v-\tau|\le C_{\rm mid}/M\le\delta/2,\qquad v\in[\delta/2,1-\delta/2].
\]
In particular $0<v<1$, so $g_M^\dagger(x,\tau)=Q_0(x,v)$. On this enlarged interval, \eqref{eq:first-derivative-tail} implies $Q_0'(x,u)\le4/(\kappa\delta)$. Therefore
\begin{equation}
    \sup_{x,\,\delta\le\tau\le1-\delta}|g_M^\dagger(x,\tau)-Q_0(x,\tau)|\le\frac{4C_{\rm mid}}{\kappa M\delta}.
    \label{eq:proof-interior-derivative-grid-value}
\end{equation}
Combining with \eqref{eq:proof-common-oracle-network} gives
\begin{equation}
    \sup_{x,\,\delta\le\tau\le1-\delta}|g_{M,N}^{\dagger,B}(x,\tau)-Q_0(x,\tau)|\le\frac{4C_{\rm mid}}{\kappa M\delta}+\Lambda_M\varepsilon_N.
    \label{eq:proof-interior-common-value}
\end{equation}
For the conditional levelwise regret $e_x(u;a)$ defined above, the density upper bound makes $F_0(\cdot\mid x)$ globally $\overline p$-Lipschitz, and the check-regret identity gives
\[
    e_x(u;a)=\int_{Q_0(x,u)}^a\{F_0(y\mid x)-u\}\,dy\le\frac{\overline p}{2}|a-Q_0(x,u)|^2.
\]
Apply this at $a=g_{M,N}^{\dagger,B}(x,u)$, take expectation over $X$, and use \eqref{eq:proof-interior-common-value}. Choosing $C_{\rm int}$ large enough gives \eqref{eq:common-oracle-interior}, including its factor of two, with $C_{\rm int}$ independent of $\delta,M,N$. The construction preceded the choice of $\delta$, so the same oracle works for all admissible intervals.

For $J=I$, let $h_{M,N}$ be the real-line oracle constructed
above and set $g_{M,N}^{\dagger,B}=T_I\circ h_{M,N}$.
This map belongs to $\cG_{M,N}^{I,\mathrm{surf}}$ and is
continuous and nondecreasing in its second argument.
Since $Y\in I$ almost surely,
$\rho_u\{Y-T_I(z)\}\le\rho_u(Y-z)$ for every $u\in(0,1)$
and $z\in\mathbb R$. Consequently,
$e_{g_{M,N}^{\dagger,B}}(u)\le e_{h_{M,N}}(u)$, which
preserves \eqref{eq:common-oracle-interior}.

Moreover, for every $x\in\cX$,
$F_{g_{M,N}^{\dagger,B}}(y\mid x)=F_{h_{M,N}}(y\mid x)$
for $y\in(a,b)$, while the projected and true conditional CDFs
agree outside $I$. Hence
\[
\begin{aligned}
\mathcal C(g_{M,N}^{\dagger,B})
&=\E_X\int_a^b
  \{F_{h_{M,N}}(y\mid X)-F_0(y\mid X)\}^2\,dy\\
&\le\E_X\int_{\mathbb R}
  \{F_{h_{M,N}}(y\mid X)-F_0(y\mid X)\}^2\,dy
=\mathcal C(h_{M,N}).
\end{aligned}
\]
The established real-line bound therefore gives the claimed
CDF approximation rate with the same constants.
Under Assumption~\ref{ass:kernel-score},
Lemma~\ref{lem:kernel-cdf-form} gives
$D_K(g_{M,N}^{\dagger,B})\le
\beta_K\mathcal C(g_{M,N}^{\dagger,B})$
for either domain. This completes the proof.
\end{proof}

\subsection{Entropy and the finite-sample risk bound}

Covering numbers use centers in the class being covered. Thus the finite generator nets consist of admissible maps to which localization applies. We take $C_{\rm ent}\ge1$ by enlarging it if necessary.
\begin{lemma}[Entropy of the clipped shared-surface class]
\label{lem:shared-surface-entropy}
Under Assumption~\ref{ass:shared-increment-surface}, for every $0<\epsilon\le1$,
\begin{equation}
    \log\mathcal N
    \left(
        \epsilon,
        \cG_{M,N}^{J,\mathrm{surf}},
        \|\cdot\|_\infty
    \right)
    \le
    C_{\rm ent}
    N(\log N)^{\xi_2}
    \log\left(
        \frac{C_{\rm ent}\Lambda_M}{\epsilon}
    \right).
    \label{eq:shared-surface-entropy}
\end{equation}
\end{lemma}

\begin{proof}[Proof of Lemma~\ref{lem:shared-surface-entropy}]
Take an $\eta$-cover of the pair class $\mathfrak H_N$ under the metric in Assumption~\ref{ass:shared-increment-surface}. If both the anchor and surface outputs of two systems differ by at most $\eta$ uniformly, the positive-part map is $1$-Lipschitz and the reconstruction identity \eqref{eq:proof-one-sided-harmonic} gives
\(
    \|g-\widetilde g\|_\infty
    \le
    \Lambda_M\eta.
\)
Coefficient clipping and $T_J$ are $1$-Lipschitz. Therefore an $(\epsilon/\Lambda_M)$-cover of $\mathfrak H_N$ induces an
$\epsilon$-cover of $\cG_{M,N}^{J,\mathrm{surf}}$.
Since $\Lambda_M\ge1$, Assumption~\ref{ass:shared-increment-surface} with $\eta=\epsilon/\Lambda_M\le1$ proves \eqref{eq:shared-surface-entropy}. Repeated evaluation of the same surface at the $M$ gap locations introduces no additional trainable function and therefore no multiplicative factor $M$ in the entropy bound. The degree $M$ enters only through the deterministic Lipschitz factor $\Lambda_M$.
\end{proof}

The common approximation oracle from Lemma~\ref{lemma:interior-oracle-approximation}, the score conditions verified in Supplementary Section~\ref{supp:kernel-verification}, and the entropy bound in Lemma~\ref{lem:shared-surface-entropy} can now be assembled. Define
\begin{align}
\Delta_{M,N}&:=C_{\rm mid}\left\{\frac{\log M}{M^2}
+\Lambda_M^2\varepsilon_N^2\right\},\nonumber\\
u_{n,M,N}(t)&:=\frac{t+\log2+C_{\rm ent}N(\log N)^{\xi_2}\log\{C_{\rm ent}\Lambda_Mn\}}n.
\label{eq:statistical-complexity-main}
\end{align}
Here $C_{\rm mid}$ is from Lemma~\ref{lemma:interior-oracle-approximation}, $\Delta_{M,N}$ bounds the oracle's CDF error, and $u_{n,M,N}(t)$ is the normalized entropy and confidence term.

\begin{lemma}[General finite-sample MMD and combined-risk bound]
\label{lemma:explicit-combined-ERM-bound}
Suppose Assumptions~\ref{ass:tail}, \ref{ass:shared-increment-surface}, and \ref{ass:kernel-score} hold. Fix $\lambda\ge0$. If $\lambda>0$, also impose Assumption~\ref{ass:bounded-weighting} and $M\delta_n>2C_{\rm mid}+1$. 
Let $\widehat g_{\lambda,\Pi_n,K,M,N,m}$ be the estimator defined in Section~\ref{subsec:combined-theory};
for $\lambda=0$ interpret it as the pure MMD approximate minimizer. Then, for every $t>0$, $m\ge2$, $N\ge N_0$, and even $M\ge2$, with probability at least $1-e^{-t}$,
\begin{align}
\mathcal E_{\lambda,\Pi_n,K}(\widehat g_{\lambda,\Pi_n,K,M,N,m})\le{}&\frac53\left[\left({\beta_K}+\frac{\lambda K_w}2\right)\Delta_{M,N}+\frac{\lambda C_{\rm int}}2\left\{\frac1{M^2\delta_n^2}+\Lambda_M^2\varepsilon_N^2\right\}\right]\nonumber\\
&+\left\{\frac83\left(1+\frac2m\right)A_{\lambda,K,M}+\frac89G_{\lambda,K,M}\right\}u_{n,M,N}(t)+\frac{7L_{\lambda,K}}{3n}+\frac43\varepsilon_{{\rm opt},n}.
\label{eq:explicit-main-bound}
\end{align}
Here $K_w$ is the endpoint density bound in Assumption~\ref{ass:bounded-weighting}. When $\lambda=0$, the weighting and interior-oracle terms vanish, and the statement applies to pure MMD without a weighting assumption. All kernel-specific score constants are derived in Lemma~\ref{lem:energy-check-verification} and Lemma~\ref{lemma:localized-combined-variance}.
\end{lemma}

\begin{proof}
Write $\mathcal E(g)=\mathcal E_{\lambda,\Pi_n,K}(g)$ and let $g^\dagger=g_{M,N}^{\dagger,B}$ be the common oracle. Its MMD risk satisfies $D_K(g^\dagger)\le \beta_K\Delta_{M,N}$ by Lemmas~\ref{lem:kernel-cdf-form} and~\ref{lemma:interior-oracle-approximation}. For $\lambda>0$, split the weighted check regret between $\mathcal J_n$ and its complement. The endpoint bound $\pi_n\le K_w$ outside $\mathcal J_n$, the CDF--check identity \eqref{eq:energy-check-identity}, and the interior bound \eqref{eq:common-oracle-interior} give
\begin{align}
e_{\Pi_n}(g^\dagger)&=\int_{\mathcal J_n^c}e_{g^\dagger}(u)\pi_n(u)\,du+\int_{\mathcal J_n}e_{g^\dagger}(u)\pi_n(u)\,du\nonumber\\
&\le\frac{K_w}{2}\Delta_{M,N}+\frac{C_{\rm int}}2\left\{\frac1{M^2\delta_n^2}+\Lambda_M^2\varepsilon_N^2\right\}.
\label{eq:proof-weighted-oracle}
\end{align}
Consequently,
\begin{equation}
\mathcal E(g^\dagger)\le\left({\beta_K}+\frac{\lambda K_w}2\right)\Delta_{M,N}+\frac{\lambda C_{\rm int}}2\left\{\frac1{M^2\delta_n^2}+\Lambda_M^2\varepsilon_N^2\right\}.
\label{eq:proof-combined-oracle-bound}
\end{equation}
This argument uses one oracle for both components; separate minimizers would not suffice.

For a deterministic comparator $g^\dagger$, let $V_i(g)=\ell_{\lambda,\Pi_n,K,m}(g;Z_i)-\ell_{\lambda,\Pi_n,K,m}(g^\dagger;Z_i)$, with the row score defined in Supplementary Section~\ref{supp:kernel-verification}. Let $P$ and $P_n$ denote expectation and the sample mean over independent observation rows $Z_i=(X_i,Y_i,U_{i1},\ldots,U_{im})$. The common auxiliary bank and Lemma~\ref{lemma:localized-combined-variance} imply
\[
\Var\{V_i(g)\}\le c_mA_{\lambda,K,M}\{\mathcal E(g)+\mathcal E(g^\dagger)\},\qquad |V_i(g)|\le G_{\lambda,K,M},\qquad c_m:=1+2/m.
\]
The variance bound is the law-of-total-variance bound \eqref{eq:total-row-variance}: the conditional mean contributes at most $A_{\lambda,K,M}$ times the sum of risks, and the conditional order-two U-statistic variance contributes at most $2A_{\lambda,K,M}/m$ times that sum. In particular the stochastic bound remains uniform for every fixed $m\ge2$.

Choose an $\epsilon$-net $\{g_1,\dots,g_L\}$ of the clipped class, with its centers in the class. For $s=t+\log(2L)$, Bernstein's inequality and a union bound imply, simultaneously over the net with probability at least $1-e^{-t}$,
\begin{align*}
(P-P_n)V(g_j)&\le\sqrt{\frac{2c_mA_{\lambda,K,M}\{\mathcal E(g_j)+\mathcal E(g^\dagger)\}s}{n}}+\frac{2G_{\lambda,K,M}s}{3n}\\
&\le\frac14\{\mathcal E(g_j)+\mathcal E(g^\dagger)\}+\left(2c_mA_{\lambda,K,M}+\frac23G_{\lambda,K,M}\right)\frac{s}{n}.
\end{align*}
For the last step use $\sqrt{2a x}\le x/4+2a$ with $a=c_mA_{\lambda,K,M}s/n$. Let $g_j$ be within $\epsilon$ of the empirical minimizer. The score Lipschitz bound gives
\[
P_nV(g_j)\le\varepsilon_{{\rm opt},n}+L_{\lambda,K}\epsilon,\qquad \mathcal E(\widehat g)\le\mathcal E(g_j)+L_{\lambda,K}\epsilon.
\]
Since $PV(g_j)=\mathcal E(g_j)-\mathcal E(g^\dagger)$, rearranging the two inequalities yields
\[
\mathcal E(\widehat g)\le\frac53\mathcal E(g^\dagger)+\left\{\frac83c_mA_{\lambda,K,M}+\frac89G_{\lambda,K,M}\right\}\frac{s}{n}+\frac73L_{\lambda,K}\epsilon+\frac43\varepsilon_{{\rm opt},n}.
\]
Set $\epsilon=n^{-1}$. Lemma~\ref{lem:shared-surface-entropy} gives $s/n\le u_{n,M,N}(t)$. Insert the common-oracle bound \eqref{eq:proof-combined-oracle-bound} to prove \eqref{eq:explicit-main-bound}. The clipped reference is used in the diagonal and check-score calculations; it need not minimize the full kernel risk. The comparator in the concentration argument is the common admissible oracle.
\end{proof}

\subsection{Completion of the scalar MMD rate}
\label{supp:scalar-completion}

\begin{proof}[Proof of Theorem~\ref{thm:energy-ERM-rate}]
Set $\lambda=0$, $t=c\log n$ in Lemma~\ref{lemma:explicit-combined-ERM-bound}. The weighted terms disappear, and Lemmas~\ref{lem:kernel-cdf-form} and~\ref{lemma:interior-oracle-approximation} control the common oracle's MMD risk. Lemma~\ref{lem:energy-check-verification} gives $A_{K,M}+G_{K,M}\lesssim\log M$ and $L_K\lesssim1$, while \eqref{eq:shared-surface-entropy} controls the cover. Using $\Lambda_M\lesssim\log M$ and $\varepsilon_N=C_{\rm app}N^{-\gamma}(\log N)^{\xi_1}$ yields \eqref{eq:energy-main-bound}, including the row-variance factor $1+2/m$.
\end{proof}

\begin{proof}[Proof of Corollary~\ref{cor:optimized-energy-rate}]
With $N_n\asymp n^{1/(1+2\gamma)}$ and $M_n\asymp N_n^\gamma$, the approximation terms and the complexity term all have polynomial order $n^{-2\gamma/(1+2\gamma)}$, up to logarithms. The confidence term is of smaller polynomial order. Taking $\chi=2+\max\{2\xi_1,\xi_2\}$ proves \eqref{eq:optimized-energy-rate}.
\end{proof}

\subsection{Global MMD and CDF-error guarantees for combined training}
\label{supp:combined-global-rate}

\begin{theorem}[Global distributional risk for combined training]
\label{thm:combined-global-energy-rate}
Suppose Assumptions~\ref{ass:tail}, \ref{ass:shared-increment-surface}, \ref{ass:kernel-score}, and \ref{ass:bounded-weighting} hold, with fixed $\lambda>0$. For $c>0$, $n\ge2$, $m\ge2$, even $M\ge2$, $N\ge N_0$, and $M\delta_n$ sufficiently large, with probability at least $1-n^{-c}$,
\begin{equation}
\begin{aligned}
\mathcal C(\widehat g_{\lambda,\Pi_n,K,M,N,m})\le\frac{C_{K,\lambda}}{\alpha_K}\bigg\{&\frac{\log M}{M^2}+\frac{\lambda}{M^2\delta_n^2}+(\log M)^2N^{-2\gamma}(\log N)^{2\xi_1}\\
&+\left(1+\frac2m\right)\log M\frac{N(\log N)^{\xi_2}\log(n\Lambda_M)+c\log n}{n}+\varepsilon_{{\rm opt},n}\bigg\}.
\label{eq:shared-surface-main-bound}
\end{aligned}
\end{equation}
The same right-hand side without $1/\alpha_K$ controls $\mathcal E_{\lambda,\Pi_n,K}(\widehat g)$ and hence $D_K(\widehat g)$. If $\delta_n\ge c_0n^{-\iota}$ with $c_0>0$, $\iota\ge0$, choose
\begin{equation}
N_n=\lceil n^{1/(1+2\gamma)}\rceil,\qquad M_n=2\left\lceil\frac{\delta_n^{-1}N_n^\gamma}{2}\right\rceil.
\label{eq:optimal-M-N}
\end{equation}
Then the global MMD, combined, and CDF errors converge at the same polynomial order $n^{-\nu_\star}$, up to logarithms and additive optimization error. The constants may depend on the fixed regularity, network, and endpoint-bound constants and on $K,\lambda,c_0,\iota$ but not on $m,n$ or the density height within $\mathcal J_n$.
\end{theorem}

\begin{proof}
Apply Lemma~\ref{lemma:explicit-combined-ERM-bound} with $t=c\log n$. Because $\lambda$ is fixed, $A_{\lambda,K,M}+G_{\lambda,K,M}\lesssim_{K,\lambda}\log M$ and $L_{\lambda,K}\lesssim_{K,\lambda}1$. The bound on $\mathcal E_{\lambda,\Pi_n,K}(\widehat g)$ is therefore
\begin{equation}
\begin{aligned}
\mathcal E_{\lambda,\Pi_n,K}(\widehat g)\le C_{K,\lambda}\bigg\{&\frac{\log M}{M^2}+\frac{\lambda}{M^2\delta_n^2}+(\log M)^2N^{-2\gamma}(\log N)^{2\xi_1}\\
&+\left(1+\frac2m\right)\log M\frac{N(\log N)^{\xi_2}\log(n\Lambda_M)+c\log n}{n}+\varepsilon_{{\rm opt},n}\bigg\}.
\label{eq:combined-risk-intermediate}
\end{aligned}
\end{equation}
The distributional term satisfies $D_K\le\mathcal E_{\lambda,\Pi_n,K}$, while Lemma~\ref{lem:kernel-cdf-form} gives $\alpha_K\mathcal C\le D_K$. Dividing the bound by $\alpha_K$ proves \eqref{eq:shared-surface-main-bound}.

With the indicated $M_n,N_n$, we have $M_n\delta_n\asymp N_n^\gamma$, so $(M_n\delta_n)^{-2}\lesssim N_n^{-2\gamma}$ and $N_n^{-2\gamma}\asymp N_n/n\asymp n^{-\nu_\star}$. The polynomial lower bound on $\delta_n$ yields $\log M_n=O(\log n)$, and the logarithmic power is bounded by $\chi=2+\max\{2\xi_1,\xi_2\}$. Hence
\begin{equation}
\mathcal E_{\lambda,\Pi_n,K}(\widehat g_{\lambda,\Pi_n,K,M_n,N_n,m})\le C_{K,\lambda}\left\{(1+c)\left(1+\frac2m\right)n^{-\nu_\star}(\log n)^\chi+\varepsilon_{{\rm opt},n}\right\}.
\label{eq:optimized-combined-risk}
\end{equation}
This is the same high-probability event used for quantile conversion, so no additional union bound is needed. For $\lambda=0$, take $M_n=2\lceil N_n^\gamma/2\rceil$ without an endpoint sequence.
\end{proof}

\subsection{Quantile curvature and uniform error conversion}
\label{supp:quantile-conversion}

The global-risk argument is complete. We now convert the intermediate combined-risk guarantee into quantile error. Unlike variance localization, this conversion requires a weight lower bound on the target interval and explicitly depends on its location. The CDF separation lemma supplies the following check-regret lower bound.
\begin{lemma}[Check-regret curvature under tail regularity]
\label{lem:check-regret-curvature}
Suppose Assumption~\ref{ass:tail} holds. Fix $x\in\cX$ and $u\in(0,1)$, write $q=Q_0(x,u)$, and let $a\in\mathbb R$. Define
\[
    e_x(u;a)
    :=
    \E\!\left[\rho_u(Y-a)-\rho_u(Y-q)\mid X=x\right].
\]
Then
\begin{equation}
    e_x(u;a)
    \ge
    \frac{\kappa u(1-u)}{2+\kappa|a-Q_0(x,u)|}
    \{a-Q_0(x,u)\}^2.
    \label{eq:check-regret-lower-tool}
\end{equation}
The bound is valid for either sign of $a-Q_0(x,u)$ and also when the interpolation between $q$ and $a$ leaves the interior of a bounded conditional support, with the density extended by zero as in Assumption~\ref{ass:tail}.
\end{lemma}

\begin{proof}[Proof of Lemma~\ref{lem:check-regret-curvature}]
Fix $x\in\cX$ and $u\in(0,1)$, and write
\[
    q=Q_0(x,u),
    \qquad
    \delta=a-q,
    \qquad
    g_t=q+t\delta,
    \qquad
    w_t=F_0(g_t\mid x).
\]
Absolute continuity of $F_0(\cdot\mid x)$ and $F_0(q\mid x)=u$ give
\[
    e_x(u;a)
    =
    \int_q^a\{F_0(y\mid x)-u\}\,\dd y
    =
    \delta\int_0^1(w_t-u)\,dt.
\]
If $\delta=0$, the desired bound is immediate. Otherwise, monotonicity of $F_0(\cdot\mid x)$ implies that $w_t-u$ has the same sign as $\delta$, and therefore \(e_x(u;a) = |\delta|\int_0^1|w_t-u|\,dt\).
Applying \eqref{eq:proof-logistic-endpoint} to $g_t=q+t\delta$ gives \(|w_t-u| \ge u(1-u)\{1-e^{-\kappa|\delta|t}\}.\)
Hence, by \eqref{eq:elementary-exp-ratio},
\begin{align*}
    e_x(u;a) \ge
    |\delta|u(1-u)
    \int_0^1\{1-e^{-\kappa|\delta|t}\}\,dt =
    |\delta|u(1-u)
    \left[
        1-\frac{1-e^{-\kappa|\delta|}}{\kappa|\delta|}
    \right] \ge
    \frac{\kappa u(1-u)}{2+\kappa|\delta|}\,\delta^2,
\end{align*}
which is \eqref{eq:check-regret-lower-tool}.
\end{proof}

\begin{lemma}[Uniform quantile-error conversion]
\label{lemma:explicit-quantile-conversion}
Suppose Assumptions~\ref{ass:tail} and~\ref{ass:kernel-score} hold, and let $\lambda\ge0$. Lemma~\ref{lem:kernel-cdf-form} gives $D_K(g)\ge\alpha_K\mathcal C(g)=2\alpha_K\int_0^1e_g(u)\,du$. Let $\mathcal I=[a,b]\subset(0,1)$ be closed with $a<b$. Define
\begin{equation*}
    c_{\mathcal I}:=\min_{\tau\in\mathcal I}\tau(1-\tau),
    \qquad
    B_{\mathcal I}
    :=B_0+\frac1\kappa
       \max\left\{
         \left|\log\frac{a}{1-a}\right|,
         \left|\log\frac{b}{1-b}\right|
       \right\}.
\end{equation*}
When $\lambda>0$, let $\Pi$ have density $\pi$ and write $\underline\pi_{\mathcal I}=\inf_{\tau\in\mathcal I}\pi(\tau)>0$. When $\lambda=0$, set $\underline\pi_{\mathcal I}=0$ and no weighting assumption is needed. Let $\mathcal I_0\subset\operatorname{int}(\mathcal I)$ be a nonempty closed interval and define
\begin{equation*}
    \eta_{\mathcal I_0,\mathcal I}
    :=\operatorname{dist}(\mathcal I_0,\partial\mathcal I)>0,
    \qquad
    L_{\mathcal I}:=\frac{1}{\kappa c_{\mathcal I}},
    \qquad
    c_{3,\mathcal I_0,\mathcal I}
    :=
    \frac{\kappa c_{\mathcal I}}
         {8L_{\mathcal I}
          \{2+\kappa L_{\mathcal I}\eta_{\mathcal I_0,\mathcal I}\}}.
\end{equation*}
For every measurable $g:\cX\times(0,1)\to J$ with $\|g\|_\infty\le B_{M,J}$ that is continuous and nondecreasing in its second argument for each $x$, the following bound holds:
\begin{align}
    \E_X\sup_{\tau\in\mathcal I_0}
    |g(X,\tau)-Q_0(X,\tau)|^2
    \le{}&
    c_{3,\mathcal I_0,\mathcal I}^{-2/3}
    \left\{
        \frac{\mathcal E_{\lambda,\Pi,K}(g)}
             {2\alpha_K+\lambda\underline\pi_{\mathcal I}}
    \right\}^{2/3}
    \nonumber\\
    &+
    \frac{8+2\kappa(B_{M,J}+B_{\mathcal I})}
         {\eta_{\mathcal I_0,\mathcal I}\kappa c_{\mathcal I}}
    \frac{\mathcal E_{\lambda,\Pi,K}(g)}
         {2\alpha_K+\lambda\underline\pi_{\mathcal I}}.
    \label{eq:combined-pointwise-quantile-control}
\end{align}
For a data-dependent estimator, $\E_X$ in these inequalities denotes expectation with respect to an independent test covariate $X\sim P_X$, conditional on the training sample and the auxiliary draws used to construct the estimator. Consequently, the bounds apply pathwise to the fitted estimator on any event controlling its combined excess risk.

\end{lemma}

\begin{remark}
For small errors, monotonicity and the local Lipschitz bound on $Q_0$ imply that an error of size $\epsilon$ persists, up to a constant factor, over an interval of length proportional to $\epsilon$. The integrated check regret is then at least of order $\epsilon^3$, giving the $2/3$ power in the squared uniform-error bound.
\end{remark}
\begin{proof}[Proof of Lemma~\ref{lemma:explicit-quantile-conversion}]
Fix $x\in\cX$ and $u\in\mathcal I$. Write
\[
    q(u)=Q_0(x,u),
    \qquad
    \delta(u)=g(x,u)-q(u),
\]
and let
\[
    e_{x,g}(u)
    :=\E\!\left[
      \rho_u\{Y-g(x,u)\}-\rho_u\{Y-q(u)\}\mid X=x
    \right].
\]
Lemma~\ref{lem:check-regret-curvature} gives
\begin{equation}
    e_{x,g}(u)
    \ge
    \frac{\kappa u(1-u)}{2+\kappa|\delta(u)|}
    \delta(u)^2.
    \label{eq:proof-check-curvature-regret}
\end{equation}
Since Lemma~\ref{lem:kernel-cdf-form} gives $D_K(g)\ge\alpha_K\mathcal C(g)=2\alpha_K\int_0^1e_g(u)\,du$, and the weighted check component is nonnegative, the local lower bound on $\pi$ gives
\[
    \int_{\mathcal I}e_g(u)du
    \le
    \frac{\mathcal E_{\lambda,\Pi,K}(g)}
         {2\alpha_K+\lambda\underline\pi_{\mathcal I}}.
\]

The logarithmic quantile envelope implies $|q(u)|\le B_{\mathcal I}$ on $\mathcal I$, and $|g(x,u)|\le B_{M,J}$, so $|g(x,u)-q(u)|\le B_{M,J}+B_{\mathcal I}$. For the interior-uniform bound, fix $x$ and set
\[
    d_x:=\sup_{u\in\mathcal I_0}|g(x,u)-q(u)|,
    \qquad
    r_x:=\int_{\mathcal I}e_{x,g}(u)du.
\]
The supremum is attained because $g(x,\cdot)$ and $q$ are continuous on $\mathcal I_0$. Equation~\eqref{eq:first-derivative-tail} implies that $q$ is $L_{\mathcal I}$-Lipschitz on $\mathcal I$. Put $\eta=\eta_{\mathcal I_0,\mathcal I}$ and $d_{\mathrm{thr}}=2L_{\mathcal I}\eta$.

Suppose first that $d_x\le d_{\mathrm{thr}}$. If the maximum is attained with positive sign at $u_0$, then monotonicity of $g$ and Lipschitz continuity of $q$ imply
\(
    g(x,u)-q(u)\ge{d_x}/{2}
\)
for $u\in[u_0,u_0+d_x/(2L_{\mathcal I})]$. If the maximum is attained with negative sign, the analogous interval lies to the left of $u_0$. In either case the interval is contained in $\mathcal I$ and has length $d_x/(2L_{\mathcal I})$. Since $z\mapsto z^2/(2+\kappa z)$ is increasing on $[0,\infty)$, \eqref{eq:proof-check-curvature-regret} gives on this interval
\(
    e_{x,g}(u)
    \ge
    {\kappa c_{\mathcal I}d_x^2}/
         {(4\{2+\kappa L_{\mathcal I}\eta\})}.
\)
Therefore, \(r_x \ge c_{3,\mathcal I_0,\mathcal I}d_x^3\) and \(d_x\le d_{\mathrm{thr}}\).

If $d_x>d_{\mathrm{thr}}$, the same monotonicity argument over an interval of length $\eta$ gives $|g(x,u)-q(u)|\ge d_x/2$ throughout that interval. Hence
\(
    r_x
    \ge
    {\eta\kappa c_{\mathcal I}d_x^2}/
         {(4\{2+\kappa d_x/2\})}.
\)
Since $d_x\le B_{M,J}+B_{\mathcal I}$,
\[
    d_x^2
    \le
    \frac{8+2\kappa(B_{M,J}+B_{\mathcal I})}
         {\eta\kappa c_{\mathcal I}}r_x,
    \qquad d_x>d_{\mathrm{thr}}.
\]
Combining the two cases gives, for every $x$,
\[
    d_x^2
    \le
    c_{3,\mathcal I_0,\mathcal I}^{-2/3}r_x^{2/3}
    +
    \frac{8+2\kappa(B_{M,J}+B_{\mathcal I})}
         {\eta\kappa c_{\mathcal I}}r_x.
\]
Taking expectation over $X$ and applying Jensen's inequality to the concave map $s\mapsto s^{2/3}$ yields \eqref{eq:combined-pointwise-quantile-control}, because
\[
    \E_Xr_X
    =\int_{\mathcal I}e_g(u)du
    \le
    \frac{\mathcal E_{\lambda,\Pi,K}(g)}
         {2\alpha_K+\lambda\underline\pi_{\mathcal I}}.
\]
\end{proof}

\medskip \noindent \textbf{Finite-sieve conversion on a moving region.}
Let $\mathcal I_n\subset\mathcal J_n$ and $\mathcal I_{0,n}\subset\operatorname{int}(\mathcal I_n)$ be as in Theorem~\ref{thm:combined-ERM-rate}. Suppose $\lambda>0$ and that the approximation and endpoint conditions in Theorem~\ref{thm:combined-global-energy-rate} hold. Write
\begin{equation}
\begin{aligned}
\mathfrak r_{\lambda,K,\mathcal I_n}(n,M,N,m,c):=\frac1{2\alpha_K+\lambda\underline\pi_n}\bigg\{&\varepsilon_{{\rm opt},n} + \frac{\log M}{M^2}+\frac{\lambda}{M^2\delta_n^2} +(\log M)^2N^{-2\gamma}(\log N)^{2\xi_1}\\
&+\left(1+\frac2m\right)\log M\frac{N(\log N)^{\xi_2}\log(n\Lambda_M)+c\log n}{n} \bigg\}.
\label{eq:targeted-finite-rate}
\end{aligned}
\end{equation}
The numerator bounds the combined MMD--check excess risk on the high-probability event, while the denominator is precisely the local comparison from Lemma~\ref{lemma:explicit-quantile-conversion}. Since $B_{M,J}=O(\log M)$, $c_{\mathcal I_n}\ge\delta_n/2$, and $B_{\mathcal I_n}\le B_0+\kappa^{-1}\log(1/\delta_n)$, the two constants in the conversion lemma satisfy
\[
c_{3,\mathcal I_{0,n},\mathcal I_n}^{-2/3}\le C\left\{\frac{1+\eta_n/\delta_n}{\delta_n^2}\right\}^{2/3},\qquad \frac{8+2\kappa(B_{M,J}+B_{\mathcal I_n})}{\eta_n\kappa c_{\mathcal I_n}}\le C\frac{1+\log M+\log(1/\delta_n)}{\eta_n\delta_n}.
\]
Thus, with $\mathfrak r=\mathfrak r_{\lambda,K,\mathcal I_n}(n,M,N,m,c)$,
\begin{equation}
\E_X\sup_{\tau\in\mathcal I_{0,n}}|\widehat g(X,\tau)-Q_0(X,\tau)|^2\le C\left[\left\{\frac{1+\eta_n/\delta_n}{\delta_n^2}\mathfrak r\right\}^{2/3}+\frac{1+\log M+\log(1/\delta_n)}{\eta_n\delta_n}\mathfrak r\right].
\label{eq:general-targeted-uniform-rate}
\end{equation}

\begin{proof}[Proof of Theorem~\ref{thm:combined-ERM-rate}]
With $M_n,N_n$ from \eqref{eq:optimal-M-N}, the global combined-risk bound \eqref{eq:optimized-combined-risk} implies $\mathfrak r_{\lambda,K,\mathcal I_n}(n,M_n,N_n,m,c)\le Cr_n^\star$, where constants depend only on the fixed kernel, weighting and regularity parameters. The polynomial lower bound on $\delta_n$ gives $1+\log M_n+\log(1/\delta_n)\le C\log n$. Substitution in \eqref{eq:general-targeted-uniform-rate} proves \eqref{eq:targeted-uniform-rate}, on the same event as the global risk bound.
\end{proof}

\medskip \noindent \textbf{Rate interpretation.}
For an interior target with $\mathcal I_n=[\tau_0-h_n/2,\tau_0+h_n/2]$ and $\mathcal I_{0,n}=[\tau_0-h_n/4,\tau_0+h_n/4]$, where $h_n=n^{-\zeta}$, we have $\eta_n=h_n/4$ and $\underline\pi_n=h_n^{-1}$ under uniform weighting on $\mathcal I_n$. Consequently, for fixed $\lambda>0$, the statistical part of the squared uniform error is bounded by
\begin{equation}
\E_X\sup_{\tau\in\mathcal I_{0,n}}|\widehat g_n(X,\tau)-Q_0(X,\tau)|^2=\widetilde{\mathcal O}_P\big(n^{-2(\nu_\star+\zeta)/3}+n^{-\nu_\star}+n^{-2\zeta/3}\varepsilon_{{\rm opt},n}^{2/3}+\varepsilon_{{\rm opt},n}\big).
\label{eq:shrinking-target-rate}
\end{equation}
For $\zeta\ge\nu_\star/2$, the statistical polynomial rate becomes $n^{-\nu_\star}$, up to logarithms. The second statistical term has this rate because the buffer shrinks at the same scale as $h_n$. For targets moving towards the response-tail endpoints, the explicit $\delta_n$ and $\eta_n$ factors in \eqref{eq:general-targeted-uniform-rate} must be retained; the fixed-interior exponent does not transfer without adjustment.

\subsection{Check-only training as a separate criterion}
\label{supp:check-endpoint}

In this subsection, set $J=\mathbb R$. The combined objective retains its MMD term for every finite $\lambda$.
We separately give a fixed-auxiliary-sample guarantee for
check-only training.

\begin{lemma}[Pure weighted-check estimation]
\label{prop:check-endpoint}
Suppose Assumptions~\ref{ass:tail}, \ref{ass:shared-increment-surface}, and \ref{ass:bounded-weighting} hold. For $m\ge1$, let $\widehat g_{\mathrm Q,\Pi_n,M,N,m}$ be a measurable minimizer of $\widehat{\cR}_{\mathrm Q,m}^{\Pi_n}$ over $\cG_{M,N}^{B,\mathrm{surf}}$, assuming it exists. For every $c>0$, $n\ge2$, even $M\ge2$ satisfying $M\delta_n>2C_{\rm mid}+1$, and $N\ge N_0$, with probability at least $1-n^{-c}$,
\begin{align}
e_{\Pi_n}(\widehat g_{\mathrm Q,\Pi_n,M,N,m})
\le C_1\bigg\{&
 \frac{\log M}{M^2}+\frac{1}{M^2\delta_n^2}
 +(\log M)^2N^{-2\gamma}(\log N)^{2\xi_1}
 \nonumber\\
&+\left(1+\frac1m\right)\log M\,
 \frac{N(\log N)^{\xi_2}\log(n\Lambda_M)+c\log n}{n}\bigg\}.
\label{eq:check-endpoint-rate}
\end{align}
Here $e_{\Pi_n}=\cR_{\mathrm Q}^{\Pi_n}-\cR_{\mathrm Q}^{\Pi_n}(Q_0)$, and $C_1$ depends only on the fixed endpoint-weight, tail and network-class constants, not on the interior concentration of $\Pi_n$. Under the polynomial lower bound on $\delta_n$, at $M_n,N_n$ from \eqref{eq:optimal-M-N}, the bound is at most
\[
    C_2(1+c)n^{-\nu_\star}(\log n)^\chi
\]
for all sufficiently large $n$, with $C_2$ also allowed to depend on $c_0,\iota$.

If $\pi_n\ge\underline\pi_{\mathcal I}>0$ on a closed interior interval $\mathcal I$, then $\int_{\mathcal I}e_g(u)du\le e_{\Pi_n}(g)/\underline\pi_{\mathcal I}$, so the deterministic quantile-curvature and monotonicity argument in Lemma~\ref{lemma:explicit-quantile-conversion} gives the corresponding local uniform quantile bound with this normalized regret. When the weighting density has a global lower bound $\underline\pi>0$, $\mathcal C(g)\le2\underline\pi^{-1}e_{\Pi_n}(g)$. Without this extra global condition, check-only training need not identify the full conditional distribution.
\end{lemma}

\begin{proof}
Let $b=Q_{0,M}^B$ be the clipped true quantile and $g^\dagger$ the common oracle. By \eqref{eq:check-second-moment-localization}, the levelwise check-score difference relative to $b$ has a second moment bounded by $K_{Q,M}$ times its nonnegative clipped-reference check regret. For one observation let $R_i(g)=m^{-1}\sum_{j=1}^m[\rho_{T_{ij}}\{Y_i-g(X_i,T_{ij})\}-\rho_{T_{ij}}\{Y_i-b(X_i,T_{ij})\}]$. Conditional on $(X_i,Y_i)$, independence of the $m$ latent levels gives $\E\operatorname{Var}_{\rm aux}(R_i(g)\mid X_i,Y_i)\le (K_{Q,M}/m)\{\cR_Q^{\Pi_n}(g)-\cR_Q^{\Pi_n}(b)\}$. The squared conditional-mean difference is bounded by the same risk difference times $K_{Q,M}$ by Jensen's inequality; hence
\[
\operatorname{Var}\{R_i(g)\}\le K_{Q,M}(1+1/m)\{\cR_Q^{\Pi_n}(g)-\cR_Q^{\Pi_n}(b)\}.
\]
The row differences are bounded by $2B_{M,J}$, have Lipschitz constant one in $\|g-h\|_\infty$, and are independent across observations. Applying Bernstein's inequality to a covering net, followed by the same approximate-ERM comparison as in Lemma~\ref{lemma:explicit-combined-ERM-bound}, gives a bound on the clipped-reference check regret of the estimator in terms of the clipped-reference regret of $g^\dagger$, the stated entropy term, and $1+1/m$. The oracle calculation \eqref{eq:proof-weighted-oracle} gives
\[
e_{\Pi_n}(g^\dagger)\le\frac{K_w}2\Delta_{M,N}+\frac{C_{\rm int}}2\{(M\delta_n)^{-2}+\Lambda_M^2\varepsilon_N^2\}.
\]
Because $b$ minimizes the weighted check population risk among bounded quantile maps, its excess risk $e_{\Pi_n}(b)$ is nonnegative and the exact relation $\cR_Q^{\Pi_n}(g)-\cR_Q^{\Pi_n}(b)=e_{\Pi_n}(g)-e_{\Pi_n}(b)$ allows the clipping bias to cancel in the ERM comparison. Combining the resulting terms yields \eqref{eq:check-endpoint-rate}. Taking $M_n,N_n$ as in \eqref{eq:optimal-M-N} gives the optimized order. The local and global comparisons follow by integrating the pointwise nonnegative check regrets with the stated lower bounds on the weighting density.
\end{proof}

If $\Pi_n=\Unif(\mathcal I_n)$ for a proper interior interval, a check-only risk constrains the quantile map only on $\mathcal I_n$. Monotone maps agreeing on that interval may differ outside it and generate distinct conditional laws. This is why the MMD component remains part of the combined objective at every finite $\lambda$.

\section{Proof of the Multivariate Response Extension}
\label{supp:multivariate-proof}

This section proves Theorem~\ref{thm:multivariate-energy-rate}. The scalar localization argument for fixed auxiliary sample size is applied to the sum of the coordinatewise energy losses evaluated at the observed conditioning variables. Since $d$ is fixed, summing the corresponding variance and envelope bounds changes only the constants. The additional step is a deterministic transfer from the aggregate stagewise risk $R(g)$ to the energy risk of the jointly generated response.

\begin{lemma}[Triangular transfer from stagewise risk to joint energy]
\label{lem:triangular-risk-transfer}
Under the bounded support, density, Lipschitz, and latent slope conditions in Assumption~\ref{ass:triangular-class}, there exists a finite constant $C_{\rm tr}$ depending only on these fixed quantities and on $d$ such that every $g\in\cG_{M,N}^{\triangle}$ satisfies
\begin{equation}
    J(g)\le C_{\rm tr}R(g).
    \label{eq:triangular-risk-transfer}
\end{equation}
\end{lemma}

\begin{proof}
We proceed in three steps. First, fix $j$ and $w\in\mathcal W_j$. For a monotone $g_j(w,\cdot)$ taking values in $K_j$, the scalar energy excess risk equals the squared $L^2$ distance between the fitted and true conditional CDFs. Equivalently, the energy and check loss identity together with the lower density bound gives
\[
    \underline f_j\,
    \E_{W_j,U_j}
    |g_j(W_j,U_j)-Q_{0,j}(W_j,U_j)|^2
    \le
    R_j(g_j).
\]
Thus the stagewise energy risk controls squared map error when the generator is evaluated at the true conditioning variables.

Second, couple the true and generated triangular systems using the same $U_1,\ldots,U_d$. Adding and subtracting the fitted generator evaluated at the true preceding coordinates gives
\[
    |Y_j^g-Y_j^0|
    \le
    \sum_{k<j}L_{jk}|Y_k^g-Y_k^0|
    +
    |g_j(X,Y_{<j}^0,U_j)
      -Q_{0,j}(X,Y_{<j}^0,U_j)|.
\]
Let $\boldsymbol\upsilon$ collect the root mean squared coordinate differences and let $\boldsymbol\varpi$ collect the corresponding root mean squared map errors evaluated at the true conditioning variables. With the strictly lower triangular matrix $\mathbf L_\triangle=(L_{jk})$, Minkowski's inequality gives
\[
    \boldsymbol\upsilon
    \le
    \mathbf L_\triangle\boldsymbol\upsilon
    +\boldsymbol\varpi,
    \qquad
    \boldsymbol\upsilon
    \le
    (I-\mathbf L_\triangle)^{-1}\boldsymbol\varpi
    =
    \{I+\mathbf L_\triangle+\cdots+\mathbf L_\triangle^{d-1}\}
    \boldsymbol\varpi.
\]
Since $\mathbf L_\triangle^d=0$, no contraction condition on the entries of $\mathbf L_\triangle$ is needed. Combining this relation with the calibration bound yields
\[
    \E\|Y^g-Y^0\|_2^2
    \le
    C_1R(g)
\]
for a finite constant $C_1$ depending only on $d$, the Lipschitz constants in the preceding coordinates, and the density lower bounds.

Third, consider the interpolation \(Y^s=(1-s)Y^0+sY^g\) for \(0\le s\le1\).
Conditional on $X$ and $U_1,\ldots,U_{j-1}$, the true and fitted $j$th coordinates are increasing functions of $U_j$. The upper density bound implies
\[
    Q_{0,j}(w,v)-Q_{0,j}(w,u)
    \ge
    \frac{v-u}{\overline f_j},
    \qquad 0< u<v < 1,
\]
while Assumption~\ref{ass:triangular-class} gives \(g_j(w,v)-g_j(w,u) \ge a_j(v-u)\). Hence the interpolated $j$th coordinate has lower latent slope
\[
    \widetilde a_j
    :=
    \min\{a_j,1/\overline f_j\}>0.
\]
Conditional on $(X,U_{<j})$, the interpolated coordinate $Y_j^s$ is a monotone function of the independent uniform $U_j$ with slope bounded below by $\widetilde a_j$, so its conditional density is bounded by $\widetilde a_j^{-1}$. Since $Y_{<j}^s$ is measurable with respect to $(X,U_{<j})$, conditioning instead on $(X,Y_{<j}^s)$ preserves this density bound by conditional mixing. Applying the resulting conditional density bounds successively over $j$ shows that, conditional on $X$, every interpolation law has a Lebesgue density bounded by
\[
    \prod_{j=1}^d\widetilde a_j^{-1}.
\]

It remains to convert the squared displacement under this common-latent coupling into energy risk. For $d\ge2$, suppose a coupling $(A,B)$ satisfies $\E\|A\|_2+\E\|B\|_2<\infty$, has finite second displacement, and every interpolation
\(
    A_s=(1-s)A+sB
\)
has density bounded by $\overline h$. Then
\begin{equation}
    \mathcal E_d\{\mathcal L(A),\mathcal L(B)\}
    \le
    \frac{C_d}{2}
    \overline h^{1/d}
    \E\|A-B\|_2^2,
    \qquad
    C_d
    =
    1+\frac{|\mathbb S^{d-1}|}{d-1}.
    \label{eq:quadratic-energy-transfer}
\end{equation}
To verify this bound, let $(A',B')$ be an independent copy, set $D=B-A$ and $D'=B'-A'$, and define
\[
    H_\epsilon(s,t)
    :=
    \E\phi_\epsilon(A_s-A_t'),
    \qquad
    \phi_\epsilon(z)
    =
    (\|z\|_2^2+\epsilon^2)^{1/2}.
\]
The regularized energy difference equals
\[
    -\frac12
    \int_0^1\int_0^1
    \partial_{st}H_\epsilon(s,t)
    \,ds\,dt.
\]
Since \(\|\nabla^2\phi_\epsilon(z)\|_{\rm op} \le \|z\|_2^{-1}\) and, for any density $p\le\overline h$,
\[
    \sup_z
    \int
    \frac{p(w)}{\|z-w\|_2}
    \,dw
    \le
    C_d\overline h^{1/d},
\]
conditioning on either copy and using \(2\|D\|_2\|D'\|_2 \le \|D\|_2^2+\|D'\|_2^2\) gives
\[
    |\partial_{st}H_\epsilon(s,t)|
    \le
    C_d\overline h^{1/d}
    \E\|A-B\|_2^2.
\]
The integral bound follows by splitting the integral over $w$ at radius $\overline h^{-1/d}$. Integrating over $(s,t)$ and letting $\epsilon\downarrow0$ proves \eqref{eq:quadratic-energy-transfer}. For $d=1$, the joint and stagewise risks coincide. For $d\ge2$, applying this inequality conditionally on $X$ with $(A,B)=(Y^0,Y^g)$ and then integrating over $X$ proves \eqref{eq:triangular-risk-transfer}.
\end{proof}

\begin{proof}[Proof of Theorem~\ref{thm:multivariate-energy-rate}]
For observation $i$, let $D_{ij,m}(g_j)$ denote the difference between the $j$th empirical energy loss contribution evaluated at $g_j$ and at $Q_{0,j}$, with both evaluated at \( W_{ij}=(X_i,Y_{i,<j}), \) and set
\[
    D_{i,m}^{\triangle}(g)
    :=
    \sum_{j=1}^dD_{ij,m}(g_j).
\]
The random vectors corresponding to different observations are independent. Let $\Psi_j$ be the single-pair energy kernel difference between $g_j$ and $Q_{0,j}$, evaluated using the same auxiliary draws. The pair-loss Lipschitz bound, together with the density calibration established in the proof of Lemma~\ref{lem:triangular-risk-transfer}, gives
\[
    \E\Psi_j^2
    \le 4\E|g_j(W_j,U_j)-Q_{0,j}(W_j,U_j)|^2
    \le \frac{4}{\underline f_j}R_j(g_j).
\]
This uses the density lower bound in Assumption~\ref{ass:triangular-class} and does not require the scalar tail regularity conditions. Conditional on the observed row, the Hoeffding decomposition bounds the auxiliary variance by $2/m$ times this pair second moment. Jensen's inequality bounds the variance of the conditional mean by the same second moment, so the law of total variance gives
\[
    \Var\{D_{ij,m}(g_j)\}
    \le
    C\left(1+\frac2m\right)R_j(g_j).
\]
Independence across coordinates is not required. Indeed,
\[
\begin{aligned}
    \Var\{D_{i,m}^{\triangle}(g)\}\le
    d\sum_{j=1}^d
    \Var\{D_{ij,m}(g_j)\}\le
    C\left(1+\frac2m\right)R(g).
\end{aligned}
\]
The fixed coordinate supports also give uniform envelope and Lipschitz bounds for the summed loss contribution. For two candidates $g,h$, inserting the true conditional quantiles and using $(a+b)^2\le2a^2+2b^2$ gives a summed pair-score second moment at most $A_\triangle\{R(g)+R(h)\}$, with a fixed $A_\triangle$. The same conditional variance decomposition gives the factor $1+2/m$ for the row difference. Let $\Delta_\triangle$ denote the right-hand side of \eqref{eq:triangular-approximation}, including $C_A$. Choose a deterministic $g^\dagger$ in the constrained class with $R(g^\dagger)\le2\Delta_\triangle$; attainment of the infimum is not required. With a net of radius $\epsilon=n^{-1}$ and
\[
s=c\log n+\log2+C_HN(\log N)^{\xi_{2,\triangle}}\log(C_HMn),
\]
Bernstein's inequality and the union bound give, for every net element, $(P-P_n)\{\ell(g)-\ell(g^\dagger)\}\le\{R(g)+R(g^\dagger)\}/4+C(1+2/m)s/n$. The loss has fixed envelope and Lipschitz constants because all coordinate ranges are fixed. Approximating the empirical minimizer by a net element and using its optimization tolerance gives $R(\widehat g)\le(5/3)R(g^\dagger)+C(1+2/m)s/n+C/n+(4/3)\varepsilon_{{\rm opt},n}$, by the same algebra as in Lemma~\ref{lemma:explicit-combined-ERM-bound}. This argument uses only Assumptions~\ref{ass:triangular-class} and~\ref{ass:triangular-approximation}, not Assumption~\ref{ass:kernel-score}. Consequently,

\[
\begin{aligned}
    R(\widehat g_{M,N,m}^{\triangle})
    \le C\bigg\{&
    \frac{\log M}{M^2}
    +(\log M)^2
    N^{-2\gamma_\triangle}
    (\log N)^{2\xi_{1,\triangle}}\\
    &+\left(1+\frac2m\right)\log M
    \frac{
        N(\log N)^{\xi_{2,\triangle}}
        \log(CnM)
        +c\log n
    }{n}
    +\varepsilon_{{\rm opt},n}
    \bigg\}
\end{aligned}
\]
with probability at least $1-n^{-c}$. Since $M\ge2$, the bounded envelope constants may be absorbed into a constant multiple of $\log M$. Lemma~\ref{lem:triangular-risk-transfer} then gives \eqref{eq:multivariate-main-bound}.

Choosing $M$ of order $N^{\gamma_\triangle}$ up to logarithmic factors and balancing the neural approximation term with $N/n$ gives
\[
    N_n\asymp n^{1/(1+2\gamma_\triangle)},
    \qquad
    M_n\asymp N_n^{\gamma_\triangle},
\]
and therefore
\[
    J(\widehat g_{M_n,N_n,m}^{\triangle})
    =
    \widetilde{\mathcal O}_P
    \left(
        n^{-2\gamma_\triangle/(1+2\gamma_\triangle)}
    \right)
    +\mathcal O(\varepsilon_{{\rm opt},n}).
\]
Under the isotropic benchmark described after Theorem~\ref{thm:multivariate-energy-rate},
\[
    \gamma_\triangle=\frac{h}{p+d},
\]
which gives the stated exponent $2h/(2h+p+d)$.
\end{proof}

\medskip \noindent \textbf{A concrete BP sufficient condition.}
For a coordinatewise generator
\[
    g_j(w,u)
    =
    \sum_{k=0}^M
    \beta_{jk}(w)b_{M,k}(u),
\]
the range and stability requirements in Assumption~\ref{ass:triangular-class} are satisfied, for example, if
\[
    l_j\le\beta_{jk}(w)\le r_j,
    \qquad
    M\{\beta_{j,k+1}(w)-\beta_{jk}(w)\}\ge a_j,
\]
together with a uniform Lipschitz bound on the coefficient functions in the preceding coordinates. These restrictions preserve the entropy order, up to a constant rescaling of the covering radius, but the approximation bound must still be verified for the constrained class itself.

If the coordinatewise networks have fixed depth, total sparsity of order $N$, polynomially bounded weights, and the stated approximation property, standard covering bounds for sparse ReLU networks give the entropy form in \eqref{eq:triangular-entropy}. This is one sufficient way to verify the complexity condition in Assumption~\ref{ass:triangular-approximation}.

\singlespacing
\setlength{\bibsep}{1pt}
\putbib[reference]

\end{bibunit}

\end{document}